\documentclass{aa}

\usepackage{graphicx}
\usepackage{txfonts}
\usepackage{placeins}

\usepackage{natbib,twoopt}
\usepackage{amsmath}
\usepackage{amscd}
\usepackage[breaklinks=true]{hyperref}
\bibpunct{(}{)}{;}{a}{}{,}
\makeatletter
\newcommandtwoopt{\citeads}[3][][]{\href{http://adsabs.harvard.edu/abs/#3}%
{\def\hyper@linkstart##1##2{}%
\let\hyper@linkend\@empty\citealp[#1][#2]{#3}}}
\newcommandtwoopt{\citepads}[3][][]{\href{http://adsabs.harvard.edu/abs/#3}%
{\def\hyper@linkstart##1##2{}%
\let\hyper@linkend\@empty\citep[#1][#2]{#3}}}
\newcommandtwoopt{\citetads}[3][][]{\href{http://adsabs.harvard.edu/abs/#3}%
{\def\hyper@linkstart##1##2{}%
\let\hyper@linkend\@empty\citet[#1][#2]{#3}}}
\newcommandtwoopt{\citeyearads}[3][][]%
{\href{http://adsabs.harvard.edu/abs/#3}
{\def\hyper@linkstart##1##2{}%
\let\hyper@linkend\@empty\citeyear[#1][#2]{#3}}}
\makeatother

\hypersetup{hidelinks}
\usepackage{etoolbox}
\let\oldhref\href
\renewcommand{\href}[2]{\oldhref{#1}{\hbox{#2}}}

\newcommand{\gacs}[1]{{\footnotesize\texttt{#1}}}
\usepackage{wasysym}

\providecommand\gaia{\textit{Gaia}\xspace}
\newcommand{\gdr}[1]{{\gaia~DR#1}}

\newcommand{\muas}{\ensuremath{\,{\mu}\text{as}}\xspace}
\newcommand{\muasyr}{\ensuremath{\,\mu\text{as\,yr}^{-1}}\xspace}

\usepackage{amstext}
\usepackage{array}

\begin{document}

\title{\textit{Gaia} Data Release 4}
\subtitle{The astrometric solution}

\author{
\fontsize{9}{11}\selectfont
J.~Hern\'{a}ndez\inst{\ref{inst:esac}}\corrauth{jose.hernandez@esa.int}
\and L.~Lindegren\inst{\ref{inst:lund}}\email{lennart.lindegren@fysik.lu.se}
\and S.~Klioner\inst{\ref{inst:tud}}\email{sergei.klioner@tu-dresden.de}
\and U.~Bastian\inst{\ref{inst:ari}}\email{bastian@ari.uni-heidelberg.de}
\and A.~Bombrun\inst{\ref{inst:hespaceesac}}\email{alex.bombrun+dpac@gmail.com}
\and C.~Crowley\inst{\ref{inst:hespaceesac}}\email{Cian.Crowley@ext.esa.int}
\and E.~Gerlach\inst{\ref{inst:tud}}\email{enrico.gerlach@tu-dresden.de}
\and M.~Ramos-Lerate\inst{\ref{inst:vega}}\email{mercedes.ramos@ext.esa.int}
\and H.~Steidelm{\"u}ller\inst{\ref{inst:tud}}\email{hagen.steidelmueller@tu-dresden.de}
\and J.~Casta\~{n}eda\inst{\ref{inst:dapcom},\ref{inst:ub},\ref{inst:ieec}} \email{jcastapo@fqa.ub.edu}
\and M.~Davidson\inst{\ref{inst:ed}}\email{mdv@roe.ac.uk}
\and N.~Rowell\inst{\ref{inst:ed}}\email{nr@roe.ac.uk}
\and A.~de~Torres\inst{\ref{inst:hespaceesac}}\email{Alfonso.DeTorres@ext.esa.int}
\and A.~Delgado\inst{\ref{inst:starion}}\email{Arancha.Delgado@ext.esa.int}
\and J.~Sahlmann\inst{\ref{inst:esac}}\email{johannes.sahlmann@esa.int}
\and D.~Teyssier\inst{\ref{inst:esac},\ref{inst:vega}} \email{david.teyssier@esa.int}
\and D.~Hobbs\inst{\ref{inst:lund}}\email{david.hobbs@fysik.lu.se}
\and I.~Dolgakov\inst{\ref{inst:tud}}\email{ivan.dolgakov@tu-dresden.de}
\and R.~Geyer\inst{\ref{inst:tud}}\email{robin.geyer@tu-dresden.de}
\and J.~Meichsner\inst{\ref{inst:tud}}\email{jan.meichsner@tu-dresden.de}
\and F.~Torra\inst{\ref{inst:starion}}\email{Ferran.Torra@ext.esa.int}
\and M.~Biermann\inst{\ref{inst:ari}}\email{biermann@ari.uni-heidelberg.de}
\and U.~Lammers\inst{\ref{inst:esac}}\email{uwe.lammers@esa.int}
\and I.~Ortiz~de~Landaluce\inst{\ref{inst:vega}}\email{Inaki.Ortiz@ext.esa.int}
\and N.~Gaillard\inst{\ref{inst:esac}}\email{nellygaillard.ng@gmail.com}
\and C.~Fabricius\inst{\ref{inst:ieec},\ref{inst:ub},\ref{inst:cu3-0024}}
\and J.~Portell\inst{\ref{inst:dapcom},\ref{inst:ub},\ref{inst:ieec}}
\and G.~Gracia-Abril\inst{\ref{inst:cu3-0081},\ref{inst:ari}}
\and U.~Abbas\inst{\ref{inst:cu3-0042}}
\and A.~Abreu Aramburu\inst{\ref{inst:cu3-0164}}
\and V.S.~Akhmetov\inst{\ref{inst:cu3-0042},\ref{inst:cu3-0167},\ref{inst:cu3-0168}}
\and M.~Altmann\inst{\ref{inst:ari},\ref{inst:cu3-0088}}
\and L.~Balaguer-N\'{u}\~{n}ez\inst{\ref{inst:ieec},\ref{inst:ub},\ref{inst:cu3-0024}}
\and Z.~Balog\inst{\ref{inst:ari}}
\and C.~Barache\inst{\ref{inst:cu3-0088}}
\and U.~Becciani\inst{\ref{inst:cu3-0131}}
\and M.~Bernet\inst{\ref{inst:ub},\ref{inst:cu3-0024},\ref{inst:ieec}}
\and C.~Bertolotto\inst{\ref{inst:cu3-0072}}
\and S.~Bertone\inst{\ref{inst:cu3-0042},\ref{inst:cu3-0216}}
\and L.~Bianchi\inst{\ref{inst:cu3-0217}}
\and S.~Bouquillon\inst{\ref{inst:cu3-0088}}
\and A.G.A.~Brown\inst{\ref{inst:cu3-0001}}
\and B.~Bucciarelli\inst{\ref{inst:cu3-0042},\ref{inst:cu3-0210}}
\and D.~Busonero\inst{\ref{inst:cu3-0042}}
\and A.G.~Butkevich\inst{\ref{inst:cu3-0042}}
\and R.~Buzzi\inst{\ref{inst:cu3-0042}}
\and D.~Cabezas\inst{\ref{inst:cu3-0101}}
\and R.~Cancelliere\inst{\ref{inst:cu3-0242}}
\and H.~C\'{a}novas\inst{\ref{inst:vega}}
\and T.~Carlucci\inst{\ref{inst:cu3-1589}}
\and V.~Cesare\inst{\ref{inst:cu3-0256}}
\and P.~Charlot\inst{\ref{inst:cu3-0014}}
\and M.~Crosta\inst{\ref{inst:cu3-0042},\ref{inst:cu3-0275}}
\and R.~Drimmel\inst{\ref{inst:cu3-0042}}
\and P.~Esquej\inst{\ref{inst:starion}}
\and A.~Fernandez Centeno\inst{\ref{inst:cu3-0101}}
\and J.~Fern\'{a}ndez-Hern\'{a}ndez\inst{\ref{inst:starion}}
\and A.~Fienga\inst{\ref{inst:cu3-0325},\ref{inst:cu3-0326}}
\and L.~Filipello\inst{\ref{inst:cu3-0042},\ref{inst:cu3-0210}}
\and E.~Fraile Garcia\inst{\ref{inst:starion}}
\and M.~Gai\inst{\ref{inst:cu3-0042}}
\and N.~Garralda Torres\inst{\ref{inst:cu3-0114}}
\and R.~Guerra\inst{\ref{inst:esac}}
\and R.~Guti\'{e}rrez-S\'{a}nchez\inst{\ref{inst:cu3-0360}}
\and N.C.~Hambly\inst{\ref{inst:ed}}
\and T.~Hilger\inst{\ref{inst:tud}}
\and J.~Hurtado Moreno\inst{\ref{inst:dapcom},\ref{inst:ub},\ref{inst:ieec}}
\and S.~Jordan\inst{\ref{inst:ari}}
\and A.~Jorissen\inst{\ref{inst:cu3-0154},\ref{inst:cu3-0155}}
\and M.G.~Lattanzi\inst{\ref{inst:cu3-0042},\ref{inst:cu3-0047}}
\and S.~Liao\inst{\ref{inst:cu3-0047},\ref{inst:cu3-0042},\ref{inst:cu3-0413}}
\and E.~Licata\inst{\ref{inst:cu3-0042}}
\and T.A.~Lister\inst{\ref{inst:cu3-0393}}
\and W.~L\"{o}ffler\inst{\ref{inst:ari}}
\and J.~L\'{o}pez-Miralles\inst{\ref{inst:cu3-0238}}
\and H.~Manche\inst{\ref{inst:cu3-0088}}
\and J.M.~Marchant\inst{\ref{inst:cu3-0430}}
\and D.~Mar\'{i}n Pina\inst{\ref{inst:ub},\ref{inst:ieec},\ref{inst:cu3-0434}}
\and J.M.~Mart\'{i}n-Fleitas\inst{\ref{inst:cu3-0135}}
\and A.~Masip\inst{\ref{inst:dapcom},\ref{inst:ub},\ref{inst:ieec}}
\and P.J.~McMillan\inst{\ref{inst:cu3-0197}}
\and F.~Mignard\inst{\ref{inst:cu3-0013}}
\and A.~Mints\inst{\ref{inst:cu3-0159}}
\and D.~Molina\inst{\ref{inst:cu3-0024},\ref{inst:ub},\ref{inst:ieec}}
\and A.~Montero\inst{\ref{inst:cu3-0101}}
\and A.~Mora\inst{\ref{inst:vega}}
\and R.~Morbidelli\inst{\ref{inst:cu3-0042}}
\and R.~Mudimadugula\inst{\ref{inst:cu3-0159}}
\and M.~Nu\~{n}ez Campos\inst{\ref{inst:cu3-0135}}
\and C.~Pagani\inst{\ref{inst:cu3-0197}}
\and P.~Panuzzo\inst{\ref{inst:cu3-0007},\ref{inst:cu3-0008}}
\and E.F.~del Peloso\inst{\ref{inst:ari}}
\and S.~Perina\inst{\ref{inst:cu3-0042}}
\and E.~Poggio\inst{\ref{inst:cu3-0042}}
\and T.~Prusti\inst{\ref{inst:cu3-0005},\ref{inst:cu3-0004}}
\and P.~Re Fiorentin\inst{\ref{inst:cu3-0042}}
\and A.~Riva\inst{\ref{inst:cu3-0042}}
\and A.~Sagrist\`{a} Sell\'{e}s\inst{\ref{inst:ari}}
\and V.~Sanchez Gimenez\inst{\ref{inst:ieec},\ref{inst:ub},\ref{inst:cu3-0024}}
\and M.~Sarasso\inst{\ref{inst:cu3-0042}}
\and E.~Sciacca\inst{\ref{inst:cu3-0131}}
\and E.~Serpell\inst{\ref{inst:cu3-0571}}
\and R.L.~Smart\inst{\ref{inst:cu3-0042},\ref{inst:cu3-0185}}
\and D.~Souami\inst{\ref{inst:cu3-0008},\ref{inst:cu3-0589}}
\and A.~Spagna\inst{\ref{inst:cu3-0042}}
\and I.A.~Steele\inst{\ref{inst:cu3-0430}}
\and M.~Stuhlinger\inst{\ref{inst:cu3-0101}}
\and F.~Taris\inst{\ref{inst:cu3-0088}}
\and E.~Utrilla\inst{\ref{inst:cu3-0135}}
\and A.~Vecchiato\inst{\ref{inst:cu3-0042}}
\and E.~Villar\inst{\ref{inst:cu3-0114},\ref{inst:ub},\ref{inst:ieec}}
\and K.~Weingrill\inst{\ref{inst:cu3-0159}}
}

\institute{Author affiliations are listed after the references.}

   \date{ }

\abstract
  {\textit{Gaia} Data Release 4 (\textit{Gaia} DR4) contains astrometric results for more than
  two~billion sources
  in the magnitude range $G=1.2$
  to 21 based on observations collected by the European Space
  Agency's \textit{Gaia} satellite during the first 66~months of its nominal operational phase.}
  {We describe the input data, the models, and the processing used for the astrometric content
  of \textit{Gaia} DR4 as well as the validation of these results performed within the astrometry task.}
  {The processing broadly followed the same procedures as previous \textit{Gaia} data releases
  but with significant improvements to the modelling of observations and instrument.
}
  {\textit{Gaia} DR4 gives full astrometric data (positions, parallaxes, proper
  motions, and pseudocolours) for 1855 (1835)~million sources and mean positions at J2017.5
  for an additional 865 (147)~million sources (the numbers in brackets refer to the
  high-confidence astrometry subset).
  The median formal uncertainty in parallax is around 0.01~mas at magnitude $G=9$
  to 14 and around 0.4~mas at  $G=20$. In proper motion, the corresponding uncertainties
  are around 0.005~mas~yr$^{-1}$ and 0.2~mas~yr$^{-1}$.
  Extensive characterisation of the statistical properties of the solutions is provided.
  \textit{Gaia} DR4 also provides time-resolved astrometric data on the level of individual charge-coupled device
  observations in the form of epoch astrometry and epoch images for all sources with
  astrometric solutions. The epoch astrometry permits fitting alternative
  astrometric models, such as orbital solutions, to arbitrary sources. We review the content, construction, and potential uses of the epoch data.}
  {}


   \titlerunning{\textit{Gaia} Data Release 4 -- Astrometric solution}
   \authorrunning{Hern{\'a}ndez et al.}

\maketitle
\nolinenumbers

\section{Introduction}
\label{sec:intro}

\textit{Gaia} Data Release 4 \citepads{DR4-DPACP-297} contains
astrometric and photometric data for more than two billion ($2\times 10^9$) sources
based on the first 66~months of observations made by the European Space Agency's
\textit{Gaia} mission \citepads{2016A&A...595A...1G} since the start of the nominal
operations in July 2014. The astrometric data in DR4 include astrometric
parameters (position at epoch J2017.5, parallax, and proper motion) for
1855~million sources and the mean positions for an additional 865~million mostly
faint sources at epoch J2017.5. All sources have magnitudes in \textit{Gaia}'s
unfiltered photometric passband, $G$, and most have two-colour photometry in the
passbands $G_\text{BP}$ and $G_\text{RP}$ defined by the blue and red photometers
(BP and RP; see \citeads{DR4-DPACP-281}). The magnitudes of the well-observed
sources range from $G=1.2$
to 21. All data are publicly available in the online \textit{Gaia} Archive.\footnote{\url{https://archives.esac.esa.int/gaia}}

Within the \textit{Gaia} Data Processing and Analysis Consortium (DPAC;
\citeads{2016A&A...595A...1G}),
most astrometric results are derived in the data processing module known
as the core astrometric solution or astrometric global iterative solution (AGIS).
This paper gives an overview of AGIS, as employed for \textit{Gaia} DR4, and
the resulting data, as given in the \gacs{all\_source\_astrometry} (ASA) table
of the \textit{Gaia} Archive. However, the main entry point in the archive is the
\gacs{gaia\_source} table, which contains data for the two billion sources
with the most reliable astrometric, photometric, spectroscopic, and other data
from the different DPAC modules \citepads{DR4-DPACP-297}.
From AGIS, a high-confidence subset of 1835~million sources with full astrometry
and 147~million with mean positions was considered eligible for inclusion in
\gacs{gaia\_source}. In this paper, when describing the astrometric results of DR4,
we focus on this high-confidence subset of the ASA table. For some nine million of
these sources, however, the AGIS results are superseded in \gacs{gaia\_source}
by alternative (presumably better) astrometry from other processing modules,
principally the non-single star analysis \citepads{DR4-DPACP-216}.

We note that AGIS was comprehensively described in the pre-launch paper by
\citetads{2012A&A...538A..78L}. This remains a useful general reference for AGIS
in spite of the many modifications and improvements introduced since 2012.
We also refer frequently to \citetads{2021A&A...649A...2L},
which describes the astrometric solution for the \textit{Gaia} Early Data Release~3
(EDR3). Because that solution was also used for \textit{Gaia} Data Release~3
(DR3; \citeads{2023A&A...674A...1G}), in the following we refer to it as the
\textit{Gaia} DR3 astrometric solution (omitting `E').

\begingroup
\newcommand{\gaiaacro}[2]{#1 & #2 \\}
\begin{table}[!ht]
\caption{Acronyms and abbreviations used throughout the paper.}
\label{tab:acronyms}
\centering
\scriptsize
\setlength{\tabcolsep}{3pt}
\renewcommand{\arraystretch}{1.04}
\begin{tabular}{@{}lp{0.66\columnwidth}@{}}
\hline\hline
Acronym & Meaning \\
\hline
\gaiaacro{2p/5p/6p/10p}{Two-, five-, six-, and ten-parameter astrometric solutions}
\gaiaacro{AC}{across-scan direction}
\gaiaacro{ADQL}{Astronomical data query language}
\gaiaacro{AF}{Astrometric field (part of focal plane)}
\gaiaacro{AGIS}{Astrometric global iterative solution}
\gaiaacro{AL}{along-scan direction}
\gaiaacro{AOCS}{Attitude and orbit control sub-system}
\gaiaacro{ASA}{all\_source\_astrometry table}
\gaiaacro{ASP}{all\_source\_photometry table}
\gaiaacro{BA}{Basic angle}
\gaiaacro{BAC}{Basic-angle corrector}
\gaiaacro{BAM}{Basic-angle monitor}
\gaiaacro{BCRS}{Barycentric celestial reference system}
\gaiaacro{BP}{Gaia's blue photometer}
\gaiaacro{CCD}{Charge-coupled device}
\gaiaacro{CG}{Conjugate gradient}
\gaiaacro{CoMRS}{Centre of mass reference system}
\gaiaacro{CTI}{Charge transfer inefficiency}
\gaiaacro{DIPD}{Detection and image parameter determination}
\gaiaacro{DPAC}{Data processing and analysis consortium}
\gaiaacro{DR}{Gaia data release (DR1--DR5)}
\gaiaacro{DS}{Data segment}
\gaiaacro{EDR3}{Gaia Early Data Release 3}
\gaiaacro{ELSF}{Empirical line spread function}
\gaiaacro{EPSL}{Ecliptic pole scanning law}
\gaiaacro{ESA}{European Space Agency}
\gaiaacro{ESAC}{European Space Astronomy Centre}
\gaiaacro{FFoV}{Following field of view}
\gaiaacro{FOC}{Focal-length and optical-distortion calibration}
\gaiaacro{FoV}{Field of view}
\gaiaacro{FPA}{focal-plane array}
\gaiaacro{Gaia-CRF}{Gaia celestial reference frame}
\gaiaacro{GoF}{Goodness of fit}
\gaiaacro{GREM}{Gaia relativity model}
\gaiaacro{HATT}{High accuracy time transformation}
\gaiaacro{ICRF}{International celestial reference frame (ICRF3: third realisation)}
\gaiaacro{ICRS}{International celestial reference system}
\gaiaacro{IDU}{Intermediate data update}
\gaiaacro{IDU-ATTAC}{IDU attitude and astrocalibration}
\gaiaacro{IDU-CALDIPD}{IDU calibration and DIPD processing chain}
\gaiaacro{IDU-SDM}{IDU scene, detection classifier, and cross-match}
\gaiaacro{INPOP}{Int\'egrateur Num\'erique Plan\'etaire de l'Observatoire de Paris}
\gaiaacro{IPD}{Image parameter determination}
\gaiaacro{JD}{Julian Date}
\gaiaacro{LMC}{Large Magellanic Cloud}
\gaiaacro{LPC}{Local plane coordinates}
\gaiaacro{LSF}{Line spread function}
\gaiaacro{NC}{Non-converged}
\gaiaacro{OBMT}{On-board mission timeline}
\gaiaacro{PDHU}{Payload data handling unit}
\gaiaacro{PFoV}{Preceding field of view}
\gaiaacro{PhotPipe}{Photometric pipeline}
\gaiaacro{PSF}{Point spread function}
\gaiaacro{QSO}{Quasi-stellar object}
\gaiaacro{RMS}{Root-mean-square}
\gaiaacro{RP}{Gaia's red photometer}
\gaiaacro{RSE}{Robust scatter estimate}
\gaiaacro{RUWE}{Re-normalised unit weight error}
\gaiaacro{SI}{Simple iteration}
\gaiaacro{SKM}{Station keeping manoeuvre}
\gaiaacro{SM}{Sky mapper (part of focal plane; SM1 and SM2)}
\gaiaacro{SMC}{Small Magellanic Cloud}
\gaiaacro{SRS}{Scanning reference system}
\gaiaacro{TCB}{Barycentric coordinate time}
\gaiaacro{TDB}{Barycentric dynamical time}
\gaiaacro{TDI}{Time-delayed integration}
\gaiaacro{UTC}{Coordinated Universal Time}
\gaiaacro{VBAC}{Velocity and basic-angle calibration}
\gaiaacro{VLBI}{Very long baseline interferometry}
\gaiaacro{VPU}{Video processing unit}
\gaiaacro{WC}{Window class (WC0, WC1, and WC2)}
\gaiaacro{WEAM}{Whitehead Eclipse Avoidance Manoeuvre}
\gaiaacro{XP}{Shortcut for BP and/or RP}
\hline
\end{tabular}
\end{table}
\endgroup

\section{Overview of the astrometric processing}

\subsection{Main processing tasks}
\label{sec:tasks}

\begin{figure*}
\center
  \includegraphics[width=\textwidth]{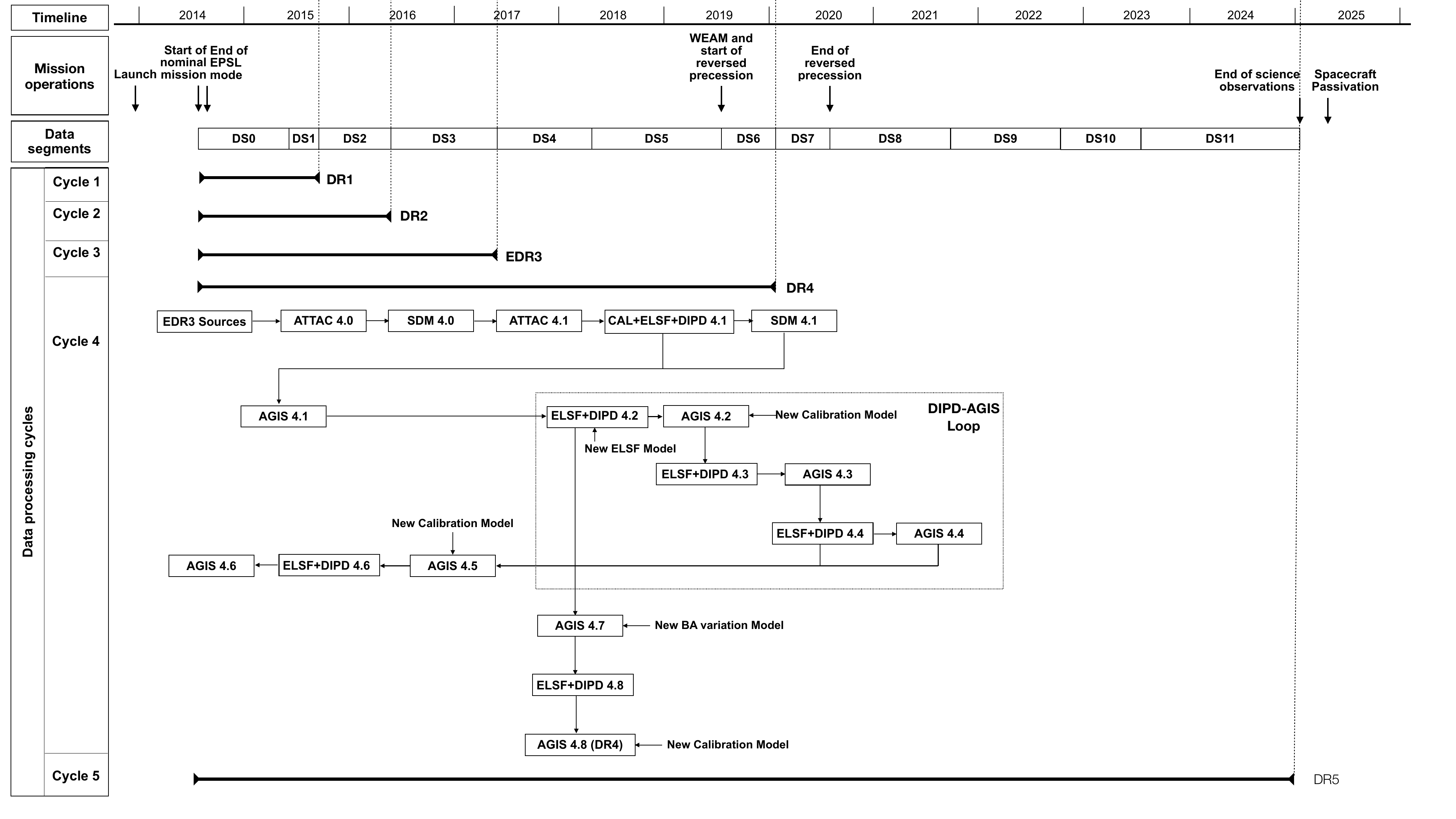}
\caption{Main steps of the DR4 astrometry processing and their place in the cyclic processing scheme of DPAC. \textit{Gaia} DR4 is generated in the fourth processing cycle (i.e.~Cycle~4). The stretches of observational data processed in the different cycles are indicated by thick horizontal lines. The boxes connected by arrows show the sequence of processing steps and their interdependencies, but they are not placed chronologically on the timeline. Identifiers such as AGIS~4.2 and ELSF+DIPD~4.3 distinguish successive processing runs within Cycle~4. The final astrometric solution is AGIS~4.8. Only steps directly relevant for the astrometry are shown, leaving out most of the complexities of the full DPAC processing. No details are given for the first three processing cycles. The first month of the nominal mission, with observations made in the EPSL mode, was not used for the astrometry in DR2, DR3, and DR4 but may possibly be incorporated in the final release, DR5, which will be using data acquired up to the end of observations on 15 January 2025. The WEAM on 16 July 2019 marks the beginning of the extended mission. In the first year of the extended mission (data segments DS6 and DS7), sky scanning was made in the reversed precession mode. The processes IDU-ATTAC, IDU-SDM, IDU-CALDIPD, AGIS, and PhotPipe are explained in Sect.~\ref{sec:tasks}.
    }
    \label{fig:timeline}
\end{figure*}
\label{sec:overview}

In the cyclic processing scheme adopted by DPAC, \textit{Gaia} DR4 is the product of the
fourth processing cycle, using observations in the first seven data segments called DS0--DS6
in Fig.~\ref{fig:timeline}. The data segments are just a convenient, but essentially
arbitrary division of the raw data by acquisition time used mostly in the daily pipeline. As suggested in the figure, the cycles
treat successively larger chunks of the raw data by including additional segments, but in
every cycle the old segments are always reprocessed together with the new ones. This
iterative reprocessing of earlier data segments is necessary in order to achieve the
uniformly best treatment of all the data, and a consistent assignment of source
identifiers to the on-board detections.

We refer to \citetads{2021A&A...649A...2L} for the definition and detailed description of the main systems producing the input data used in the astrometric processing, namely IDU-ATTAC, IDU-SDM, IDU-CALDIPD (together called Intermediate Data Update, IDU, in the following) and PhotPipe.
As the photometric processing (PhotPipe) for Cycle~4 was running in parallel with AGIS,
most of the processing described here used photometric data from the previous cycle,
corresponding to \textit{Gaia} DR3.

As can be seen from a comparison of Fig.~\ref{fig:timeline} with the corresponding figure in
\citetads{2021A&A...649A...2L}, a number of things were done differently in~Cycle~4 than
in previous cycles. The main differences are \citep{GaiaDR4_Preprocessing_2026} the following:
\begin{itemize}
\item At the start of the cycle, the IDU processing was run afresh, using only some astrometric and photometric source parameters from~Cycle~3 as input in addition to the raw data.
The attitude and astrometric calibration were reset, and initial values were estimated in IDU by a
new process called IDU-ATTAC. This removed the dependency on AGIS for the initial IDU and ensured
that no artefacts from previous cyclic calibrations were carried over to this cycle.
\item The image parameter determination (IPD) was improved in order to treat the cases where multiple sources are observed simultaneously on the same window
and, depending on the scan direction, the CCD image contains more than one
peak. This improved IPD is called DIPD (Detection\&IPD). Because the improved DIPD
affects the matching of observations to sources, the set of processes leading to the definition of the working source list (summarised under the acronym IDU-SDM, \citeads{GaiaDR4_Preprocessing_2026}) was run a second time after the first DIPD.
\item After an initial AGIS run followed by~DIPD~4.2, three iterations between IDU and AGIS
were done, involving updates of the ELSF and PSF
calibrations, the DIPD, and the AGIS source parameters,
attitude, and calibration, using a reduced dataset of about 100~million sources with $G < 16$.
This IDU--AGIS loop was done to ensure uniqueness of the joint IDU and AGIS solution,
by showing that the successive updates converge to zero (see Sect.~\ref{sec:iduagis}).
\end{itemize}

After the IDU--AGIS loop's convergence was established, there was another iteration using an
improved AGIS calibration model, and exporting some newly found effects to IDU that had not been treated
in the IDU-CALDIPD (like non-linear chromaticity and magnitude-dependent effects). This was done
in~AGIS~4.5 followed by~IDU~4.6 and~AGIS~4.6. The analysis of~AGIS~4.6 compared to~AGIS~4.4
did not show any significant improvements; the decision was therefore taken not to export
these new effects to the AGIS calibration to be used in the final DR4 IDU run,~IDU-CALDIPD~4.8.
A new AGIS run (AGIS~4.7) was done to be used in the final~IDU-CALDIPD~4.8 that was executed on all the data
available. The final DR4 AGIS run was then~AGIS~4.8, which included a number of improvements
in the calibration model, particularly correcting for effects related to the scan rate in the across-scan direction, as described in
Sects.~\ref{sec:cal} and \ref{sec:glob}.

\subsection{Observations used}
\label{sec:data}

\textit{Gaia} DR4 is based on data collected from the start of the nominal observations
on 25 July 2014 (10:30 UTC) until 20 Jan 2020 (22:00 UTC), or 2005.5~days
(data segments DS0--DS6 in Fig.~\ref{fig:timeline}). However, data from the first
77.7~days were not used in the astrometric solution, including the first month,
when the special ecliptic pole scanning law (EPSL) was employed, and some period
after when the instrument was still suffering from high contamination of the telescope by water ice. The data for the astrometry therefore start on 11 October 2014 (02:54 UTC) and cover 1927.8~days or
5.28~yr, with some interruptions mentioned below.
Throughout this paper, we use $T_{\rm DR4,span}$ for the full DR4 collection time span and $T_{\rm DR4,astro}$ for the shorter astrometric observation baseline. Both quantities denote elapsed time intervals, including internal gaps, rather than accumulated observing time.
While some time intervals such as the EPSL were excluded from the astrometric solution, they
were still processed to provide useful (albeit less precise) attitude and calibration data for
the photometric and radial-velocity processing.

The time coverage for this solution is therefore about two and a half years longer than the astrometric
solution for \textit{Gaia} DR3, which covered 1009~days or 2.76~years. The expected
improvement from the added data and longer time baseline scales as $T^{-1/2}$ for the
parallaxes and positions at the mean epoch of observation, and as $T^{-3/2}$ for the
proper motions; thus, formal uncertainties should be smaller by a factor 0.72 for the parallaxes
and positions and by a factor 0.38 for the proper motions. As shown in Sect.~\ref{sec:form}, the
median ratios of the formal uncertainties are even better than this, thanks to additional
improvements in the instrument and attitude modelling. The reference epoch J2017.5 used
for the astrometry in \textit{Gaia} DR4 (Sect.~\ref{sec:source}) is close to the mid-point of
the observations.

The on-board mission timeline (OBMT) is conveniently used to label on-board events; it is
expressed as the number of nominal revolutions of exactly 21\,600~s (6~h) on-board time from
an arbitrary origin.%
\footnote{The rubidium atomic clock on board \textit{Gaia} does not count SI seconds because
it is a free-running oscillator with some (very small) time-dependent frequency error. This is
calibrated in a special part of the data processing (see Sect.~\ref{sec:aux}), but ignored when giving
intervals in OBMT.}
The approximate relation between OBMT (in revolutions) and the barycentric
coordinate time (TCB; in Julian years) at \textit{Gaia} is
\begin{equation}\label{eq:obmt}
\text{TCB} \simeq \text{J}2015.0 + (\text{OBMT} - 1717.6256~\text{rev})/(1461~\text{rev~yr}^{-1}) \, ,
\end{equation}
or as a Julian Date,
\begin{equation}\label{eq:obmtJD}
\text{JD}2457023.75 + (\text{OBMT} - 1717.6256~\text{rev})/(4~\text{rev~d}^{-1}) \, .
\end{equation}
The nominal observations start at OBMT 1078.38~rev. The astrometric solution used
data in the interval OBMT 1389.11--9100.29~rev (J2014.78--2020.05), with major gaps as listed in Table~\ref{tab:gaps}.

\begin{table}
\caption{Major gaps and events affecting the astrometric solution.
\label{tab:gaps}}
\tiny
\begin{tabular}{ccrl}
\hline\hline
\noalign{\smallskip}
$t_\text{beg}$ & $t_\text{end}$ & length & description\\
\noalign{\smallskip}
\hline
\noalign{\smallskip}
1078.380 & 1316.490 & 238.110 & EPSL and contamination period\\
1316.490 & 1389.113 & 72.623 & Decontamination {\#}4\\
1397.003 & 1413.505 & 16.502 & Modelling problem\\
1424.315 & 1444.200 & 19.885 & Refocus (following FoV)\\
1471.942 & 1472.238 & 0.296 & Observation gap\\
1623.571 & 1624.217 & 0.646 & AOCS autonomous transition\\
1650.166 & 1651.835 & 1.669 & PDHU anomaly\\
1653.800 & 1672.000 & 18.200 & Phased-Array Antenna anomaly\\
1776.937 & 1777.242 & 0.306 & AOCS convergence loss\\
1820.900 & 1849.150 & 28.250 & Phased-Array Antenna anomaly\\
1951.340 & 1951.600 & 0.260 & VPU5 reset and AOCS transition\\
2094.000 & 2099.000 & 5.000 & PDHU anomaly\\
2179.125 & 2195.218 & 16.093 & VPU software update\\
2238.000 & 2242.000 & 4.000 & VPU parameters update\\
2322.300 & 2401.559 & 79.259 & Decontamination {\#}5\\
2405.967 & 2408.642 & 2.675 & Observation gap\\
2408.934 & 2409.968 & 1.035 & Observation gap\\
2574.640 & 2575.672 & 1.032 & Refocus (preceding FoV)\\
2922.120 & 2923.060 & 0.940 & Star Tracker anomaly\\
2954.200 & 2970.000 & 15.800 & Moon eclipse\\
3045.110 & 3061.000 & 15.890 & PDHU anomaly\\
3236.263 & 3254.286 & 18.024 & Saturn transit and SKM\\
3603.250 & 3605.227 & 1.976 & Observation gap\\
3646.800 & 3679.000 & 32.200 & Moon eclipse\\
4074.209 & 4087.621 & 13.412 & PDHU anomaly\\
4112.463 & 4180.000 & 67.537 & Decontamination {\#}6\\
4271.755 & 4289.267 & 17.512 & Phased-Array Antenna anomaly\\
4477.441 & 4498.572 & 21.131 & Phased-Array Antenna anomaly\\
4512.502 & 4532.490 & 19.988 & Phased-Array Antenna anomaly\\
4545.144 & 4560.000 & 14.856 & Phased-Array Antenna anomaly\\
4795.372 & 4795.804 & 0.432 & Observation gap\\
5017.782 & 5018.617 & 0.835 & Modelling problem\\
5078.547 & 5080.600 & 2.053 & SKM\\
5260.855 & 5310.375 & 49.521 & Spacecraft safe mode\\
5406.214 & 5409.454 & 3.240 & Refocus (both FoV)\\
5606.393 & 5607.604 & 1.211 & Observation gap\\
5651.500 & 5658.000 & 6.500 & Solar flare\\
6280.013 & 6349.999 & 69.985 & Spacecraft safe mode\\
6480.997 & 6482.803 & 1.806 & PDHU anomaly\\
6675.642 & 6676.257 & 0.615 & Observation gap\\
6690.827 & 6692.147 & 1.321 & Observation gap\\
6771.100 & 6794.784 & 23.684 & VPU outage \& propellant movement\\
7221.900 & 7225.114 & 3.214 & Observation gap\\
7447.699 & 7449.454 & 1.755 & Refocus (both FoV)\\
7657.165 & 7659.606 & 2.440 & Observation gap\\
7729.645 & 7729.903 & 0.258 & Observation gap\\
7786.411 & 7798.411 & 12.000 & AOCS convergence loss \\
7930.800 & 7947.310 & 16.510 & PDHU anomaly and Jupiter transit\\
7969.000 & 7971.130 & 2.130 & PDHU anomaly\\
8283.412 & 8298.029 & 14.617 & AOCS convergence loss \\
8345.761 & 8361.010 & 15.249 & WEAM\\
8545.100 & 8545.530 & 0.430 & PDHU anomaly\\
8549.190 & 8550.177 & 0.987 & PDHU anomaly\\
\noalign{\smallskip}
\hline
\end{tabular}
\tablefoot{The table lists gaps longer than one revolution (0.25~day) and some other events of relevance
for the calibration model. The terms $t_\text{beg}$ and $t_\text{end}$ are the start and end times of the
gap in OBMT revolutions (see Eq.~\ref{eq:obmt}). The third column is the length of the gap in
revolutions.
Observation gaps are periods without enough astrometric observations to determine the attitude.
Acronyms are defined in Table~\ref{tab:acronyms}.
}
\end{table}

\subsection{Use of colour information in IDU and AGIS}
\label{sec:nuEff}

As described in \citetads{2021A&A...649A...2L}, the colour of the source affects the results
of the DIPD and AGIS, and the calibration models used by these processes need to take this
into account. Significant improvements in the colour correction have been incorporated into
the ELSF and PSF models used for the Cycle~4 DIPD. As a result, the main astrometric component
of the instrument chromaticity, namely a linear variation of the along-scan image
centroid position with the effective wavenumber $\nu_\text{eff}$, is now almost fully
absorbed by the ELSF and PSF calibrations. Some of the remaining (linear and quadratic)
chromaticity is taken care of by the AGIS calibration model as detailed in Sect.~\ref{sec:cal}.

The colour used by IDU and AGIS for a specific source is here denoted $\tilde{\nu}_\text{eff}$,
and is available in the \textit{Gaia} DR4 source and epoch astrometry tables as
\gacs{nu\_eff\_used\_in\_astrometry}. Although many stars have a significant colour variation,
a constant value was assumed for all the observations of a given source. Moreover, for schedule
reasons (see Sect.~\ref{sec:overview}) this colour had to be derived from Cycle~3 photometry
(when available). The precise computation of $\tilde{\nu}_\text{eff}$ is detailed below,
but essentially it is a weighted mean of the effective wavenumber $\nu_\text{eff}$ derived
in Cycle~3 by PhotPipe from BP and RP spectra, and the default value
$\nu_\text{eff}^\text{def}=1.43~\mu\text{m}^{-1}$. This latter was chosen because it is
close to the mean effective wavenumber of faint \textit{Gaia} sources. For DR3 sources
without photometric colours, as well as for new sources created in the
Cycle~4 cross-match, $\tilde{\nu}_\text{eff}$ was set equal to $\nu_\text{eff}^\text{def}$.%

Among the 2.8 billion sources processed by DIPD, 36.41\% (mostly faint ones)
were assigned the default colour.
Due to the sequence of the processing in Cycle~4 (see Sect.~\ref{sec:tasks}), a small fraction
of sources (3.13\%) ended up having observations processed in DIPD with inconsistent
colours, for example a mixture of default and non-default values. For these sources all the
transits were nevertheless used in the AGIS secondary solutions.

In the IDU processing the $\tilde{\nu}_\text{eff}$ colours were used both to determine the
colour-dependent components of the ELSF and PSF calibrations (for which only sources with
good colours were selected), and subsequently to apply the appropriate ELSF or PSF model
in the DIPD processing of all sources. Similarly in AGIS, these  colours were used both
in the primary five-parameter solution (Sect.~\ref{sec:prim}) to determine the
colour-dependent parts
of the astrometric calibration (using only primary sources with known colours), and subsequently
to apply this calibration in the secondary solutions for all sources.

The secondary solutions
(Sect.~\ref{sec:sec}) fit a six-parameter model, which in addition to the usual five astrometric
parameters includes a correction $\Delta\nu_\text{eff}$ to the assumed colour. The
astrometrically estimated effective wavenumber of the source, known as the pseudocolour, is therefore obtained as
\begin{equation}\label{eqq:pc}
\hat{\nu}_\text{eff}=\tilde{\nu}_\text{eff}+\Delta\nu_\text{eff}\,.
\end{equation}
In the \textit{Gaia} DR4 source tables this quantity and its associated uncertainty
$\sigma(\hat{\nu}_\text{eff})$ are given respectively as \gacs{pseudocolour} and
\gacs{pseudocolour\_error}; they are available for all sources that have a full astrometric
solution, that is including parallax and proper motion. For numerical stability, and to avoid
extreme values of the pseudocolour, the six-parameter solutions use a Gaussian
prior $\Delta\nu_\text{eff}\sim{\cal N}(0,0.085^2)$, where 0.085~$\mu\text{m}^{-1}$ is the
typical RMS scatter of effective wavenumbers among the faint Galactic stars. As a consequence,
\gacs{pseudocolour\_error} cannot exceed 0.085~$\mu\text{m}^{-1}$.

The inclusion of pseudocolour in the secondary solutions mitigates the systematic errors
that could otherwise be created by errors in $\tilde{\nu}_\text{eff}$. Furthermore, for sources
without an accurate photometric colour, the pseudocolour can provide an astrophysically
meaningful estimate of the colour index $G_\text{BP}-G_\text{RP}$ by means of the
approximate transformation in Eq.~(4) of \citetads{2021A&A...649A...2L}.

The calculation of $\tilde{\nu}_\text{eff}$ used the formula
\begin{equation}\label{eq:NuEff}
\tilde{\nu}_\text{eff} = \max\left[1.08,~\min\left(1.90,~
\frac{1.43+\nu_\text{eff}\times\sigma(\nu_\text{eff})^{-1.4}}%
{1+\sigma(\nu_\text{eff})^{-1.4}}\right)\right]\,,
\end{equation}
where all wavenumbers and uncertainties are in $\mu$m$^{-1}$. Here, $\nu_\text{eff}$
is the DR3 PhotPipe estimate of the effective wavenumber derived from the BP and RP
spectra, and $\sigma(\nu_\text{eff})$ its associated uncertainty from PhotPipe.
The formula was derived from a dedicated analysis of the DR3 PhotPipe estimates
in comparison with the less precise but statistically independent pseudocolours in DR3.
The analysis showed that the photometric estimates of $\nu_\text{eff}$ were generally
very reliable, but their uncertainties $\sigma(\nu_\text{eff})$ were significantly
overestimated. Empirically, it was found that a more realistic estimate was obtained as
$0.085\times\sigma(\nu_\text{eff})^{0.7}$. Using this value to compute a weighted mean
of $\nu_\text{eff}$ and $\nu_\text{eff}^\text{def}$ (where the latter obtains the prior
uncertainty 0.085~$\mu\text{m}^{-1}$) gives Eq.~(\ref{eq:NuEff}) after constraining to the
astrophysically realistic range [1.08, 1.90]~$\mu$m$^{-1}$. The associated (posterior)
uncertainty is
\begin{equation}\label{eq:NuEffErr}
\sigma(\tilde{\nu}_\text{eff}) = 0.085\times\left(1+\sigma(\nu_\text{eff})^{-1.4}\right)^{-0.5} \,.
\end{equation}
This value is available as \gacs{nu\_eff\_error} in the epoch astrometry table
of \textit{Gaia} DR4. It should be noted that this is not the prior uncertainty
applied to the pseudocolour in the six-parameter astrometric solutions (for which the
value 0.085 is always used). Its provision in DR4 allows the original Cycle~3 PhotPipe
estimates of $\nu_\text{eff}$ and $\sigma(\nu_\text{eff})$ to be reconstructed by means
of Eqs.~(\ref{eq:NuEff}) and (\ref{eq:NuEffErr}).

The above procedure, adopted in Cycle~4, is a simplification and logical extension of the
procedure used in Cycle~3, where different astrometric solutions were computed depending
on the available colour information. Sources with a reliable photometric colour obtained a
five-parameter solution, in which $\nu_\text{eff}$ (from Cycle~2 PhotPipe) was assumed to
be perfectly known. All other sources were processed in IDU and AGIS using the default
colour and obtained a six-parameter solution and hence the pseudocolour estimate
$\hat{\nu}_\text{eff}=\nu_\text{eff}^\text{def}+\Delta\nu_\text{eff}$. The use of two
different flavours of astrometric solutions in \textit{Gaia} DR3 was unsatisfactory in
many respects. It did not make optimal use of the available photometric information for
all stars, and it complicated the interpretation and statistical uses of the results.
For example, it was found that the parallax bias in \textit{Gaia} DR3 is different for the
five- and six-parameter solutions \citep{2021A&A...649A...4L}.

Another difference with respect to the Cycle~3 processing concerns the determination
of the along-scan (AL)%
\footnote{The terms AL and AC respectively refer to the along-scan and across-scan directions.
The observations of \textit{Gaia} are more precise in the AL direction thanks to the
smaller pixel size and higher optical resolution AL and the on-board binning of
pixels in the AC direction. The field angles, measured from the centre of the FoV,
are denoted $\eta$ (AL) and $\zeta$ (AC).}
chromaticity $C_\eta=\partial\eta/\partial\nu_\text{eff}$. This
value is needed to estimate pseudocolour in the six-parameter solutions.
In Cycle~3 it was determined in a separate AGIS calibration using a dedicated IPD
dataset for which the default colour had been assumed (see Sect.~4.1, Step~6, in
\citeads{2021A&A...649A...2L}). In Cycle~4 it was instead derived as part of
the ELSF and PSF calibrations. In the epoch astrometry tables of \textit{Gaia} DR4 the
equivalent information is preserved in the field $\gacs{colour\_factor\_al}$, which
equals $C_w$. To first order in $(\eta,\zeta)$,
$C_w\equiv\partial w/\partial\nu_\text{eff}$ is the same as $C_\eta$.

\subsection{Auxiliary data}
\label{sec:aux}

The goal of processing \textit{Gaia} data is to produce the most accurate astrometric catalogue
consistent with the observations while using a minimum of external auxiliary data. Some external data
are nevertheless needed, for example, to align the catalogue with the celestial reference system
and correct for stellar aberration. The main auxiliary data used in the processing are described below.

\subsubsection{Reference frame}
\label{sec:refframe}

It is well known that the \gaia astrometric solutions have six degrees of
freedom: three angles of orientation (affecting the source positions) and
three components of constant angular velocity (affecting the source proper
motions). These six quantities can, in principle, be chosen arbitrarily
(within certain limits, so as not to violate the reference frame of the
ephemerides used in the modelling too severely). As in all previous
data releases, these six degrees of freedom were frozen using certain
lists of quasars and a special AGIS process called `Frame Rotator'
that is described in Appendix~E
of \citetads{2022A&A...667A.148G}. Fixing the orientation is only a
convention. The astrometric solution of \gdr4 was aligned to the ICRF3
\citepads{2020A&A...644A.159C}. Using quasars to fix the global rotation
of the solution is an application of the principles of the International Celestial Reference System
(see Sect.~1 of \citeads{2022A&A...667A.148G} for a detailed discussion).

The input data for the Frame Rotator are given by a list of quasars
with known VLBI positions to fix the orientation as well as an
additional list of quasars to be used (together with the
first list) to fix the rotation.  To select the first list of quasars
the ICRF3, radio catalogue was cross matched with a preliminary version
of astrometric solution~AGIS~4.1, that gave 3352 matched sources. To get
the second list, we started with the 1\,897\,754 quasars from the
`astrometric selection' of \gdr3 as introduced in Sect.~5.4
of \citetads{2023A&A...674A..41G}. Those quasars can be found in
the \gaia archive using the ADQL request:

{\small
\begin{verbatim}
SELECT source_id FROM gaiadr3.qso_candidates
   WHERE astrometric_selection_flag = 'true'
\end{verbatim}}

\noindent
The astrometric selection is a natural extension
of \gaia-CRF3 \citepads{2022A&A...667A.148G}.  This list of quasars
was cross-matched with~AGIS~4.1 and the astrometric filters from
Sect. 2.2 of \citetads{2022A&A...667A.148G} (modified to the parallax
zero point of~AGIS~4.1) were applied. This procedure gave a total of
1\,887\,935 astrometrically well-behaving quasar candidates.

Both source lists were then filtered to satisfy all criteria for a
source to be used in the AGIS primary solution (e.g. a source must
have relevant colour information).  This reduced the total number of
quasar candidates used for the Frame Rotator in \gdr4 to
1\,883\,052. All of these sources were considered to be used to fix the
rotation of the solution, while 3262 sources with ICRF3 positions were
considered to fix the orientation of the solution.

We note that all 1.88 million quasars are part of \gaia-CRF4 which contains a total of
2.83 million sources. The full \gaia-CRF4 was not available when the analysis of
AGIS 4.8 was completed. Here, we only use a sample of 1.88 million \gaia-CRF4 sources discussed above.

In~AGIS~4.8, a new strategy was followed in order to avoid differences in the
reference frame between the primary (5p) and the secondary (6p) solutions%
\footnote{As explained in Sect.~\ref{sec:nuEff}, the primary solution used a standard
five-parameter (5p) astrometric source model, for which the colour was assumed to be
known, whereas the secondary solutions used a six-parameter (6p) model with the
pseudocolour as the sixth parameter.}.
This consisted of the five steps:
\begin{enumerate}
\item Start with the attitude and 5p source parameters from the final primary solution.
\item Do a 6p source update of the primary sources, using the secondary solution mode.
\item Determine the frame rotation needed to bring this 6p solution in agreement with
      the ICRF3 positions and the assumed zero spin of the Frame Rotator sources.
\item Apply this frame rotation to the attitude in Step~1.
\item Use the attitude obtained in the previous step as the final attitude for all the
      secondary solutions.%
\end{enumerate}

Having the sources described above as input, the algorithm of the Frame
Rotator may reject some of them if a source shows unexpectedly large
residuals (see Appendix~E of \citetads{2022A&A...667A.148G}).
Table \verb|gaiadr4.frame_rotator_source| gives the information on
which of the sources were indeed used to fix the reference frame:
these are 2835 sources for the orientation and 1\,874\,286
sources for the rotation.

\subsubsection{Solar System ephemerides}
A Solar System ephemeris provides the positions and velocities of all major bodies in the Solar System and establishes the Solar System’s barycentre. In the processing of \textit{Gaia} data, such an ephemeris is essential for determining the barycentric position and velocity of the \textit{Gaia} satellite. This information is crucial for accounting for parallactic and aberrational effects in observations, as well as for calculating relativistic effects in the propagation of light within the Solar System.

The Solar System ephemeris used for \gdr4 is
INPOP19a \citep{FiengaEtAl2019}. At the time when the data processing
for \gdr4 began, INPOP19a was the newest, most comprehensive and
reliable ephemeris of the INPOP team. The data processing also uses
the astronomical constants (e.g. mass parameters) compatible with
INPOP19a. The ephemeris INPOP19a is available online.\footnote{\url{https://www.imcce.fr/recherche/equipes/asd/inpop/download19a}}
It is provided in TDB- and TCB-compatible versions. The corresponding files of the
TCB-compatible INPOP19a available online were used to convert the
ephemeris in the DPAC-internal form that was then used in \gdr4.

\subsubsection{\gaia ephemeris}

The ephemeris of the \textit{Gaia} satellite has been provided by the ESA Flight
Dynamics department. The ephemeris is the last reconstructed orbit that used
all available data and the final dynamical model for the \gaia
spacecraft. The \gaia ephemeris was created using the Solar System
ephemeris INPOP19a and its corresponding constants. The ephemeris was
reformatted, rescaled and re-parametrised by the \gaia DPAC to define
the position and velocity of \gaia in the BCRS relative to the
barycentre of the Solar System, parameterised by TCB and using
TCB-compatible spatial coordinates. The \gaia ephemeris used in AGIS
covers the time interval of the data used in \gdr4.

\subsubsection{High accuracy time transformation}

The raw \gaia data are tagged by the reading of the on-board atomic
rubidium clock. The calibration of the on-board clock has been performed
using special clock observations as described
in \citetads{2015jsrs.conf...55K} and \citetads{2017SSRv..212.1423K}. The calibration
called high accuracy time transformation (HATT) gives the
transformations between the on-board time OBMT and TCB for the whole
time span covered by the \gdr4 data and has an accuracy of about
1 microsecond. The HATT is used to transform the time tags of the data
into TCB which is the time scale used in the data processing and for
the final \gaia catalogue.

\subsubsection{Basic-angle corrector}
\label{sec:bac}

Accurate knowledge of the basic-angle at the times of observation is crucial
for the global astrometric analysis of the \textit{Gaia} data. The
interferometric basic-angle monitor \citepads[BAM;][]{2016SPIE.9904E..2DM}
measured basic-angle variations at $\mu$as precision with a time resolution of
23.5~s throughout the operational lifetime of \textit{Gaia}. The basic-angle
corrector (BAC) is a continuous time series derived by off-line analysis of the
BAM interferograms, and serves as a first-order approximation to the detailed
modelling described in Sects.~\ref{sec:cal} and \ref{sec:glob}. Although the
total basic-angle variations are thus ultimately derived from the astrometric
observations, the BAC is still very important because it allows simple detection
of jumps and other rapid variations that otherwise might have gone unnoticed
in the astrometric residuals. The processing of the BAM data was done in the
same manner as for DR2 and EDR3 (Sect.~2.4 in \citeads{2018A&A...616A...2L}),
resulting in a table of basic-angle jumps, with their estimated times and
amplitudes, and a spline function representing the smooth variation between
jumps. The jumps and spline together define the function $\Delta\Gamma(t)$
in Eq.~(\ref{eq:calAL_DR4_full}).

\section{Models}
\label{sec:models}

\subsection{Source model}
\label{sec:source}

The source model used in the main astrometric solution for \textit{Gaia} DR4
is the standard model of stellar motion
\citep{1997ESASP1200.....E,2012A&A...538A..78L,2020A&A...633A...1L},
in which sources outside of the Solar System are assumed to move with uniform
space velocity relative to the Solar System barycentre. This model takes into account
perspective acceleration when relevant, but ignores non-linear motions caused by
binarity and other dynamical perturbations, which however are included in
various extensions of the basic model discussed in Sect.~\ref{sec:AccJerk}.

The astrometric modelling is based on a consistent theory of relativistic astronomical
reference systems \citepads{2003AJ....126.2687S}. The primary coordinate system is
the BCRS, with origin at the Solar System
barycentre and axes aligned with the International Celestial Reference System (ICRS).
The time-like coordinate of the BCRS is the barycentric coordinate time (TCB), denoted
$t$. It is assumed that the motion of \textit{Gaia} in the BCRS is exactly known as
represented by the time-dependent vector $\vec{b}_\text{G}(t)$ (Sect.~\ref{sec:aux}).
The frame alignment procedure (Sect.~\ref{sec:aux}) ensures that the positions and
proper motions refer to the ICRS.

According to the standard model of stellar motion, the coordinate direction from
\textit{Gaia} towards the source at the time of observation $t$ is given by the unit vector
\begin{equation}\label{eq:Src1}
\vec{\bar{u}}(t) = \Bigl\langle \vec{r} + (t_\text{B}-t_\text{ep})\left(\vec{p}\mu_{\alpha*}+
\vec{q}\mu_\delta+\vec{r}\mu_r\right) - \vec{b}_\text{G}(t)\varpi/A_\text{u}\Bigr\rangle \, ,
\end{equation}
where the angular brackets denote vector normalisation;
$\vec{p}$, $\vec{q}$, and $\vec{r}$ are orthogonal unit vectors defined in
terms of the astrometric parameters $\alpha$ and $\delta$ as
\begin{equation}\label{eq:Src2}
\vec{p}=\begin{bmatrix}-\sin\alpha\\ \cos\alpha\\ 0 \end{bmatrix} , \quad
\vec{q}=\begin{bmatrix}-\sin\delta\cos\alpha\\ -\sin\delta\sin\alpha\\ \cos\delta \end{bmatrix} , \quad
\vec{r}=\begin{bmatrix} \cos\delta\cos\alpha\\ \cos\delta\sin\alpha\\ \sin\delta \end{bmatrix} ; \quad
\end{equation}
$A_\text{u}$ is the astronomical unit; $t_{\mathrm{ep}}$ is the DR4 reference epoch (see below); and
\begin{equation}\label{eq:Src3}
t_\text{B} = t + \Delta t = t + \vec{r}'\vec{b}_\text{G}(t)/c\,
\end{equation}
is the time of observation corrected for the R{\o}mer delay. In the last equation,
the prime ($^\prime$) denotes scalar product, and $c$ is the speed of light.
The quantity $\Delta t$, known as the barycentric correction,%
\footnote{We adopt here the convention that the correction is positive when the event at the
barycentre is later than the time of observation at \textit{Gaia}. The name `R{\o}mer delay' is sometimes used for the same quantity but with the opposite sign.\label{fn:Roemer}}
is important for sources with a high proper motion.
The maximum difference is $|t_\text{B}-t|\simeq 500$~s,
corresponding to the light time of 1~au, during which the highest proper motion object, Barnard's star, moves
about 160~$\mu$as.

The above equations define the stellar motion in terms of the six parameters
$\alpha$ (\gacs{ra}), $\delta$ (\gacs{dec}), $\varpi$ (\gacs{parallax}),
$\mu_{\alpha*}=\mu_\alpha\cos\delta$ (\gacs{pmra}), $\mu_\delta$ (\gacs{pmdec}),
and $\mu_r=v_r\varpi/A_\text{u}$ (radial proper motion), with $v_r$ being the radial velocity of the  source. In the main astrometric
processing, the sixth parameter $\mu_r$ is never estimated but computed from the
parallax and spectroscopic radial velocity $v_r$ (or set to 0 if $v_r$ is not known).
Thus, only five astrometric parameters are estimated per source ($\alpha$,
$\delta$, $\varpi$, $\mu_{\alpha*}$, and $\mu_\delta$) plus (sometimes) the pseudocolour
parameter $\hat{\nu}_\text{eff}$, which is an astrometric estimate of the effective
wavenumber (colour) of the source (Sect.~\ref{sec:nuEff}).%
\footnote{Astrometric solutions estimating only five parameters of the standard model
(for fixed $v_r$)
are called five-parameter (5p) solutions; if pseudocolour is solved as an additional
parameter they are called six-parameter (6p) solutions. The latter should
not be confused with the use of the radial proper motion $\mu_r$ as the sixth
kinematic parameter in Eq.~(\ref{eq:Src1}).}
All parameters refer to the reference epoch $t_\text{ep}$, which for
\textit{Gaia} DR4 is J2017.5= JD 2457 936.875 (TCB) = 2017 July 2, 09:00:00 (TCB).

Equation~(\ref{eq:Src1}) is derived from the following model of the BCRS
coordinates $\vec{b}$ of the source as a function of time,
\begin{equation}\label{eq:Src0}
\vec{b}(t_{\mathrm{B}}) = \vec{b}_{\mathrm{ep}} + (t_{\mathrm{B}} - t_{\mathrm{ep}})\,\vec{v}\,.
\end{equation}
Here $\vec{b}_\text{ep}$ is the BCRS coordinates of the source at the
reference epoch $t_\text{ep}$ and $\vec{v}$ is the space velocity of the source relative to the Solar System barycentre.
Subtracting $\vec{b}_\text{G}(t)$ from Eq.~(\ref{eq:Src0}) and
multiplying by $\varpi/A_\text{u}=|\vec{b}_\text{ep}|^{-1}$
gives Eq.~(\ref{eq:Src1}) after vector normalisation and a change of notation.
In Eq.~(\ref{eq:Src0}) the time argument is denoted $t_\text{B}$ to emphasise
that the motion is modelled in terms of the time of light reception at the
Solar System barycentre. In principle, uniform space motion requires
constant $\text{d}\vec{b}/\text{d}t_*$, where $t_*$ is the time of light emission
at the source, whereas Eq.~(\ref{eq:Src0}) assumes constant
$\text{d}\vec{b}/\text{d}t_\text{B}$. Because $\text{d}t_\text{B}/\text{d}t_*$
in general is not constant, this implies that the space motion is not strictly
uniform according to the standard model. The errors introduced by this
approximation are in practice negligible for the modelling of the observed
motions, but may have to be taken into account when interpreting the
(apparent) astrometric parameters in terms of the (actual) space motions
(\citeads{2003AJ....125.1580K}; \citeads{2014A&A...570A..62B}).
The approximation is consistent with the usual practice in astrometry to
neglect the (poorly known) light time $t_\text{B}-t_*$ from the source to
the Solar System barycentre, which can amount to millions of years, while
the (accurately known) barycentric correction $\Delta t$ may be taken into
account as is done in Eq.~(\ref{eq:Src1}).

For a direct comparison with the observations, the coordinate direction
$\vec{\bar{u}}(t)$ in Eq.~(\ref{eq:Src1}) must be transformed into the proper direction $\vec{u}(t)$
in the Centre-of-Mass Reference System (CoMRS) co-moving with \textit{Gaia}.
This is done by means of the \textit{Gaia} Relativity Model (GREM), which
takes into account the gravitational light-bending due to the Sun, the major
planets and the Moon (including effects of the quadrupole gravitational fields
of the giant planets), as well as the stellar aberration due to \textit{Gaia}'s
velocity in the BCRS. The relativity model is designed to provide a numerical
accuracy better than 0.1~$\mu$as \citepads{2003AJ....125.1580K,2004PhRvD..69l4001K}.

\subsection{Extended source models: acceleration and jerk}
\label{sec:AccJerk}

The astrometric solution described in this paper always used the basic source model
described in Sect.~\ref{sec:source}, using the standard five astrometric parameters
($\alpha$, $\delta$, $\varpi$, $\mu_{\alpha*}$, $\mu_\delta$) augmented with the
pseudocolour ($\hat{\nu}_\text{eff}$). However, for test purposes and special solutions
it is sometimes desirable to extend the source model with various ad~hoc parameters.
The software for the source update is flexible enough that in principle arbitrary
parameters can be added by a corresponding extension of the method calculating
the partial derivatives of the field angles with respect to the new parameters.
Because AGIS is only designed
to work with least-squares problems that are (almost) linear, the extended model
must however remain essentially linear in the parameter domain of interest.

An important application is the determination of an
acceleration $\dot{\mu}_{\alpha*}$, $\dot{\mu}_\delta$ (first derivative of proper motion)
and a jerk $\ddot{\mu}_{\alpha*}$, $\ddot{\mu}_\delta$ (second derivative of proper motion), which for long-period astrometric binaries often provide a useful approximation of
the orbital motion (Sect.~\ref{acceleration_solutions}). The relevant partial derivatives
of the AL field angle $\eta$ can for instance be calculated as\footnote{In fact, for the DR4 acceleration solutions (Sect.~\ref{acceleration_solutions}) they are calculated differently, for consistency with the DR3 parameterisation of the acceleration solutions. For details see Sect.~\ref{acceleration_solutions}.}
\begin{equation}\label{eq:Src4}
\left.\begin{aligned}
\frac{\partial\eta}{\partial\dot{\mu}_{\alpha*}} &=
	\frac{\tau}{2}\,\frac{\partial\eta}{\partial{\mu}_{\alpha*}}\, , &
\frac{\partial\eta}{\partial\dot{\mu}_{\delta}} &=
	\frac{\tau}{2}\,\frac{\partial\eta}{\partial{\mu}_{\delta}}\\[6pt]
\frac{\partial\eta}{\partial\ddot{\mu}_{\alpha*}} &=
	\frac{\tau^2}{6}\,\frac{\partial\eta}{\partial{\mu}_{\alpha*}}\, , &
\frac{\partial\eta}{\partial\ddot{\mu}_{\delta}} &=
	\frac{\tau^2}{6}\,\frac{\partial\eta}{\partial{\mu}_{\delta}}
\end{aligned}\quad\right\}
\end{equation}
(with corresponding expressions for the AC field angle $\zeta$), where
$\tau=t_\text{B}-t_\text{ep}$ and
$\partial\eta/\partial\mu_{\alpha*}$, $\partial\eta/\partial\mu_{\delta}$
are the partial derivatives with respect to the proper motion components. The
latter are rigorously computed in the same manner as for the basic source model.

In the published DR4 astrometry tables, the flag \gacs{astrometric\_params}
is a bit-wise encoding of the parameters updated
for a given source, with the least-significant bit corresponding to $\alpha$.
The sixth bit is reserved for $\mu_r$ (but is in practice never set), and the seventh bit is
for the pseudocolour. The standard astrometric solution with pseudocolour
(the `six-parameter solution') is therefore coded as $1011111_2=95$.
Pseudocolour solutions including the acceleration parameters
$\dot{\mu}_{\alpha*}$ and $\dot{\mu}_\delta$ are coded as
$111011111_2=479$ and as
$11111011111_2=2015$ if the jerk parameters
$\ddot{\mu}_{\alpha*}$ and $\ddot{\mu}_\delta$ are also included.

\subsection{Attitude model}
\label{sec:attitude}

The attitude model for \textit{Gaia} DR4 is the same as was used for DR2 and DR3,
and we refer to Sect.~3.2 of \citetads{2018A&A...616A...2L} for a description
of that model. However, while the AL observations made in window class WC0b
(see Sect.~\ref{sec:cal}) were skipped for the DR3 attitude determination, it was now
possible, thanks to improvements in the calibration model, to use all AF observations
of primary sources for the attitude determination.

Another difference concerns the computation of the solution statistic formerly known as the
attitude excess noise. As described in \citetads{2012A&A...538A..78L}, this quantity was
originally introduced to take care of attitude modelling errors, and as such it was assumed
to be the same for all magnitudes and only vary with time. In practice, it was seen that
the main contributions to this statistic come from modelling errors in the ELSF and AGIS
calibrations, which vary considerably depending on several other parameters including
the magnitude. As a consequence, in \textit{Gaia} DR4 the attitude excess noise is
replaced by a new statistic called calibration excess noise. It is computed using the
same method as was used for the attitude excess noise, except that it includes several
new dependencies (see Sect.~\ref{sec:excess_noise}) and is computed with a much
longer time resolution of 60~days to ensure a sufficient number of observations per
calibration unit.

\subsection{Calibration model}
\label{sec:cal}
The calibration model for \textit{Gaia} DR4 builds upon the framework established in previous
releases, incorporating targeted improvements while retaining the core principles described in
the pre-launch model \citepads{2012A&A...538A..78L}. As in earlier releases, the calibration
attempts to account for systematic effects across the focal plane, aiming to ensure accurate
transformations between field angles ($\eta, \zeta$) and CCD pixel coordinates ($\mu$).
More precisely, the calibration model (together with the spin-related distortion model described
in Sect.~\ref{sec:glob}) provides the `observed' field angles $(\eta_\text{obs},\zeta_\text{obs})$
of the image centroid in terms of the various dependencies described below. In the AGIS solution,
the unknown source, attitude and calibration parameters are adjusted to minimise
the AL residuals $\eta_\text{obs}-\eta_\text{calc}$, and for two-dimensional (window class WC0)
observations also the AC residuals $\zeta_\text{obs}-\zeta_\text{calc}$, where the `calculated'
field angles $(\eta_\text{calc},\zeta_\text{calc})$ are derived from the source and attitude
parameters.

Following the
refinements introduced for DR3 \citepads{2021A&A...649A...2L}, the DR4 model addresses residual
systematics impacting high-precision astrometry, resulting in a more complex calibration model
than used in any prior data release.
Key updates in the DR4 calibration model include the implementation of a refined gate and
window class (WC) partitioning scheme (denoted $g^\star$, see Sect.~\ref{sec:cal_dependencies});
a more sophisticated treatment of small-scale pixel effects; complex chromatic and magnitude-
dependent corrections; and a new dependency related to the window de-centring ($\tilde{w}$).
A major effort was also invested in modelling effects related to the AC scan rate ($\dot{\zeta}$);
these are discussed in more detail in Appendix~\ref{sec:calib_model_appendix} and Sect.~\ref{sec:AC-rate-globals}. For the remainder of this section, in a similar vein to the overview presented in Sect.~3.3 of
\citetads{2021A&A...649A...2L}, we outline the main aspects of the DR4 model.

The model combines nominal
baseline values with a series of correction terms or `effects', which represent variations
due to multiple factors including observation time, CCD location,  FoV index, and
observation or source properties. The specific effects incorporated into the DR4 calibration
model for the AF CCDs are summarised in Table~\ref{tab:caldr4}. These AGIS calibrations
are distinct from the modelling of the LSF and PSF performed upstream by the IDU
system, and many of them (specifically the colour-, magnitude-, and AC-scan-rate-dependent effects;
Sect.~\ref{sec:iduagis}) can be considered as corrections applied on top of the IDU processing results.

Similar to Table~2 in \citetads{2021A&A...649A...2L} for the DR3 astrometric solution,
Table~\ref{tab:caldr4} lists the different effects of the DR4 calibration model,
the basis functions used (where applicable), the dependencies involved, and the resulting
approximate number of calibration parameters for each effect (for some partitions
the number of applicable observations were too small to derive accurate parameters).
The table is broadly divided into corrections applied in the AL and AC directions.

\begin{table*}[t]
    \caption{Summary of the astrometric calibration model components and the
    approximate number of calibration parameters for each component in the astrometric
    solution for \textit{Gaia} DR4.\label{tab:caldr4}}
    \small
    \setlength{\tabcolsep}{4.5pt}
    \begin{tabular}{rllcccccccccccccrl}
    \hline\hline
    \noalign{\smallskip}
    && \multicolumn{1}{l}{Basis}
    & \multicolumn{13}{c}{Multiplicity of dependencies} &
    \multicolumn{1}{c}{Number of} \\
    \multicolumn{2}{l}{Effect ($i$) and Description} &
    \multicolumn{1}{l}{functions} & \multicolumn{1}{c}{$K_{lm}$}
    & \multicolumn{1}{c}{$j$} & \multicolumn{1}{c}{$f$} & \multicolumn{1}{c}{$n$} &
    \multicolumn{1}{c}{$g^\star$} & \multicolumn{1}{c}{$p$}  & \multicolumn{1}{c}{$\nu_\text{eff}$} & \multicolumn{1}{c}{$G$} & \multicolumn{1}{c}{$S$} & $\phi$
    & \multicolumn{1}{c}{$\Delta t$} & \multicolumn{1}{c}{$\dot{\zeta}$} & \multicolumn{1}{c}{$\tilde{w}$} &
    \multicolumn{1}{c}{parameters} \\
    \noalign{\smallskip}
    \hline
    \noalign{\smallskip}
    1\rlap{*}& AL large-scale geometric  & $lm=00,01$    & 2 & 570 & 2 & 62 & 10 & -  & - & - & - & - & - & - & - & 1\,413\,600 \\
    2\rlap{*}  & AL large-scale geometric (cross-term)  & $lm=11$       & 1 & 32  & 2 & 62 & 10 & -  & - & - & - & - & - & - & - & 39\,680 \\
    3\rlap{*}& AL medium-scale geometric       & $lm=00,10$    & 2 & 32  & 2 & 62 & 10 & 9  & - & - & - & - & - & - & - & 714\,240 \\
    4\rlap{*}& AL small-scale geometric        & $lm=00$        & 1 & 1   & 2 & 62 & 10 & 397& - & - & - & - & - & - & - & 492\,280 \\
    5& AL large-scale colour           & $lm=00$         & 1 & 32  & 2 & 62 & 10 & -  & 3 & - & - & - & - & - & - & 119\,040 \\
    6& AL large-scale magnitude (linear)  & $lm=00,01$         & 2 & 32  & 2 & 62 & 10 & -  & - & 1 & - & - & - & - & - & 79\,360 \\
    7& AL large-scale magnitude (right-squared) & $lm=00$         & 1 & 32  & 2 & 62 & 2  & -  & - & 1 & - & - & - & - & - & 7\,936 \\
    8& AL large-scale magnitude (left-squared) & $lm=00$         & 1 & 32  & 2 & 62 & 1  & -  & - & 1 & - & - & - & - & - & 3\,968 \\
    9& AL large-scale saturation       & $lm=00$         & 1 & 32  & 2 & 62 & 8  & -  & - & - & 1 & - & - & - & - & 31\,744 \\
    10& AL large-scale saturation (magnitude)       & $lm=00,01$         & 2 & 32  & 2 & 62 & 8  & -  & - & 1 & 1 & - & - & - & - & 63\,488 \\
    11& AL small-scale saturation& $lm=00$         & 1 & 1   & 2 & 62 & 8  & 397& - & - & 1 & - & - & - & - & 393\,824 \\
    12& AL large-scale subpixel         & $lm=00$         & 1 & 32  & 2 & 62 & 10 & -  & - & - & - & 2 & - & - & - & 79\,360 \\
    13& AL large-scale parallel CTI              & $lm=00$         & 1 & 32  & 2 & 62 & 10 & -  & - & - & - & - & 3 & - & - & 119\,040 \\
    14& AL large-scale AC rate          & $lm=00$         & 1 & 32  & 2 & 62 & 10 & -  & - & - & - & - & - & 2 & - & 79\,360 \\
    15& AL large-scale window de-centring & $lm=00$         & 1 & 32  & 2 & 62 & 10 & -  & - & - & - & - & - & - & 3 & 119\,040 \\
    \noalign{\smallskip}
    \hline
    \noalign{\smallskip}
    16\rlap{*}& AC large-scale geometric        & $lm=00,01,11$ & 3 & 32  & 2 & 62 & 8  & -  & - & - & - & - & - & - & - & 95\,232 \\
    17\rlap{*}& AC medium-scale geometric       & $lm=00,10$    & 2 & 32  & 2 & 62 & 8  & 9  & - & - & - & - & - & - & - & 571\,392 \\
    18\rlap{*}& AC small-scale geometric      & $lm=00$         & 1 & 1   & 2 & 62 & 8  & 397& - & - & - & - & - & - & - & 393\,824 \\
    19& AC large-scale colour           & $lm=00$         & 1 & 32  & 2 & 62 & 8  & -  & 3 & - & - & - & - & - & - & 95\,232 \\
    20& AC large-scale magnitude        & $lm=10$         & 1 & 32  & 2 & 62 & 8  & -  & - & 1 & - & - & - & - & - & 31\,744 \\
    21& AC large-scale saturation       & $lm=00$         & 1 & 32  & 2 & 62 & 8  & -  & - & - & 1 & - & - & - & - & 31\,744 \\
    22& AC large-scale saturation (magnitude)       & $lm=00,10$         & 2 & 32  & 2 & 62 & 8  & -  & - & 1 & 1 & - & - & - & - & 63\,488 \\
    23& AC small-scale saturation       & $lm=00$         & 1 & 1   & 2 & 62 & 8  & 397& - & - & 1 & - & - & - & - & 393\,824 \\
    24& AC large-scale AC rate          & $lm=00$         & 1 & 32  & 2 & 62 & 8  & -  & - & - & - & - & - & 3 & - & 95\,232 \\
    25& AC large-scale serial CTI              & $lm=10$         & 1 & 32  & 2 & 62 & 8  & -  & - & 1 & - & - & - & 1 & - & 31\,744 \\
    \noalign{\smallskip}
    \hline
    \end{tabular}
    \tablefoot{
    Summary of the calibration model components. The column `Basis functions' lists the
    combination of Legendre polynomial indices $l,m$ used to model variations with the AC
    coordinate of a CCD ($\tilde{\mu}$) within a time granule ($\tilde{t}$). `Multiplicity of
    dependencies' gives the number of distinct functions or values for each dependency
    or a dash if there is no explicit dependency for that component. The columns are as follows: number of basis functions
    ($K_{lm}$), granule index ($j$), field index ($f$), CCD index ($n$), gate/WC partition
    ($g^\star$), AC pixel partition ($p$), effective wavenumber ($\nu_\text{eff}$), magnitude
    ($G$), saturation flag ($S$), subpixel phase ($\phi$), time since last charge injection
    ($\Delta t$), AC scan rate ($\dot{\zeta}$), and window de-centring ($\tilde{w}$).
    The final column gives the approximate number of calibration parameters
    for the component, derived from the product of multiplicities. Some effects are
    split into multiple components with different dependencies, in which case the components
    are given in separate lines. An asterisk in the first column indicates a geometrical effect rather than a
    colour-, magnitude-, or AC-scan-rate-dependent effect (Sect.~\ref{sec:iduagis}).}
\end{table*}

\begin{table}[h]
    \centering
    \caption{Definition of the gate/WC partitioning ($g^\star$) used in the DR4 calibration model together with the associated reference magnitudes.}
    \label{tab:gstar_partition}
    \small
    \begin{tabular}{c c c r r r}
        \hline\hline
        \noalign{\smallskip}
        $g^\star$ index & Gate & Window class & $G_\text{ref}$ & $G_\text{sat}$ & $G_\text{CTI}$\\
        \noalign{\smallskip}
        \hline
        \noalign{\smallskip}
        0 & 0 (ungated) & WC0 & 12.8 & 11.6 & 13.0\\
        1 & 4 & WC0 & 8.7 & 5.6 & 6.0\\
        2 & 7 & WC0 & 9.2 & 8.0 & 7.0\\
        3 & 8 & WC0 & 9.9 & 8.8 & 8.0\\
        4 & 9 & WC0 & 10.5 & 9.6 & 9.0\\
        5 & 10 & WC0 & 10.9 & 10.3 & 10.0\\
        6 & 11 & WC0 & 10.9 & 10.9 & 11.0\\
        7 & 12 & WC0 & 12.3 & 10.9 & 12.0\\
        8 & all gates & WC1 & 14.5 & 13.0 & --\\
        9 & all gates & WC2 & 17.7 & 16.0 & --\\
        \noalign{\smallskip}
        \hline
    \end{tabular}
    \tablefoot{
    The terms $G_\text{ref}$, $G_\text{sat}$, and $G_\text{CTI}$ are fixed reference magnitudes used to centre the corresponding magnitude-dependent calibration functions. The quantities $G_\text{ref}$ and $G_\text{sat}$ are used for the regular and saturated-observation dependencies in Eqs.~(\ref{eq:PsiMagLin}) and~(\ref{eq:PsiSatLin}), and $G_\text{CTI}$ is used for the AC serial CTI dependency for 2D-window observations, as defined in Eq.~(\ref{eq:PsiZetaMagMu}). A dash indicates that the corresponding reference magnitude is not used for that partition.
    }
\end{table}

\subsubsection{Calibration model dependencies}
\label{sec:cal_dependencies}

The calibration model corrections depend on a variety of factors related to the instrument,
observation time, source properties, and specific observation conditions. The main
dependencies accounted for in the \textit{Gaia} DR4 model, corresponding to the
columns in Table~\ref{tab:caldr4}, are as follows:

\begin{itemize}
    \item
    Across-scan (AC) pixel coordinate, $\mu$: This is the location of the source on the
    CCD in the AC direction. It spans the nominal image area of the CCD of approximately
    $\mu=13.5$ to 1979.5 pixels, see Fig.~3 in \citetads{2021A&A...649A...2L}.
    \item
    Time, $t$: Observation time is partitioned into intervals or `granules', indexed by $j$,
    such that $t_j\le t<t_{j+1}$. Different calibration effects utilise different time axes
    with varying granularity to capture phenomena on appropriate timescales. Three
    different time axes are used, with 570, 32 and 1 granule(s) spanning the length of the
    dataset. The finest (used only for the large-scale AL geometric effect) has granules of
    typically $\sim 3$~days; a medium axis (used for most other effects) has $\sim 62$-day
    granules; and a single granule spanning the entire data set is used for the small-scale
    effects that have no explicit time dependency in the model.
    \item
    Field of view index, $f$: This specifies whether the observation occurred in the preceding
    ($f=+1$; PFoV) or following ($f=-1$; FFoV) FoV.
    \item
    Charge-coupled device index, $n$: This identifies the specific CCD within the astrometric field (AF),
    including all six or seven rows across AF1 to AF9, or 62 AF CCDs in total, taking into
    account the missing AF9 device on row~4.
    \item
    Gate/window class (gate/WC) partition $g^\star$: This combined index replaces the separate gate
    ($g$) and WC ($w$) dependencies used in previous releases. It aligns the AGIS
    calibration partitions with those used in IDU, simplifies the model structure and allows for
    more effective application of constraints compared to DR3. The index $g^\star$ takes
    the ten values defined in Table~\ref{tab:gstar_partition}. The table also lists the fixed reference magnitudes used to centre the magnitude-dependent calibration functions associated with each partition.
    \item
    Across-scan pixel partition, $p$: This index defines spatial divisions in the AC direction
    ($\mu$) used for calibrating effects at different spatial scales. This was designated $b$
    in the documentation for previous releases, because it always aligned with a `stitch block'
    if it did not span the entire AC width of the CCD. However, since DR4 also includes a
    small-scale pixel calibration, we have changed the designation of this axis to $p$ to avoid confusion.
    The index $p$ is used to define three different partitionings:
        \begin{itemize}
            \item[--] Large-scale effects generally have no dependency on $p$
            (i.e.\ a single calibration applies across the full AC width).
            \item[--] Medium-scale effects use a partition based on the nine `stitch blocks'
            defined by boundaries approximately every 250 pixels AC (index $p=1\dots 9$).
            These boundaries align with known detector features.
            \item[--] Small-scale effects, introduced in DR4, use a finer partition based on
            contiguous blocks of 5-pixel AC (index $p=1\dots 397$). Fitting these small-scale
            effects is computationally intensive and is in practice in a dedicated calibration
            update 'small C block' in Table~\ref{tab:iterations}.
        \end{itemize}
    \item
    Effective wavenumber, $\nu_\text{eff}$: This is the photon-weighted inverse wavelength,
    computed from the integrated BP and RP spectra, and expressed in $\mu\text{m}^{-1}$ (see Sect.~\ref{sec:nuEff}).
    It serves as the primary measure of source colour for chromaticity corrections.
    \item
    Magnitude, $G$: The stellar magnitude in the \textit{Gaia} $G$-band, used for modelling
    magnitude-dependent effects. The specific $G$ magnitudes used in the astrometric
    processing pipeline are derived during the photometric processing steps as detailed in
    Sect.~\ref{sec:nuEff}.
    \item
    Saturation flag, $S$: A binary flag ($S=0,\,1$) indicating whether the observation
    was potentially suffering from saturation, based on thresholds derived by IDU.
    \item
    Subpixel phase, $\phi$: This is $2\pi$ times the fractional part of the precise observation
    time expressed in TDI periods ($\simeq 0.982$~ms).
    Inaccuracies in the LSF and PSF models used by the IDU can lead to systematic AL centroiding
    errors depending on the subpixel phase.
    \item
    Time since last charge injection, $\Delta t$: To mitigate the effects of charge transfer
    inefficiency (CTI), periodic charge injections are performed across the CCDs (typically
    every 2000 TDI periods). $\Delta t$ is the time elapsed since the most recent injection
    prior to an observation. CTI effects, such as charge trapping and release, can cause
    systematic AL image shifts that depend on $\Delta t$.
    \item
    Across-scan rate, $\dot{\zeta}$: The rate of motion of the source image in the AC
    direction, primarily induced by \textit{Gaia}'s scanning law \citepads{2016A&A...595A...1G}.
    It varies periodically (with $\simeq 6$~h period) with amplitudes up to approximately
    $\pm 173$~mas~s$^{-1}$. Imperfections in LSF and PSF modelling can lead to systematic
    centroiding errors (both AL and AC) that depend on $\dot{\zeta}$.
    A description of the treatment of the AL linear AC rate effects within the spin-related distortion model is presented in
    Sect.~\ref{sec:AC-rate-globals}.

    \item
    Normalised window de-centring, $\tilde{w}$: This is a new dependency introduced in DR4,
    representing the relative AC location of the source within its observation window. It is
    defined as $\tilde{w} = (\mu - \mu_0)/\Delta\mu$, where $\mu$ is the
    observed AC coordinate, $\mu_0$ the AC coordinate of the window centre, and
    $\Delta\mu$ half the window size in the AC direction.
    This addresses systematics identified in residuals, likely arising from second-order
    effects where the interaction between the AC rate and the finite window size causes
    variations in the marginalised 1D image profile, an effect not fully captured by the
    upstream LSF modelling.
\end{itemize}

\subsubsection{Mathematical formulation}
\label{sec:cal_maths}

As for the calibration models of previous releases, the variation with $t$ and $\mu$
within a time granule is modelled as a linear combination of basis functions,
\begin{equation}\label{eq:Klm}
K_{lm}(\tilde{\mu},\tilde{t})=\tilde{P}_l(\tilde{\mu})\tilde{P}_m(\tilde{t}\,) \, ,
\end{equation}
where $\tilde{P}_l(x)$, $\tilde{P}_m(x)$ are the shifted Legendre polynomials%
\footnote{The shifted Legendre polynomials $\tilde{P}_n(x)$ are related to the
(ordinary) Legendre polynomials $P_n(x)$ by $\tilde{P}_n(x)=P_n(2x-1)$.
Specifically, $\tilde{P}_0(x)=1$, $\tilde{P}_1(x)=2x-1$, and
$\tilde{P}_2(x)=6x^2-6x+1$. The shifted Legendre polynomials are orthogonal
on $0\le x\le 1$.\label{fn2}}
of degree $l$ and $m$;
$\tilde{\mu}=(\mu-13.5)/1966$ is the normalised AC pixel coordinate; and
$\tilde{t}=(t-t_j)/(t_{j+1}-t_j)$ is the normalised time within granule $j$.
The third and fourth columns in Table~\ref{tab:caldr4} list the combination of indices
$l$ and $m$ used for a particular effect and the number of basis functions
$K_{lm}$.

Each combination of indices for the relevant dependencies (e.g.\ $j$, $f$, $n$, $g^\star\!$, $p$)
defines a `calibration unit' which receives an independent set of calibration parameters.
Within a calibration unit, the calibration correction for effect $i$ (referring generally to the
effects listed in Table~\ref{tab:caldr4}) is typically modelled as a linear combination of
products $K_{lm}(\tilde{\mu},\tilde{t})\,\Psi_k(x)$, where the first factor describes
the dependence on $\mu$ and $t$ according to Eq.~(\ref{eq:Klm}), while $\Psi_k(x)$
describes the dependence on some other variable(s) $x$ as specified in the table.
The specific functions $\Psi_k(x)$ used in the DR4 model are defined as follows.

\begin{itemize}
\item
For purely geometric effects that only depend on $t$ and $\mu$
(effects~1, 2, 3, 4, 16, 17, 18 in Table~\ref{tab:caldr4}), we formally have
    \begin{equation}
    \label{eq:Psi0}
    \Psi_0 = 1\,.
    \end{equation}

\item
For dependencies on effective wavenumber, $\nu_\text{eff}$, (effects~5, 19) and
using $\nu_\text{ref} = 1.43~\mu\text{m}^{-1}$,
    \begin{gather}
    \label{eq:PsiNuEffLin}
    \Psi_1(\nu_\text{eff}) = \nu_\text{eff} - \nu_\text{ref}\,, \\
    \label{eq:PsiNuEffSqL}
    \Psi_2(\nu_\text{eff}) = (\nu_\text{eff} - \nu_\text{ref})^2 \text{ if } \nu_\text{eff} \le \nu_\text{ref}, \text{ else } 0\,, \\
    \label{eq:PsiNuEffSqR}
    \Psi_3(\nu_\text{eff}) = (\nu_\text{eff} - \nu_\text{ref})^2 \text{ if }\nu_\text{eff} \ge \nu_\text{ref}, \text{ else } 0\,.
    \end{gather}

\item
For dependencies on magnitude, $G$, (effects 6, 7, 8, 20),
    \begin{gather}
    \label{eq:PsiMagLin}
    \Psi_4(G) = G - G_\text{ref}\,,\\
    \label{eq:PsiMagSqL}
    \Psi_5(G) = (G - 17.7)^2 \text{ if $G \le 17.7$ and $g^\star=9$}, \text{ else } 0\,,\\
	\label{eq:PsiMagSqR}
    \Psi_6(G) = \begin{cases} (G - 7.0)^2 &\text{if $G \ge 7.0$ and $g^\star=1$}\,,\\
    (G - 14.5)^2 &\text{if $G \ge 14.5$ and $g^\star=8$}\,,\\
    0 &\text{otherwise}\,, \end{cases}
    \end{gather}
where $G_\text{ref}$ depends on the $g^\star$ partition
(Table~\ref{tab:gstar_partition}). We note that $\Psi_5$ and $\Psi_6$ are only used in AL.

\item
For dependencies on saturation flag, $S$, (effects 9, 10, 11, 21, 22, 23),
    \begin{gather}
    \label{eq:PsiSatConst}
    \Psi_7(S) = S, \\
    \label{eq:PsiSatLin}%
    \Psi_8(S, G) = (G - G_\text{sat})\,S,
    \end{gather}
where $G_\text{sat}$ depends on the $g^\star$ partition (Table~\ref{tab:gstar_partition}).

\item
For dependencies on subpixel phase, $\phi$, (effect 12),
    \begin{gather}
    \label{eq:PsiPhiCos}
    \Psi_9(\phi) = \cos\phi\,, \\
    \label{eq:PsiPhiSin}
    \Psi_{10}(\phi) = \sin\phi\,.
    \end{gather}

\item
For dependencies on time since last charge injection, $\Delta t$, (effect 13),
    \begin{equation}
    \label{eq:PsiDeltaT}
    \Psi_{11+k}(\Delta t) = a_k - \exp(-\Delta t/\tau_k)\,, \quad k=0, 1, 2
    \end{equation}
with e-folding times $\tau_0=10$, $\tau_1=100$, $\tau_2=2000$~TDI periods
and $a_k=(\tau_k/2000)[1-\exp(-2000/\tau_k)]$ to ensure zero mean over the
interval $0 \le \Delta t \le 2000$ TDI periods. This is a simplification from the
DR3 model, which had four exponentials.

\item
For dependencies on AC rate, $\dot{\zeta}$, (effects 14, 24, 25),
    \begin{gather}
    \label{eq:PsiZetaLin}
    \Psi_{14}(\dot{\zeta}) = \dot{\zeta}\,, \\
    \label{eq:PsiZetaSqL}
    \Psi_{15}(\dot{\zeta}) = \dot{\zeta}^2 \text{ if } \dot{\zeta} \le 0, \text{ else } 0\,, \\
    \label{eq:PsiZetaSqR}
    \Psi_{16}(\dot{\zeta}) = \dot{\zeta}^2 \text{ if } \dot{\zeta} \ge 0, \text{ else } 0\,, \\
    \label{eq:PsiZetaMagMu}
    \Psi_{17}(G,\tilde{\mu},\dot{\zeta}) = (G-G_\text{CTI})\,\tilde{\mu}\,
    \sqrt{1 + (\dot{\zeta}/\dot{\zeta}_0)^2}\,,
    \end{gather}
where $\Psi_{14}$ (effect 24) and $\Psi_{17}$ (effect 25) are only used AC.
The latter function, designed to model the AC effects of
serial CTI, depends on $G$ and $\tilde{\mu}=(\mu-13.5)/1966$ in addition to $\dot{\zeta}$,
with $\dot{\zeta}_0=0.75~\text{pixel~s}^{-1}\simeq 133~\text{mas~s}^{-1}$.
The dependence on $\tilde{\mu}$ is indicated by $lm=10$ in Table~\ref{tab:caldr4}, but
because the serial CTI is expected to be directly proportional to $\tilde{\mu}$ it is actually
computed according to Eq.~(\ref{eq:PsiZetaMagMu}) rather than through
$\tilde{P}_l(\tilde{\mu})$ in Eq.~(\ref{eq:Klm}). $G_\text{CTI}$ depends on the $g^\star$
partition as detailed in Table~\ref{tab:gstar_partition}.

\item
For dependencies on normalised window de-centring, $\tilde{w}$, (effect 15),
    \begin{gather}
    \label{eq:PsiWstarLin}
    \Psi_{18}(\tilde{w}) =
    \max(-2,\min(2,\tilde{w}-w_\text{ref}))\,,\\
    \label{eq:PsiWstarSqL}
    \Psi_{19}(\tilde{w}) = \bigl(\Psi_{18}(\tilde{w})\bigr)^2 \text{ if } \tilde{w} \le w_\text{ref}, \text{ else } 0\,, \\
    \label{eq:PsiWstarSqR}
    \Psi_{20}(\tilde{w}) = \bigl(\Psi_{18}(\tilde{w})\bigr)^2 \text{ if } \tilde{w} \ge w_\text{ref}, \text{ else } 0\,,
    \end{gather}
using device-dependent reference values $\tilde{w}_\text{ref}$ (not specified here).
\end{itemize}

For a given observation, the calibration model provides the `observed' AL field angle
as the sum of four terms,
    \begin{equation}\label{eq:calAL_DR4_full}
    \eta_\text{obs} = \eta_{ng}^{(0)} + {\textstyle\frac{1}{2}}f\Delta\Gamma(t)
    + \Delta\eta + \delta\eta(f,t,\eta,\zeta) \, ,
    \end{equation}
where $\eta_{ng}^{(0)}$ is the nominal AL location of the fiducial observation line for
CCD $n$ and gate $g$ \citepads[Sect.~3.4 in][]{2012A&A...538A..78L},
the second term contains the basic-angle correction $\Delta\Gamma(t)$ derived from
BAM data (Sect.~\ref{sec:bac}), $\Delta\eta$ is the correction
fitted in the calibration block of AGIS, and $\delta\eta$ is the correction fitted in the spin-related distortion model (Sect.~\ref{sec:glob}). (For simplicity, the many indices and
arguments applicable to $\eta_\text{obs}$ and $\Delta\eta$ have been suppressed in
Eq.~(\ref{eq:calAL_DR4_full}).) The separation of instrumental effects into
astrometric calibration and spin-related ones is largely artificial and motivated by their different
modelling approaches. The calibration block treats every FoV, CCD, time granule, and
AC pixel partition as an independent calibration unit, while the spin-related distortion model (Sect.~\ref{sec:glob}) describes
distortions that are continuous functions of time and field angles.

The AL calibration correction $\Delta\eta$ in Eq.~(\ref{eq:calAL_DR4_full}) is the sum
of the contributions from all AL effects $i$ listed in Table~\ref{tab:caldr4}:
\begin{equation}\label{eq:calAL_DR4_sum}
    \Delta\eta = \sum_{i=1}^{15}\sum_{lmk}
    \Delta\eta^{(i)}_{lmk} K_{lm}(\tilde{\mu}, \tilde{t}) \Psi_k(x) \,,
\end{equation}
where the second sum is taken over the relevant combinations of $l$, $m$, and $k$ for each effect.
The calibration parameters $\Delta\eta^{(i)}_{lmk}$ are in general multi-dimensional arrays,
as required by the lengths of the different axes in $j$, $f$, $n$, $g^\star$, and $p$
reported in Table~\ref{tab:caldr4}.

Similarly, the AC calibration model provides the `observed' AC field angle as the sum of
three terms,
    \begin{equation}\label{eq:calAC_DR4_full}
    \zeta_\text{obs} = \zeta_{fng}^{(0)}(\mu) + \Delta\zeta + \delta\zeta(f,t,\eta,\zeta) \, ,
    \end{equation}
where $\zeta_{fng}^{(0)}(\mu)$ is the nominal AC field angle at pixel coordinate $\mu$ for
FoV $f$, CCD $n$, and gate $g$ \citepads[Sect.~3.4 in][]{2012A&A...538A..78L},
while the second and third terms are the corrections fitted in the calibration.
The  AC calibration correction $\Delta\zeta$ is the sum of contributions from all
AC effects $i$ listed in Table~\ref{tab:caldr4}:
\begin{equation}\label{eq:calAC_DR4_sum}
    \Delta\zeta = \sum_{i=16}^{25} \sum_{lmk} \Delta\zeta^{(i)}_{lmk}
    K_{lm}(\tilde{\mu}, \tilde{t}) \Psi_k(x) \,,
\end{equation}
where, as for the AL case, the second sum is taken over the relevant combinations of
$l$, $m$, and $k$ for each effect, and the calibration parameters $\Delta\zeta^{(i)}_{lmk}$
are multi-dimensional arrays as required by the different axes in $j$, $f$, $n$, $g^\star$,
and $p$.

Summing up the number of parameters in Table~\ref{tab:caldr4} gives a total of
approximately 3.8 million AL and 1.8~million AC parameters fitted within the AGIS calibration
block. This represents a substantial increase in complexity compared to the
1.0~million AL and 0.05~million AC parameters used for the DR3 astrometric solution.
This increase reflects the introduction of new dependencies (in particular the small-scale
effects), the more complex modelling of magnitude, colour, saturation, and
AC rate effects, and the extended time coverage of DR4. These enhancements were necessary
to address residual systematic errors identified in previous solutions and have resulted in
an improved overall accuracy of the astrometry. Selected results of the astrometric calibration are given in
Appendix~\ref{sec:calib_model_appendix}.

\subsection{Spin-related distortion model}
\label{sec:glob}
As in \gdr2 and \gdr3, the astrometric solution of \gdr4 uses a
special calibration model responsible for the effects with periods
close to and below the rotational period of the \gaia satellite.  The
model for \gdr4 is a further development of the \gdr3 model
described in Sect.~3.4 of \citetads{2021A&A...649A...2L}.
The \gdr4 model contains four different kinds of parameters.
The first three (Sects.~\ref{sec:foc}--\ref{sec:poisson-VBAC}) are
particular forms of the model described in Eqs.~(14)--(16) of
\citetads{2021A&A...649A...2L}, where an arbitrary AL distortion
is represented in terms of two-dimensional orthogonal polynomials
$\Phi_{lm}(\eta,\zeta)$,
\begin{equation}\label{expansion-general-eta}
\delta\eta(f,t,\eta,\zeta)
=\sum\limits_{l\ge0}\sum\limits_{m\ge0}\;\delta\eta_f^{lm}(t)\;\Phi_{lm}(\eta,\zeta)\,,
\end{equation}
where $l$ and $m$ are polynomial degrees in $\eta$ and $\zeta$.
As in the \gdr3 model, a distinction is made between the components
with $l+m>0$, known as focal length and optical distortion calibration (FOC),
and components with $l=m=0$, known as velocity and basic angle calibration (VBAC).
The latter are only used in the specific combination
$\delta\Gamma(t)=\delta\eta^{00}_{+1}(t)-\delta\eta^{00}_{-1}(t)$
corresponding to the basic-angle variation averaged over the astrometric
field. (The complementary combination
$\frac{1}{2}[\delta\eta^{00}_{+1}(t)+\delta\eta^{00}_{-1}(t)]$
would correspond to a pure rotation of the instrument and is effectively
constrained to zero to avoid degeneracy with the attitude.)
As explained in Sect.~3.4.2 of \citetads{2021A&A...649A...2L}, the
representation of $\delta\Gamma(t)$ cannot be chosen arbitrarily because
of the `VBAC degeneracy' between a certain component of the basic-angle
variation and a combination of source and attitude parameters
\citepads{2017A&A...603A..45B}.
In \gdr4 it is written as the sum,
\begin{equation}\label{eq:deltaGamma}
\delta\Gamma(t)=\delta\Gamma_\text{s}(t)+\delta\Gamma_\text{p}(t)\,,
\end{equation}
of the two representations described in Sects.~\ref{sec:slow-VBAC}
and \ref{sec:poisson-VBAC}. The fourth kind of parameters, described
in Sect.~\ref{sec:AC-rate-globals}, model effects that were not at all
taken into account for \gdr3.

\subsubsection{The FOC splines}
\label{sec:foc}

The FOC is the
differential calibration within each FoV. It can describe both
optical and mechanical distortions of the instrument, including variations
of the focal length.
In \gdr4 we use the basis functions $\Phi_{lm}(\eta,\zeta)$ with $1\le l+m\le3$
and $m<3$ in Eq.~(\ref{expansion-general-eta}) for the FOC, giving a
total of eight basis functions. As in \gdr3, only the correction of the AL
field angle is modelled.
The coefficients $\delta\eta^{lm}_f(t)$ are represented by cubic B-splines
with a typical knot interval of 40~min (the actual knot interval
may vary to accommodate gaps in the data, including those
in Table~\ref{tab:gaps}). Separate splines are fitted per FoV and
window class (WC0, WC1, and WC2), giving a total of 48 FOC splines.
Degeneracies between FOC and other calibration parameters represented
by $\Delta\eta$ in Eq.~(\ref{eq:calAL_DR4_full}) are avoided by applying,
at each iteration, a special filter to the FOC splines that removes signals
that can be represented by $\Delta\eta$.

The FOC splines all show quasi-periodic variations related to the spin period.
The RMS of $\delta\eta^{lm}_f(t)$ represented
by the splines ranges from 4.8 to 32.2~\muas, depending on the FoV, degrees
$l$ and $m$, and window class.

\subsubsection{The slow VBAC spline}
\label{sec:slow-VBAC}

The first part $\delta\Gamma_\text{s}(t)$ of VBAC is a free cubic B-spline with
regular knot intervals of 4~h (again the actual knot intervals can
vary to accommodate gaps in the data). The rationale for
$\delta\Gamma_\text{s}(t)$ is as follows.  It is well known that the VBAC
degeneracy is present as soon as $\delta\Gamma(t)$ can describe
signals with periods of the \gaia rotational period of 6~h. On the
other hand, the AGIS calibration model cannot mitigate possible
effective basic-angle variations with periods below the typical length of
calibration units of 3 days. However, the data show that variations of the effective basic angle
with periods from 6~h to 3~days do exist and have quite noticeable
magnitudes (see
e.g.\ the residual plots of the astrometric solution of \gdr3, Fig.~A.2
in \citetads{2021A&A...649A...2L}). This kind of basic-angle
variation can be directly fitted by a free spline provided that it
does not contain any signal with periods $\le 6$~h.
Given the well-known properties of a cubic spline as a digital low-pass
filter, it was expected, and demonstrated in dedicated simulations,
that a free cubic spline with knot intervals of 4~h avoids the VBAC
degeneracy and can be safely fitted to the data as a part of AGIS.
For $\delta\Gamma_\text{s}(t)$, separate splines were fitted for
window classes WC0a, WC0b, WC1 and WC2. As for the FOC splines,
special filters were used to remove signals that can also be
represented by other calibration parameters. The RMS of the fitted
$\delta\Gamma_\text{s}(t)$ is approximately 11.3~\muas with
differences between window classes below 0.3~\muas.

\subsubsection{The Poisson series for VBAC}
\label{sec:poisson-VBAC}

The second part $\delta\Gamma_\text{p}(t)$ of VBAC is the standard
Poisson series already used in previous data releases, namely
\begin{multline}\label{eq:calVF3c}
\delta\Gamma_\text{p}(t) = d(t)^{-2}
\sum_{p=1}^8\, \Bigl[\delta C_{p,0}+(t-t_\text{ep})\,\delta C_{p,1}\Bigr]\cos p\Omega(t) \\[-6pt]
+ d(t)^{-2}
\sum_{p=1}^8\, \Bigl[\delta S_{p,0}+(t-t_\text{ep})\,\delta S_{p,1}\Bigr]\sin p\Omega(t) \,,
\end{multline}
where $d(t)$ is the Sun–-\textit{Gaia} distance in au, $\Omega(t)$ is the
heliotropic spin phase \citepads{2018A&A...616A...2L}, and
$t_\text{ep}=\text{J}2017.5$ is the reference epoch for \gdr4.
This model is itself split into three parts as described below.
\begin{itemize}
\item[1.] Among the 32 coefficients $\delta C_{p,q}$, $\delta S_{p,q}$, all
except the four with $(p,q)=(1,0)$ and (2,0) are fitted directly and independently
of other parameters.
\item[2.] The coefficients $\delta C_{2,0}$, $\delta S_{1,0}$ and $\delta S_{2,0}$
have large correlations with the AC scan rate calibration parameters
(Sect.~\ref{sec:AC-rate-globals}) and must be fitted together with those
parameters as described below.
\item[3.] The coefficient $\delta C_{1,0}$ was not fitted at all in \gdr4, but it was
effectively constrained to zero.
\end{itemize}
The decision not to fit $\delta C_{1,0}$ for \gdr4 requires some explanation.
As described for example in Sect.~3.4.4
of \citetads{2021A&A...649A...2L}, this term is closely related to the
parallax zero point of the solution.%
\footnote{The parallax zero point of the astrometric solution is here somewhat
arbitrarily defined as the median parallax of the \gaia-CRF4 sources. It should
not be confused with the estimated parallax bias for a specific source, which may
be a complicated function of several variables including the magnitude, colour,
and position of the source.}
Nevertheless, with a good enough instrument calibration, it can be determined
purely from the \gaia observations, and the method to do so without jeopardising
the parallax zero point is outlined in the above-mentioned reference.
However, in spite of considerable efforts to include
$\delta C_{1,0}$ as a free parameter in the astrometric solution
together with the Cycle~4 operational calibration model,
we were unable to find a way to do so within the available time.

The main reason for this failure is believed to be the
complicated interplay of this term with the AC scan rate calibration model
(see below). During the Cycle~4 development phase several solutions were
obtained in which $\delta C_{1,0}$ was successfully fitted, resulting in
parallax zero points close to zero. However, these solutions all used simpler
calibration models, in particular for the AC scan rate effects, which resulted
in slightly worse results in various other respects. Based on the adopted quality
metric (which does not take into account the parallax zero point achieved),
these solutions were discarded in favour of what became the final operational
solution for \gdr4. That solution includes the full AC scan rate calibration
model but does not fit $\delta C_{1,0}$.
Given the size of other coefficients in Table~\ref{tab:VBACP} we expect that
$\delta C_{1,0}$ is of the order of some tens of microarcseconds, which
could explain the \gdr4 parallax zero point of about $-46$~\muas.

Similarly to the slow VBAC spline in Sect.~\ref{sec:slow-VBAC}, the parameters
in Eq.~(\ref{eq:calVF3c}) were fitted separately for window classes
WC0a, WC0b, WC1 and WC2. Results are shown
in Table~\ref{tab:VBACP}. The largest amplitudes are obtained for
$p=1$ and $2$: up to $\sim\,$50~\muas for the constant terms ($q=0$)
and $\sim\,$6~\muasyr for the linear time dependence ($q=1$).
For $p=3$ and $4$ the amplitude reaches several \muas and is more
pronounced in WC0. For $p\ge5$ the coefficients with $q=0$ do not
exceed 1.9~\muas in absolute value, while for $q=1$ they are all below
1~\muas.

\newcolumntype{R}{>{$}r<{$}}
\begin{table}[h!]
    \caption{Fitted coefficients in Eq.~(\ref{eq:calVF3c}).}
    \label{tab:VBACP}
    \small
    \begin{tabular}{llRRRR}
    \hline\hline
    \noalign{\smallskip}
    Window &$p$ & \delta C_{p,0} & \delta C_{p,1} & \delta S_{p,0} & \delta S_{p,1} \\
    class & &  [\muas] &  [\muasyr] & [\muas] &  [\muasyr] \\
    \noalign{\smallskip}
    \hline
    \noalign{\smallskip}
    WC0a& 1 & \hfill\text{---} & -0.37 & -9.16 & +0.85 \\
    & 2 & -10.90 & -0.79 & +51.44 & +0.70 \\
    & 3 & -2.72 & -0.24 & +4.34 & -0.02 \\
    & 4 & -2.32 & -0.01 & -1.65 & +0.20 \\
    & 5 & -1.17 & +0.21 & -0.12 & +0.10 \\
    & 6 & +0.08 & -0.28 & -1.69 & -0.09 \\
    & 7 & +0.21 & -0.06 & -0.20 & +0.00 \\
    & 8 & +0.32 & +0.13 & +0.84 & +0.00\\[4pt]
    WC0b& 1 & \hfill\text{---} & -0.92 & -9.26 & +0.78 \\
    & 2 & -10.28 & -0.69 & +46.82 & +0.62 \\
    & 3 & +2.20 & -0.43 & +7.81 & -0.73 \\
    & 4 & -6.07 & -0.39 & -2.03 & +0.12 \\
    & 5 & -1.80 & +0.36 & -0.22 & +0.17 \\
    & 6 & +0.68 & -0.09 & -1.90 & -0.16 \\
    & 7 & -0.30 & -0.08 & -0.39 & +0.06 \\
    & 8 & +0.40 & +0.10 & +0.67 & +0.00 \\[4pt]
    WC1& 1 & \hfill\text{---} & -1.60 & -16.76 & +1.40 \\
    & 2 & -12.94 & -0.49 & +11.00 & +2.17 \\
    & 3 & -2.88 & -0.08 & +2.68 & -0.06 \\
    & 4 & -3.34 & -0.14 & -0.15 & +0.43 \\
    & 5 & -1.16 & +0.17 & -0.14 & +0.01 \\
    & 6 & +0.53 & -0.00 & -0.91 & -0.07 \\
    & 7 & +0.18 & -0.00 & -0.02 & -0.09 \\
    & 8 & +0.27 & +0.07 & +0.39 & -0.04 \\[4pt]
    WC2& 1 & \hfill\text{---} & -5.71 & -34.98 & -2.04 \\
    & 2 & -13.85 & -1.16 & +42.61 & +2.76 \\
    & 3 & -2.14 & +0.13 & -2.68 & -0.82 \\
    & 4 & -2.72 & -0.20 & -2.88 & +0.09 \\
    & 5 & -0.88 & +0.03 & -0.50 & -0.01 \\
    & 6 & -0.09 & -0.29 & -1.14 & -0.17 \\
    & 7 & +0.02 & +0.09 & +0.22 & -0.02 \\
    & 8 & +0.48 & +0.14 & +0.73 & -0.04 \\[2pt]
    \hline
\end{tabular}
    \tablefoot{The coefficient $\delta C_{1,0}$ was not fitted in \gdr4.}
\end{table}

\subsubsection{AC scan rate calibration model}
\label{sec:AC-rate-globals}

The last part of the spin-related distortion model deals with the
effects related to the AC scan rate $\dot{\zeta}$ for the AL data
(the corresponding model for the AC data is described in Sect.~\ref{sec:cal}
and is not further discussed).
Analysis of numerous test solutions showed that these effects play an
important role and have complicated dependencies on multiple variables
such as window class, gate, magnitude, FoV, CCD and time.
The AL effects that are linear in $\dot{\zeta}$ are especially problematic
to calibrate, as they have a relatively strong correlation with the parallax
zero point, as discussed in Appendix~B of \citetads{2021A&A...649A...2L}.
Although this correlation is inverted by the reversed precession mode used
during the last six months of the Cycle~4 data (see Fig.~\ref{fig:timeline}),
it requires a delicate tuning of the calibration model and special measures
to prevent divergence of the solution.

The dependence on the AC rate is split between the quadratic functions
$\Psi_{15}(\dot{\zeta})$ and $\Psi_{16}(\dot{\zeta})$ in
Eqs.~(\ref{eq:PsiZetaSqL}) and (\ref{eq:PsiZetaSqR}) and the linear terms
described by Eq.~(\ref{ACrate-model}) below. As can be seen for calibration
effect~14 in Table~\ref{tab:caldr4}, the quadratic dependence is split per
CCD, FoV, time bins of approximately 62 days, and the gate/WC partitioning
scheme in Table~\ref{tab:gstar_partition}. For the AL effects linear in
$\dot{\zeta}$, dedicated tests showed that it is advantageous to have
separate coefficients for positive and negative $\dot{\zeta}$ and to allow
a finer division depending on the source magnitude than for the quadratic
effects. The linear effects are therefore calibrated using the model
\begin{equation}
\label{ACrate-model}
\delta\eta(f,g^{**},{\dot{\zeta}})=p^{\rm L}_{fg} P_{\rm L}(\dot{\zeta})+ p^{\rm R}_{fg} P_{\rm R}(\dot{\zeta})\,,
\end{equation}
where
\begin{align}
\label{eq:ZetaL}
P_{\rm L}(\dot{\zeta}) &= \dot{\zeta} \text{ if } \dot{\zeta} \le 0, \text{ else } 0\,, \\
\label{eq:ZetaR}
P_{\rm R}(\dot{\zeta}) &= \dot{\zeta} \text{ if } \dot{\zeta} \ge 0, \text{ else } 0\,.
\end{align}
Here $0\le g^{**}\le 68$ is an index enumerating the different partitions in
window classes, gates and magnitude given in Table~\ref{tab:acRate_partition}.
For a particular observation only one of the functions $P_{\rm L}(\dot{\zeta})$ and
$P_{\rm R}(\dot{\zeta})$ is not zero and contributes to $\delta\eta$ with the
corresponding coefficient in Eq.~(\ref{ACrate-model}).

The AL effects linear and quadratic in $\dot{\zeta}$ are highly
correlated to the VBAC coefficients $\delta C_{1,0}$, $\delta C_{2,0}$,
$\delta S_{1,0}$ and $\delta S_{2,0}$ in Eq.~(\ref{eq:calVF3c}), as
well as to the parallax zero point of the solution. As already mentioned,
$\delta C_{1,0}$ is not fitted at all. The other three VBAC coefficients,
split into window classes (thus 12 coefficients in all) are fitted jointly
with the 276 coefficients $p^{\rm L}_{fg}$ and $p^{\rm R}_{fg}$.
The correlation with the parallax zero
point and with the corresponding variations of the attitude are taken
into account using the approach of 'consider parameters' introduced in
Sect.~3.4.4 of \citetads{2021A&A...649A...2L} and aimed at stabilising
the iterative solution.

The results for the 12 VBAC parameters are shown in Table~\ref{tab:VBACP}.
The results for $p^{\rm L}_{fg}$ and $p^{\rm R}_{fg}$ (not given here) show
a strong dependence on the FoV and $g^{**}$. All $p^{\rm L}_{fg}$ are
negative and range from $-170$~\muas to $-10$~\muas, while
all $p^{\rm R}_{fg}$ are positive between $+15$~\muas to $+120$~\muas.

\begin{table}[h]
    \centering
    \caption{Gate/WC/magnitude partitioning for the linear AC scan rate calibrations.}
    \label{tab:acRate_partition}
    \small
    \begin{tabular}{l l l l}
        \hline\hline
        \noalign{\smallskip}
        Index $g^{**}$ & Window class & Gate & $G$ min -- max [(step)]\\
        \noalign{\smallskip}
        \hline
        \noalign{\smallskip}
        0 & WC2 & any & $\phantom{00.00} - 16.00$\\
       1 -- 16 & WC2 & any & $16.00 - 20.00$\ \ (0.25)\\
       17 & WC2 & any & $20.00 - 20.50$\\
       18 & WC2 & any & $20.50 - \phantom{00.00} $\\[3pt]
       19 & WC1 & any & $\phantom{00.00} - 13.00$\\
       20 -- 30 & WC1 & any & $13.00 - 15.75$\ \ (0.25) \\
       31 & WC1 & any & $15.75 - \phantom{00.00} $\\[3pt]
       32 & WC0 & 0 & $\phantom{00.00} - 11.75$\\
       33 & WC0 & 0 & $11.75 - 12.25$\\
       34 -- 35 & WC0 & 0 & $12.25 - 12.75$\ \  (0.25)\\
       36 & WC0 & 0 & $12.75 - \phantom{00.00}$\\[3pt]
       37 & WC0 & 12 & $\phantom{00.00} - 11.00$\\
       38 -- 42 & WC0 & 12 & $11.00 - 12.25$\ \ (0.25)\\
       43 & WC0 & 12 & $12.25 - \phantom{00.00}$\\[3pt]
       44 & WC0 & 11 & $\phantom{00.00} - 11.00$\\
       45 -- 47 & WC0 & 11 & $11.00 - 11.75$\ \ (0.25)\\
       48 & WC0 & 11 & $11.75 - \phantom{00.00}$\\[3pt]
       49 & WC0 & 10 & $\phantom{00.00} - 10.25$\\
       50 -- 52 & WC0 & 10 & $10.25 - 11.00$\ \ (0.25)\\
       53 & WC0 & 10 & $11.00 - \phantom{00.00}$\\[3pt]
       54 & WC0 & 9 & $\phantom{00.00} - \phantom{0}9.75$\\
       55 -- 58 & WC0 & 9 & $\phantom{0}9.75 - 10.75$\ \ (0.25)\\
       59 & WC0 & 9 & $10.75 - \phantom{00.00}$\\[3pt]
       60 & WC0 & 8 & $\phantom{00.00} - \phantom{0}9.25$\\
       61 -- 62 & WC0 & 8 & $\phantom{0}9.25 - \phantom{0}9.75$\ \ (0.25)\\
       63 & WC0 & 8 & $\phantom{0}9.75 - 10.25$\\
       64 & WC0 & 8 & $\phantom{0}9.75 - \phantom{00.00}$\\[3pt]
       65 & WC0 & 7 & $\phantom{00.00} - \phantom{0}8.80$\\
       66 & WC0 & 7 & $\phantom{0}8.80 - \phantom{00.00}$\\[3pt]
       67 & WC0 & 4 & $\phantom{00.00} - \phantom{0}8.00$\\
       68 & WC0 & 4 & $\phantom{0}8.00 - \phantom{00.00}$\\[2pt]
        \hline
    \end{tabular}
    \tablefoot{A total of 69 partitions were used for each linear AC
    scan rate parameter. The data for each partition $g^{**}$ were selected based on
    a combination of the window class, gate, and magnitude range
    $G_{\rm min}\le G<G_{\rm max}$, as given in this table. The
    partitions were selected based on the analysis of the real data
    used for the primary solution to ensure that sufficient data
    points are present for each partition. Missing $G_{\rm min}$ or $G_{\rm max}$ means that
    the corresponding partition is not bound in this direction in the magnitude $G$.
    In many cases a constant
    step in $G$ was used to define a group of several consecutive (adjacent)
    partitions. In these cases the table gives $G_{\rm min}$ for the
    first partition and $G_{\rm max}$ for the last partition of the
    group, while the step in $G$ is given in
    parentheses. For example, '$9.25 - 9.75$\ (0.25)'
    means two partitions with $9.25\le G<9.50$ and $9.50\le G<9.75$.}
\end{table}

\subsection{Error model}
\label{sec:error_model}

As mentioned in Sect.~\ref{sec:attitude}, the attitude excess noise used in the astrometric
solutions for previous releases was in DR4 replaced by the more elaborate (and renamed)
`calibration excess noise' described in Sect.~\ref{sec:excess_noise} below. Apart from that
improvement, the error model used in the primary solution (Sect.~\ref{sec:prim})
is essentially unchanged since the original formulation in \citetads{2012A&A...538A..78L},
to which we refer for details including the algorithms to detect outliers and estimate the
excess noise. The error model for the secondary solutions (Sect.~\ref{sec:sec}), in which
the final astrometric parameters are estimated, has undergone a more important change
described below (Sect.~\ref{sec:weights-outliers}).

To put the changes in context, we recall that astrometric parameters of a given source
minimise the quantity
\begin{equation}\label{eq:Qall}
Q = \sum_l \frac{R_l^2\, w_l}{\sigma_{\text{IPD},\,l}^2 + \epsilon_{\text{cal},\,l}^2
+ \epsilon^2}\, ,
\end{equation}
where the sum is taken over all AL observations $l$ of the source. (For simplicity, we ignored the analogous treatment of the AC observations, which are only used in the primary
solution.) Omitting the subscript $l$ for brevity, $R=\eta_\text{obs}-\eta_\text{calc}$ is
the residual in the AL field angle $\eta$, $w$ is the downweighting factor of the observation
(normally $=1$),
$\sigma_\text{IPD}$ is the centroiding uncertainty from IPD (essentially photon noise),
$\epsilon_\text{cal}$ is the calibration excess noise, and $\epsilon$ is the source excess noise.
The downweighting factor is a function of the normalised residual
$r=R/(\sigma_\text{IPD}^2+\epsilon_\text{cal}^2+\epsilon^2)^{1/2}$ such that
$w(r)=1$ when $|z|$ is small (less than a few) and $w(r)=0$ for large $|r|$. The aim
of the source update is to adjust the source parameters (and hence $\eta_\text{calc}$)
and the source excess noise ($\epsilon$) to minimise both $Q$ and $\epsilon$, subject
to the constraint that $Q$ does not exceed the number of degrees of freedom, i.e.\ number
of AL observations minus 6. The RMS value of $r$ is therefore $\simeq 1$, which
is necessary for a sensible downweighting. In this optimisation process $\eta_\text{obs}$,
$\sigma_\text{IPD}$, and $\epsilon_\text{cal}$ are fixed values per observation.

\begin{figure}
        \centering
                \includegraphics[width=0.9\hsize]{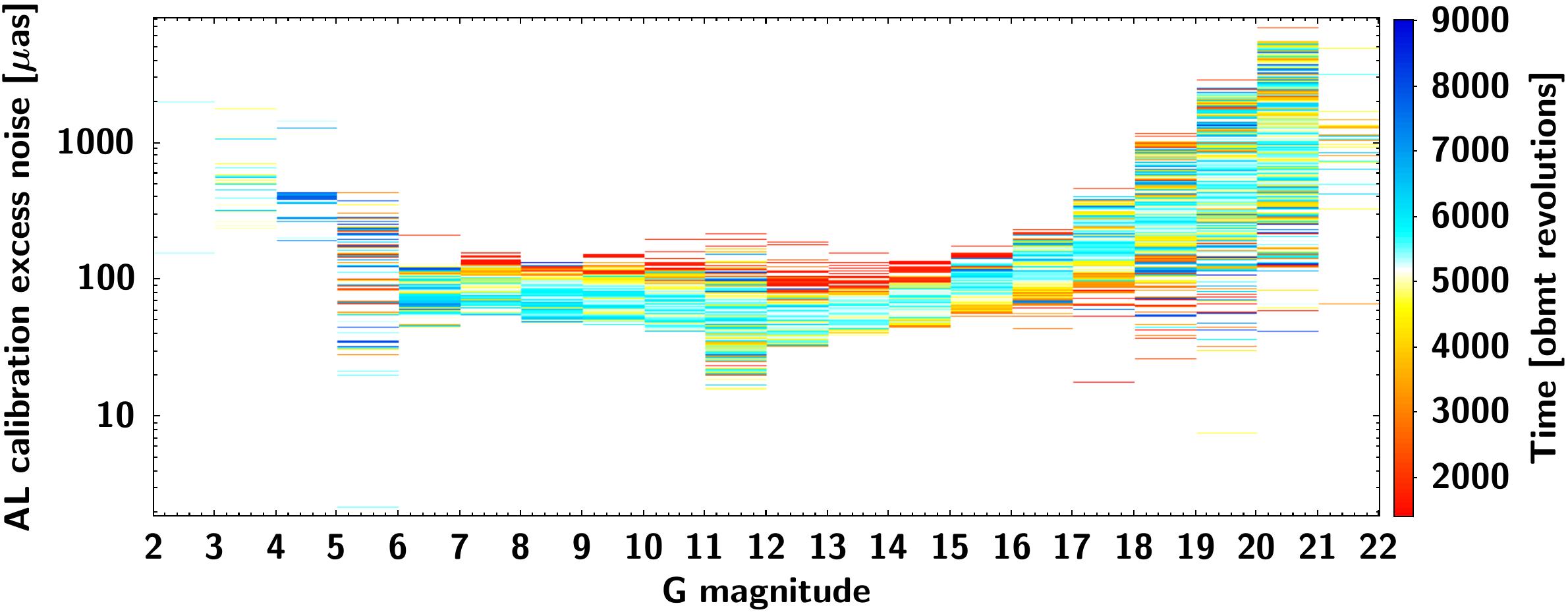}
                \caption{Calibration excess noise in the AL direction ($\epsilon_\text{cal}$).
                The different horizontal
                lines represent the values for the different combinations of CCD, FoV, time
                interval, and magnitude.} \label{fig:attitudeExcessNoiseAL}
\end{figure}

\begin{figure}
        \centering
                \includegraphics[width=0.9\hsize]{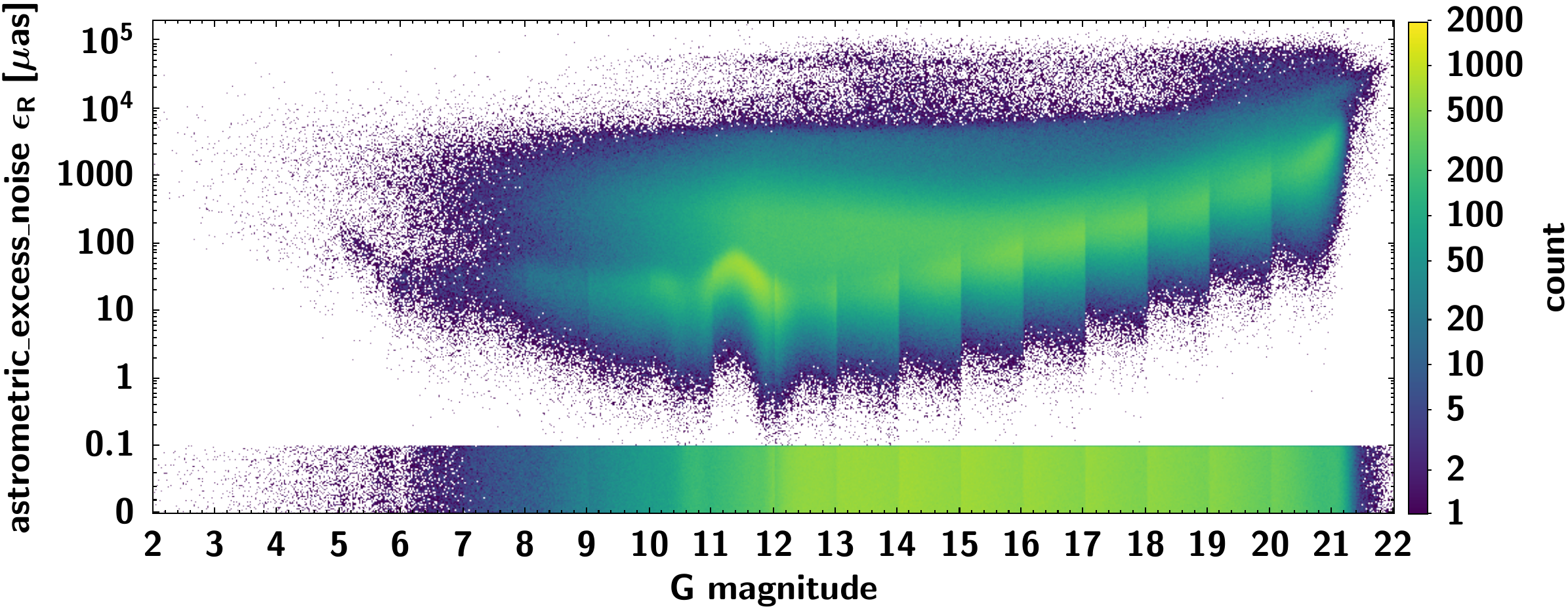}
                \caption{Rescaled source excess noise ($\epsilon_\text{R}$, given in the field
                \gacs{astrometric\_excess\_noise}) for a selection of 20.5~million high-confidence core
                astrometry sources. The selection includes all sources brighter than
                $G=11.7$~mag and an exponentially decreasing random selection of the
                fainter sources. Roughly half of the selected sources have
                $\epsilon_\text{R}=0$ and are plotted as a random value
                between 0 and 0.1~$\mu$as. The vertical bands mainly seen for zero or
                insignificant $\epsilon_\text{R}$ are created by the magnitude
                discretisation of the calibration excess noise
                (see Fig.~\ref{fig:attitudeExcessNoiseAL}).}
                 \label{fig:sourceExcessNoise}
\end{figure}

\subsubsection{Excess noise}
\label{sec:excess_noise}

The excess noise is an expedient, although far from perfect, way to deal with model
mismatches in the astrometric solution. The most important mismatches are of
two kinds: those connected with the calibration models in Sects.~\ref{sec:cal}
and \ref{sec:glob}, and those related to the standard kinematic source model in
Sect.~\ref{sec:source}. The corresponding RMS modelling errors are represented by
$\epsilon_\text{cal}$ and $\epsilon$ in Eq.~(\ref{eq:Qall}). The separation of the
two terms is made possible by the condition that the source excess noise $\epsilon$
must be the same for every AL observation of a given source, while the calibration
excess noise $\epsilon_\text{cal}$ typically varies from one CCD observation to
the next, as it is linked to the different calibration units. By construction, the excess
noises cannot be negative.

A major shortcoming of this simplistic error model is that it implicitly assumes
uncorrelated errors. This is usually a good approximation for the IPD centroiding
errors, which are dominated by photon noise, but not so good for the calibration
errors and (especially) the errors related to the source. In the solution the correlated
excess noise is propagated to the formal uncertainties of the astrometric parameters
in exactly the same way as the (uncorrelated) photon noise, which is one of the reasons
why the astrometric uncertainties are generally underestimated.

The calibration excess noise $\epsilon_\text{cal}$ is a statistical estimate of the RMS
modelling errors in the calibration models. It is computed using the methodology developed
for the attitude excess noise (Sect.~5.2.5 in \citeads{2012A&A...538A..78L}), but
introducing dependencies with time, FoV, CCD and the magnitude of the source observed.
The magnitude dependency has been modelled using bins of 1~magnitude for each time,
FoV, and CCD combination. This improved model has led to more accurate values of the
source excess noise (else some of the calibration modelling errors would be absorbed in
the source excess noise). The time resolution was set to 60 days in order to ensure that
enough observations were available in each bin. The calibration excess noise is generally
between 50 and 100~$\mu$as for $G=6$ to 16~mag, somewhat higher before the 5th
decontamination at OBMT $\simeq 2400$~rev (Table~\ref{tab:gaps}) and much higher
for brighter and fainter sources, especially in some CCDs
(Fig.~\ref{fig:attitudeExcessNoiseAL}).

The source excess noise $\epsilon$ is expected to be zero or insignificant for the majority of
sources, which are in fact adequately described by the standard single-star model.
This is not found to be the case in practice, however, and $\epsilon$ is consequently
not a good statistical indicator of deviations from the standard model.
The main DR4 tables (\gacs{gaia\_source} and ASA) therefore
provide a rescaled version of it, denoted $\epsilon_\text{R}$, in the field
\gacs{astrometric\_excess\_noise}. $\epsilon_\text{R}$ is significantly different from
zero only for some 15\% of the faint and 30\% of the bright sources (see
Table~\ref{tab:statP6}). A side effect of the discretisation of the magnitude
dependence of the calibration excess noise (Fig.~\ref{fig:attitudeExcessNoiseAL})
is the stepwise change of $\epsilon_\text{R}$ versus $G$ illustrated in
Fig.~\ref{fig:sourceExcessNoise}. As a GoF measure in angular units (mas), $\epsilon_\text{R}$ provides an
alternative to the dimensionless rescaled standard score $z_\text{R}$ given in the
field \gacs{astrometric\_gof\_al} (see Appendix~\ref{sec:statSol} and
Table~\ref{tab:notation} for details).

\subsubsection{Outlier elimination}
\label{sec:weights-outliers}

The downweighting factors $w_l$ applied to each term in Eq.~(\ref{eq:Qall}) were introduced
to make the solutions robust against outliers. To this end a variety of downweighting functions
$w(r)$ have been implemented in AGIS. The source updates of the primary solution for DR4
used the function in Eq.~(66) of \citetads{2012A&A...538A..78L}, which is equal to 1 for
$|r|\le 2$ and exponentially decreasing for $|r|>3$, with a smooth transition in between.
This continuous downweighting is necessary for $Q$ to be a continuous
function of the astrometric parameters and $\epsilon$, thus avoiding a possible oscillation
between different sets of outliers. In the secondary solutions the same downweighting
function was used in the first several iterations of the source update. Then, in the final
iteration, a switch was made to a Heaviside step function, whereby an observation
is either accepted (downweighting factor $=1$) or rejected (downweighting factor $=0$).

More precisely, the downweighting procedure used for each source in the secondary solutions
of DR4 was the following:
\begin{enumerate}
\item Produce a regular 6p source update including the estimation of the source excess noise
and downweighting factors as described in \citetads{2012A&A...538A..78L}, and as was
done up to and including EDR3. To cope with this inherently non-linear optimisation
problem, several iterations may be necessary.
\item After convergence, change each downweighting factor to 1 or 0 depending on
whether the downweighting factor from Step~1 was $\ge 0.2$ or $<0.2$.
\item Produce a new source update without further changing the source excess noise or
downweighting factors.
\end{enumerate}
The threshold of 0.2 on the Step~1 downweighting factor corresponds to a threshold of
$-3\ln 0.2 \simeq 4.83$ on the absolute value of the normalised residual.

The use of the Heaviside step function for the downweighting gives a well-defined value for
the degree of freedom of the parameter adjustment for each individual source. It also improves
transparency for end users of the epoch astrometry (Sect.~\ref{sec:cu3ast_epoch_data})
by making it possible to reproduce the AGIS results including most of the source statistics
(see Sect.~\ref{sec:sec} and Appendix~\ref{sec:statSol} for details).

Step~3 in the above scheme results in residuals that are slightly different from the ones in
Step~1, and they therefore might exceed 4.83 standard deviations. Similarly, they will in general
not be fully consistent with the source excess noise computed in Step~1. These (slight)
inconsistencies are however acceptable, as they only affect the weighting scheme, which in
any case is somewhat arbitrary for non-Gaussian errors. Ideally, both the downweighting
(using Heaviside)
and source excess noise should be recomputed in Step~3 for complete consistency, but such
a solution is potentially non-unique (outlier oscillation) and therefore risky and more complicated
to compute. We therefore prefer the much simpler and safer scheme described above.

The slight inconsistency described above prevents the exact re-creation of the DR4 AGIS
solutions from the DR4 epoch astrometry data (Sect.~\ref{sec:cu3ast_epoch_data}),
unless the source excess noise from AGIS (available as \gacs{agis\_source\_excess\_noise}
in the epoch astrometry tables) is used. Recomputing the source excess noise from DR4
epoch astrometry will in general result in a slightly different value.

\section{Astrometric solutions}
\label{sec:agis}

\subsection{IDU--AGIS iterations}
\label{sec:iduagis}

The IDU uses the AGIS source astrometry, attitude and calibration in order to determine the ELSF and PSF calibrations. This is done using the AGIS results to predict the location of the image centroids in the CCD data, and then to optimise the ELSF model parameters in order to get an optimal match, see \citeads{2021A&A...649A..11R}. Once the ELSF calibrations are determined, the image parameter determination (IPD) on all the observations takes place. This yields the observation times and across-scan centroid positions used by AGIS.

There is a circular dependency between IDU and AGIS. In order to characterise it and find out the joint convergence of the two systems, a number of consecutive runs ELSF/PSF+DIPD$\to$AGIS$\to$ELSF/PSF+DIPD... were performed in this cycle. In those iterations the ELSF and PSF calibration models and the AGIS calibration model had to be kept fixed (i.e.~only their adjustable parameters were allowed to change) as the idea was to measure the magnitude of the changes and improvements caused solely by the iterations.

As the ELSF and PSF calibrations used only sources with  $G<16$, the loop was done using about 100M sources. In AGIS a constant set of 27.3~million primaries was used, updating the astrometry, attitude, and calibration blocks. This was followed by a secondary-sources update performed on all the 100M sources.

As shown in Fig.~\ref{fig:timeline} the loop sequence was~AGIS~4.2 $\to$ ~ELSF/PSF+DIPD~4.3 $\to$ ~AGIS~4.3 $\to$ ~ELSF/PSF+DIPD~4.4 $\to$ ~AGIS~4.4. The changes in the DIPD and AGIS in this sequence were evaluated in order to assess the convergence of the loop.

\begin{figure}
\centering
  \includegraphics[width=0.9\hsize]{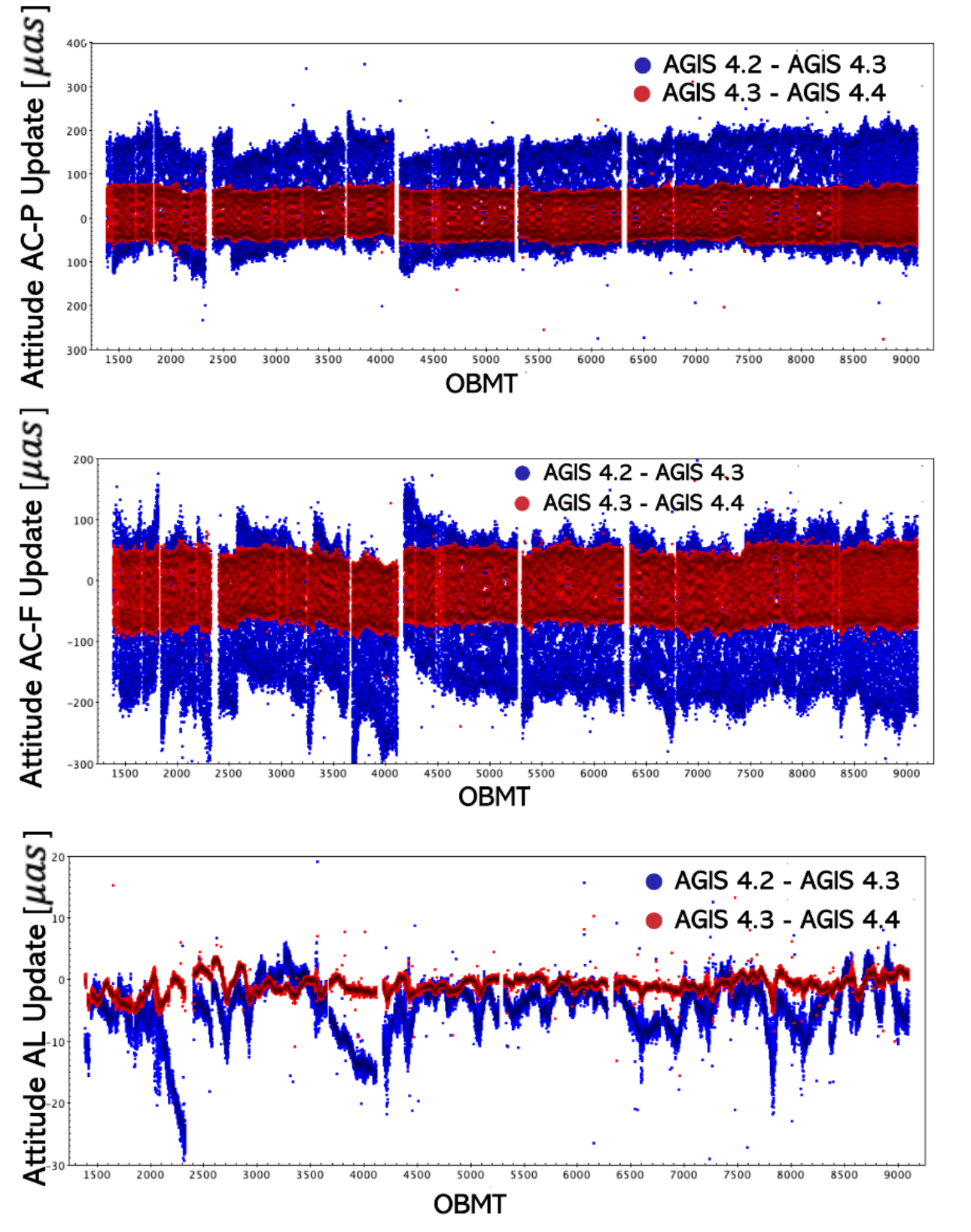}
    \caption{Differences in the AGIS attitude between successive iterations in the IDU--AGIS loop. Top: Across-scan position updates. Middle: Across-scan rate updates. Bottom: Along-scan attitude updates. Blue and red points compare AGIS~4.2 with AGIS~4.3 and AGIS~4.3 with AGIS~4.4, respectively.}
    \label{fig:convatt}
\end{figure}

\begin{figure}
\centering
  \includegraphics[width=0.9\hsize]{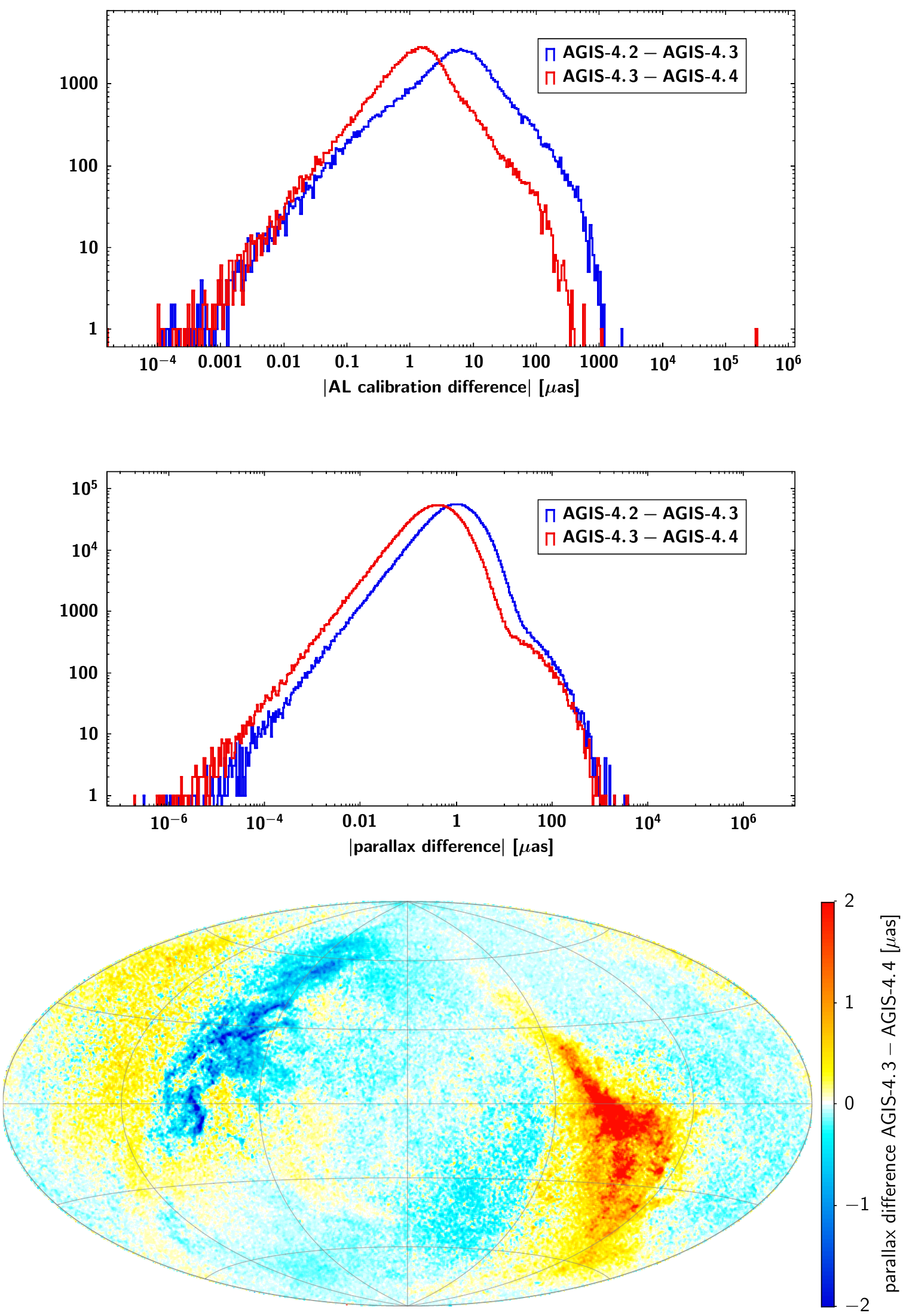}
    \caption{Differences between successive iterations in the IDU--AGIS loop. Top: Distributions of the AL-calibration differences. Middle: Distributions of the absolute source-parallax differences. Bottom: Sky map of the source-parallax difference between AGIS~4.3 and AGIS~4.4. Blue and red curves in the top and middle panels compare AGIS~4.2 with AGIS~4.3 and AGIS~4.3 with AGIS~4.4, respectively.}
    \label{fig:convcalvarpi}
\end{figure}

As can be seen in Fig.~\ref{fig:convatt} and Fig.~\ref{fig:convcalvarpi} the differences in the attitude, calibration and source parameters decreased significantly in the second outer iteration and only marginally in the third one. This shows that two iterations are enough to reach a good level of convergence.

\subsection{Primary solution for AGIS~4.8}
\label{sec:prim}

The main steps in the processing are similar to those described in \citetads{2021A&A...649A...2L}. However, there are significant improvements and simplifications worth highlighting:
\begin{enumerate}
\item
The observation filters applied in the preprocessing were removed in order to improve the epoch astrometry completeness. Instead the filters were applied on the fly when AGIS was executed.
\item
A new algorithm for the primary selection was implemented. The aim was to take the best sources while being as complete and homogeneous as possible in magnitude, colour and sky distribution. The sky was divided using the healpix \citepads{2005ApJ...622..759G} scheme at level 7 (0.21 square degrees). For each healpix cell, 20$\times$100 magnitude and $\nu_\text{eff}$ bins were created, and all the sources which were considered as bona-fide single stars in the AGIS 4.1 secondary update (see Table~\ref{tab:primarybonafide}) were stored in their corresponding bin. Finally, within each bin the sources were sorted by their astrometric weight (see Eq.~(119) in \citetads{2012A&A...538A..78L}), and the best sources in each bin were selected. The number of sources per bin was set to a number between 5 and 18 depending on the magnitude of the bin in order to have a more homogeneous distribution of sources across the magnitude space. Brighter sources ($G$ magnitude < 13) were favoured in order to have as many as possible for the calibration. As many as possible are needed in order to improve the calibration of the gated observations (75\% of all the sources with $G$ < 13 were taken as primaries). A cross-match with the ICRF and \textit{Gaia} quasars catalogue was done and the quasars needed to determine the reference frame orientation and spin were added to the primaries. A total of 27\,303\,540 primary sources were used in DR4. Figure~\ref{fig:primaries} shows the final results of the primary selection.

\begin{figure*}
  \includegraphics[width=0.50\hsize]{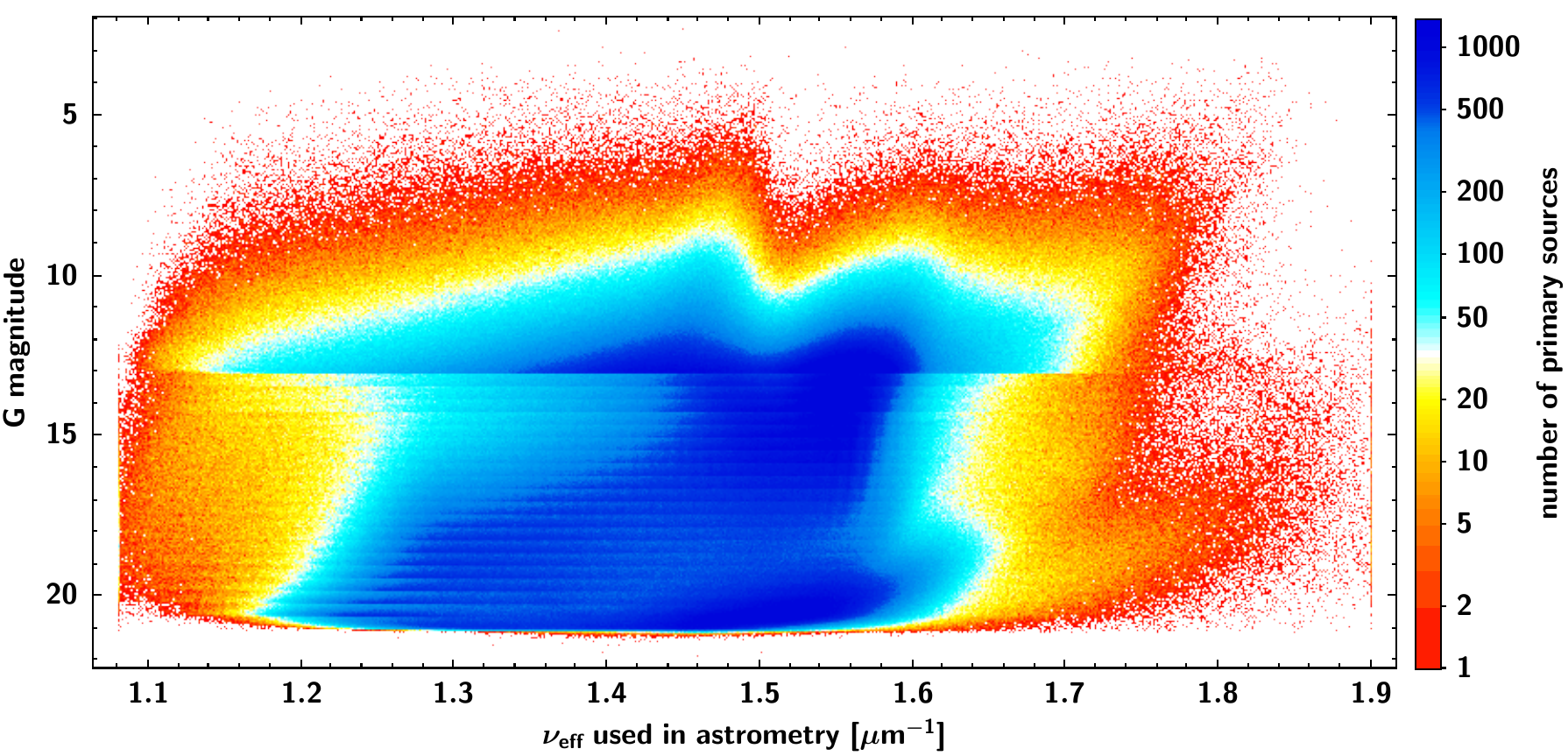}
  \includegraphics[width=0.49\hsize]{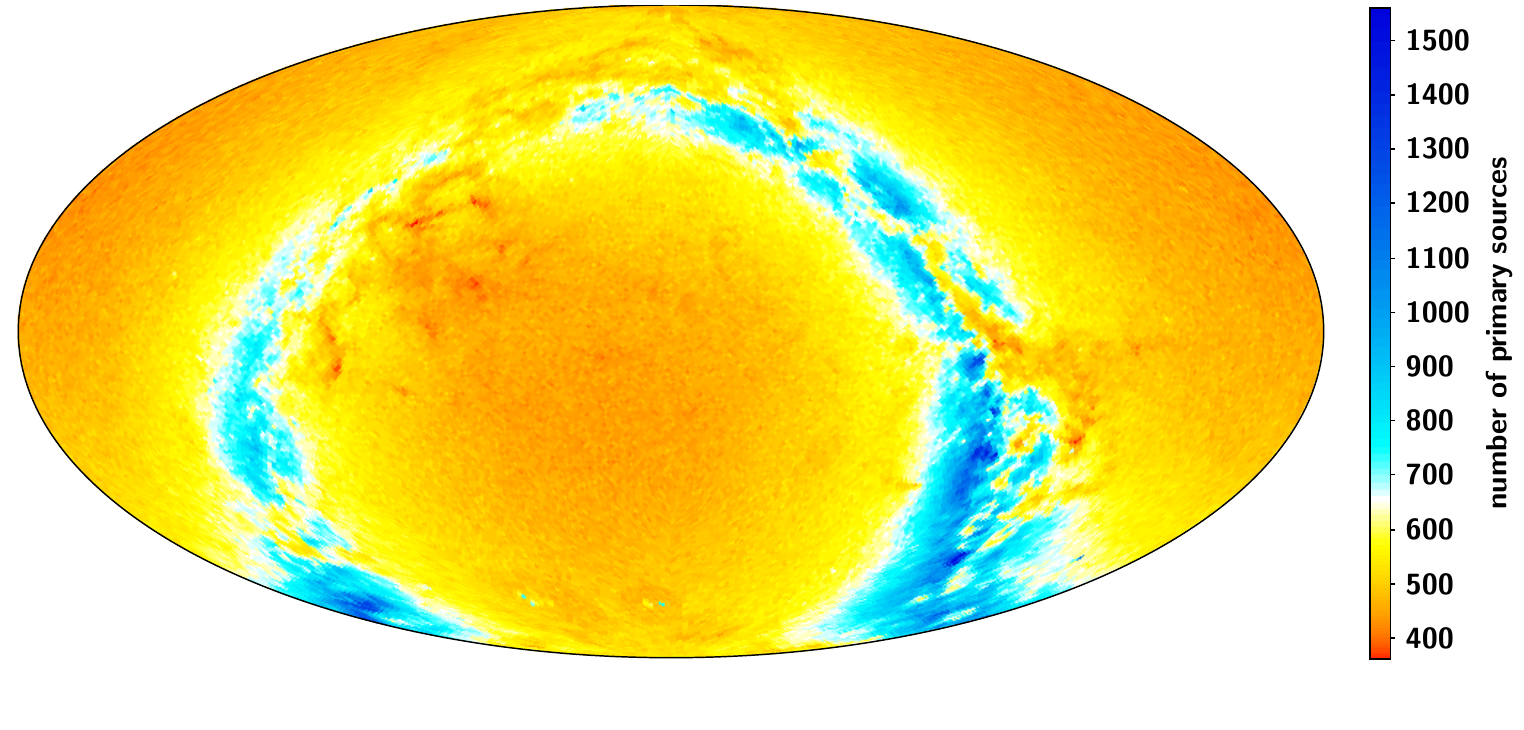}
    \caption{Left: Colour magnitude diagram of the primary sources showing the number of sources per bin. The magnitude bins are visible at $G$ > 13. Right: Sky distribution of the primary sources.}
    \label{fig:primaries}
\end{figure*}

\begin{table}
\caption{Criteria for selecting primary sources.}
\label{tab:primarybonafide}
\center
\begin{tabular}{ll}
\hline\hline
\noalign{\smallskip}
Data & Condition \\
\noalign{\smallskip}
\hline
\noalign{\smallskip}
colour used in DIPD & available\\
\gacs{ruwe} & $< 1.5$\\
\gacs{ipd\_frac\_multi\_peak} & $<3$\\
\gacs{ipd\_gof\_harmonic\_amplitude} & $<2$\\
\gacs{relegation\_factor} & $< 25$\\
\gacs{visibility\_periods\_used} & $\ge 10$\\
\noalign{\smallskip}
\hline
\end{tabular}
\end{table}

\item In DR3, a dedicated AGIS calibration using the default-colour DIPD was needed --- because the linear chromaticity estimated in the ELSF and PSF calibrations was to be used in AGIS, see Sect.~\ref{sec:nuEff}). That dedicated purely geometric calibration (without $G$-magnitude and colour effects) to be used in downstream systems didn't need to be regenerated for DR4 because a new mechanism to turn off these corrections in the main AGIS calibration was implemented.
\end{enumerate}

As in DR3 and earlier solutions, the four kinds of unknowns, namely, source (S), attitude (A), calibration (C), and global parameters (G), were updated in the primary run using the hybrid solver. The iteration sequence adopted was to perform two simple iterations (SIs) followed by four conjugate gradient (CG) iterations \citep{2021A&A...649A...2L} until convergence. A new feature was implemented in the calibration update that allowed groups of parameters to be solved in isolation, neglecting the cross-correlation with other calibration parameters. This was used to update only some parts of the calibration model at different stages of the run. For example, the small C block shown in Table~\ref{tab:iterations} was updated in this way.

The sequence of iterations executed in the primary solution for DR4 (i.e.~for AGIS~4.8) is detailed in Table~\ref{tab:iterations}. The calibration (Sect.~\ref{sec:cal}) and global (Sect.~\ref{sec:glob}) models used in AGIS~4.8 were significantly more complex and included more effects than the ones used in earlier releases. These models were developed and tested doing hundreds of trial runs prior to the final operational one described in Table~\ref{tab:iterations}. Typically for each of these trial runs the AGIS residuals were analysed, and the effects of the new features added to the model in the astrometry were
scrutinised. In order to speed up the convergence of the primary run, some of these effects were activated at different stages when the solution was closer to convergence. A total of 97 iterations were made in the final run (Table~\ref{tab:iterations}).

Another change worth highlighting was how the AC pixel coordinate $\mu$ was used. In earlier releases it was calculated using the window coordinates, which provided a rough estimate only. The AC pixel coordinate plays a role in the along-scan geometric calibration
(specifically effects~2, 3, and 4 in Table~\ref{tab:caldr4}, which correct AL displacements
due to angular CCD misalignments and optical distortion).
The new scheme was to use a $\mu$ calculated from the latest source astrometry, attitude and calibration, and then use that calculated $\mu$ in AGIS. This calculation was done in every simple iteration, while in the conjugate-gradient iterations the latest calculated $\mu$ was kept fixed. The use of this calculated AC pixel coordinate was seen to have a positive effect in reducing the parallax bias at the bright end, particularly in the $G$ range 11--13.

\begin{table}
\caption{Iteration sequence for the primary solution of AGIS~4.8.
\label{tab:iterations}}
\small
\begin{tabular}{lllll}
\hline\hline
\noalign{\smallskip}
Iterations & Blocks active & Algorithm & Remark\\
\noalign{\smallskip}
\hline
\noalign{\smallskip}
\small
1 & S & simple & source update \\
2--12 & A & simple & attitude update \\
13--14 & A-C & simple & update AC \\
15--21 & A-C-G & hybrid & partial G model \\
22--26 & A-C-G & hybrid & full G model \\
27--32 & S-A-C-G & hybrid & full \\
33--44 & S-A-C-G & hybrid & correct C model \\
45 & S-C & simple & small C block \\
46--77 & S-A-C-G & hybrid & full \\
78--97 & S-A-C-G & hybrid & correct C model  \\
\noalign{\smallskip}
\hline
\end{tabular}
\end{table}

The primary run was concluded with two simple iterations. Normally it is desirable to finish off with simple iterations as in those the across-scan observations (less accurate than the along-scan ones) are not used in the source update, while they are used in the conjugate-gradient iterations. The primary run was seen to diverge slightly (updates growing at $\simeq\,$0.3 $\mu${as}/iteration) when doing simple iterations only. This is believed to be caused by the fact that the attitude can also absorb some of the biases caused by the across-scan rate effects because these are at least partially  modelled in the calibration and global blocks, too. In the conjugate-gradient iterations this divergence was not present.  This is because the conjugate-gradient iterations use information from the previous iteration when calculating the new updates for the current one.

The primary solution for AGIS~4.8 processed about 18.4 billion ($18.4\times 10^9$) CCD observations for 27.3~million primary sources. Their distribution in colour, magnitude and position on the sky is shown in Fig.~\ref{fig:primaries}. The solution determined 136.5 million source astrometric parameters together with 20.2 million attitude parameters, 5.7 million calibration parameters, and 3.0 million global parameters; the redundancy factor (mean number of observations per unknown) $\simeq\,$112. This does not count the high-frequency corrective attitude, for which a largely different set of
observations was used to estimate some 30~million parameters.

\subsection{Secondary solutions}
\label{sec:sec}

The secondary solution consists of one execution of the source update block, using the calibration, attitude and global parameters from the primary solution. As in earlier data releases, in the secondary solution the astrometric parameters were computed for all sources, including the primary sources. However, in the \textit{Gaia} DR4 secondary solution, a number of things were improved:
\begin{itemize}
\item As described in Sect.~\ref{sec:nuEff} on all the sources a six-parameter update with
a prior for the colour was performed. (Computationally this was achieved by formally adding
$\Delta\nu_\text{eff}=0\pm 0.085~\mu\text{m}^{-1}$ as an extra `observation' to the
set of observation equations, where $\Delta\nu_\text{eff}$ is the sixth source parameter;
this was done without incrementing the observations count.)
If the quality of that solution was not acceptable, only the mean position is published and
flagged $\gacs{astrometric\_params} = 3$ (see Sect.~\ref{sec:accept}). Therefore, and in
contrast to DR3, in \textit{Gaia} DR4 there is only one type of AGIS secondary solution
giving complete astrometry, namely the six-parameter solutions flagged
$\gacs{astrometric\_params} = 95$.
\item The way the observations were weighted in the secondary solutions was also
different in \textit{Gaia} DR4. As mentioned in Sect.~\ref{sec:weights-outliers},
in the secondary solutions the outliers were rejected rather than downweighted to some
non-zero weight.  The source update was therefore done in two steps. In the first step,
the source excess noise and the downweighting factors were determined exactly as in
the primary solution, applying a continuous downweighting function to the individual
observations (Eq.~66 in \citeads{2012A&A...538A..78L}). In the second step, the source
update used a Heaviside step function for the downweighting, so an observation was
either fully used or not used at all (see Sect.~\ref{sec:weights-outliers}).
This makes the source update statistics more consistent and easier to interpret.
In particular, the degree of freedom becomes well defined. A slight drawback of this
improved weighting scheme is detailed in Sect.~\ref{sec:weights-outliers}.
\item As described in the section on the primary solution, the across-scan coordinate $\mu$ was calculated using the latest source astrometry, attitude, calibration and global parameters. As $\mu$ is used to evaluate some of the along-scan calibrations, its value will be different after the source update. In order to deal with this interdependency between the source parameters and the calculated  $\mu$ a new loop was introduced. In practice it was seen that two iterations of that loop were enough to reach convergence. This loop also ensured that the epoch astrometry to be generated from the secondary solution is fully consistent with the AGIS solution.
\item The treatment of blended observations. When two sources happen to be very close in the sky, depending on the scan direction the DIPD could treat them separately (non-blended) or together (blended). In reality this meant that for a given source there would be a mixture of FoV transits, with some blended and some non-blended. The strategy to treat those sources was as follows:

\begin{enumerate}
\item If there were enough (more than seven visibility periods) non-blended or blended observations to perform a six-parameter solution, only observations of a given type were used. For a definition of the visibility periods concept see Sect.~\ref{sec:accept}.
\item If the number of non-blended observations was higher than or equal to the blended then only the non-blended were used and the blended observations were discarded. These sources are flagged in the public DR4 archive with the blended flag = 0. This category contains approximately 2.67~billion sources.
\item If the number of blended observations was higher than the non-blended, then only the blended were used and the non-blended observations were discarded. These sources are flagged in the archive with the blended flag = 1. There are about 33.6~million of them in the ASA table,
viz.\ 32.4~million with six-parameter solutions and 1.2~million with two-parameter solutions.
\item If there were not enough blended or non-blended observations to attempt a six-parameter source update, a solution mixing blended and non-blended observations was performed. These are flagged in the archive with \gacs{blended}\,=\,2. The number of sources falling under this category is about 14.1~million, viz.\ 6.6~million with six-parameter solutions and 7.5~million with two-parameter solutions. It is expected that these sources will have a poorer quality.
\end{enumerate}

It is worth mentioning that the blended or non-blended treatment of a given FoV transit is recorded in the \gacs{epoch\_astrometry} table (in the blended field of that table). In addition, the number of blended transits matched to each source is also available in the ASA table (in the
\gacs{blended\_transits} field).
\end{itemize}

The secondary solution processed nearly 115~billion FoV transits, generating converged solutions for 2.72~billion sources (of which 1855~million have six-parameter,
and 865~million have two-parameter solutions). All the converged secondary AGIS DR4 sources are available in the ASA table without any filtering. The selection  $\gacs{astro\_pipeline}=3$ will retrieve the 2.72~billion sources with astrometry from AGIS DR4. The remaining sources in the
ASA table were included in order not to lose their observations despite the fact that AGIS was unable to do a solution, and in order to make a link to their epoch astrometry possible.

The \gacs{quality\_flag} of the ASA table indicates whether the source astrometry is considered of high or low confidence. It is set as a bitwise code, mapping the different reasons for which the source astrometry could be considered of a lower level of confidence. The numbers of sources affected by the various reasons are given in Table~\ref{table:quality_flag_encoding}. A value of 0 means that the source astrometry is considered of high confidence. The meaning of each bit is as follows (the symbols in parentheses refer to the column headings in Table~\ref{table:quality_flag_encoding}):

\begin{itemize}
\item Bit 0 ($\sigma_\text{5d, max}>100$): Set to 1 if the semi-major axis of the error ellipse in position is greater than 100~mas. There are 619\,015\,269 sources under this category.
\item Bit 1 (NC): Set to 1 if the AGIS solution for DR4 was non-converged and the source astrometry stems from an older processing cycle of AGIS or from the IDU processing. There are 72\,964\,400 sources under this category.
\item Bit 2 ($N_\text{tr, astr}<5$): Set to 1 if the number of field-of-view transits used by AGIS in DR4 is less than 5. There are 732\,661\,058 sources under this category.
\item Bit 3 (D): Set to 1 if the source was considered a loser of a duplication scenario. There are 33\,191\,827 sources under this category.
\item Bit 4 (S): sources which are classified as spurious by IDU. There are 484\,266\,220 sources under this category.
\end{itemize}

\begin{table}[h!]
\centering
\caption{Quality flag encoding and number of sources with different flags set.
}
\small
\setlength{\tabcolsep}{5pt}
\begin{tabular}{crccccc}
\hline\hline
\noalign{\smallskip}
Quality& \multicolumn{1}{c}{$N$} & $\sigma_\text{5d,max}\!>\!100$ & NC & $N_\text{tr,astr}\!<\!5$ & D & S \\
\noalign{\smallskip}
\hline
\noalign{\smallskip}
  0 & 1\,982\,430\,065 &  &  &  &  & \\
  1 & 2\,970\,998 & \checkmark &  &  &  & \\
  2 & 95\,855 &  & \checkmark &  &  & \\
  4 & 113\,012\,334 &  &  & \checkmark &  & \\
  5 & 181\,550\,920 & \checkmark &  & \checkmark &  & \\
  6 & 3\,672 &  & \checkmark & \checkmark &  & \\
  7 & 7\,113 & \checkmark & \checkmark & \checkmark &  & \\
  8 & 20\,536\,620 &  &  &  & \checkmark & \\
  9 & 64\,437 & \checkmark &  &  & \checkmark & \\
  12 & 830\,035 &  &  & \checkmark & \checkmark & \\
  13 & 7\,241\,299 & \checkmark &  & \checkmark & \checkmark & \\
  17 & 1 & \checkmark &  &  &  & \checkmark\\
  18 & 54\,250\,534 &  & \checkmark &  &  & \checkmark\\
  20 & 2\,568\,695 &  &  & \checkmark &  & \checkmark\\
  21 & 404\,320\,328 & \checkmark &  & \checkmark &  & \checkmark\\
  22 & 213\,184 &  & \checkmark & \checkmark &  & \checkmark\\
  23 & 18\,394\,042 & \checkmark & \checkmark & \checkmark &  & \checkmark\\
  28 & 53\,305 &  &  & \checkmark & \checkmark & \checkmark\\
  29 & 4\,466\,131 & \checkmark &  & \checkmark & \checkmark & \checkmark\\
\noalign{\smallskip}
\hline
\end{tabular}
\tablefoot{Quality = \gacs{quality\_flag}. $N=$ number of sources.
Columns~3--7: A check mark means that the condition in the header is true (see text for
an explanation of the conditions).}
\label{table:quality_flag_encoding}
\end{table}

Only sources with high confidence, i.e.\ with $\gacs{quality\_flag} = 0$ appear in the
\gacs{gaia\_source} table with their AGIS solution. Note, however, that a non-zero value
of this flag does not necessarily imply that the source does not appear at all in
\gacs{gaia\_source}, because it could well be that a low-confidence solution in ASA
gets superseded by a higher-quality one from some other DPAC processing (e.g.\ from
the non-single star processing).

\subsection{Acceptance criteria and fallback (two-parameter) solutions}
\label{sec:accept}

The decision whether a converged secondary solution is accepted as a
six-parameter solution depends on two quantities: $N_\text{vpu}$ and $\sigma_\text{5d, max}$. Both are
calculated in the course of the source update process.
$N_\text{vpu}$ (\gacs{visibility\_periods\_used}) is the number of distinct observation epochs
(`visibility periods') used in the solution, where a visibility period is a group of observations
separated from other groups by a gap of at least four days, and $\sigma_\text{5d, max}$
(\gacs{astrometric\_sigma5d\_max}) is the five-dimensional
equivalent to $\sigma_\text{pos, max}$. The latter is calculated as described in Sect.~4.3 of
\citetads{2018A&A...616A...2L}, but with $T_{\rm DR4,astro}$ for the time coverage of the data
used in the DR4 astrometric solution. Note that the calculation of $\sigma_\text{5d, max}$
ignores the uncertainty of the pseudocolour.

For every source, a solution with six parameters was first tried. This was accepted if it converged and satisfied the
criterion
\begin{equation}\label{eq:critP56}
N_\text{vpu}\ge 8 ~~~
\& ~~~ \sigma_\text{5d, max}<50~\text{mas}.
\end{equation}
The acceptance criterion has been relaxed compared to DR3
(see Eq.~21 in \citeads{2020A&A...633A...1L}): The upper limit on $G$ has been removed;
the minimum $N_\text{vpu}$ has been decreased from 9 to 8; and the threshold on
$\sigma_\text{5d, max}$ has been set to 50~\text{mas} for all sources, independent of
magnitude, while it was as small as 1.2~mas for DR3 in the magnitude range $G=6$--18.
This relaxation of the thresholds was done in order to retain as many useful solutions as
possible in DR4. But it also means that a large number of problematic solutions
have been included, and the new flag \gacs{unreliable\_astrometry} described in
Sect.~\ref{sec:potentially_unreliable} was introduced to help users identify such
potentially bad cases.

The requirement of eight visibility periods concerns distinct observation epochs, rather than
individual CCD measurements or field-of-view transits. The number of visibility periods depends
strongly on magnitude and sky position. Among accepted six-parameter solutions, the mean
decreases from 39.6 at $G^\ast=9$--12 to 12.7 at $G^\ast=21$ (Table~\ref{tab:statP6}),
whereas the two-parameter solutions have mean values of only 5.4--7.5 over the magnitude
intervals in Table~\ref{tab:statP2}. The decrease towards the faint limit is partly due to on-board
deletion of observations. The losses vary across the sky and are more severe in crowded regions,
as can be assessed using the \gacs{crowded\_field\_source} and \gacs{onboard\_detections\_af\_xp} tables.

Like in DR3, if the six-parameter solution did not converge, or failed to satisfy
Eq.~(\ref{eq:critP56}), prior information on the parallax and proper motion was added,
based on the Galactic model described in \citetads{2015A&A...583A..68M} and Sect.~4.3
of \citetads{2018A&A...616A...2L}. In such cases only the position parameters
($\alpha$, $\delta$) at epoch J2017.5 and their covariances were retained out of the
full five-parameter solution. As explained in \citetads{2015A&A...583A..68M}, the purpose
of the Galactic prior is to provide more realistic uncertainties for the positions of sources
with a very small number of observations, by making some reasonable assumption about
the sizes of their parallaxes and proper motions. The resulting published position is called
a two-parameter solution ($\gacs{astrometric\_params}=3$), although in reality
all five parameters are estimated (when the Galactic prior is used, the pseudocolour is not
estimated, and therefore these are five parameter solutions).

It is worth mentioning that in the \gacs{gaia\_source} table, the same filters that were used
in DR3 were applied to the sources produced by AGIS. Only the two-parameter solutions
that satisfied the criterion
\begin{equation}\label{eq:crit}
N_\text{tr, astr}\ge 5 \quad \& \quad \sigma_\text{pos, max}<100~\text{mas} \, 
\end{equation}
were accepted for publication. Sources with $\gacs{quality\_flag}=0$ satisfy this criterion
(Table~\ref{table:quality_flag_encoding}).

The same treatment with regard to the duplicates as in DR3 was applied in the AGIS secondary solutions for DR4, except that the radius to consider a source as solitary (i.e.\ not part of a
source duplication) was reduced from 0.18 to 0.12~arcsec. If multiple sources are found at
smaller separations, only one source is kept, namely, in order of precedence:
(i) a source previously identified as relevant for the extragalactic reference frame;
(ii) the six-parameter solution with the smallest $\sigma_\text{5d, max}$;
(iii) the two-parameter solution with the smallest $\sigma_\text{5d, max}$.
In such cases the retained source has the flag \gacs{duplicated\_source} set in all
relevant tables of the public \textit{Gaia} archive.

As already mentioned, only the sources satisfying the quality filter described above have
a chance to enter the \gacs{gaia\_source} table (in addition there is a photometric filter
requiring that the source has got a calibrated $G$ magnitude from the photometric
processing system in Cycle~4). Additionally, some of the high-confidence AGIS solutions
will be replaced or complemented
by those from a different astrometric processing system of the \textit{Gaia}
consortium. Specifically, these systems are
the non-single star processing chain \citepads{DR4-DPACP-216},
the source environment analysis process \citepads{DR4-DPACP-283},
and the astrometric treatment by the crowded-field system \citepads{DR4-DPACP-204}.
These special processes take precedence over
AGIS whenever their solution is considered better. The \gacs{astrometry\_origin} field in
the \gacs{gaia\_source} table reflects this, and the original AGIS solution is always available
in the ASA table, using the selection $\gacs{astro\_pipeline}=3$.

\subsection{Potentially unreliable solutions}
\label{sec:potentially_unreliable}
The relaxed acceptance criterion in Eq.~(\ref{eq:critP56}) for six-parameter solutions
means that \textit{Gaia} DR4 contains many more sources with bad parallaxes and
proper motion than in DR3. Furthermore, with the aim to create an inventory of point
sources as complete as possible down to the resolution limit of \textit{Gaia}
($\sim 0.15$~arcsec), the detection and cross-matching algorithms in Cycle~4
are considerably more sophisticated than in previous cycles, which unfortunately
also increased the risk of creating bad solutions. The usual solution statistics, such
as formal uncertainties and goodness-of-fit measures, are not always sufficient to
identify such cases of bad astrometry, and the flag \gacs{unreliable\_astrometry}
was created to help the user. If the flag is set to `true' there is a risk (higher than
usual) that the solution is wrong, or at least much worse than suggested by the
solution statistics. It should be noted, however, that the flag is also raised for many
perfectly reasonable and useful solutions, and it must therefore be used with
discretion. The user may choose to ignore the flag entirely if there is independent
information, perhaps from the photometry, that the astrometry can be accepted
at face value.

There are many situations where a solution can be obtained that looks fine in terms
of the solution statistics, but which is nevertheless completely wrong. Usually this
happens when the AL positions combined in the astrometric solution for a given
(nominal) source were in fact produced by two or more physically distinct sources.
They are therefore essentially cases of inconsistent cross-matching between detections
and sources, where the erroneous cross-matches accidentally fit the standard source
model (Sect.~\ref{sec:source}). Such erroneous cross-matches can be corrected by
means of the epoch astrometry (Sect.~\ref{ssec:cu3ast_epoch_astrom}) for the mixed-up
sources, after which valid astrometric solutions might be obtained for both of them.

\begin{figure}
	\centering
		\includegraphics[width=0.9\hsize]{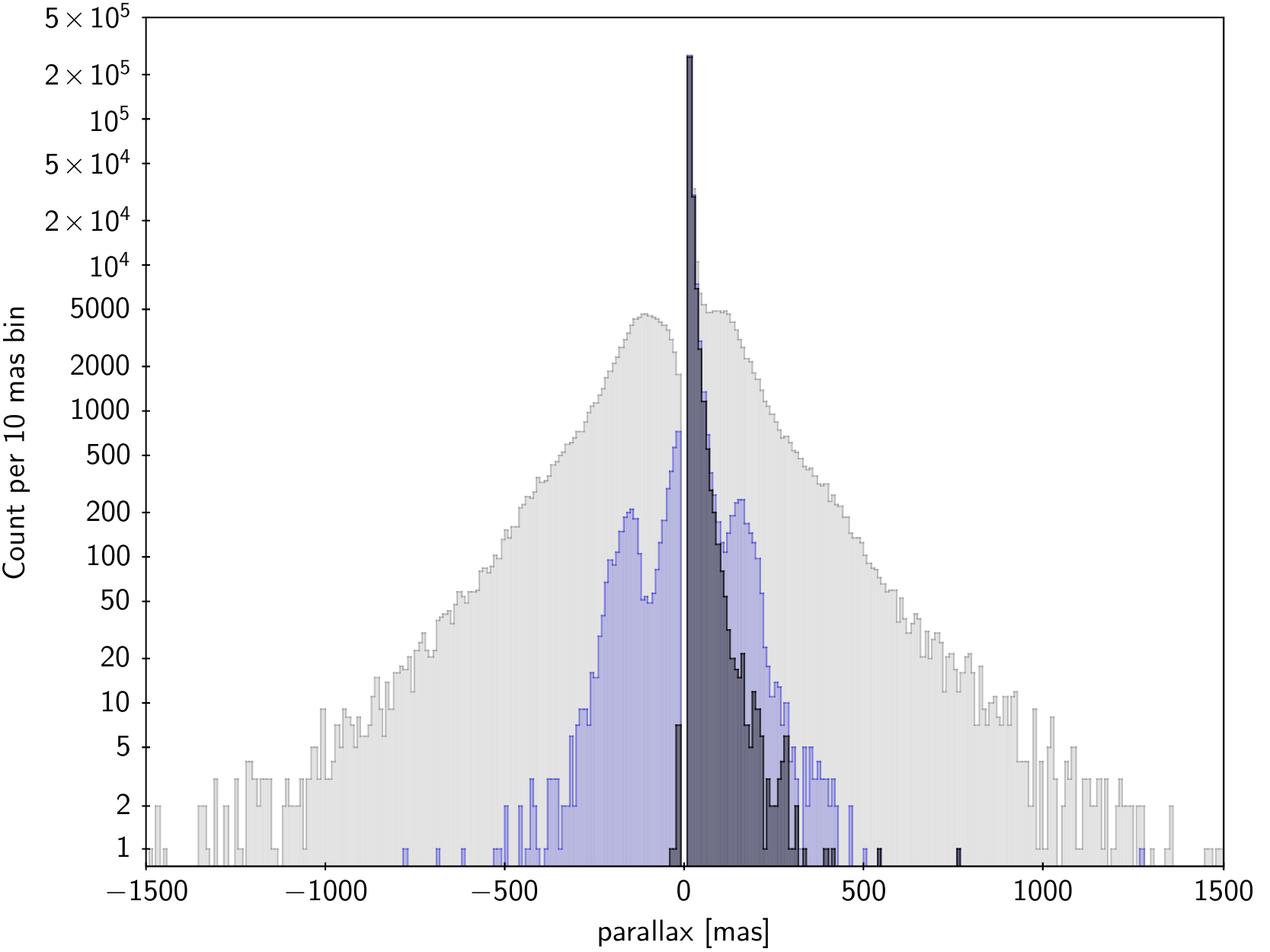}
		\caption{Distribution of nominally significant parallaxes in
		ASA.
		Light grey: Sources satisfying the criterion for an accepted six-parameter
		solution (Eq.~\ref{eq:critP56}). A few tens of parallaxes fall outside the plotted range.
		Light blue: Subset of above satisfying the corresponding DR3 criterion
		in Eq.~(\ref{eq:critDr3}).
		Black: Subset of sources with $\gacs{unreliable\_astrometry}=\text{false}$.
		\label{fig:histPlxGt10}}
\end{figure}

The issue is illustrated in Fig.~\ref{fig:histPlxGt10}, where the light grey histogram
shows the distribution of 484\,235 sources in ASA with
accepted six-parameter solutions, $\gacs{quality\_flag}=0$ (Sect.~\ref{sec:sec}),
$|\varpi|>10$~mas, and $|\varpi/\sigma_\varpi|>20$. Nominally, a negligible number
of these sources are expected to have negative parallaxes (i.e.\ $\varpi<-10$~mas),
but in fact 87\,796 (18\%) fall in this category and are therefore too small by at least
20 standard deviations. While these cases are easy to find, there should be a similar number
of positive parallaxes that are equally wrong, and they are not so easily recognised.
Part of the problem stems from the generous acceptance limits in Eq.~(\ref{eq:critP56}).
This can be seen from the light blue histogram in Fig.~\ref{fig:histPlxGt10}, showing
the distribution obtained with the stricter selection
\begin{equation}\label{eq:critDr3}
N_\text{vpu}\ge 9 \quad \& \quad \sigma_\text{5d, max}<(1.2~\text{mas})\times\gamma_4(G)\, ,
\end{equation}
where $\gamma_4(G)=\min\bigl(10^{0.2\max(6-G,\,0,\,G-18)},10\bigr)$. This is
essentially the acceptance criterion that was used for DR3 and gives here 318\,935
sources, of which 4125 (1.3\%) are negative. (This is still not as clean as the
corresponding DR3 selection, where only 0.6\% are negative.)
Of special interest in the blue histogram are the two local maxima at $\pm 150$~mas;
these are cases of so-called mirrored parallaxes, resulting from a mix-up of the
components in binaries with certain characteristics. They are located near the ecliptic and
have components of similar brightness, separated by $\simeq 0.3$~arcsec and roughly
aligned with the ecliptic. Further investigation identified three separate conditions,
each of which greatly increases the risk of having an unreliable solution: a large
$\sigma_\text{5d, max}$, a small $N_\text{vpu}$, and a duplicated, unblended
source in the ecliptic zone. This led to the following criterion: An accepted six-parameter
solution ($\gacs{astro\_pipeline}=3$, $\gacs{quality\_flag}=0$, and
$\gacs{astrometric\_params}=95$) is flagged as unreliable
($\gacs{unreliable\_astrometry}=\text{true}$) if
\begin{multline}\label{eq:unreliable}
R > 1.2 \quad | \quad N_\text{vpu} < \max(10,\,\min(25,\,5+40R)) \quad |\\
\Bigl(\gacs{duplicated\_source} ~ \& ~ \gacs{blended}=0~
\& ~ |\varpi| > 90 ~ \& ~ |\,\beta\,| < 15\Bigr)\, ,
\end{multline}
where $R=\sigma_\text{5d, max}/\gamma_4(G)$ and $\beta$ is ecliptic latitude in
degrees (\gacs{ecl\_lat}). The black histogram in Fig.~\ref{fig:histPlxGt10} shows the
distribution of parallaxes for the subset with $\gacs{unreliable\_astrometry}=\text{false}$; there are 306\,352 such sources, of which only nine have negative parallaxes.

Solutions with $\gacs{quality\_flag}>0$ (Table~\ref{table:quality_flag_encoding}) are also
considered unreliable, while accepted two-parameter solutions (Sect.~\ref{sec:accept}) are
not flagged as unreliable. Solutions not originating in AGIS have this flag undefined (NULL).

It is important to note that many perfectly good solutions will have
$\gacs{unreliable\_astrometry}=\text{true}$. The flag should be regarded as a
warning to the user, in the absence of other information that might confirm or refute the
validity of the solution. An example is the quasar sample used by the Frame Rotator
(Sect.~\ref{sec:refframe}). Of the 1.88~million sources in \gacs{frame\_rotator\_source}, as many as 8\%
are classified as `unreliable' by this criterion. Because this quasar sample has been
extensively validated using \textit{Gaia} astrometry (parallaxes and proper motions) as well
as cross-correlation with external catalogues, it is safe to ignore the
\gacs{unreliable\_astrometry} flag for these sources. Similar considerations could be
made for example based on photometric information. However, in the absence of such supporting information, the flag could usefully complement other quality cuts based for example on \gacs{astrometric\_gof\_al} when it is important to have a clean sample.
Overall, of the sources in ASA with $\gacs{astro\_pipeline}=3$ (see ~\ref{sec:sec}),
$\gacs{quality\_flag}=0$, $\gacs{astrometric\_params}=95$, and having a
$G$ magnitude in \gacs{gaia\_source}, about 24\%  are classified as unreliable
($\gacs{unreliable\_astrometry}=\text{true}$). The overwhelming majority of them are
faint; their median $G$ magnitude is 20.7. Of the sources with $G<16$ ($G<18$), only
0.6\% (1.7\%) are classified as unreliable.

\section{Astrometric epoch data}
\label{sec:cu3ast_epoch_data}

With DR4, data on \textit{Gaia}'s individual astrometric observations are
for the first time published, in addition to the summary astrometric data
per source presented in previous data releases. The term `astrometric epoch
data' is the generic designation of three types of data published in
DR4, namely
(i) epoch astrometry,
(ii) epoch images, and
(iii) on-board detections.
Because these datasets are major new additions in \textit{Gaia} DR4, and in
a sense represent a more fundamental contribution than the summary
astrometry per source, we give in this section a rather detailed description of their
meaning, contents, and possible uses.

\subsection{Epoch astrometry}
\label{ssec:cu3ast_epoch_astrom}

The epoch astrometry tables provide the individual position measurements
(per CCD observation) for each \textit{Gaia} source treated in DR4. They are
derived from the astrometric centroids as produced in the DIPD processing of
the SM and AF images. In the published form, the centroids are given as
`local plane coordinates' (LPCs), projected onto a tangent plane of the
celestial sphere that is fixed for a given source.

The goal of the epoch astrometry data is to simplify as much as possible the
analysis of \textit{Gaia}'s astrometric measurements by external users of the data.
To this end, the LPCs have been corrected for a number of effects as outlined in
Sect.~\ref{sec:LpcTutorial}. The precise mathematical definition of the
LPCs is given in Sect.~\ref{sec:LpcMaths}, with additional details in
Appendix~\ref{LPC_details}. The epoch astrometry is also input to some DPAC downstream systems,
in particular the non-single star processing of astrometric binaries and
exoplanets \citepads{DR4-DPACP-216}.

The main astrometry processing generated 129\,625\,750\,708 records of epoch
astrometry for 2\,793\,008\,451 sources. Each record corresponds to one
field-of-view transit of a source, typically containing nine or ten CCD transits.

The public epoch astrometry tables contain all data needed for the practical usage of epoch
astrometry. These include, among others, the source identifier, the observation time,
the LPCs and their formal uncertainties, their derivatives with respect to the source
astrometric parameters (including the source colour), and  the barycentric light travel
time correction. About 20 fields provide detailed status information on the observations,
which are of relevance for their interpretation.

In addition to the epoch astrometry table from the main astrometric processing, with
the source and record numbers mentioned above, there are two more tables which are
much smaller. One is for 19~million sources from the crowded-fields processing
\citepads{DR4-DPACP-204}, and the other is for 49 sources from the special treatment
of the 51 brightest stars in the sky \citepads{DR4-DPACP-268}.

\begin{figure*}
	\center
		\includegraphics[width=17cm]{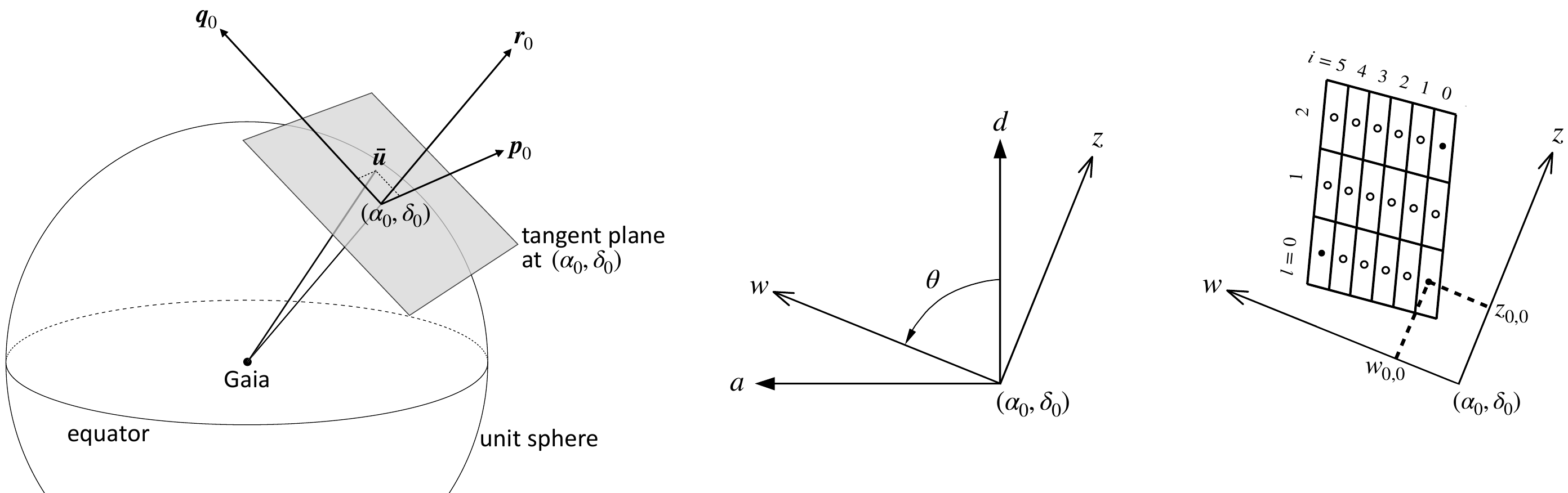}
		\caption{Local plane coordinates for epoch astrometry and epoch images.
		Left: Reference point and local celestial plane.
		The reference point $(\alpha_0,\delta_0)$ is the tangent point on the unit sphere
		of the plane containing unit vectors $\vec{p}_0$ (towards East) and
		$\vec{q}_0$ (towards North). The coordinate direction $\vec{\bar{u}}$ pointing
		to the source at the time of observation is given by the LPCs $a$ and $d$ along
		$\vec{p}_0$ and $\vec{q}_0$, respectively.
		Middle: Local celestial and scan coordinates. The two variants of LPCs are the
		local celestial coordinates $(a,d)$, oriented along $\vec{p}_0$ and $\vec{q}_0$,
		and the local scan coordinates $(w,z)$, oriented AL and AC.
		The two systems are uniquely related by the position angle of the scan $\theta$.
		Right:
		Specification of a window of $I\times L=6\times 3$ samples in
		local scan coordinates $(w,z)$. The circles mark the centre $(w_{i,l},z_{i,l})$ of
		each sample. The three filled circles are the sample coordinates from
		which Eq.~(\ref{eq9a}) is derived. For illustration purposes the amount of
		shear is grossly exaggerated. The left drawing gives an `outside' view,
		while the middle and right drawings show the sense of directions as seen
		from the observer at the centre of the celestial sphere, with local north upwards.}
		\label{fig:LL-061-fig13}
\end{figure*}

\subsubsection{Meaning and usage of LPCs}
\label{sec:LpcTutorial}

The transformation of the image centroids into the LPCs is done by means
of the accurate instrument calibration and attitude, determined in the
astrometric primary solution as described in Sect.~\ref{sec:prim}.
This includes all known geometric and magnitude- and colour-dependent
effects of the instrument, which the user of the epoch astrometry therefore
need not consider.%
\footnote{The colour terms are applied at a fixed, assumed colour of the
given source; but since both this assumed value, as well as the derivative
of the LPCs with respect to colour are given in  the epoch astrometry tables,
the colour remains a free, adjustable parameter in the usage of epoch
astrometry data, see Appendix~\ref{sec:LpcSrc}.}

An important point to note is that the LPCs do not give the actually observed
celestial direction of the source at the time of observation, that is the proper
direction $\vec{u}(t)$. In the interest of user friendliness, they give instead
the \textit{Gaia}-centric coordinate direction of the source, that is the
vector $\vec{\bar{u}}(t)$ appearing in the geometric source model of
Eq.~(\ref{eq:Src1}). The LPCs are thus corrected for the effects of
stellar aberration (due to \textit{Gaia}'s motion in the BCRS) and gravitational
light bending (due to the masses of objects in the Solar System).

While these corrections greatly simplify the usage of the epoch astrometry
in most applications, it means that they cannot be used to determine,
for example, \textit{Gaia}'s barycentric velocity (from stellar aberration), or the
gravitational masses of the Sun and planets (using gravitational light bending), or
a completely independent calibration of \textit{Gaia}'s astrometric instrument.

The epoch astrometry, however, can be used to re-determine the astrometric
parameters of a source and to detect and quantify
additional effects such as proper motion curvature in long-period multiple-star
systems and the astrometric orbits of short-period systems,
variability-induced motion, perspective acceleration,
and astrometric lensing events caused by masses outside the Solar System.
Appendix~\ref{sec:LpcSrc} gives some basic information on how to proceed
in such cases.

Moreover, \textit{Gaia}'s epoch astrometry can be combined with other kinds
of data, either from \textit{Gaia} or from external sources, which in many cases
will enable new or improved solutions to be computed for specific objects.
Examples of such data are epoch radial velocities and epoch photometry, old astrometric
observations, non-astrometric distance determinations, and the periods of spectroscopic
and eclipsing binaries. Such combined solutions may result in astrometric
parameters that are more accurate than in the published \textit{Gaia} catalogues.

It should be noted that the concept of LPCs as presented in this paper cannot be
used for Solar System objects. First of all, it would be impractical because every
transit would require its own reference point, owing to the rapid motions of these
objects. But a more fundamental reason is that the removal of gravitational deflection
(part of the transformation from proper direction to coordinate direction) for an object within
the Solar System requires accurate knowledge of its distance, which in general is
not available at this stage. For Solar System objects, the fundamental observation
must therefore be the proper direction corresponding to the image centroid
\citepads{2023A&A...674A..12T}.

\subsubsection{Mathematical definition of LPCs}
\label{sec:LpcMaths}

The LPCs are rectangular coordinates in the tangent plane of the unit sphere,
obtained through a gnomonic (central) projection of the coordinate direction
$\vec{\bar{u}}$ (Eq.~\ref{eq:Src1}) onto the tangent plane touching the celestial
sphere at the given
reference point $(\alpha_0,\delta_0)$, see Fig.~\ref{fig:LL-061-fig13} (left).
As illustrated in the middle part of the figure, there are two variants of the LPCs:
the local celestial coordinates $(a,d)$, and the local scan coordinates $(w,z)$.
The local celestial coordinates are similar to the `standard coordinates' customarily
used in small-angle astrometry (e.g.\ \citeads{1981ASSL...85.....V}). The usual
notation for standard coordinates in the literature is $(\xi,\eta)$, but we use
$(a,d)$ to avoid confusion with the along-scan field angle $\eta$. The precise
definition of $a$ and $d$ is given below; roughly, they correspond to the
differential coordinates $\Delta\alpha\cos\delta$ and $\Delta\delta$ with
respect to the reference point.

The local celestial coordinate system $(a,d)$ is uniquely defined by the chosen
reference point $(\alpha_0,\delta_0)$. This choice is in principle arbitrary, but
for the published epoch astrometry it is always taken to coincide with the
astrometric parameters $\alpha$, $\delta$ of the source at the reference epoch
of the release (J2017.5 for DR4), as given in the main astrometric solution.
This guarantees that the reference point is always approximately
centred on the observations.%
\footnote{Although $\alpha_0=\alpha$ (etc.)
for the published epoch astrometry, it is still necessary to preserve the distinction
between the astrometric parameters $(\alpha,\delta)$, which are estimated quantities
with uncertainties, and the reference point $(\alpha_0,\delta_0)$, which is arbitrary
but fixed (without uncertainty). Appendix~\ref{app:ChangeRefPoint} gives an example
where the distinction matters.}

For the chosen reference point $(\alpha_0,\delta_0)$ we define the reference
triad $[\vec{p}_0~\vec{q}_0~\vec{r}_0]$ in exact analogy with the triad
$[\vec{p}~\vec{q}~\vec{r}]$ in Eq.~(\ref{eq:Src2}), only adding subscript $0$
to all the quantities.
$\vec{r}_0$ is consequently the direction to the reference point, while $\vec{p}_0$
indicates local `East' (increasing $\alpha$) and $\vec{q}_0$ local
`North' (increasing $\delta$).%
\footnote{While the concepts of `East' and
`North' break down at the celestial poles ($\delta_0=\pm 90^\circ$),
the reference triad is perfectly well-defined everywhere in terms of
$\alpha_0$ and $\delta_0$. At the poles, the chosen value of
$\alpha_0$ remains significant. For example, the two reference points
$(\alpha_0,\delta_0)=(0^\circ,90^\circ)$ and
$(\alpha_0,\delta_0)=(90^\circ,90^\circ)$ correspond to different reference
triads according to definitions, and hence they result in different values for
$a$, $d$, and $\theta$ for the same observation.}

For the arbitrary coordinate direction $\vec{\bar{u}}$ (in the vicinity of
$\vec{r}_0$, so that $\vec{r}_0'\vec{\bar{u}}>0$), local celestial coordinates
$(a,d)$ are defined through the gnomonic projection
\begin{equation}\label{eq2}
a = \frac{\displaystyle\vec{p}_0'\vec{\bar{u}}}{\displaystyle\vec{r}_0'\vec{\bar{u}}}\, ,
\quad\quad
d = \frac{\displaystyle\vec{q}_0'\vec{\bar{u}}}{\displaystyle\vec{r}_0'\vec{\bar{u}}}\, .
\end{equation}
The inverse relation is
\begin{equation}\label{eq3}
\vec{\bar{u}} = \frac{\displaystyle\vec{r}_0 + \vec{p}_0 a + \vec{q}_0 d}%
{\displaystyle (1+a^2+d^2)^{1/2}} \, .
\end{equation}
Equations~(\ref{eq2}) and (\ref{eq3}) are mathematically equivalent to the usual
transformations between celestial and standard coordinates,
expressed in vectorial form \citep{1983veas.book.....M}.

In the equations above, we have defined LPCs with respect to equatorial coordinates
(ICRS), but by a simple rotation around the origin in the tangent plane, they can be
transformed to refer to any other coordinate system, such as Galactic coordinates.
For the epoch astrometry it is most convenient to use local scan coordinates $(w,z)$.
This is because most of the measurements are one-dimensional in the AL direction,
and even the minority of two-dimensional ones have very different characteristics
AL and AC. The use of $(w,z)$ instead of $(a,d)$ allows one to easily distinguish
between AL and AC quantities. For example, in many cases only the AL
coordinate ($w$) is of interest, and we may then disregard $z$ altogether.
In fact, in the epoch astrometry for DR4, the observed $z$ coordinate is
not given, only the value computed based on the fitted standard astrometric
model (see Sect.~\ref{sec:EpochAstromSteps} and Appendix~\ref{necessity_of_zeta}).
The specification of LPCs for samples in the epoch images
(Sect.~\ref{ssec:cu3ast_epoch_image}) is also naturally related to $(w,z)$.

The transformation between local celestial coordinates $(a,d)$ and local scan coordinates
$(w,z)$ is completely determined by $\theta$, the position angle of the scan
(Fig.~\ref{fig:LL-061-fig13}, middle):
\begin{equation}\label{eq5}
\left.\begin{aligned}
w &= \phantom{-}a\sin\theta + d\cos\theta \\
z &= -a\cos\theta + d\sin\theta
\end{aligned}\,\,\right\} \quad\Leftrightarrow\quad
\left.\begin{aligned}
a &= w\sin\theta - z\cos\theta \\
d &= w\cos\theta + z\sin\theta
\end{aligned}\,\,\right\} \, .
\end{equation}
Loosely speaking,
$+w$ is the local direction in which the FOV moves on the sky
(the AL direction in the local system), while $+z$ is the
local AC direction (with the Sun at $z>0$).
More precisely, $+w$ is the local direction of increasing field coordinate
$\eta$, and $+z$ is the local direction of increasing field coordinate $\zeta$
in the given FoV (PFoV or FFoV) and at the time of observation, $t_\text{obs}$.

The position angle of the scan $\theta$ is computed from the reference point
$(\alpha_0,\delta_0)$ and the attitude at the time of the observation. The attitude
defines the celestial direction of the nominal spin axis $\vec{z}$, and the local
scan direction (along $+w$) is therefore given by the (non-unit) vector
$\vec{z}\times\vec{r}_0$. We let $\psi$ be the angle (close to $90^\circ$) between
$\vec{z}$ and $\vec{r}_0$. The following identities are then readily derived:
\begin{equation}\label{eq:theta}
\left.\begin{aligned}
\sin\psi\sin\theta &=(\vec{z}\times\vec{r}_0)'\vec{p}_0
= (\vec{r}_0\times\vec{p}_0)'\vec{z} = \vec{q}_0'\vec{z}\\[3pt]
\sin\psi\cos\theta &= (\vec{z}\times\vec{r}_0)'\vec{q}_0
= (\vec{r}_0\times\vec{q}_0)'\vec{z} = -\vec{p}_0'\vec{z}\,
\end{aligned}\right\} ,
\end{equation}
from which $\theta=\mbox{atan2}(\vec{q}_0'\vec{z},-\vec{p}_0'\vec{z})$.
(See Appendix \ref{necessity_of_zeta} for a discussion of possible issues
with this choice of $\theta$.)

Given the reference point $(\alpha_0,\delta_0)$, the above equations rigorously
define the transformation $\vec{\bar{u}}\leftrightarrow (a,d)$. Given also $\theta$,
which in general is a function of $t$, we also have the transformation
$\vec{\bar{u}}\leftrightarrow (w,z)$. This completes the formal definition of
the LPCs.

\subsubsection{Processing steps and statistics}
\label{sec:EpochAstromSteps}

The generation of the epoch astrometry is in principle a straightforward extension of
the AGIS secondary solutions (Sect.~\ref{sec:sec}). It needs as input the same observations,
attitude, and calibration data. The main difference is that instead of using the observations
to update the source parameters, the observations themselves are converted into LPCs
and stored.
For logistic reasons, the generation of the epoch astrometry is nevertheless executed as
a separate process after the secondary solutions, and takes some input from the
secondary solutions, such as $\alpha$ and $\delta$ (used as reference point
$\alpha_0$, $\delta_0$ for the epoch astrometry) and the list of observations actually
used in the source update (indicated by the flag \gacs{used\_by\_agis\_al} in the
epoch astrometry tables).

The practical computation of LPCs from a given CCD observation proceeds as follows.
The elementary astrometric observation consists of the accurate time of observation
$t_\text{obs}$ plus meta data such as the FoV, CCD, and gate indices, and the
AC pixel coordinate $\mu$ predicted from the astrometric parameters of the source.
Using these data, the calibration model (Sect.~\ref{sec:cal}) gives the field angles
$(\eta,\zeta)$ of the observed direction in the SRS at the time of observation.
Applying the attitude at $t_\text{obs}$ then gives the proper direction $\vec{u}$
in the CoMRS, which is transformed to the coordinate direction $\vec{\bar{u}}$
using GREM. Finally, the LPCs $(w,z)$ are calculated for the given reference point
according to Sect.~\ref{sec:LpcMaths}. Note that the AC pixel coordinate $\mu$
used above is always the predicted value, even for two-dimensional images where
DIPD provides an observed AC coordinate of the image centroid. The same remark
therefore applies to the value $z$, which in the epoch astrometry tables is given as
\gacs{calc\_pos\_ac}; it should never be treated as an observation.

Whereas the AGIS secondary solutions typically rejected some observations in
the core astrometric solution, the epoch astrometry tables contain all the
observations for which it was possible to generate LPCs -- essentially whenever
the AGIS attitude was available for the time of observation. There are two
main reasons why observations were rejected for the secondary solutions. Some
observations were filtered out upfront, because it was known that they would be
problematic for the astrometric solutions (for example the SM and AF AC observations,
and periods such as the EPSL where the calibration was suboptimal); other observations
were rejected because they gave large residuals in the solutions and therefore got zero
weight in the source update. It can be noted that the AGIS solutions (and residuals)
can be recalculated by means of the epoch astrometry (see Appendix~\ref{sec:LpcSrc}),
from which it can be found out if an observation was a poor fit to the standard
source model.

The number of epoch astrometry records generated was 129\,625\,750\,708
for 2\,793\,008\,451 sources. Each epoch astrometry record corresponds to one FoV
transit and typically contains values for 10 individual CCD observations (one SM and nine AF
observations). Some epoch astrometry records contain many empty fields, for example
if the DIPD failed for that transit, but they are still included to preserve the information
that an observation had been made.

\subsubsection{A caveat on SM epoch astrometry}\label{sec:SM_caveat}
\begin{figure}
\centering
\includegraphics[width=\hsize]{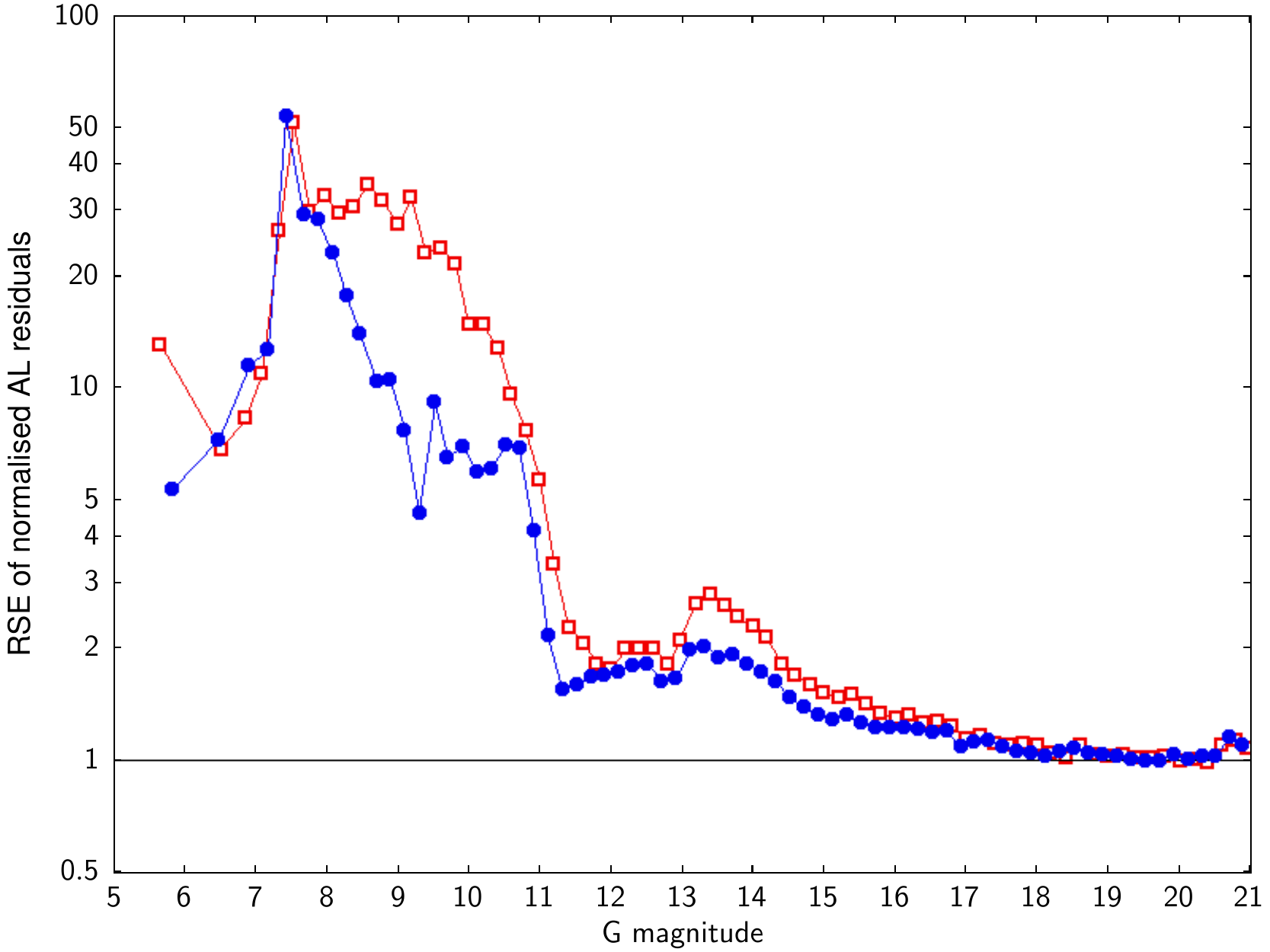}
\caption{Robust scatter estimate$^{\ref{fn:RSE}}$ of the normalised AL residuals
(Eq.~\ref{eq:sm-normalised-residual}) for SM observations
in the preceding FoV (SM1; filled blue circles) and in the following FoV (SM2; open red squares).
Nominally, this statistic should be close to 1.0 for all magnitudes.}
\label{fig:cu3ast_EpochData_SM}
\end{figure}

An important caveat concerns the epoch astrometry for SM observations. As
mentioned above, the SM observations were not used for estimating the source
parameters in the core astrometric solution. In addition to their low statistical weight
compared with the AF observations, this choice was motivated by calibration issues
caused, for example, by the severe AL undersampling of the PSF (due to the AL binning
of SM pixel values) and the ensuing risk of biasing the astrometry. For the same reasons,
users of the epoch data are strongly recommended not to use the SM data if it can be
avoided. A side effect of this choice is that no calibration excess noise was estimated
for the SM observations, so $\epsilon_\text{cal}$ is always set to zero in the epoch
astrometry. If the epoch astrometry of the SM observations is taken at face value,
this leads to a severe underestimation of their AL uncertainties. This is illustrated in
Fig.~\ref{fig:cu3ast_EpochData_SM}, which shows the RSE%
\footnote{As a measure of the dispersion, we used the robust scatter estimate (RSE),
computed as  $\bigl[2\!\sqrt{2}\,\text{erf}^{-1}(4/5)\bigr]^{-1}\approx0.390152$
times the difference between the 90th and 10th percentiles of the sample values.
For a Gaussian distribution the RSE equals the standard deviation.\label{fn:RSE}}
of the normalised AL residuals of the SM observations of primary sources as a
function of magnitude. For an SM observation, the normalised AL residual becomes
\begin{equation}
r = \frac{\eta_\text{obs}-\eta_\text{calc}}{\sqrt{\sigma_\text{IPD}^2+\epsilon^2}}\,,
\label{eq:sm-normalised-residual}
\end{equation}
where $\sigma_\text{IPD}$ is the centroiding uncertainty from IPD and $\epsilon$
is the source excess noise.
Because this statistic is nominally expected to be around 1.0, the diagram shows that
the uncertainty (using this error model) is underestimated by a large factor, especially
for $G\lesssim 11$. If the SM epoch astrometry is nevertheless used, it is necessary to take
this underestimation into account. (Users are in any case advised always to scrutinise
the residuals of their solutions to detect possible problems with the data or model.)
It is unclear whether the same factor holds for the \gacs{BrightSourceEpochAstrometry},
and because of the small number of sources it may be impossible to determine it reliably.
For the \gacs{CrowdedFieldEpochAstrometry}, the factor is estimated independently
\citepads{DR4-DPACP-204}.

\subsection{Epoch images}
\label{ssec:cu3ast_epoch_image}

The \gacs{epoch\_image} table of \textit{Gaia} DR4 provides the image data from
SM and AF for all sources treated in the core astrometric processing. The image data
consist of the individual CCD sample values, plus details about their precise projection
onto the celestial sphere and other information describing the properties of the image.
The sample values are given in electrons (as a floating-point number) and have been
corrected for electronic bias, which includes the slowly varying prescan level and the
bias non-uniformity depending on the CCD readout sequencing
\citepads{2018A&A...616A..15H}. The samples have not been corrected for background
and dark signal, nor do they incorporate any kind of photometric calibration.

The main usage of the epoch images would be for a detailed astrometric and photometric
($G$ band) analysis of sources, whose images are more complex than that of an
unresolved point source (for which the epoch astrometry and epoch photometry
normally provide all relevant information). This includes double and multiple stars
with separations below $\simeq 0.5$~arcsec, galaxies and other extended objects,
and the local environments of unresolved sources (e.g.\ looking for faint companions).
The epoch images could also provide complementary information to the epoch
astrometry, for example to find out why some observations have been rejected.
Potential users should however be warned that such undertakings, to be meaningful,
could entail very substantial efforts to understand the data on a fundamental level,
and to perform the required photometric and optical calibrations (e.g.\ of LSF or PSF).
This is true even for the analysis of just one source. In principle, however, the epoch
images could be the starting point for a large-scale re-reduction of the entire
\textit{Gaia} astrometry.

\subsubsection{Definition of sample coordinates}
\label{sec:EpochImagesDef}

The projection onto the celestial sphere of a given CCD readout window is specified
in terms of the local scan coordinates $(w,z)$ of the samples in the window.
Consider the typical case of a window containing $I\times L$ samples, as shown in
Fig.~\ref{fig:LL-061-fig13} (right) for $I=6$ and $L=3$ (one-dimensional windows are
represented with $L=1$).
Within the window, the samples are indexed $i=0\dots I-1$ AL and $l=0\dots L-1$
AC. For any sample $(i,l)$ we may compute the observed (proper) direction corresponding
to its geometrical centre in a similar way as for the image centroid in
Sect.~\ref{sec:EpochAstromSteps}
(but with the important modification described further below). Removing aberration
and light deflection gives the coordinate direction of the sample, and hence
using Eqs.~(\ref{eq2}) and (\ref{eq5}), its local scan coordinates $w_{i,l}$ and $z_{i,l}$ can be obtained.
However, rather than specifying these coordinates for every sample, it is
sufficient to give a few values from which they can be computed as functions of $i$
and $l$. As discussed in Appendix~\ref{sec:shear}, the following linear model is used:
\begin{equation}\label{eq9a}
\left.\begin{aligned}
w_{i,l} &= w_{0,0} + i\Delta w + l c_w \\[4pt]
z_{i,l} &= z_{0,0} + l\Delta z + i v_z
\end{aligned}\right\},~~i=0\dots I-1,~~l=0\dots L-1\, .
\end{equation}
Here $(w_{0,0},z_{0,0})$ is the position of the centre of the first sample,
$\Delta w$ and $\Delta z$ are the mean sample separations AL and AC in the window,
and $c_w$ and $v_z$ are (small) shear terms needed to take into account
various subtle effects discussed in Appendix~\ref{sec:shear}. It should
be noted that the sample separations and shear factors vary among the
observations because of differential optical distortion, aberration, and related effects,
so it is not possible to use fixed values. Instead they are computed
from the $(w,z)$ positions of the three samples marked with filled circles in
Fig.~\ref{fig:LL-061-fig13} (right), that is $(i,l)=(I-1,0)$ and $(0,L-1)$, in addition to
$(0,0)$. For one-dimensional windows ($L=1$), $\Delta z$ and $c_w$ are
set to zero.

The complete epoch image data for a CCD window thus consists of
$t$ (the approximate time of observation in OBMT encoded in the transit\_id); $\theta$ (the position angle
of the scan); $I$ and $L$ (the size of the window); $w_{0,0}$ and $z_{0,0}$
(the local scan coordinates of the first sample); $\Delta w$ and
$\Delta z$ (the sample separations in local scan coordinates);
$c_w$ and $v_z$ (shear factors AL and AC); and the de-biased sample
values $S_{il}$ for $i=0\dots I-1$ and $l=0\dots L-1$. The parallax factors (see Appendix~B of \citeads{2021A&A...649A...2L})
$f_w$ and $f_z$ (assumed to be identical for all CCD observations in a given
FoV transit) are also given, and the reference point $(\alpha_0,\delta_0)$, which
is the same for all FoV transits of a given source. Several more fields, not detailed
here, provide detailed status information on the observations, which are of relevance for their
interpretation.

The calculation of $(w,z)$ for the CCD samples differs in one fundamental way from
the corresponding calculation for the image centroids in the epoch astrometry tables.
Contrary to the entire image of a source, from which its centroid is derived, the
individual CCD samples do not have a well-defined colour or magnitude. In fact,
due to the unavoidable wavelength dependence of the PSF, the
spectral distribution of the light collected in a sample is different for every sample
of a star image, and so is of course the flux level. It therefore makes no sense to apply
magnitude- and colour-dependent astrometric calibration terms to the positions of
individual samples. For the epoch images, the instrument calibration used to
calculate the celestial direction of a given sample therefore only includes the
subset of purely geometric calibration terms indicated in Table~\ref{tab:caldr4}.

\subsubsection{Processing steps and statistics}
\label{sec:EpochImagesSteps}

The epoch image data were created in two steps. The first step was executed by
the IDU system and generated the sample data part of the epoch images, using the
raw \textit{Gaia} observations as input and applying only the electronic pre-calibration
to the sample values. In the second step, the geometric information projecting the
samples on the sky was added by AGIS, using the attitude and geometric calibration
determined in the primary astrometric solution. This ensures that the epoch images
are on strictly the same celestial reference frame as the core astrometry and epoch
astrometry. The total number of epoch image records generated was
129\,754\,155\,338.

\subsection{All on-board detections}
\label{ssec:cu3ast_epoch_all_detections}

The \textit{Gaia} DR4 table \gacs{onboard\_detections\_af\_xp} contains all
confirmed on-board sky mapper (SM) image detections that led to \textit{Gaia}
observations in the main astrometric field (AF) and in the blue and red
photometers (BP and RP, jointly abbreviated XP); in other words, for which the
corresponding CCD windows from SM, AF and XP were generated, regardless of
whether those data were subsequently used or not.

The table thus gives a (very nearly) complete inventory of the confirmed on-board
detections. In particular, it includes detections where the windows were never
downlinked (because they were deliberately deleted on board or otherwise got lost).
Also included are detections classified on ground as spurious (and then omitted from
all further ground-based science processing). This table is the only record of these
detections, as the present plan is not to publish the corresponding
\gacs{epoch\_image} and \gacs{epoch\_astrometry}.
Examples of possible use cases for this table are the determination of sky statistics; studies of diffuse or knotty objects (planetary
nebulae, Herbig-Haro objects and the like); and the localisation and identification
of astrophysical transient sources.

The table also includes the virtual objects, that is the artificial `detections' without
a corresponding SM detection. More information on these is given in the field
description of \gacs{virtual\_object\_flag} in the table.
The table does not include on-board SM detections that fell victim to the on-board
resource allocation restrictions (e.g.\ CCD data rate limits, strong overlapping/truncation
of potential CCD windows) before entering the confirmation process. The latter process
is based on data from the AF1 CCDs and therefore occurs after the SM detection
and resource allocation.

For each detected and confirmed image, its projection onto the celestial sphere is
given using the attitude and geometric calibration from the cyclic first on-ground attitude (IDU-SDMOGA)
and geometric calibration (IDU-SDMAC); see Sect. 3.4.5.4 of the DR4 online documentation \citep{GaiaDR4_Preprocessing_2026}.
The precision of this positional information is limited to one across-scan sample size, which is about 0.18\,arcsec.

This is the best positional accuracy that can be obtained for detections that are not
matched to any \textit{Gaia} catalogue object, which is the case for about 20\% of
the detection records. It is, however, normally sufficient for the main use cases of the
table (sky statistics, astrophysical transients, etc.).

It should be noted that the given coordinates are \textit{Gaia}-centric coordinate
directions, that is the observed (proper) directions corrected for aberration and
light deflection in the Solar System. Within their positional accuracy ($\sim 0.18$~arcsec),
they can therefore be directly matched to existing catalogues and to ground-based
observations of, for example, transient phenomena or Solar System objects measured
relative to standard source catalogues.

\subsection{Access to epoch data in the archive}

The epoch\_astrometry and epoch\_image data products can be retrieved from the \textit{Gaia} ESA Archive\footnote{\url{https://archives.esac.esa.int/gaia}} using the DataLink protocol. For these products, source\_id acts as the so-called linking parameter. Details and practical examples are provided in the \textit{Gaia} DR4 ESA Archive paper \citepads{DR4-DPACP-209} and in the archive user guide.\footnote{\url{https://www.cosmos.esa.int/web/gaia-users/archive/help}}

There are three epoch astrometry DataLink products in \textit{Gaia} DR4:
\begin{itemize}
\item \gacs{epoch\_astrometry:} This product provides the epoch astrometry for all sources
treated in the main astrometric processing, in other words, for all sources in the
ASA table.
\item \gacs{bright\_source\_epoch\_astrometry:} This product provides the epoch astrometry for
the 49 sources successfully treated in the special bright-star processing described by
\citetads{DR4-DPACP-268}, in other words, for the same 49 (among the 51 brightest sources)
for which the astrometric parameters are presented in the \gacs{bright\_source\_astrometry}
table of \textit{Gaia} DR4.
\item \gacs{crowded\_field\_epoch\_astrometry:} This product provides the epoch astrometry for
the sources successfully treated in the special crowded-field processing \citepads{DR4-DPACP-204},
in other words, for all sources in the \gacs{crowded\_field\_source} table of \textit{Gaia} DR4.
\end{itemize}
The presentation of the epoch astrometry data in the latter two products is basically the
same as in the main \gacs{epoch\_astrometry} product, albeit with some specifics from the
processing of the bright sources and crowded fields.

\section{Acceleration solutions}
\label{acceleration_solutions}

\subsection{Motivation}
\label{accel_sol_motivation}

The astrometric acceleration solutions published with \textit{Gaia} DR3 were produced within the non-single star processing pipeline. Due to the limited computational resources available for that pipeline, a heavy pre-selection was necessary to reduce the number of sources to be treated. This was mainly done by pre-selecting on a bad fit of the observations to the standard source model. It had, however, been known for a long time that this would exclude the majority of the possible statistically significant acceleration and jerk solutions, while emphasising other --- unrelated --- astrometric disturbances in the sample of sources. In order to avoid an excessive proportion of spurious solutions in the published DR3 table, a strong post-fit filtering had thus to be applied in addition.

Towards the completion of \textit{Gaia} DR3 it was realised that an extension of the AGIS software could be used to produce acceleration solutions for all \textit{Gaia} sources, without any pre-selection. This would make it possible to investigate all \textit{Gaia} sources for significant acceleration terms, thus strongly reducing the emphasis on sources astrometrically disturbed by other effects.

A mechanism for a flexible choice of the source model(s) was implemented in 2020/21. Preliminary tests on the DR3 input data showed that in this way a catalogue of significant acceleration solutions could be produced which was an order of magnitude larger than the already completed DR3 catalogue, and which at the same time did not contain a higher proportion of spurious cases.

Thus it was decided to go along this path for DR4. The AGIS team was to finish and streamline the software additions and produce acceleration solutions for (essentially) all sources having enough observations in the DR4 mission time range. An agreed subset of these was delivered to the non-single star team for detailed validation, post-fit filtering and actual catalogue production.
The pre-selection of this subset was again necessitated by the limited computational resources available for non-single star processing.

\subsection{The extended source model and its parameterisation}
\label{accel_sol_model}

For the acceleration solutions, the standard source model is extended by four terms representing the second and third time derivative of the source's coordinate direction in right ascension and declination, respectively. In other words, they loosely represent the first and second time derivative of the proper motion. In the following, these terms are called `acceleration' and `jerk', respectively, in accordance with the usual terminology in general physics.

It is to be noted that by construction such source models are unphysical, contrary to the standard source model (i.e.~to linear motion in space) and to Keplerian orbit models. But they can give a good approximation for long-period binaries. Their advantage over Keplerian orbit models is that they are linear in all their parameters. They thus do not need the period search necessary for orbital models, and their least-squares solutions remain unique under all circumstances. In addition, they remain non-degenerate for binaries with orbital periods longer than the mission duration. The computational load per source is very small compared to that of full orbital solutions.

In detail, the extended source model is given by
\begin{equation}
\label{eq:Src1accel}
\begin{split}
\vec{\bar{u}}(t) &= \Bigl\langle\vec{r} + \tau\left(\vec{p}\mu_{\alpha*}+
\vec{q}\mu_\delta+\vec{r}\mu_r\right) - \vec{b}_\text{G}(t)\varpi/A_\text{u}\\
&\quad+ \frac{1}{2}\left[\tau^2-T^2_A\right]\left(\vec{p}\dot\mu_{\alpha*}+
\vec{q}\dot\mu_\delta+\vec{r}\dot\mu_r\right)\\
&\quad+ \frac{1}{6}\left[\tau^2-T^2_B\right]\tau\left(\vec{p}\ddot\mu_{\alpha*}
+\vec{q}\ddot\mu_\delta+\vec{r}\ddot\mu_r\right)
  \Bigr\rangle ,
\end{split}
\end{equation}
where $\tau=t_\text{B}-t_\text{ep}$. The first line contains the terms of the standard source
model (Eq.~\ref{eq:Src1}), and the second and third lines contain the acceleration and jerk
terms, respectively. The radial proper motion $\mu_r$ is computed as in the standard model
(Sect.~\ref{sec:source}) from the radial velocity if available, and otherwise it is set to zero.
The radial acceleration and jerk ($\dot\mu_r$ and $\ddot\mu_r$) are always assumed to be zero.

The specific model used for the acceleration solutions uses the same reference epoch $t_\text{ep}$ as the standard source model and two additional constants,
$T_A$ and $T_B$, which are further discussed and explained below. In consequence, the partial derivatives of the along-scan field angle $\eta$ with respect to the acceleration
and jerk terms are
\begin{equation}\label{eq:pdg}
\left.\begin{aligned}
\frac{\partial\eta}{\partial\dot{\mu}_x} &= \frac{1}{2}\left[\tau^2-T_A^2\right]
\frac{\partial\eta}{\partial x}\, ,\\
\frac{\partial\eta}{\partial\ddot{\mu}_x} &= \frac{1}{6}\left[\tau^2-T_B^2\right]\tau\,
\frac{\partial\eta}{\partial x}\, ,
\end{aligned}\quad\right\}
\end{equation}
where for brevity $x$ stands for either $\alpha_*$ or $\delta$. The corresponding expressions for the across-scan field angle $\zeta$ are exactly analogous.

Note that these derivatives are more complex than the ones suggested in Eq.~(\ref{eq:Src4}).
The difference is motivated by the desire to minimise the statistical correlations between the five
standard astrometric parameters and the acceleration and jerk terms, i.e.~to make the new terms
roughly orthogonal to the standard ones. A straight Taylor expansion (underlying Eq.~\ref{eq:Src4})
would in particular create strong correlations between the position and acceleration, and between
the proper motion and jerk.
The introduction of the (non-zero) constants $T_A$ and $T_B$ implies that $\vec{r}$,
$\mu_{\alpha*}$, and $\mu_\delta$ in the extended model no longer represent the instantaneous
position and proper motion at the reference epoch, as can be seen by putting $\tau=0$ in
Eq.~(\ref{eq:Src1accel}). Their exact meaning in this model is explained further below.

If the observations for a source are uniformly distributed over $-T/2 < \tau < +T/2$
(where $T$ is the mission duration), then the
analytical condition for orthogonality between the position and acceleration is
$\int 1\times(\tau^2-T_A^2)\,\text{d}\tau = 0$, or $T_A^2 = T^2/12$, where the
integral is taken over the interval $[-T/2,+T/2]$.
Similarly, for orthogonality between the proper motion and jerk we have the condition
$\int \tau\times (\tau^2-T_B^2)\tau\,\text{d}\tau = 0$, or $T_B^2 = 3T^2/20 = (9/5)T_A^2$.

Using the astrometric observation time baseline $T_{\rm DR4,astro}$  and the
relations above, we find $T_A\simeq 1.524$~yr and $T_B\simeq 2.044$~yr. However, the
choice of $T_A$ and $T_B$ is somewhat arbitrary in the sense that it will never be `ideal' for
any particular source. At most, it can be more or less ideal in some statistical sense, i.e.\ for the
`average' source (in this respect, the choice $T_A = T_B = 0$, as in Eq.~(\ref{eq:Src4}), is the
least favourable choice). Therefore, and for convenience, it seems reasonable to choose some
rounded values. The actually used constants for DR4 are $T_A=1.5$ Julian years and
$T_B=2.0$ Julian years exactly. Thus $T_A^2=2.25$~yr$^2$ and $T_B^2=4.00$~yr$^2$ exactly.
These values serve the intended purpose quite well.

Two explanatory remarks may be useful here. First, with the introduction of $T_A$ and $T_B$, the
positions and proper motions listed in the release tables represent some mean values over the
observation time interval, rather than the instantaneous positions and proper motions at reference
epoch $t_\text{ep}=\text{J}2017.5$. Specifically, for all sources the acceleration terms vanish
precisely at the two epochs J2016.0 and J2019.0 $(t=t_\text{ep}\pm T_A)$, while the jerk terms
vanish precisely at the three epochs J2015.5, J2017.5 and J2019.5 $(t=t_\text{ep},~t_\text{ep}\pm T_B)$.

Second, this permits the following strict interpretation of the model underlying the positions and
proper motions given in the corresponding DR4 table: The tabulated positions are the mid-points
between the fitted positions at J2016.0 and J2019.0, while the tabulated proper motions are the
mean annual motions between J2015.5 and J2019.5.

\subsection{Actual production and delivery of acceleration solutions}
\label{accel_sol_actual}

Technically, the operational production of the DR4 acceleration solutions was a secondary
solution (see Sect.~\ref{sec:sec}), consisting of one execution of the source
update block of AGIS, using the calibration, attitude and global parameters
from the primary solution. The major difference to the main secondary solution
(Sect.~\ref{sec:sec}) was the usage of the extended source model described in the previous
subsection. There are ten adjusted parameters for all sources treated:
the five standard astrometric parameters, the pseudocolour and the four acceleration and
 jerk parameters. This is why the acceleration solutions are often briefly called 10p solution.%
\footnote{In \gacs{gaia\_source} the field \gacs{astrometric\_params} then takes the
value 11111011111$_2$ = 2015.}
Contrary to \textit{Gaia} DR3, no acceleration solutions without jerk terms were produced;
for DR4 this was no longer necessary, as sufficient numbers of observations were now
available for all sources except for very faint ones and highly crowded ones. Secondly,
given a significant acceleration, even a zero jerk can give valuable information on the
actually underlying long-period binary orbit.

Contrary to all other operational AGIS runs, the production of the acceleration solutions was
not done at the \textit{Gaia} operations centre at ESAC, Villafranca, Spain but at the
computing centre of the Technical University at Dresden, Germany. A total of 2.793~billion
sources were treated, among which 1.716~billion actually got a valid 10p solution (the
remaining ones having insufficient or grossly discrepant observations). The number of
1.716~billion solutions favourably compares with the 1.855 billion accepted 6p solutions
in the main secondary solution.

Of course, the vast majority of such solutions will have insignificant acceleration and jerk terms.
Even among the significant terms, a proportion of accidental and spurious cases must be
expected. Therefore it was agreed between the AGIS team and the non-single star team not
to deliver all 10p solutions, but instead a generously selected subset, dubbed the
10p release candidate.

It is quite obvious that a catalogue of stars with astrometric disturbances due to non-linear
source motion cannot possibly aim at completeness (this statement equally holds for
acceleration and orbital solutions): Any astrometric binarity signal can become arbitrarily
small --- depending on the distance of the object from the sun, on the length of the
orbital period, and on the masses of the bodies involved in a system.%
\footnote{Even close-by systems involving considerable masses will display zero astrometric
binarity signals if the mass-to-light ratio of the partners is equal, for instance, in twin
main-sequence binaries and in some pairs of a white dwarf and a main-sequence star.}
Therefore a compromise between the potential loss of real effects and the proportion of
spurious ones had to be found. Extensive experimenting with many combinations of
selection criteria ultimately led to the delivery of 14,253,041 sources (slightly under
1\% of the total) based on the following criteria:
\begin{itemize}
\item Parallax $>$0.5\,mas: Astrophysical considerations in combination with the achievable
precision of \textit{Gaia} DR4 indicate that only very few real acceleration signals can be expected
beyond 2~kpc from the sun. The vast majority of significant ones will either be accidental (i.e.\
in the normal tail of the noise distribution) or spurious (i.e.~due to disturbances other than
astrometric binarity).
\item $G$ magnitude $<$18: This criterion is based on perfectly analogous considerations.
\end{itemize}
Note that both these criteria can potentially lead to the loss of a small number of astrophysically
interesting cases. Examples are distant stellar black holes in the first instance, and white dwarfs
with substellar or compact companions in the second.
\begin{itemize}
\item Three-sigma significance criterion: Either the two-dimensional acceleration vector or the
two-dimensional jerk vector (or both) shall be larger than three times their formal uncertainty,
where the computation of that formal uncertainty takes the correlations between the two
components of each vector into account.
\item Visibility periods used $>$11: This criterion makes sure that the observation history allows a
well-conditioned adjustment problem (for a definition of the visibility periods concept see
Sect.~\ref{sec:accept}). Note that this criterion assures a degree of freedom larger than about
90 (and usually larger than 200) for each source solution.
\item Maximum semi-axis of the nine-dimensional error ellipsoid $<$100\,mas: This criterion
eliminates a variety of peculiar cases.
\item Parallax significance $\varpi/\sigma_\varpi>$20: This at first sight perhaps surprising
criterion was found experimentally, but it can also be motivated theoretically. It is highly
effective in eliminating spuriously large accelerations and jerks.
\end{itemize}
The resulting delivery of 14.23 million sources contains only about 0.4\% (roughly 60\,000)
cases with acceleration terms that are suspiciously large astrophysically. A solution was considered
to fall into this category if its solution implied a two-dimensional linear acceleration larger than
1.1\,au/year$^2$ over the 5.28-year ($T_{\rm DR4,astro}$) mission time range entering
\textit{Gaia} DR4.\footnote{The linear acceleration is the product of the angular (astrometric)
acceleration with the parallax-inferred distance of an object.}

For the 14~million 10p release candidate sources, AGIS delivered the full 10p astrometric
data, including the $10\times 10$ covariance matrices, to the non-single star team.
The further validation, refinement, and filtering of these sources is described in the paper
by \citetads{DR4-DPACP-216} on the DR4 astrometric binaries. In particular, for sources where a
Keplerian orbit could be derived, the 10p solution was superseded by an orbital fit directly to the
epoch astrometry.

\section{Results: astrometric properties of DR4}
\label{sec:results}

\subsection{Overview of the data}
\label{sec:overviewData}
\begin{figure}
\center
  \resizebox{\hsize}{!}{\includegraphics{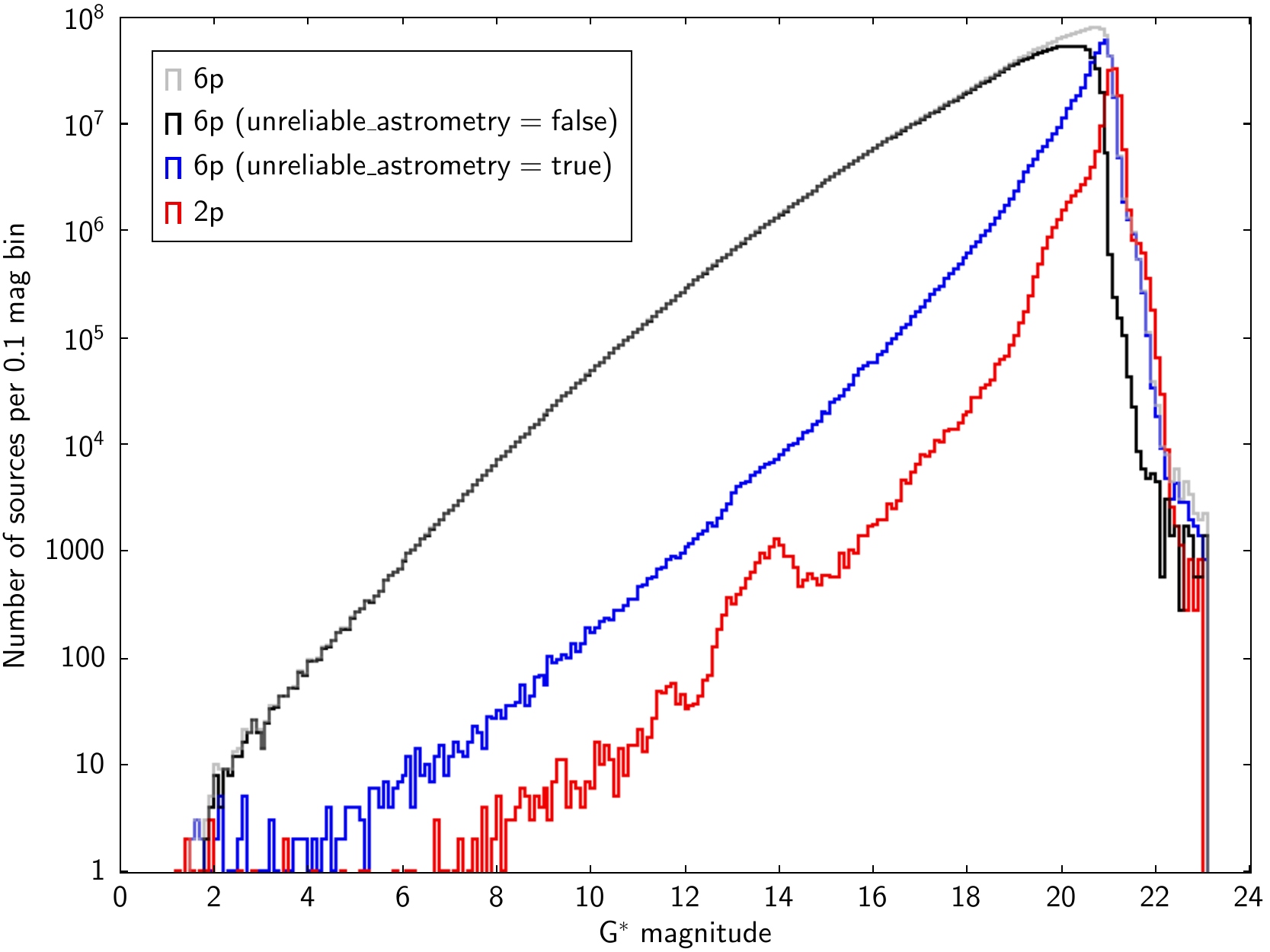}}
    \caption{Magnitude distribution of sources in \textit{Gaia} DR4 with high-confidence  astrometry.
	Grey and red histograms show the six- and two-parameter solutions. The
	six-parameter solutions are further divided into solutions with
	\gacs{unreliable\_astrometry} = true (blue) and false (black).}
    \label{fig:histVsG}
\end{figure}

\begin{table*}[t]
\caption{Statistics for 1835~million high-confidence  astrometry sources in \textit{Gaia} DR4
with six-parameter solutions ($\gacs{astrometric\_params}=95$).
\label{tab:statP6}}
\small   \setlength{\tabcolsep}{4.5pt}
\begin{tabular}{lrrrrrrrrrrl}
\hline\hline\noalign{\vspace{2pt}}
& \multicolumn{10}{c}{Value at $G^\ast=$} \\
Quantity & $9$--$12$& $13$ & $14$ & $15$ & $16$ & $17$ & $18$ & $19$ & $20$ & $21$ & Unit \\
\hline\noalign{\vspace{2pt}}
Percentage of sources with 6p solutions & 99.98& 99.95& 99.92& 99.98& 99.97& 99.94& 99.90& 99.75& 97.81& 69.30& \% \\
Median uncertainty in $\alpha$ at J2017.5 & 0.0067& 0.0070& 0.0100& 0.0150& 0.0239& 0.0398& 0.071& 0.141& 0.315& 1.549& mas \\
Median uncertainty in $\delta$ at J2017.5 & 0.0056& 0.0056& 0.0081& 0.0122& 0.0195& 0.0327& 0.058& 0.111& 0.243& 1.415& mas \\
Median uncertainty in $\varpi$ & 0.0084& 0.0086& 0.0123& 0.0188& 0.0301& 0.0503& 0.089& 0.171& 0.372& 1.956& mas \\
Median uncertainty in $\mu_{\alpha*}$ & 0.0046& 0.0048& 0.0067& 0.0101& 0.0161& 0.0268& 0.048& 0.096& 0.216& 1.024& mas~yr$^{-1}$ \\
Median uncertainty in $\mu_{\delta}$ & 0.0039& 0.0040& 0.0057& 0.0085& 0.0137& 0.0228& 0.040& 0.080& 0.176& 0.968& mas~yr$^{-1}$ \\
Median uncertainty in $\hat{\nu}_\text{eff}$ & 0.0014& 0.0016& 0.0024& 0.0037& 0.0059& 0.0099& 0.017& 0.032& 0.057& 0.083& $\mu$m$^{-1}$ \\
Median $z_\text{R}$ (\gacs{astrometric\_gof\_al}) & 0.928& 0.655& 0.436& 0.432& 0.431& 0.438& 0.409& 0.409& 0.378& 0.426&   \\
Median $u_\text{R}$ (\gacs{ruwe}) & 1.024& 1.017& 1.011& 1.011& 1.011& 1.011& 1.011& 1.011& 1.011& 1.024&   \\
Percentage of 6p with $z_\text{R}>2$ & 36.3& 33.0& 28.3& 25.2& 22.3& 21.1& 19.0& 17.5& 15.1& 16.4& \% \\
Median $\epsilon_\text{R}$ (\gacs{astrometric\_excess\_noise})\tablefootmark{a} & 0.157& 0.132& 0.142& 0.151& 0.186& 0.267& 0.425& 0.874& 2.034& 5.019& mas \\
Mean number of visibility periods used & 39.6& 39.0& 38.6& 38.4& 37.9& 37.4& 36.9& 35.3& 31.6& 12.7&   \\
Mean number FoV transits used & 85.3& 83.1& 82.5& 82.3& 81.3& 80.2& 79.0& 74.3& 64.1& 16.9&   \\
Mean number good observations AL & 748& 728& 721& 719& 710& 701& 690& 649& 559& 145&   \\
Mean fraction bad observations AL &  0.7&  0.7&  1.0&  1.0&  0.9&  0.8&  0.6&  0.4&  0.3&  0.8& \% \\
Median \gacs{ipd\_gof\_harmonic\_amplitude} & 0.161& 0.121& 0.077& 0.080& 0.082& 0.080& 0.078& 0.078& 0.078& 0.124&  \\
Mean \gacs{ipd\_frac\_multi\_peak} &  2.7&  2.9&  2.7&  2.8&  2.3&  2.1&  2.5&  3.4&  3.4&  1.8& \% \\
Mean \gacs{ipd\_frac\_odd\_win} &  0.0&  0.4&  0.6&  0.6&  0.7&  0.8&  1.3&  2.6&  4.7&  3.0& \% \\
Mean \gacs{ipd\_frac\_high\_gof} &  5.3&  3.2&  2.8&  8.0&  4.9&  6.9&  0.9&  0.6&  0.2&  0.2& \% \\
Percentage of 6p with unreliable astrometry &  0.4&  0.5&  0.5&  0.7&  1.0&  1.7&  3.0&  5.7& 16.0& 97.5& \% \\
\hline
\end{tabular}

\tablefoot{
\tablefoottext{a}{Median value for sources with significant $\epsilon_\text{R}$,
that is $z_\text{R}>2$.}
}
\end{table*}

\begin{table*}[t]
\caption{Statistics for 147~million high-confidence  astrometry sources in \textit{Gaia} DR4
with two-parameter solutions ($\gacs{astrometric\_params}=3$).
\label{tab:statP2}}
\small   \setlength{\tabcolsep}{6pt}
\begin{tabular}{lrrrrrrrrrrl}
\hline\hline\noalign{\vspace{2pt}}
& \multicolumn{10}{c}{Value at $G^\ast=$} \\
Quantity & $9$--$12$& $13$ & $14$ & $15$ & $16$ & $17$ & $18$ & $19$ & $20$ & $21$ & Unit \\
\hline\noalign{\vspace{2pt}}
Percentage of sources with 2p solutions &  0.02&  0.05&  0.08&  0.02&  0.03&  0.06&  0.10&  0.25&  2.19& 30.70& \% \\
Median uncertainty in $\alpha$ at J2017.5 & 18.93& 22.10& 23.75& 16.63& 17.59&  9.82&  7.61&  6.61&  4.03&  6.41& mas \\
Median uncertainty in $\delta$ at J2017.5 & 22.36& 28.76& 27.96& 15.75& 12.89&  7.26&  4.76&  3.58&  1.65&  4.15& mas \\
Mean number of visibility periods used &  5.9&  5.6&  5.4&  7.1&  7.5&  6.7&  6.6&  6.8&  6.1&  5.8&   \\
Mean number FoV transits used &  8.2&  8.3&  8.0& 11.4& 11.9& 10.6& 11.5& 13.0&  9.0&  7.9&   \\
Mean number good observations AL & 68& 71& 68& 98& 103& 92& 100& 113& 78& 67&   \\
Mean fraction bad observations AL &  1.0&  1.3&  1.4&  1.4&  2.0&  1.3&  1.1&  1.1&  0.7&  0.8& \% \\
Median \gacs{ipd\_gof\_harmonic\_amplitude} & 2.295& 6.905& 5.158& 3.475& 2.894& 2.364& 2.147& 1.889& 0.834& 0.301&  \\
Mean \gacs{ipd\_frac\_multi\_peak} & 18.9& 16.3& 12.1& 55.5& 52.5& 42.4& 35.6& 29.8& 18.9&  1.5& \% \\
Mean \gacs{ipd\_frac\_odd\_win} & 11.4& 10.6&  8.6& 34.5& 26.8& 22.4& 22.3& 24.7& 16.1&  6.9& \% \\
Mean \gacs{ipd\_frac\_high\_gof} & 27.0&  8.0&  7.8& 32.2& 41.6& 50.3& 17.7&  7.8&  1.5&  0.3& \% \\
\hline
\end{tabular}
\end{table*}

This section gives a statistical overview of the properties of the high-confidence subset
of the secondary solutions in \textit{Gaia} DR4, that is the 1\,982\,430\,065 sources
with $\gacs{astro\_pipeline}=3$ and $\gacs{quality\_flag}=0$ in the
\gacs{all\_source\_astrometry} (ASA) table (Sect.~\ref{sec:sec}).  For brevity we refer to
this sample as the `high-confidence  astrometry' of the DR4 results, as it constitutes a minimally
quality-filtered output of the core astrometry processing pipeline (IDU-AGIS).
The 2.72~billion converged secondary solutions described in Sect.~4.3
comprise 1.855~billion six-parameter solutions with full astrometry and 865~million
two-parameter solutions, whereas the high-confidence astrometry sample
considered here contains 1.835~billion and 147~million of these, respectively.
For statistical purposes we also need the mean $G$ magnitude for the core astrometry
sources. While they all have an entry in \gacs{gaiadr4.all\_source\_photometry}
(ASP), it does not always contain a mean $G$ magnitude from the PhotPipe processing,
and when present it is sometimes flagged as unreliable. On the other hand, ASP always
has an approximate value \gacs{raw\_g\_mean\_mag\_all} derived by IDU. We define
here an average magnitude designated $G^\ast$, equal to \gacs{phot\_g\_mean\_mag}
for the 99.4\% of high-confidence astrometry sources where this quantity is available in ASP with
$\gacs{unreliable\_g}=\text{false}$, and equal to \gacs{raw\_g\_mean\_mag\_all}
for remaining sources.

It should be noted that some of the solutions in the high-confidence  astrometry subset
are superseded in the \gacs{gaia\_source} table by alternative (and
presumably better) astrometry from other processing modules, such as the
non-single star analysis \citepads{DR4-DPACP-216}, the source environment
analysis \citepads{DR4-DPACP-283} and the astrometric treatment
by the crowded-field system \citepads{DR4-DPACP-204};
the reader is referred to the separate publications for a description of these
alternative solutions.

The high-confidence  astrometry sample consists of 1\,835\,244\,762 sources
with full astrometry (six-parameter solutions including parallax, proper motion, and
pseudocolour) and 147\,185\,303 sources with only positions (two-parameter
solutions). Of the six-parameter solutions, 439\,906\,205 (23.97\%) have the
flag \gacs{unreliable\_astrometry} set to `true'. The distribution of $G^\ast$ for
the various samples is shown in Fig.~\ref{fig:histVsG}. The two-parameter solutions
and the unreliable six-parameter solutions are mostly faint. Their median $G^\ast$
is 21.1 and 20.9, respectively, whereas 95\% of the six-parameter solutions have
$G^\ast<21.0$.
Tables~\ref{tab:statP6} and \ref{tab:statP2} give summary statistics for the six- and
two-parameter solutions as functions of the $G^\ast$ magnitude. To facilitate a
comparison with previous releases, the quantities considered are essentially the
same as in Tables~4--6 of the DR3 astrometry paper \citepads{2021A&A...649A...2L} but
with the following notable differences:
\begin{itemize}
\item DR4 contains no five-parameter solutions, because the pseudocolour
($\hat{\nu}_\text{eff}$) is now
always estimated along with the five astrometric parameters.
\item The reference epoch is J2017.5 (TCB), that is 1.5~yr later than for DR3.
\item  The GoF statistics \gacs{astrometric\_gof\_al}, \gacs{ruwe}, and
\gacs{astrometric\_excess\_noise} have been rescaled (see Appendix~\ref{sec:statSol})
to reflect better the actual quality of the fit to the standard source model.
\item No field called \gacs{astrometric\_excess\_noise\_sig} is included in DR4.
The significance of the source excess noise is instead given by \gacs{astrometric\_gof\_al}
(see Appendix~\ref{sec:statSol}).
\item \gacs{ipd\_frac\_high\_gof} is new in DR4. It gives the fraction of windows
(expressed as a percentage from 0 to 100) having a bad IPD GoF, although the IPD
was successful and did not detect any secondary peak. It is computed using all
transits for which the IPD was successful. A high percentage could indicate an
extended object, unresolved but elongated double-star image, or similar.
\item \gacs{unreliable\_astrometry} is new in DR4 (Sect.~\ref{sec:potentially_unreliable}).
This flag is undefined for two-parameter solutions, and the fraction of sources for which
it is set to \gacs{true} is therefore only given for the six-parameter solutions.
\end{itemize}
The statistics in Tables~\ref{tab:statP6} and \ref{tab:statP2} were computed using
all 2.9~million sources with $9\le G^\ast\le 12$~mag for the first data column,
and for subsequent columns $G^\ast=13\pm 0.1$, $14\pm 0.04$, $15\pm 0.02$,
$16\pm 0.01$, $17\pm 0.005$, $18\pm 0.003$, $19\pm 0.002$, $20\pm 0.001$,
and $21\pm 0.001$, each selection yielding 1.0 to 1.5~million sources.
Median values are given for quantities with open-ended distributions, whereas
mean values are preferred for other quantities.

\subsection{Angular resolution}
\label{sec:resolution}
\begin{figure*}
\sidecaption
  \includegraphics[width=12cm]{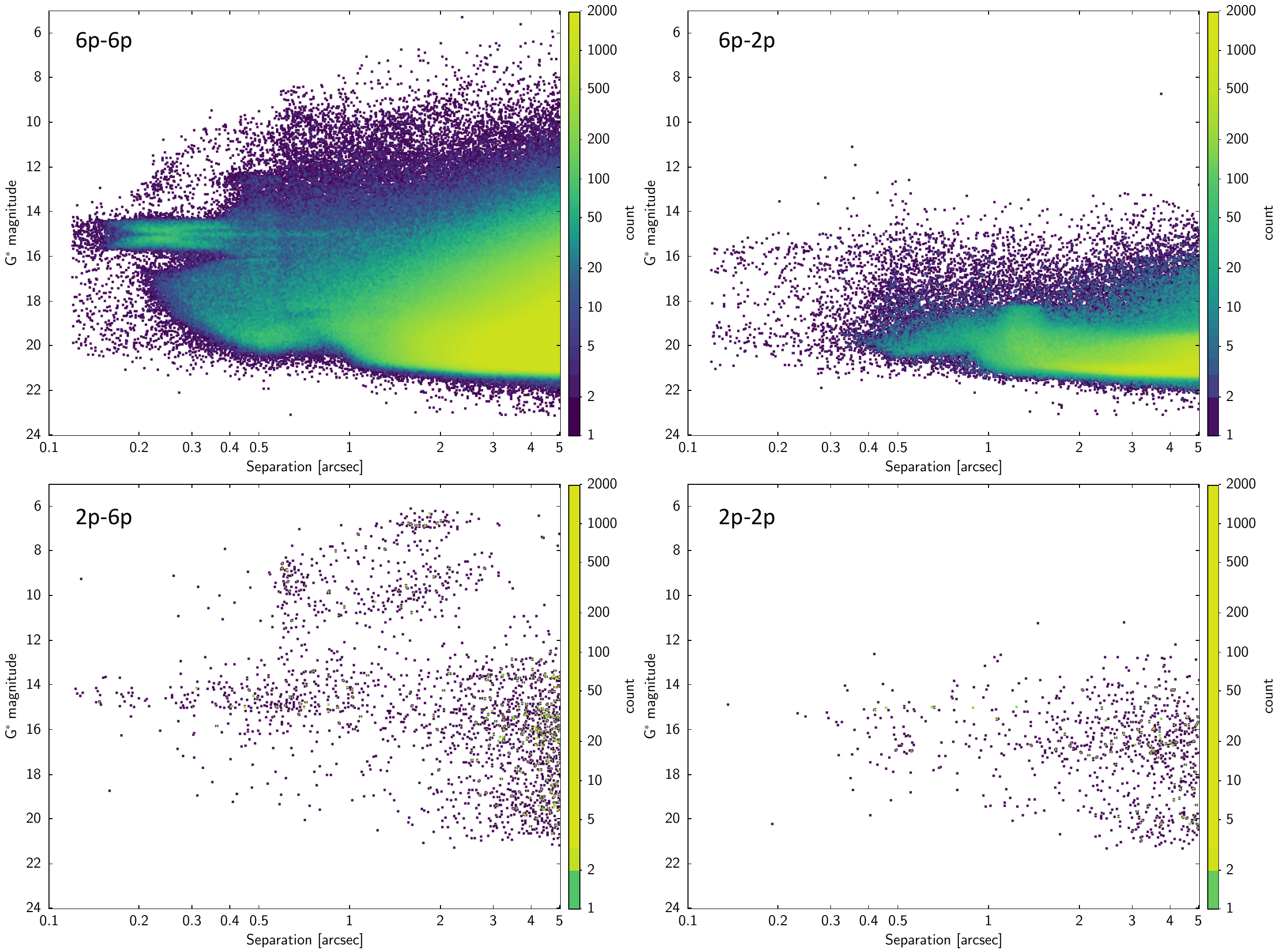}
  \caption{Neighbourhood of 15th magnitude high-confidence astrometry sources in \textit{Gaia} DR4.
    Top panels: Neighbourhood of sources with six-parameter solutions.
    Bottom panels: Neighbourhood of sources with two-parameter solutions.
    Left panels: Neighbours with six-parameter solutions.
    Right panels: Neighbours with two-parameter solutions.
    Note: This plot uses $G^*$.
  \label{fig:resGast15}}
\end{figure*}

Resolution here refers to the minimum angular separation between distinct sources
in \textit{Gaia} DR4, both of which have high-confidence  astrometry solutions as defined above.
In a given situation,
the effective resolution depends on many different factors
such as the magnitudes of the sources, their relative orientation on the sky, and the
kinds of solutions involved (with six or two parameters). The complex situation
is illustrated in Fig.~\ref{fig:resGast15}, which shows all sources with high-confidence  astrometry
within 5~arcsec of any one of the 2.79~million high-confidence  astrometry sources in DR4
with $14.95<G^\ast<15.05$~mag.
The four panels show the different distributions of the
separation and magnitude of the neighbour depending on the kind of solutions.
For example, the panel labelled 6p-2p (top right) shows the two-parameter solutions
in the neighbourhood of the six-parameter solutions with $G^\ast=15\pm 0.05$~mag.

Comparison with the corresponding diagrams for
\textit{Gaia} DR3 (Fig.~6 in \citeads{2021A&A...649A...2L}) shows that in DR4
there are many more neighbours at separation 0.15--0.6~arcsec. In most of
these pairs both sources have full astrometry, as shown in the 6p-6p panel of
Fig.~\ref{fig:resGast15}. The minimum separation is 0.12~arcsec. The higher
resolution achieved in DR4 is mainly a result of several improvements in the
IDU tasks (Sect.~\ref{sec:tasks}), in particular the DIPD.

Some features of the distribution of 6p-6p pairs in Fig.~\ref{fig:resGast15} have an
astrophysical explanation, in particular at small separations ($\lesssim 1$~arcsec)
where the physical pairs dominate. This includes the relatively flat distribution in
$\log(\text{separation})$ between $\sim\,$0.2 and 0.8~arcsec ({\"O}pik's law; \citeads{1924PKUJ...25E...1O}) and the enhanced number of equal-magnitude
pairs most clearly seen for separations 0.3--1~arcsec
(\citeads{2007A&A...463..683S}; \citeads{2019MNRAS.489.5822E}).
Many structures seen in the plots, especially for separations $\lesssim\,$1.2~arcsec,
can be related to the LSF width, the sizes of the observation windows, and other
factors governing the observability of close pairs. At greater separations the
distribution mainly reflects the overall distribution of high-confidence  astrometry sources in
\textit{Gaia} DR4.

\subsection{Goodness-of-fit statistics}
\label{sec:gof}
\begin{figure*}
\sidecaption
  \includegraphics[width=12cm]{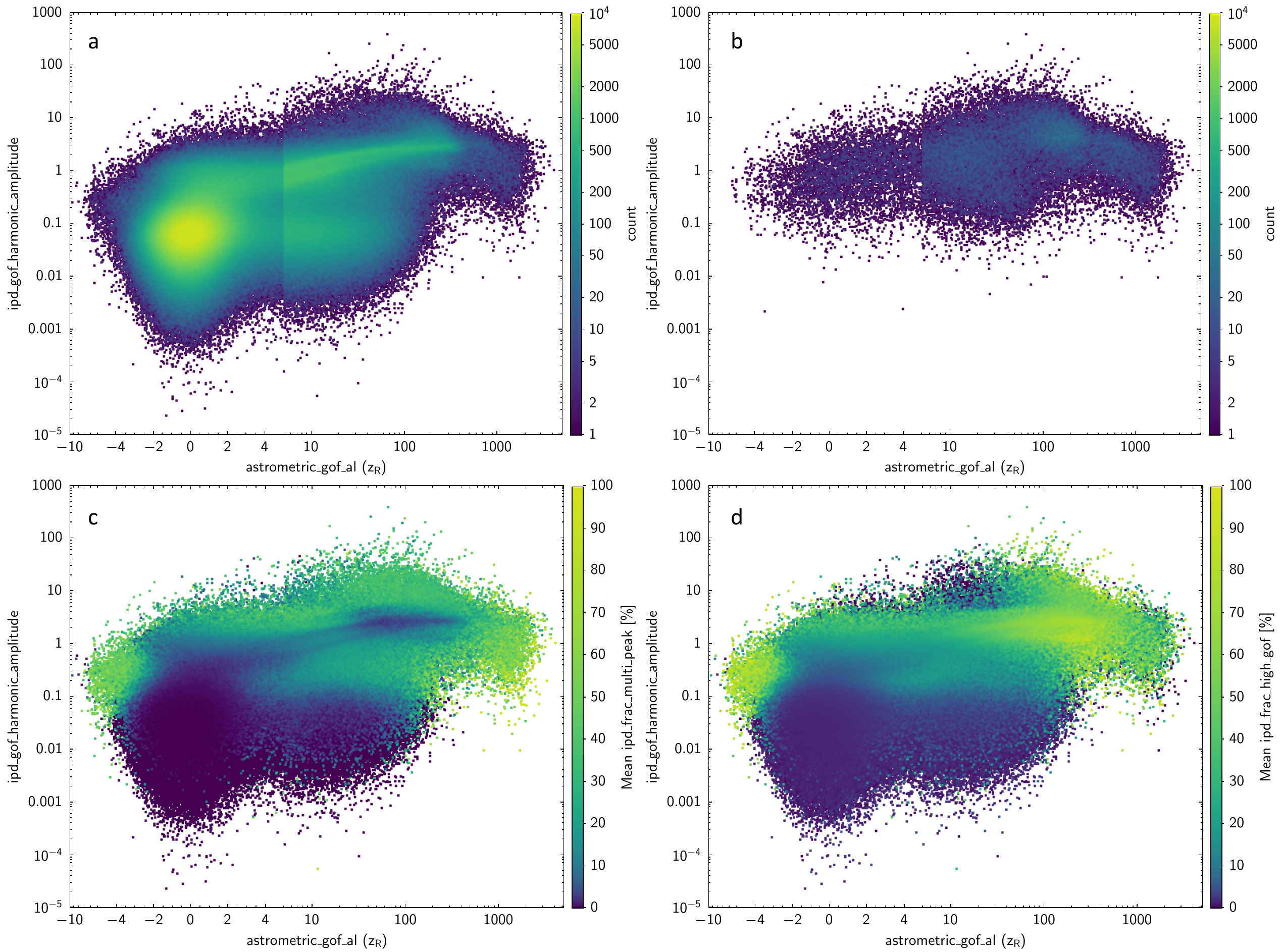}
  \caption{Goodness-of-fit statistics for 15th magnitude high-confidence  astrometry sources
  with six-parameter solutions in \textit{Gaia} DR4.
    (a) Joint distribution of \gacs{astrometric\_gof\_al} ($z_\text{R}$) and
    \gacs{ipd\_gof\_harmonic\_amplitude}.
    (b) Subset of the six-parameter solutions that are flagged
    $\gacs{unreliable\_astrometry}=\text{true}$.
    (c) Same as panel a but colour-coded by \gacs{ipd\_frac\_multi\_peak}.
    (d) Same as panel a but colour-coded by \gacs{ipd\_frac\_high\_gof}.
    The horizontal axis uses a symmetric logarithmic scale, which is linear for
    $-5\le z_\text{R}\le 5$ and logarithmic for greater positive and negative values.
    The apparent discontinuity in the top panels at $z_\text{R}=5$ is created by the
    abrupt transition between the linear and logarithmic regimes.
  \label{fig:gof}}
\end{figure*}

Several statistics in Tables~\ref{tab:statP6} and \ref{tab:statP2} quantify the
goodness-of-fit of the standard astrometric (single-star) model to the
observations. They are derived either at the image parameter determination level
(\gacs{ipd\_*}) or in the astrometric solution ($z_\text{R}$, $u_\text{R}$,
$\epsilon_\text{R}$, and fraction of bad observations AL). As they are at least
partially sensitive to different kinds of model discrepancies, it is not possible
to give a unique recipe for what constitutes a `good' and a `bad' fit. The
complex relationships between the different statistics are illustrated in
Fig.~\ref{fig:gof} showing the distribution of six-parameter high-confidence  astrometry
sources with $14.9\le G^\ast\le 15.1$ against selected goodness-of-fit statistics.
On the horizontal axis we have \gacs{astrometric\_gof\_al}, also designated
$z_\text{R}$ (see Appendix~\ref{sec:statSol}):
this is the Gaussianised goodness-of-fit of the astrometric solution,
expected to follow a unit normal distribution ${\cal N}(0,1)$ if the AL centroid
position is adequately modelled by the standard astrometric source model
(Sect.~\ref{sec:source}). High positive values of $z_\text{R}$ therefore indicate
either a non-linear proper motion (for an astrometric binary or similar), or
that the centroid position derived in IDU corresponds to different locations
depending, for example, on the position angle of scan. On the vertical axis we
have \gacs{ipd\_gof\_harmonic\_amplitude}, which is only sensitive to intrinsic
properties of the AL image profile, in particular a variation of the AL image
width or skewness with the scan direction. High values of this statistic
indicate an elongated or asymmetric image.

Panel a of Fig.~\ref{fig:gof} shows the general distribution of six-parameter
solutions in the \gacs{ipd\_gof\_harmonic\_amplitude} versus $z_\text{R}$ plane.
The dominant feature is the yellow blob in the left part of the diagram. This
corresponds to solutions that are well-behaved both astrometrically and at
the image level: $z_\text{R}$ is approximately unit normal,
and \gacs{ipd\_gof\_harmonic\_amplitude} is approximately log-normal with
standard deviation $\simeq 0.3$~dex around the geometric mean $\simeq 0.066$
(note that these values may only apply to 15th magnitude). Two more features
are strikingly visible in the diagram. First, there is a horizontal extension of the
main blob towards large positive values of $z_\text{R}$, in which
\gacs{ipd\_gof\_harmonic\_amplitude} remains approximately log-normal
around $\simeq 0.066$. This extension is most likely produced by astrometric
binaries that are completely point-like in the observation window, either
because they are unresolved, fully resolved, or with an invisible companion.
Secondly, for all values of $z_\text{R}$ there is an excess of sources with
\gacs{ipd\_gof\_harmonic\_amplitude} higher than extrapolated from
the log-normal distribution, and increasing with $z_\text{R}$ for
$z_\text{R}\gtrsim 5$. This feature may be produced by the elongated
images of partially resolved binaries. Depending on the detailed characteristics
of the binary, the AL centroid position is sometimes well modelled by the standard
astrometric model, resulting in small $z_\text{R}$. Panel b shows
that the solutions flagged \gacs{unreliable\_astrometry} nearly always have
higher-than-average values of \gacs{ipd\_gof\_harmonic\_amplitude}, and
usually large $z_\text{R}$ as well.

Figure~\ref{fig:gof} (panels c and d) shows that
\gacs{ipd\_frac\_multi\_peak} and \gacs{ipd\_frac\_high\_gof} could provide
additional, and mutually complementary information about the solutions
with significant \gacs{ipd\_gof\_harmonic\_amplitude}. The interpretation of
the various regimes is however far from obvious and will not be attempted here.
The generally high values of \gacs{ipd\_frac\_multi\_peak} and
\gacs{ipd\_frac\_high\_gof} obtained for quite a number of solutions with
$z_\text{R}\lesssim -2$ is surprising, and could indicate an unrecognised
problem with the calculation of $z_\text{R}$.

\subsection{Formal uncertainties}
\label{sec:form}
\begin{figure*}[t]
\centering
  \includegraphics[width=\hsize]{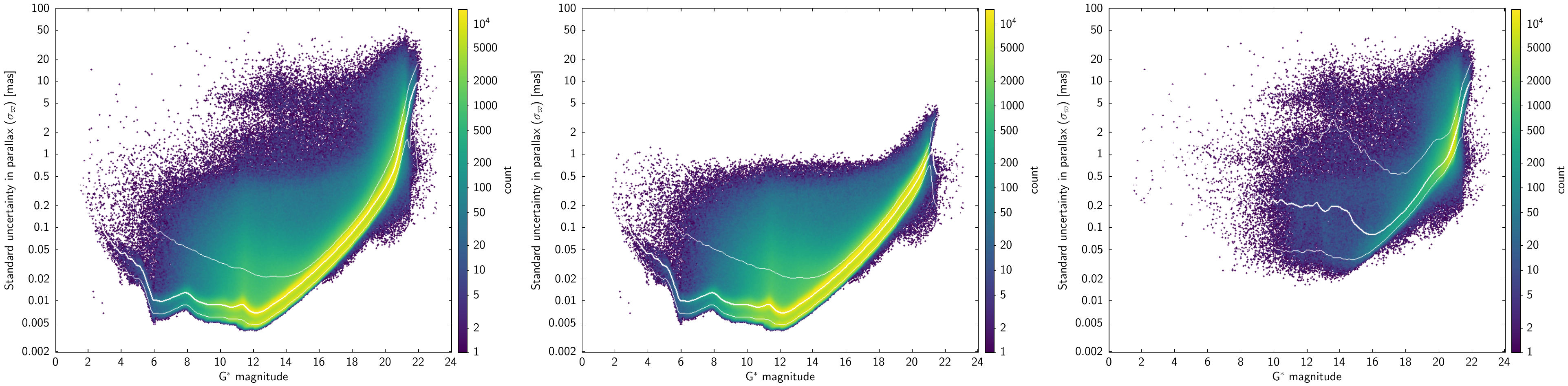}
  \caption{Uncertainty in parallax versus magnitude.
  Left: Representative sample of six-parameter solutions.
  Middle: Subset of the sample having $\gacs{unreliable\_astrometry}=\text{false}$.
  Right: Subset of the sample having $\gacs{unreliable\_astrometry}=\text{true}$.
  The white curves show the 10th, 50th, and 90th percentiles of the distribution at a
  given magnitude, smoothed by a Gaussian of standard width 0.1~mag.}
  \label{fig:plxEvsG}
\end{figure*}

\begin{figure*}
\centering
  \includegraphics[width=\hsize]{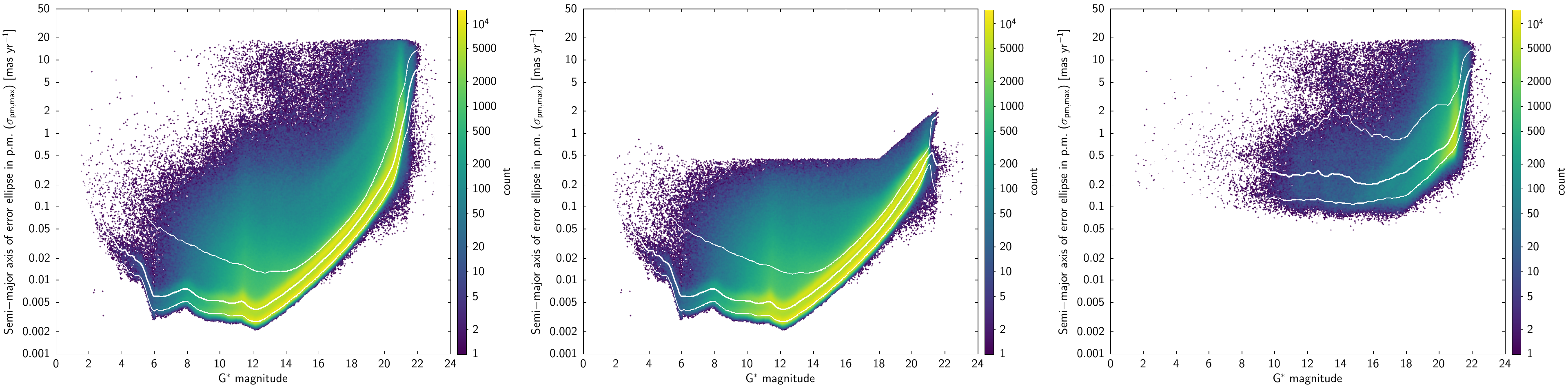}
  \caption{Semi-major axis of the error ellipse in proper motion.
  Left: A representative sample of six-parameter solutions.
  Middle: Subset of the sample having $\gacs{unreliable\_astrometry}=\text{false}$.
  Right: Subset of the sample having $\gacs{unreliable\_astrometry}=\text{true}$.
  The white curves show the 10th, 50th, and 90th percentiles of the distribution at a
  given magnitude, smoothed by a Gaussian of standard width 0.1~mag.}
  \label{fig:pmEvsG}
\end{figure*}

Figures~\ref{fig:plxEvsG} and \ref{fig:pmEvsG} show the formal uncertainties in parallax
and proper motion for a representative sample of the high-confidence  astrometry sources with
six-parameter solutions. (To construct the plots, all such sources with $G^\ast<11.5$ were
extracted, plus a geometrically decreasing random fraction of the fainter sources,
yielding a roughly constant number of sources per magnitude interval down to
$G^\ast=19.5$;
thereafter a constant fraction 0.358\% of the sources are plotted.) In the middle
and right panels the sample is split according to the flag \gacs{unreliable\_astrometry}.
As expected from the definition of this flag (Sect.~\ref{sec:potentially_unreliable}), the
solutions with $\gacs{unreliable\_astrometry}=\text{false}$ (middle diagrams) have an
upper bound on their uncertainties, set by the condition on $\sigma_\text{5d,max}$;
however, many solutions below the boundary have the flag set to true for other reasons,
typically because the number of visibility periods is $\lesssim 20$.

A surprising feature in Figs.~\ref{fig:plxEvsG} and \ref{fig:pmEvsG} is the group
of four sources in the lower left corner of the left and middle diagrams, for which the
uncertainties are an order of magnitude smaller than typically found for their magnitudes.
They are
\begin{itemize}
\item \gdr4~205499655244862208 ($\epsilon$~Aur),
\item \gdr4~1823067317718285440 ($\gamma$~Sge),
\item \gdr4~4049506483413484672 ($\delta$~Sgr), and
\item \gdr4~6227443304915069056 ($\sigma$~Lib).
\end{itemize}
Remarkably, they are the four brightest sources in the primary solution of AGIS
(Sect.~\ref{sec:prim}), with magnitudes in the range from 2.31 to 2.90~mag,
and the only primary sources in the brightest magnitude bin ($G<3.0$) used for
the determination of the calibration excess noise (Sect.~\ref{sec:excess_noise}).
As a result, most of the time/FoV/CCD combinations in this magnitude bin only
contain one observation, namely of one of these sources, and the calibration
excess noise is then set to the absolute value of the corresponding AL residual.
The end result of this over-fitting of the calibration excess noise is not too bad
for the astrometric parameters, as it effectively means that they are estimated by
$L_1$-norm minimisation instead of the intended $L_2$-norm minimisation
(least-squares method), but still using all the available AL observations; however,
it makes the standard uncertainties and the AL goodness-of-fit
(\gacs{astrometric\_gof\_al} and \gacs{ruwe}) much too small. Improved solutions
for the four sources may be computed from the epoch astrometry.

\begin{figure}
\centering
  \includegraphics[width=0.8\hsize]{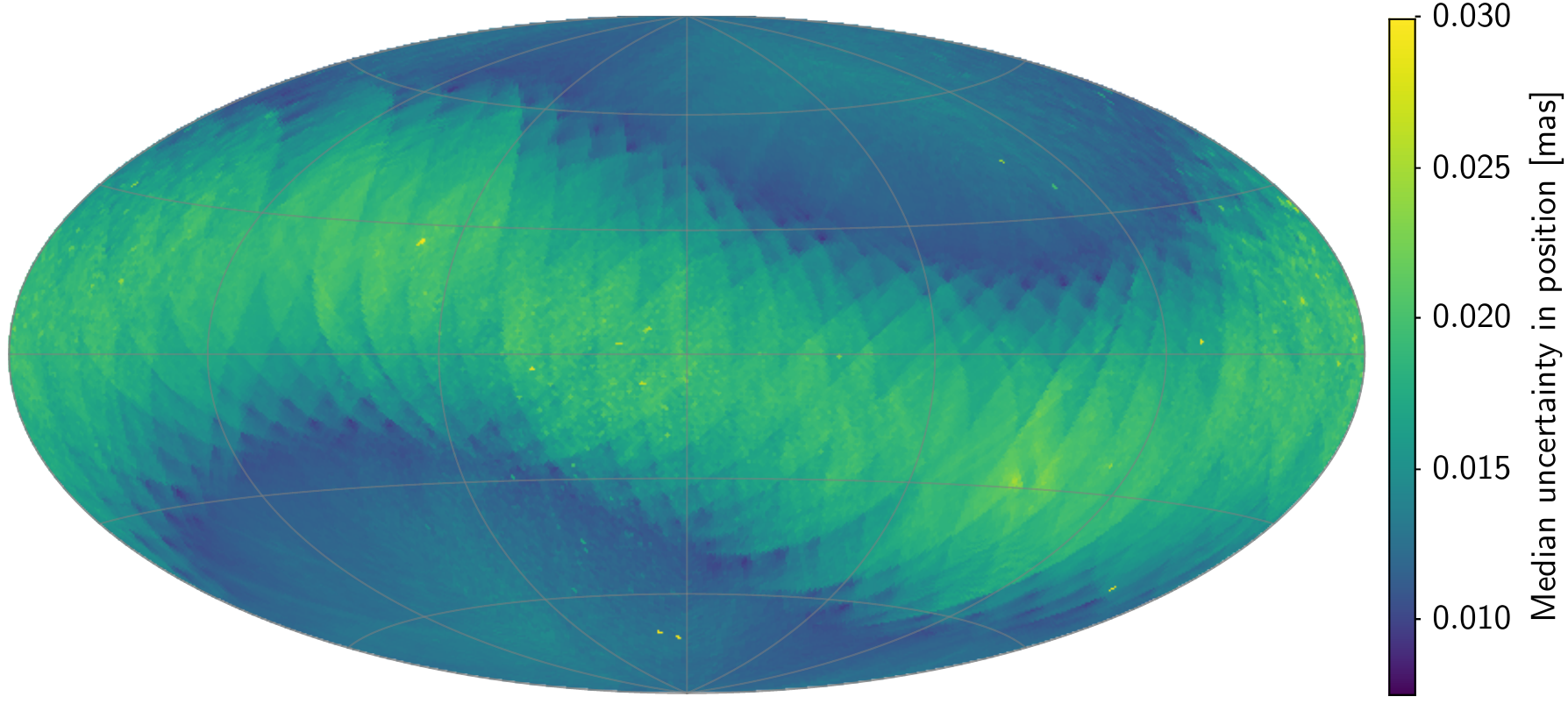}
  \includegraphics[width=0.8\hsize]{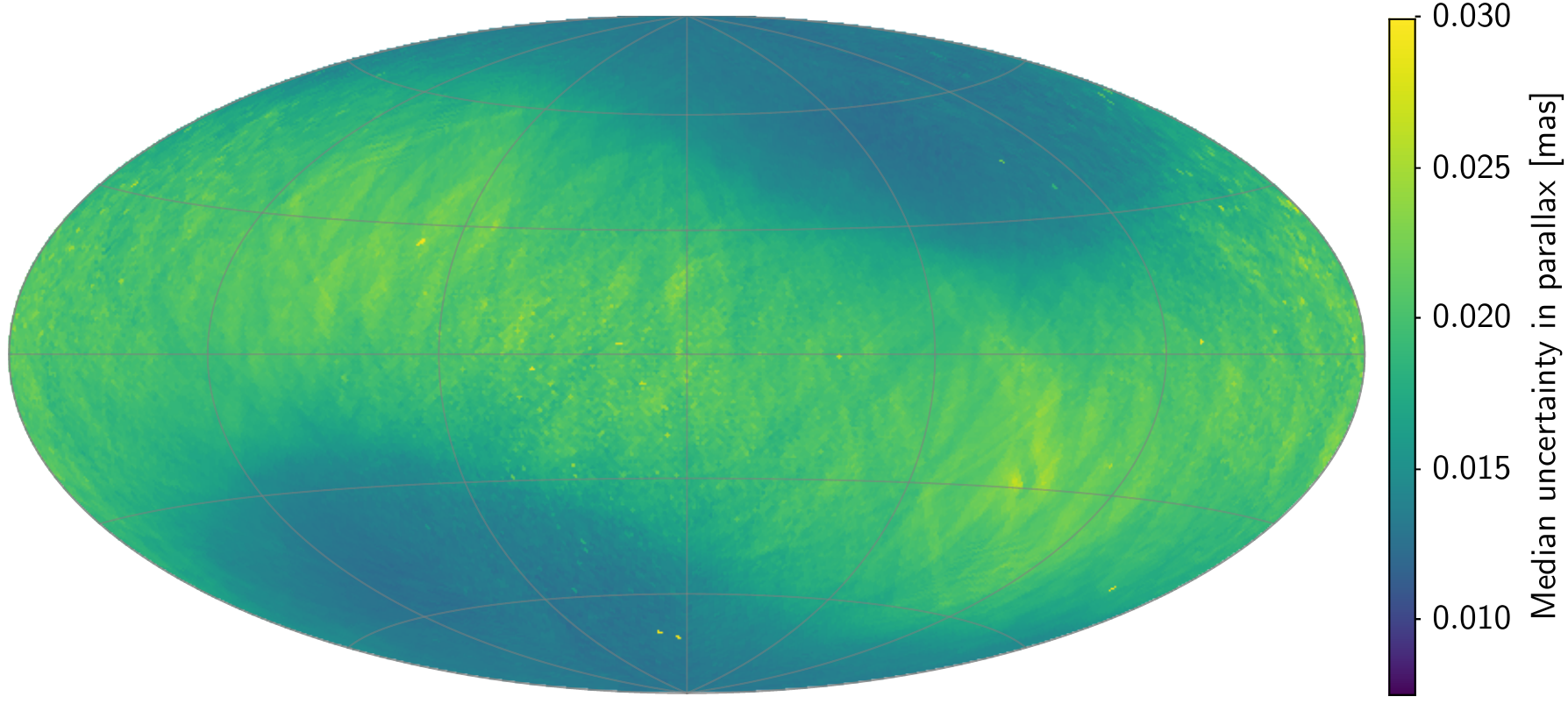}
  \includegraphics[width=0.8\hsize]{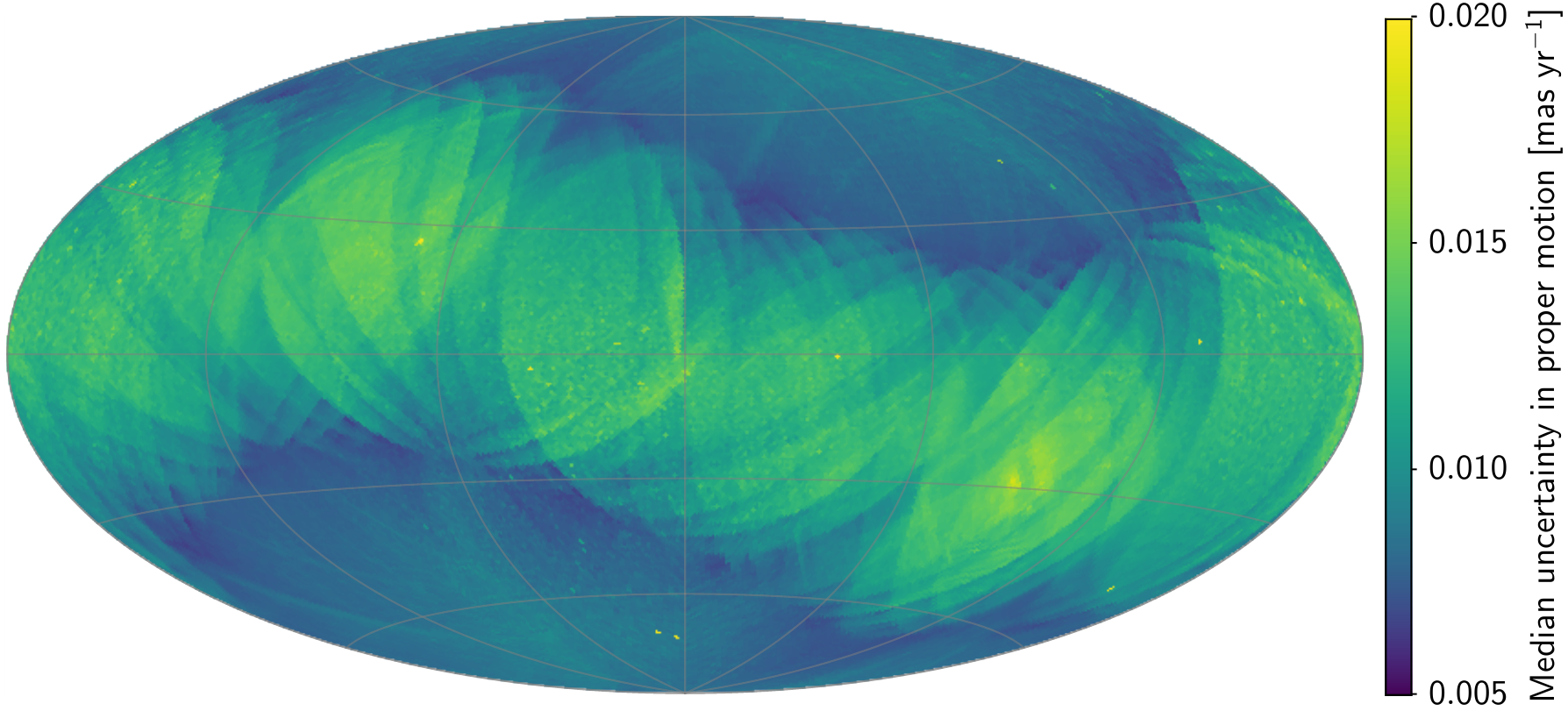}
  \caption{Formal uncertainties at $G^\ast\simeq 15$ for sources with a
  six-parameter solution in DR4.
    Top: Semi-major axis of the error ellipse in position at epoch J2017.5.
    Middle: Standard deviation in parallax.
    Bottom: Semi-major axis of the error ellipse in proper motion.
    These and all other full-sky maps in the paper use a Hammer--Aitoff
    projection in equatorial (ICRS) coordinates, with $\alpha=\delta=0$ at the
    centre, north up, and $\alpha$ increasing from right to left.}
  \label{fig:mapsUnc}
\end{figure}

\begin{figure}
\centering
  \includegraphics[width=0.8\hsize]{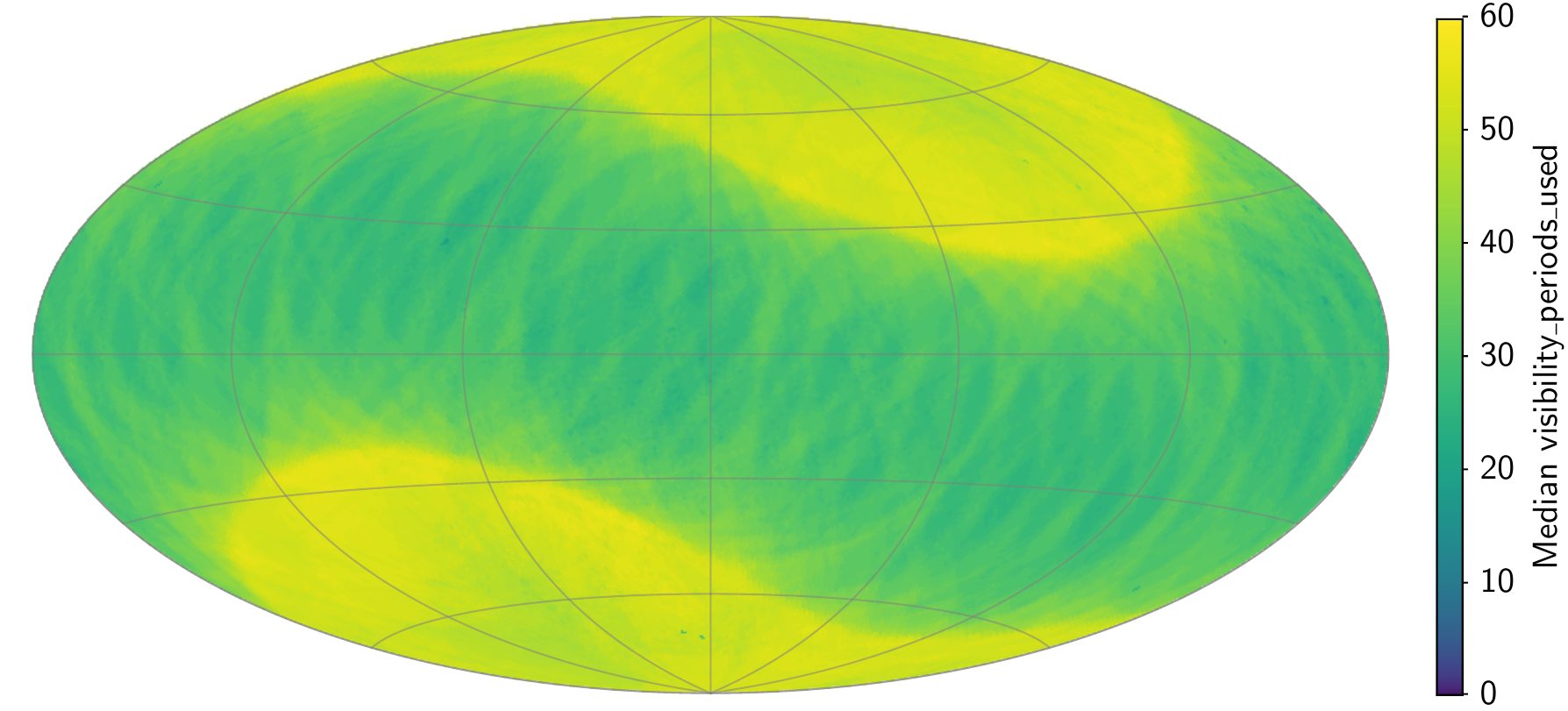}
  \includegraphics[width=0.8\hsize]{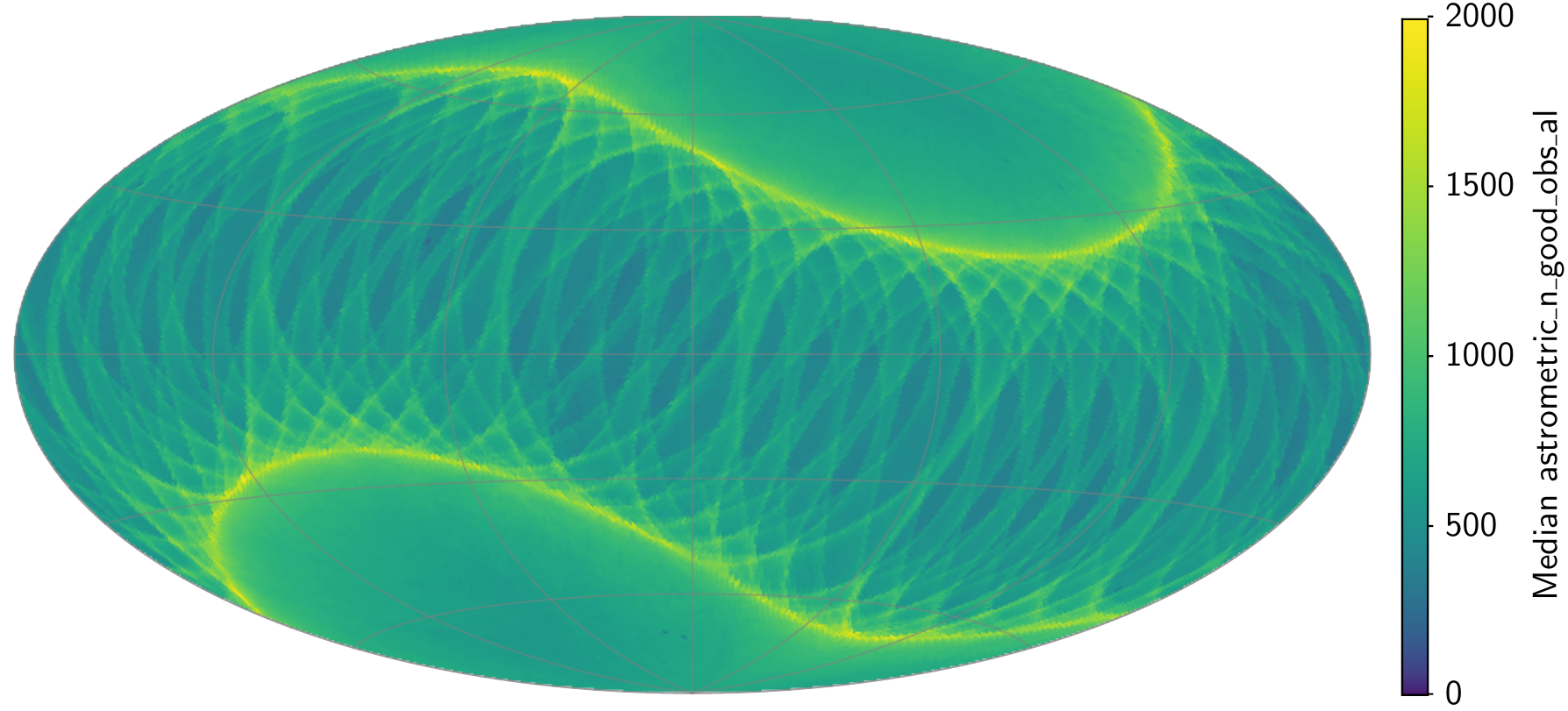}
  \includegraphics[width=0.8\hsize]{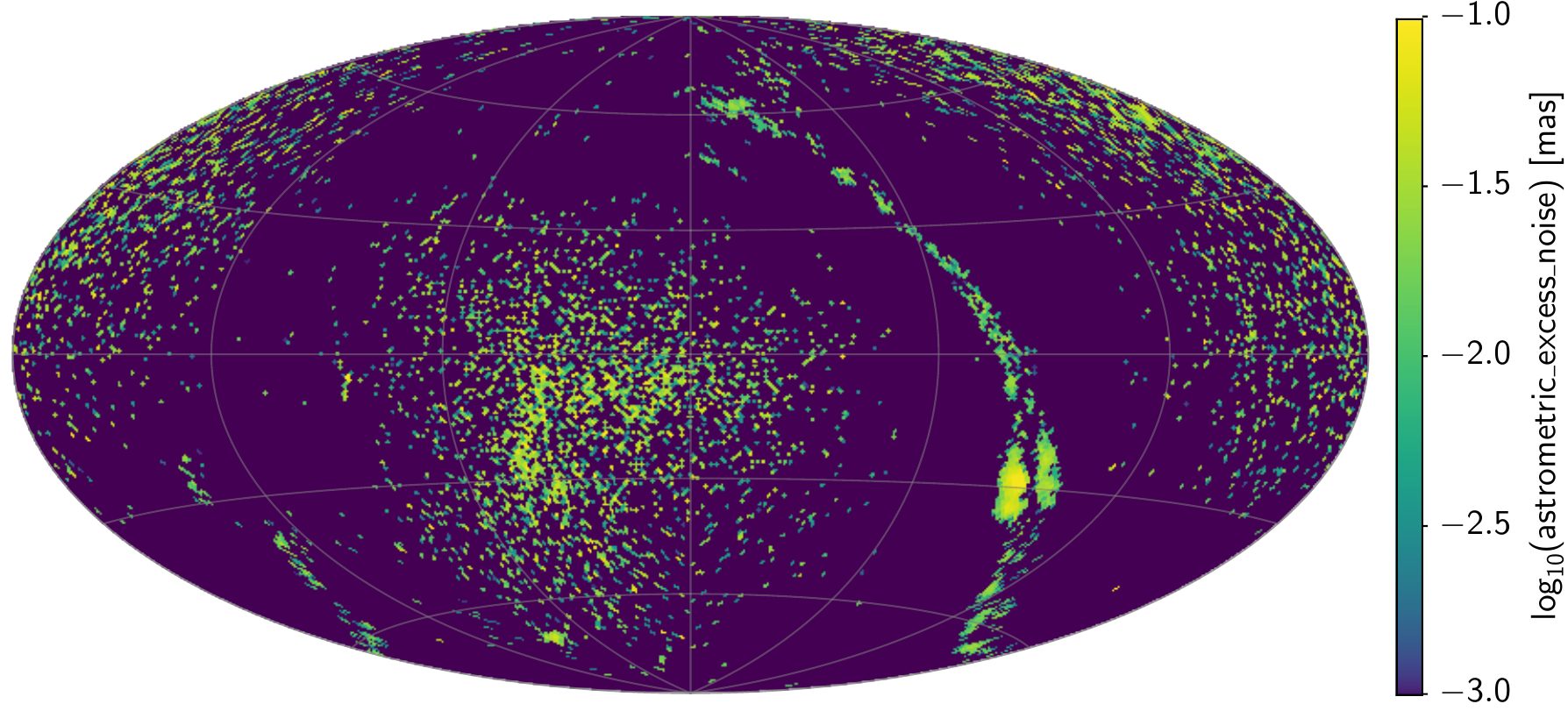}
  \caption{Selected observation statistics at $G^\ast\simeq 15$ for sources with
    a six-parameter solution in DR4.
    Top: Number of visibility periods used.
    Middle: Number of good CCD observations AL. (The number of FoV
    transits used in the solution looks very similar. The numbers are smaller by a factor of nine.)
    Bottom: Median of $\log_{10}[\max(0.001,\,\gacs{astrometric\_excess\_noise})]$.}
  \label{fig:mapsVpu}
\end{figure}

The sky distributions of the formal uncertainties and selected observation statistics at $G^\ast\simeq 15$ are shown in Figs.~\ref{fig:mapsUnc} and~\ref{fig:mapsVpu}, respectively. As has been the case in all previous \textit{Gaia} data releases, the formal uncertainties
of the astrometric parameters in \gdr4 are generally underestimated by a moderate factor,
usually in the range 1.05 to 1.3.
This is most directly seen from the distribution of quasar parallaxes, but also (at brighter
magnitudes) from the distribution of the parallax differences in binaries and clusters
\citepads{DR4-DPACP-207}.
In various astrophysical applications of the data, this
deficiency (if not ignored) is typically accounted for by applying a multiplicative factor
(inflation factor) on the uncertainties, or sometimes by quadratically adding some constant
uncertainty, or by a combination of both. It is not possible to give a general prescription for
such a procedure, but users should be aware of the possible need for it.

\subsection{Systematic errors}
\label{sec:systematic-errors}

\label{sec:syst}
\begin{figure}
\centering
  \includegraphics[width=\hsize]{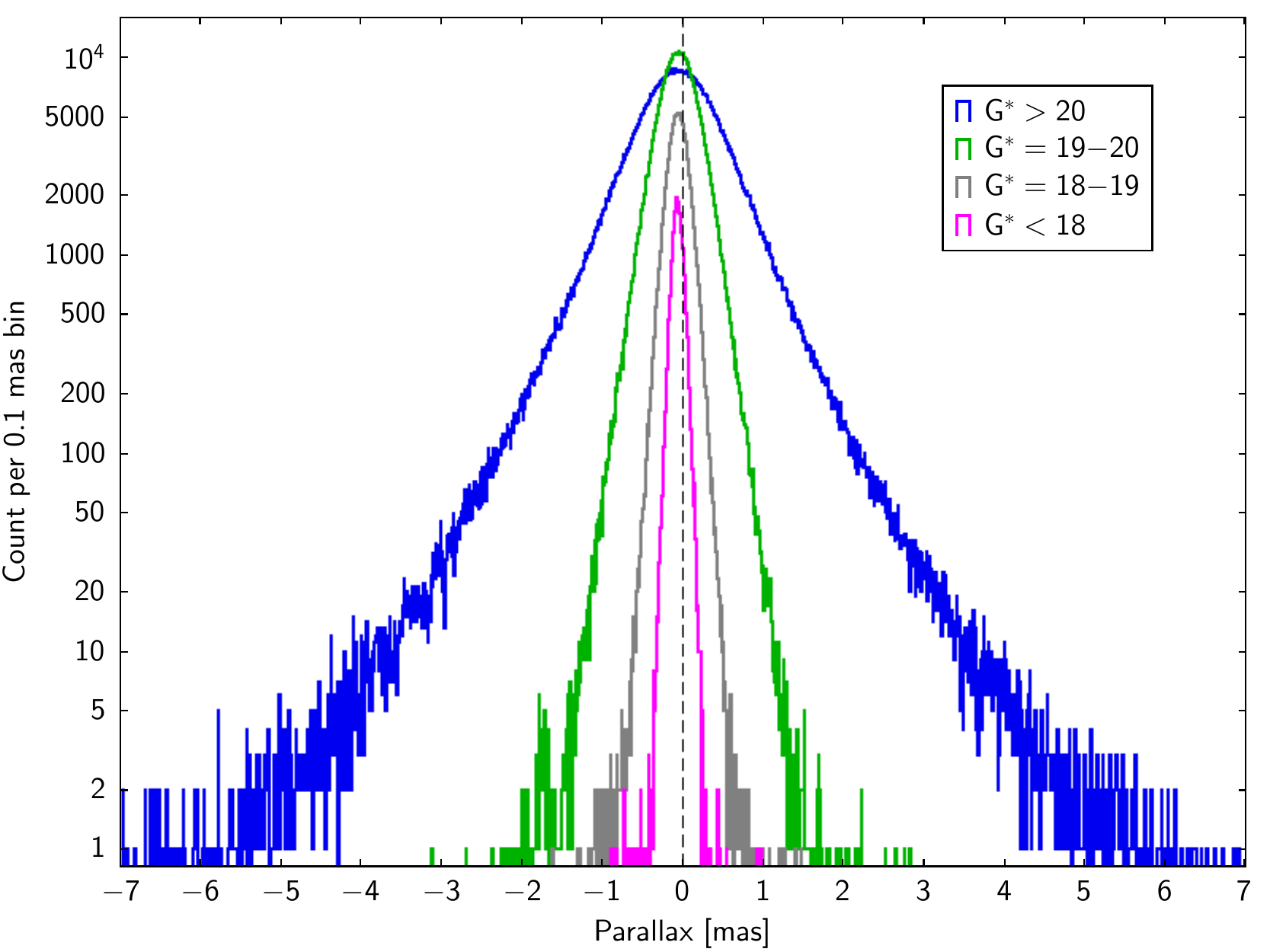}
  \caption{Distribution of parallaxes for 1.88~million CRF4 sources (quasars).
  Forty-five sources fall outside the plotted interval; all of them are fainter than
  $G^\ast=20.5$. The dashed vertical line is at zero parallax.}
  \label{fig:histCRF4Plx}
\end{figure}

\begin{figure*}
\centering
  \includegraphics[width=0.90\hsize]{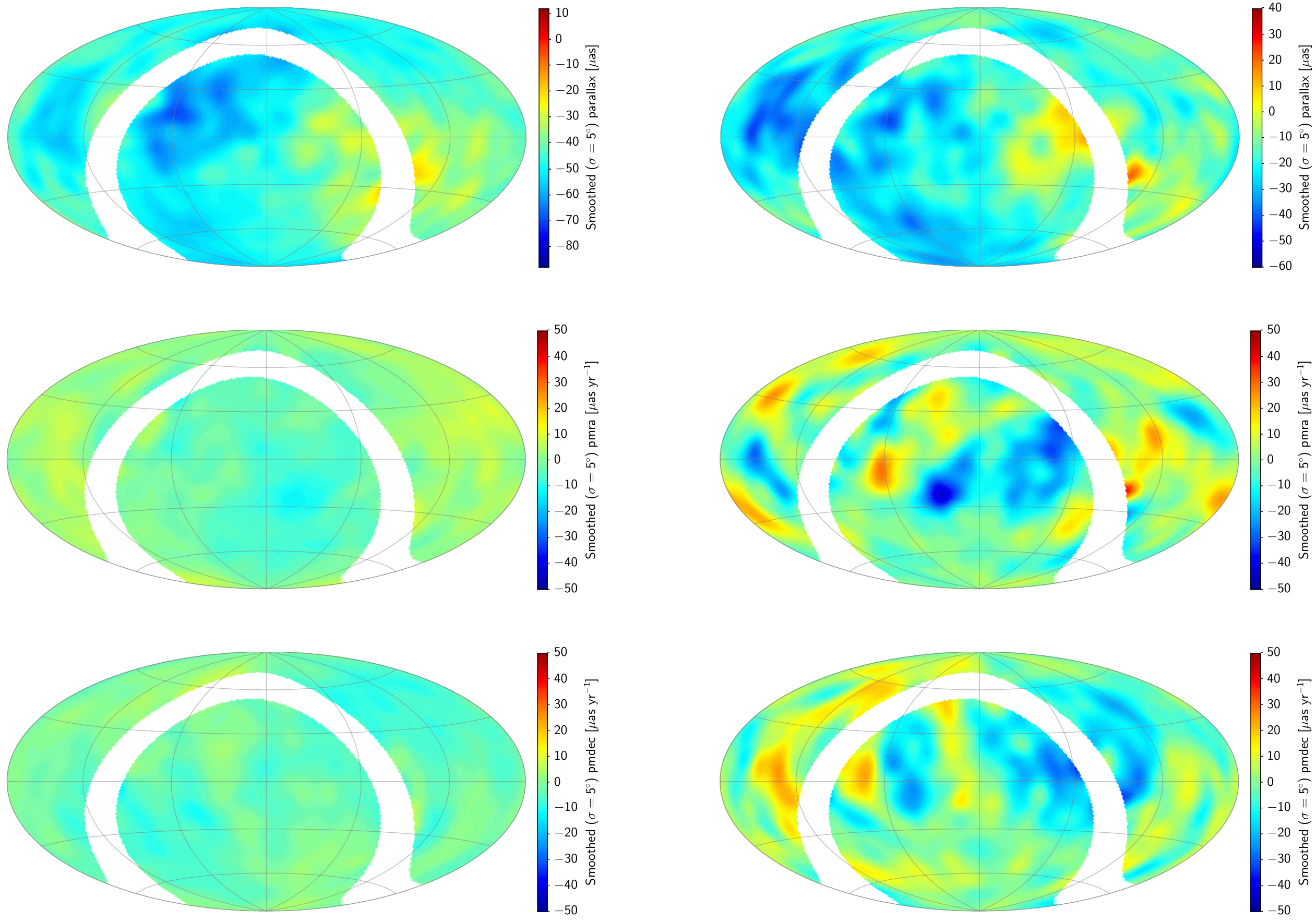}
  \caption{Smoothed maps of quasar parallaxes and proper motions.
  Left column: Maps derived from DR4 data for 0.8~million \textit{Gaia} CRF4
  sources brighter than $G^\ast=20$~mag.
  Right column: Maps derived from DR3 data for the same sources as in the left column.
 From top to bottom, the maps show the parallax, proper motion in right
  ascension, and proper motion in declination. The maps were smoothed using a
  Gaussian kernel with a standard deviation of $5^\circ$.
  Due to the scarcity of quasars in the Galactic zone, no data are shown for
  $|\,b\,|<10^\circ$, where $b$ is Galactic latitude.}
  \label{fig:mapsQso}
\end{figure*}

\begin{figure*}
\sidecaption
  \includegraphics[width=12cm]{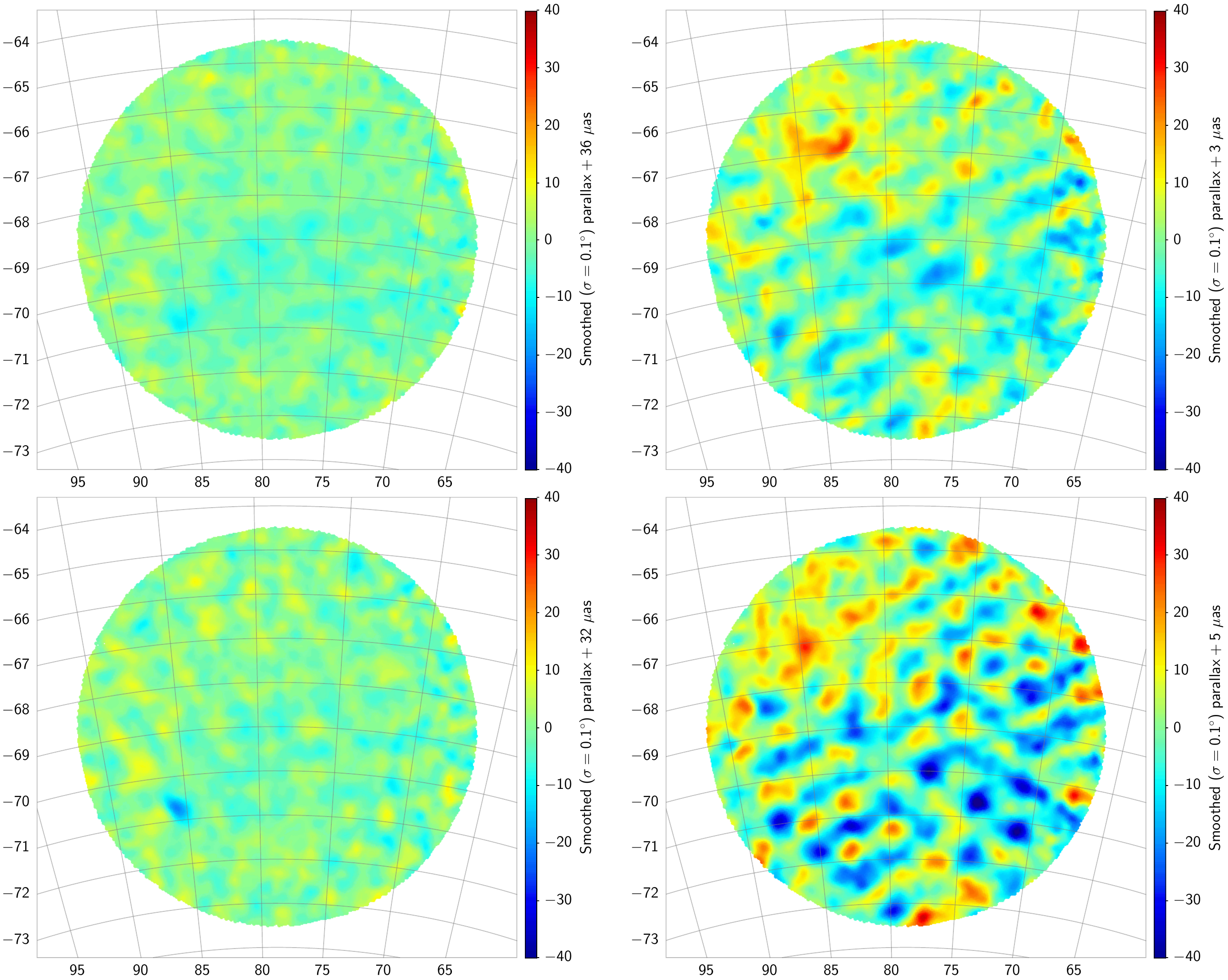}
  \caption{Smoothed maps of parallaxes in the LMC area visualising small-scale
  systematics in \textit{Gaia} DR4 (left) and DR3 (right).
  Top: Maps based on 826\,000 sources with $G=16$--18~mag.
  Bottom: Maps based on 6.38~million sources with $G=18$--20~mag.
  The sources were kinematically selected as probable
  members of the LMC system, as described in Appendix~C of \citeads{DR4-DPACP-207}.
  The maps were smoothed using a Gaussian kernel with a standard deviation of $0.1^\circ$.
  Only a circular area within a $4.5^\circ$ radius of the adopted LMC centre is displayed.
  To facilitate comparison, the median parallax of each sample was subtracted from the
  smoothed values, as indicated in the colour bar.}
    \label{fig:LMCmaps}
\end{figure*}

\begin{table}
\small
\caption{RMS level of systematic errors in the quasar and LMC
samples at different angular scales for DR4 and (in brackets) for DR3.
\label{tab:rmsSyst}}
\begin{tabular}{llll}
\hline\hline
\noalign{\smallskip}
Sample & Angular & Parallax & Proper motion\\
& scales & [$\mu$as] & [$\mu$as~yr$^{-1}$] \\
\noalign{\smallskip}
\hline
\noalign{\smallskip}
QSO & $>10^\circ$ & 7.1\quad (7.7) & 3.2\quad (8.0)\\
QSO & $>7^\circ$ & 7.5\quad (8.2) &  3.4\quad (9.1)\\
QSO & $>5^\circ$ & 7.7\quad (8.7) & 3.5\quad (9.9)\\
QSO & $>3^\circ$ & 8.0\quad (9.5) & 3.7\quad (11.0)\\
QSO & $>2^\circ$ & 8.0\quad (10.1) & 3.8\quad (11.8)\\
QSO & $>1^\circ$ & 8.0\quad (11.6) & 4.1\quad (13.4)\\
LMC ($G=16$--18) & $0.1{-}4.5^\circ$ & 2.9\quad (7.3)\\
LMC ($G=18$--20) & $0.1{-}4.5^\circ$ & 3.5\quad (11.4)\\
\noalign{\smallskip}
\hline
\end{tabular}
\tablefoot{The lower limit in the second column is the standard deviation of the
Gaussian smoothing kernel; the upper limit (for LMC) is the radius of the area
examined. Columns~3 and 4 give estimates of the RMS variations of the
systematics, computed as described in \citetads{2021A&A...649A...2L}.
In brackets are the corresponding estimates for DR3, using the same samples.
For the proper motion, the values refer to a single component and are the
mean of the RMS in $\mu_{\alpha*}$ and $\mu_\delta$. The RMS values in
brackets (for DR3) are slightly different from the ones given in Table~7 of
\citetads{2021A&A...649A...2L} mainly because the samples are different.}
\end{table}

As was the case in previous releases, systematic errors (biases) in the astrometry
of \textit{Gaia} DR4 are evident in many different datasets. In this section we
summarise the main conclusions concerning the systematics in parallaxes and
proper motions, and highlight some differences with respect to \textit{Gaia} DR3.
No results are given concerning possible systematics in positions, as they are
very difficult to evaluate owing to the lack of sufficiently accurate comparison
data (see however \citeads{DR4-DPACP-229} for a discussion of the positions
in \textit{Gaia}-CRF4).

In this section, we are not concerned with the systematics produced by errors in the source
model (Sect.~\ref{sec:source}), for example, the orbital motion in astrometric
binaries or the centroid shifts in resolved sources. The errors described here
are caused by deficiencies in the calibration models of AGIS and IDU and in
principle affect to some extent the astrometry of all sources.

\paragraph{Parallaxes}
Figure~\ref{fig:histCRF4Plx} shows the distribution of parallaxes for the
1.88~million \gaia-CRF4 sources, subdivided by magnitude.
As these sources are believed to be active galactic nuclei at cosmological
distances, their true parallaxes should be below 0.01~$\mu$as and the
measured parallaxes should be centred on zero. However, as
shown in the figure, the distribution is consistently non-central in all four
magnitude intervals, which means the parallax estimates are biased.
Consistent with the terminology in previous releases we define bias as
the systematic difference in the sense (measured parallax) minus (true parallax).
Closer examination shows that the parallax bias in \textit{Gaia} DR4
is a complicated function of many factors, including the magnitude, colour,
and position of the source, as well as its local environment on the sky.
The main dependencies on large angular scales ($\gtrsim 30^\circ$) are
investigated in a separate paper \citepads{DR4-DPACP-207}, from which
a tentative parallax bias function $Z(G^\ast,\tilde{\nu}_\text{eff},\alpha,\delta)$
for DR4 is derived (field \gacs{tentative\_parallax\_bias} in table
\gacs{gaiadr4.gaia\_source}). For the \textit{Gaia} CRF4 sources, the
tentative parallax bias ranges between $-80$~$\mu$as and $-4$~$\mu$as,
with a median value of $-46$~$\mu$as, equal to the median value of
their measured parallaxes.

In \textit{Gaia} DR3 the median parallax of the \textit{Gaia} CRF3 sources was
$-20$~$\mu$as, and in DR2 the corresponding value was $-28$~$\mu$as.
In terms of the global parallax offset, DR4 is therefore worse than previous
releases. One reason for this is our decision to constrain
the calibration parameter $\delta C_{1,0}$ to zero, as discussed in
Sect.~\ref{sec:poisson-VBAC}, rather than actually solving it in AGIS, as
was done for DR3. On the other hand, the parallax bias is more uniform in
DR4 than in previous releases; for example it has a much weaker dependence
on colour especially for the bright sources ($G^\ast<13$), as shown in
\citetads{DR4-DPACP-207}, and the small-scale variations are also much reduced,
as illustrated below.

The top panels of Fig.~\ref{fig:mapsQso} show
smoothed parallax maps at $5^\circ$ resolution for the 796\,445
\textit{Gaia}-CRF4 sources brighter than $G^\ast=20$~mag, using data
from DR4 (left panel) and DR3 (right panel).
The restriction to $G^\ast<20$ was introduced because systematic errors
appear to increase rapidly for fainter sources \citepads{DR4-DPACP-207}
which are not representative for astrophysical applications.
Compared with DR3 the parallax map is less structured in DR4, although the
amplitude of the dominant dipole-like pattern is not much reduced. This
is confirmed by the RMS amplitudes on different angular scales reported in
Table~\ref{tab:rmsSyst}. On scales $>1^\circ$ the amplitude is reduced
by a factor 0.7 from DR3 to DR4, while on scales $>10^\circ$ it is only
reduced by a factor 0.9. This trend is even more obvious when looking
only on the small-scale variations, as revealed by the parallaxes of
sources in the LMC (Fig.~\ref{fig:LMCmaps}).
Here the RMS amplitude is reduced by a factor 0.3--0.4 depending on
the magnitude (the last two rows in Table~\ref{tab:rmsSyst}).
Figure~\ref{fig:LMCmaps} also shows that the amplitude of the
small-scale variations increases for faint sources. However, it should be
noted that the small amplitude of $\simeq 3$~$\mu$as obtained for the
LMC sources may not be representative for the small-scale variations
of parallax bias in other parts of the sky. The LMC's location close to the
ecliptic pole ($\beta\simeq -85^\circ$) resulted in a rather uniform
distribution of scans across the object, more favourable for reducing the
amplitude of spatial variations than the situation in most of the sky,
in particular for ecliptic latitudes $|\,\beta\,|\lesssim 45^\circ$.

A peculiar effect noted only in \textit{Gaia} DR4 is the `proximity bias'
described in Appendix~B.6 of \citetads{DR4-DPACP-207}. It was
discovered as a systematic difference in parallax between the components
of resolved binaries having a separation of less than about 4~arcsec, but it is
likely present whenever two sources are sufficiently close on the sky as
a parallax bias in either or both sources. The maximum size of the
effect is about 13~$\mu$as for separations of less than 1~arcsec; it is
much smaller for separations $\gtrsim 2$~arcsec and may be absent
at all separations for $G^\ast<13$.

\paragraph{Proper motions}
The middle and bottom panels of Fig.~\ref{fig:mapsQso} show the smoothed
map of $\mu_{\alpha*}$ and $\mu_\delta$ for the \textit{Gaia}-CRF4 sources
brighter than $G^\ast=20$. The improvement relative to DR3 in the right panels
is dramatic. As detailed in Table~\ref{tab:rmsSyst} the RMS amplitude is
reduced by a factor 0.3--0.4, depending on the angular scale. In fact the maps
for DR4 are visibly dominated by the pattern of apparent proper motions
produced by the acceleration of the Solar System barycentre in the cosmological
frame \citepads{2021A&A...649A...9G}: negative $\mu_{\alpha*}$ in the centre of
the map ($|\,\alpha\,\lesssim 90^\circ$) and positive in the outer left and right
parts, negative $\mu_\delta$ in the first and third quadrant of the map, and
positive in the second and fourth. Subtracting the expected effect of the
Galactic acceleration (5~$\mu$as~yr$^{-1}$ towards the Galactic centre) reduces
the RMS residual from 3.5 to 2.8~$\mu$as at $5^\circ$ smoothing.

\subsection{Recommended usage}

This paper describes the production and properties of the 1982~million
astrometry sources which form the high-confidence subset of the DR4 ASA table
(Tables~\ref{tab:statP6} and \ref{tab:statP2}). The 1835~million sources
with full (six-parameter) astrometry (Table~\ref{tab:statP6}) can in principle
be recovered from the \textit{Gaia} Archive by means of the ADQL query

{\small
\begin{verbatim}
SELECT source_id FROM gaiadr4.all_source_astrometry
   WHERE astro_pipeline = 3
     AND quality_flag = 0
     AND astrometric_params = 95
\end{verbatim}}

\noindent
but we strongly advise against trying this query without additional conditions
that reduce the sample to a manageable size. This subset of ASA only contains data
generated in IDU and AGIS; there is, for example, no photometric data from PhotPipe
and no radial velocity data or any other DR4 data from the downstream DPAC modules.
The more convenient entry point for most users of the \textit{Gaia} DR4 data is therefore
the consolidated \gacs{gaia\_source} table, which collects the `best' source parameters
derived from the model or analysis method most appropriate for a given source
\citepads{DR4-DPACP-297}. For example, if an astrometric binary has a reliable
orbital solution from the non-single star analysis, then the parallax and other
astrometric parameters in \gacs{gaia\_source} are not taken from ASA but from
the non-single star module instead, as indicated in the \gacs{gaia\_source} table
by the flag $\gacs{astrometry\_origin}=\gacs{'nss\_two\_body\_orbit'}$, and the
full orbital solution is provided in the \gacs{nss\_two\_body\_orbit} table.%
\footnote{This scheme is not consistently followed for all types of solutions.
The user should consult the DR4 `Known issues' page at
\url{https://www.cosmos.esa.int/web/gaia/dr4-known-issues} for
information on this and other issues related to the DR4 data and archive.}

Among the sources in \gacs{gaia\_source} with valid parallaxes
and proper motions, these and other astrometric data are taken from ASA in
95\% of the cases. The properties and statistics discussed in this paper therefore
remain highly relevant for most uses of the \textit{Gaia} DR4 astrometry.
Importantly, however, the ASA processing is based on the assumption that the
stellar images are point-like and that their observed positions can be described
in terms of a uniform space motion (Sect.~\ref{sec:source}).

The principal statistic indicating deviation from uniform motion (caused for
example by non-linear photocentre motion in an astrometric binary) is
\gacs{astrometric\_gof\_al} ($z_\text{R}$), which is expected to follow the
unit normal distribution if the observations agree with the model. From the
entry for $z_\text{R}>2$ in Table~\ref{tab:statP6}, this model appears to be
adequate for roughly 64\% of the bright ($G<12$~mag) and 85\% of the faint
sources ($G\simeq 20$~mag) with six-parameter solutions.
Thanks to the detailed rescaling in Appendix~\ref{sec:statSol} and its simpler
statistical interpretation, \gacs{astrometric\_gof\_al} should in general be used
as `the' astrometric GoF measure, replacing \gacs{ruwe}.

For sources with a large value of \gacs{astrometric\_gof\_al} (say, $>\,$3 or $>\,$5),
the \gacs{astrometric\_excess\_noise} provides an estimate of the angular
size of the mismatch. A large \gacs{astrometric\_gof\_al} does not necessarily
imply that the fitted astrometric parameters are bad, but it does usually mean that the
astrometric uncertainties are underestimated by a larger factor than typical
(see Sect.~\ref{sec:form}).

The \gacs{unreliable\_astrometry} flag was introduced to identify sources with
an elevated risk of having erroneous astrometry due to a very specific feature
of the DR4 processing. As discussed in Sect.~\ref{sec:potentially_unreliable},
this flag should be treated as a warning rather than as an unconditional
rejection criterion. Solutions affected by the feature typically have parallax errors
that are wrong by many standard deviations. Users of the epoch astrometry
should furthermore be aware that the uncertainties of SM observations can be
severely underestimated (Sect.~\ref{sec:SM_caveat}), and that SM observations
should preferably not be used for astrometry.

Systematic errors in the \textit{Gaia} DR4 astrometry are discussed in
Sect.~\ref{sec:systematic-errors}. Except for the overall negative bias (by
several tens of $\mu$as) of the parallaxes, systematics are in general believed
to be small in comparison with the random errors of the individual sources.
For sample averaging and model fitting involving many sources, however, they can
be very serious, and mitigating measures are necessary. The simplest
remedy is to use `debiased' parallaxes calculated as
$\gacs{parallax}-\gacs{tentative\_parallax\_bias}$; users should however be aware
of the many limitations of this procedure outlined in Sect.~\ref{sec:systematic-errors}
and discussed in greater detail in \citetads{DR4-DPACP-207}. Appendix~E of
the latter reference also provides recipes for estimating the RMS values and
angular covariances of the parallax systematics remaining after debiasing.
A further systematic effect specific to DR4 is the proximity bias observed for
sources separated by less than a few arcseconds (Sect.~\ref{sec:systematic-errors}).

Although the 1835~million high-confidence 6p sample in ASA satisfies a number of
important quality criteria, users will very often want to define subsets of even higher
precision and/or reliability by means of a more stringent filtering. There are many
diagnostic quantities and flags available in the \textit{Gaia} DR4 tables that can help
to achieve this.%
\footnote{The \textit{Gaia} DR4 documentation at
\url{https://gea.esac.esa.int/archive/documentation/GDR4}
should be consulted for explanations of all fields.}
 In addition to the ones already mentioned (\gacs{astrometric\_gof\_al},
\gacs{astrometric\_excess\_noise}, \gacs{unreliable\_astrometry}) there are, for instance,
\gacs{blended}\,=\,0 (removes about 20~million sources),
\gacs{duplicated\_source}\,=\,\gacs{'false'} (removes about 23~million sources),
\gacs{sea\_env\_flag}\,=\,0 (removes about 576~million sources), and the
several \gacs{ipd\_*} statistics discussed in Sect.~\ref{sec:gof}, which could remove
certain kinds of binaries and sources in crowded fields. Other statistics quantifying
the number and distribution of observations are more sensitive to unfavourable
observing conditions, which could result in less reliable solutions; they include,
for example, \gacs{visibility\_periods\_used}, \gacs{scan\_direction\_strength\_k*},
and \gacs{parallax\_pseudocolour\_corr}.

It is not possible to give universally valid recipes for the filtering of the
\textit{Gaia} DR4 astrometry. Users of the data are encouraged to investigate which
selections are best adapted to their specific scientific questions, bearing in mind that
any filtering that improves the quality of the source parameters could at the same time
be a scientific disadvantage for stellar population studies, or exclude some object
types entirely.

\section{Improvements for \textit{Gaia} DR5}
\label{sec:impr}

At the time of writing of this paper, work on the processing of Cycle~5 data has already started. There have been a number of improvements in the ELSF calibration (like adding a dependence on source AC location, refining colour and AC‑position modelling, introducing time‑segment‑specific basis components, handling of saturated observations etc.). \textit{Gaia} itself was very stable during most of the additional 5 years of data. Only in the last six months of its final operational life did a number of issues appear that made the instrument less stable. It is expected that the addition of this good-quality data will also help improve our understanding of the instrument and calibrations in other parts of the mission.

A lot of investigations and tests have been carried out in order to understand better the convergence issues seen in some of the \textit{Gaia} DR4 primary runs. The handling of the calibration constraints needed to avoid degeneracies between the attitude and the calibration was not complete and they are believed to cause these convergence issues. A new approach to implement the constraints is being studied at the moment.

It is also expected that several iterations between IDU and AGIS will be performed, with further improvements to the calibration model, probably related to the modelling of colour- and AC-rate-related biases. A great effort will be dedicated to reduce the systematic errors as much as possible before the astrometric solution for \textit{Gaia} DR5 is realised.

As well as improving the accuracy and precision of the astrometry, work in trying to understand and hopefully remove the parallax zero-point using AGIS will continue. It is still believed that the origin of this zero-point shift is related to the imperfect modelling of the basic angle, and experiments have shown that this should be possible to improve to a large extent in AGIS.

During all the AGIS test runs where we try to improve the calibration model we always perform a thorough assessment of the new solutions, using a predefined set of sources with known astrometric and photometric properties (LMC, SMC, quasars, wide binaries, etc.). This set of validation sources will be improved so that the astrometric systematic errors and their multiple dependencies can be better characterised, allowing for a better understanding of the remaining issues in the AGIS models.

\section{Conclusions}
\label{sec:concl}

\textit{Gaia} DR4 represents a major step forward in the astrometric processing of the \textit{Gaia}
observations. It is based on 5.49~yr of data collection, of which 5.28~yr are used
in the astrometric solution, compared with 2.76~yr for \textit{Gaia} DR3. The longer time
baseline together with substantial improvements in the instrument and attitude
modelling have resulted in considerably improved astrometric precision and generally
reduced systematic errors. \textit{Gaia} DR4 provides full astrometric solutions, including
positions, parallaxes, proper motions, and pseudocolours, for 1.855 billion sources
and positions at epoch J2017.5 for an additional 865 million sources. The median
formal uncertainty in parallax is around 0.01~mas at $G=9$--14 and around 0.4~mas
at $G=20$. The corresponding proper-motion uncertainties are approximately 0.005
and 0.2~mas~yr$^{-1}$.

A number of important changes were introduced in the astrometric processing
compared with DR3. In particular, the calibration and spin-related distortion
models were substantially extended to account for effects depending on magnitude,
colour, saturation, AC scan rate, window de-centring, and CCD position at several
spatial scales. The iterative coupling between IDU and AGIS was explicitly
investigated by performing successive ELSF/PSF+DIPD and AGIS runs, demonstrating
that the joint solution reaches a good level of convergence after a small number
of iterations.
In addition, acceleration and
jerk solutions were computed for all available AGIS sources, providing a basis for the
DR4 astrometric treatment of long-period binary systems by the non-single star
processing module.

\textit{Gaia} DR4 also marks an important change in the kind of astrometric information
made available to users. For the first time, time-resolved astrometric information
is published in the form of epoch astrometry and epoch images. These data allow
the observations underlying the catalogue solutions to be inspected and
re-analysed, as the core AGIS astrometric solution can be reproduced (to within
$\sim$1~$\mu$as), residuals can be calculated, and alternative source models can be fitted.
The epoch images even give access to the astrometric observations on the most
fundamental level, that is the individual CCD samples.

Despite these improvements, important limitations remain. The global parallax
zero point of \textit{Gaia} DR4 is approximately $-46~\mu$as and is therefore larger in
absolute value than in DR3. This is related to the decision not to fit the
$\delta C_{1,0}$ term of the spin-related basic-angle model, favouring instead calibration
models that give better overall astrometric results while explicitly accepting
a larger parallax bias. The relaxed acceptance
criteria adopted for the DR4 secondary solutions retain many more potentially
problematic solutions than in DR3, and some recommendations on the usage of
the data are provided.

\textit{Gaia} DR5 will use the complete set of observations obtained during the scientific
operations of \textit{Gaia}, extending the observational time span to almost 10.5~yr. From
the increased time baseline alone, the formal uncertainties are expected to
improve by approximately a factor 0.71 for positions and parallaxes and 0.36 for
proper motions compared with DR4. Further improvements are expected from continued
development of the ELSF, PSF, and AGIS calibration models. In particular, work is
continuing on the treatment of attitude--calibration degeneracies and on calibration effects dependent on colour and
AC scan rate as well as on determining the basic angle
term associated with the parallax zero point. These efforts are aimed at reducing
the remaining systematic errors and fully exploiting the substantially longer time
baseline available for the final \textit{Gaia} astrometric solution.

\begin{acknowledgements}

This work presents results from the European Space Agency (ESA) space mission \textit{Gaia}. \textit{Gaia} data are being processed by the \textit{Gaia} Data Processing and Analysis Consortium (DPAC). Funding for the DPAC is provided by national institutions, in particular the institutions participating in the \textit{Gaia} Multilateral Agreement (MLA). The \textit{Gaia} mission website,\footnote{\url{https://www.cosmos.esa.int/gaia}} the \textit{Gaia} Archive website,\footnote{\url{https://archives.esac.esa.int/gaia}} the detailed list of acknowledgements for the \textit{Gaia} mission and data processing,\footnote{\url{https://gea.esac.esa.int/archive/documentation/GDR4/Miscellaneous/sec_acknowl}} and the instructions for acknowledging use of \textit{Gaia} data\footnote{\url{https://www.cosmos.esa.int/web/gaia-users/credits}} are available online. The detailed acknowledgements are also given by \citet{DR4-DPACP-297}.
This work was financially supported by
the Swedish National Space Board (SNSB/Rymdstyrelsen),
the European Space Agency (ESA) in the framework of the \textit{Gaia} project, and
the German Aerospace Agency (Deutsches Zentrum für Luft- und Raumfahrt e.V., DLR) through grants 50QG1401, 50QG1402, 50QG2101, and 50QG2102.

The authors gratefully acknowledge the computing time made available
to them on the high-performance computer at the NHR Center of TU
Dresden. This centre is jointly supported by the Federal Ministry of
Research, Technology and Space of Germany and the state governments
participating in the NHR.\footnote{\url{https://www.nhr-verein.de/unsere-partner}}

The authors gratefully acknowledge the computing resources and technical support
provided by the ESA Space HPC, which facilitated extensive investigations
related to the DR4 processing and the development and testing of improvements for DR5.

The photometric data used in this work were generated using the IRIS computing resources
funded by the Science and Technology Facilities Council (UK).

Diagrams were produced using the astronomy-oriented data handling and visualisation software TOPCAT
\citepads{2005ASPC..347...29T}.

\end{acknowledgements}

\bibliographystyle{aa}
\bibliography{aa62345-26}

\section*{Author affiliations}
\begingroup
\small
\begin{enumerate}
\item European Space Agency (ESA), European Space Astronomy Centre (ESAC), Camino Bajo del Castillo s/n,
28692 Villanueva de la Ca{\~n}ada, Madrid, Spain
\label{inst:esac}%
\item Lund Observatory, Division of Astrophysics, Department of Physics, Lund University, Box 43,
22100 Lund, Sweden
\label{inst:lund}%
\item Lohrmann-Observatorium, Technische Universit\"{a}t Dresden, Mommsenstra{\ss}e 13,
01062 Dresden, Germany
\label{inst:tud}%
\item Astronomisches Rechen-Institut, Zentrum f\"ur Astronomie der Universit{\"a}t Heidelberg, M{\"o}nchhofstra{\ss}e 12--14,
69120 Heidelberg, Germany
\label{inst:ari}%
\item HE Space Operations BV for ESA/ESAC, Camino Bajo del Castillo s/n,
28692 Villanueva de la Ca{\~n}ada, Madrid, Spain
\label{inst:hespaceesac}%
\item DAPCOM Data Services, Vilabella 5-7, 08500 Vic (Barcelona), Spain \label{inst:dapcom}
\item Institut de Ci\`{e}ncies del Cosmos (ICCUB), Universitat de Barcelona (UB), Mart\'{i} i Franqu\`{e}s 1, 08028 Barcelona, Spain \label{inst:ub}
\item Institut d'Estudis Espacials de Catalunya (IEEC), c. Esteve Terradas 1, 08860 Castelldefels (Barcelona), Spain \label{inst:ieec}
\item Institute for Astronomy, University of Edinburgh, Royal Observatory, Blackford Hill,
Edinburgh EH9 3HJ, United Kingdom
\label{inst:ed}%
\item Starion for European Space Agency (ESA), Camino bajo del Castillo s/n,
28692 Villanueva de la Ca{\~n}ada, Madrid, Spain
\label{inst:starion}%
\item Telespazio UK Ltd for ESA/ESAC, Camino Bajo del Castillo s/n,
28692 Villanueva de la Ca{\~n}ada, Madrid, Spain
\label{inst:vega}%
\item INAF - Osservatorio Astrofisico di Torino, via Osservatorio 20, 10025 Pino Torinese (TO), Italy\label{inst:cu3-0042}
\item Universidad Complutense de Madrid, Av. Complutense, s/n, Moncloa - Aravaca, 28040 Madrid, Spain\label{inst:cu3-0164}
\item Main Astronomical Observatory, National  Academy of Sciences of Ukraine, 27 Akademika Zabolotnoho St, 03143 Kyiv, Ukraine\label{inst:cu3-0167}
\item Institute of Astronomy, V.N.Karazin Kharkiv National University, Svobody sq. 4, 61022, Kharkiv, Ukraine\label{inst:cu3-0168}
\item LTE, Observatoire de Paris, Universit\'{e} PSL, Sorbonne Universit\'{e}, Universit\'{e} de Lille, LNE, CNRS, 61 avenue de l'Observatoire, Paris, 75014, France\label{inst:cu3-0088}
\item Departament de F\'{i}sica Qu\`{a}ntica i Astrof\'{i}sica (FQA), Universitat de Barcelona (UB), c. Mart\'{i} i Franqu\`{e}s 1, 08028 Barcelona, Spain\label{inst:cu3-0024}
\item INAF - Osservatorio Astrofisico di Catania, via S. Sofia 78, 95123 Catania, Italy\label{inst:cu3-0131}
\item ALTEC S.p.a, Corso Marche, 79,10146 Torino, Italy\label{inst:cu3-0072}
\item University of Maryland, College Park, MD, USA\label{inst:cu3-0216}
\item EURIX S.r.l., Corso Vittorio Emanuele II 61, 10128, Torino, Italy\label{inst:cu3-0217}
\item Leiden Observatory, Leiden University, Einsteinweg 55, 2333 CC Leiden, The Netherlands\label{inst:cu3-0001}
\item University of Turin, Department of Physics, Via Pietro Giuria 1, 10125 Torino, Italy\label{inst:cu3-0210}
\item Serco Gesti\'{o}n de Negocios for European Space Agency (ESA), European Space Astronomy Centre (ESAC), Camino bajo del Castillo, s/n, 28692 Villanueva de la Ca\~{n}ada, 28692 Madrid, Spain\label{inst:cu3-0101}
\item University of Turin, Department of Computer Sciences, Corso Svizzera 185, 10149 Torino, Italy\label{inst:cu3-0242}
\item IRA, Medicina Radio Astronomical Station, INAF, Via Fiorentina 3513, 40059, Medicina (BO), Italy\label{inst:cu3-0256}
\item Laboratoire d'astrophysique de Bordeaux, Univ. Bordeaux, CNRS, B18N, all{\'e}e Geoffroy Saint-Hilaire, 33615 Pessac, France\label{inst:cu3-0014}
\item University of Turin, Mathematical Department "G.Peano", Via Carlo Alberto 10, 10123 Torino, Italy\label{inst:cu3-0275}
\item Universit\'{e} C\^{o}te d'Azur, Observatoire de la C\^{o}te d'Azur, CNRS, Laboratoire G\'{e}oazur, Bd de l'Observatoire, CS 34229, 06304 Nice Cedex 4, France\label{inst:cu3-0325}
\item IMCCE, Observatoire de Paris, Universit\'{e} PSL, CNRS, Sorbonne Universit{\'e}, Univ. Lille, 77 av. Denfert-Rochereau, 75014 Paris, France\label{inst:cu3-0326}
\item ATG Europe for European Space Agency (ESA), European Space Astronomy Centre (ESAC), Camino bajo del Castillo, s/n, 28692 Villanueva de la Ca\~{n}ada, 28692 Madrid, Spain\label{inst:cu3-0114}
\item Gaia DPAC Project Office, ESAC, Camino bajo del Castillo, s/n, Urbanizaci\'{o}n Villafranca del Castillo, Villanueva de la Ca\~{n}ada, 28692 Madrid, Spain\label{inst:cu3-0081}
\item Departamento de Astrof\'{i}sica, Centro de Astrobiolog\'{i}a (CSIC-INTA), ESA-ESAC. Camino Bajo del Castillo s/n. 28692 Villanueva de la Ca\~{n}ada, Madrid, Spain\label{inst:cu3-0360}
\item Institut d'Astronomie et d'Astrophysique, Universit\'{e} Libre de Bruxelles CP 226, Avenue Franklin Roosevelt 50, 1050 Brussels, Belgium\label{inst:cu3-0154}
\item Brussels Laboratory of the Universe (BLU-ULB), Universit\'{e} libre de Bruxelles, Brussels, Belgium\label{inst:cu3-0155}
\item Shanghai Astronomical Observatory, Chinese Academy of Sciences, 80 Nandan Road, Shanghai 200030, People's Republic of China\label{inst:cu3-0047}
\item University of Chinese Academy of Sciences, No.19(A) Yuquan Road, Shijingshan District, Beijing 100049, People's Republic of China\label{inst:cu3-0413}
\item Las Cumbres Observatory, 6740 Cortona Drive Suite 102, Goleta, CA 93117, USA\label{inst:cu3-0393}
\item SSC Space for European Space Agency (ESA), European Space Astronomy Centre (ESAC), Camino bajo del Castillo, s/n, 28692 Villanueva de la Ca\~{n}ada, 28692 Madrid, Spain\label{inst:cu3-0238}
\item Astrophysics Research Institute, Liverpool John Moores University, 146 Brownlow Hill, Liverpool L3 5RF, United Kingdom\label{inst:cu3-0430}
\item Institut f\"{u}r Theoretische Astrophysik, Zentrum f\"{u}r Astronomie der Universit\"{a}t Heidelberg, M\"{o}nchhofstr. 12-14, 69120 Heidelberg, Germany\label{inst:cu3-0434}
\item Aurora Technology for European Space Agency (ESA), European Space Astronomy Centre (ESAC), Camino bajo del Castillo, s/n, 28692 Villanueva de la Ca\~{n}ada, 28692 Madrid, Spain\label{inst:cu3-0135}
\item School of Physics and Astronomy, University of Leicester, University Road, Leicester LE1 7RH, United Kingdom\label{inst:cu3-0197}
\item Universit\'{e} C\^{o}te d'Azur, Observatoire de la C\^{o}te d'Azur, CNRS, Laboratoire Lagrange, Bd de l'Observatoire, CS 34229, 06304 Nice Cedex 4, France\label{inst:cu3-0013}
\item Leibniz Institute for Astrophysics Potsdam (AIP), An der Sternwarte 16, 14482 Potsdam, Germany\label{inst:cu3-0159}
\item UNIDIA, Observatoire de Paris, Universit\'{e} PSL, CNRS, 5 Place Jules Janssen, 92190 Meudon, France\label{inst:cu3-0007}
\item LIRA, Observatoire de Paris, Universit\'{e} PSL, Sorbonne Universit\'{e}, Universit\'{e} Paris Cit\'{e}, CY Cergy Paris Universit\'{e}, CNRS, 5 Place Jules Janssen, 92190 Meudon, France\label{inst:cu3-0008}
\item Department of Theoretical Physics and Astrophysics, Faculty of Science, Masaryk University, Kotl\'{a}\v{r}sk\'{a} 2, 611 37 Brno, Czechia\label{inst:cu3-0005}
\item European Space Agency (ESA), European Space Research and Technology Centre (ESTEC), Keplerlaan 1, 2201AZ Noordwijk, The Netherlands\label{inst:cu3-0004}
\item Telespazio Germany for European Space Agency (ESA), European Space Operations Centre (ESOC), Robert-Bosch Strasse 5, 64293 Darmstadt, Germany\label{inst:cu3-0571}
\item Centre for Astrophysics Research, University of Hertfordshire, College Lane, AL10 9AB, Hatfield, United Kingdom\label{inst:cu3-0185}
\item naXys, Department of Mathematics, University of Namur, Rue de Bruxelles 61, 5000 Namur, Belgium\label{inst:cu3-0589}
\item DIO, Observatoire de Paris, Universit\'{e} PSL, CNRS, 61 avenue de l'Observatoire, 75014 Paris, France\label{inst:cu3-1589}
\end{enumerate}
\endgroup

\begin{appendix}
\nolinenumbers

\section{Selected residual statistics}
\label{sec:propSol}

In this Appendix we show a selection of intermediate results from the primary astrometric
solution for AGIS~4.8 (Sect.~\ref{sec:prim}), providing additional insights into the quality
of the solution in terms of the statistics of the residuals. To facilitate comparison with
(E)DR3, the plots in Figs.~\ref{fig:alSdVsG}--\ref{fig:gMagDep} have their equivalents in
Figs.~A.1, A.2, A.4, and A.5 of \citetads{2021A&A...649A...2L}.

\subsection{Dispersion of residuals}
\label{sec:resid}

\begin{figure}[!htbp]
\centering
  \includegraphics[width=0.9\hsize]{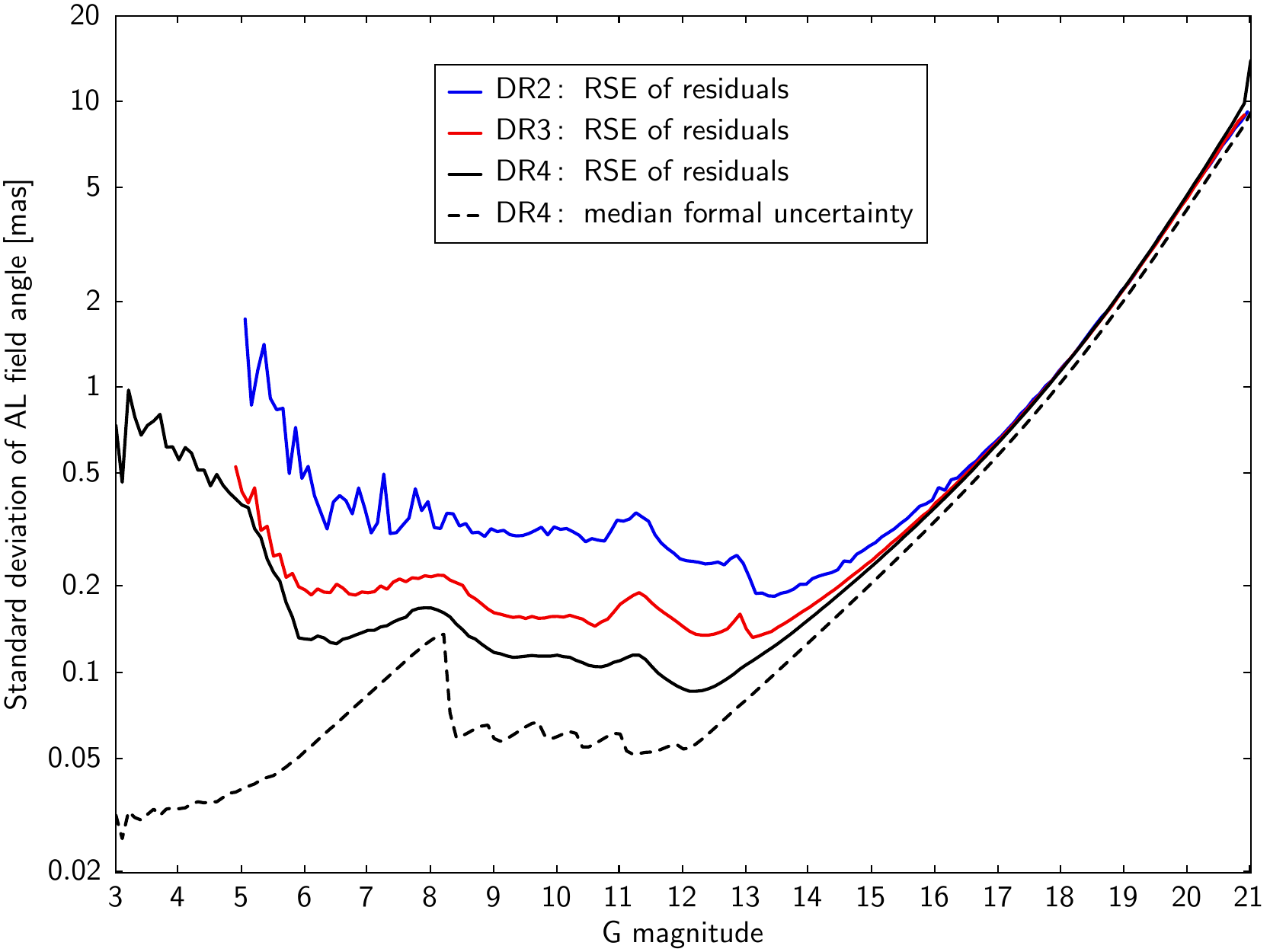}
  \caption{Precision of along-scan astrometric measurements as a function of magnitude.
  The solid (upper) curves are robust estimates (RSE$^{\ref{fn:RSE}}$) of the
  standard deviations of the post-fit
  residuals in DR2, DR3, and DR4. The dashed (bottom) curve is the median formal
  precision from the image parameter determination in DR4.
  \label{fig:alSdVsG}}
\end{figure}

In Fig.~\ref{fig:alSdVsG} we compare the dispersion of post-fit AL residuals
in the primary solutions for DR2, DR3, and DR4 with the formal standard uncertainties
of the AL locations obtained in DIPD (Sect.~\ref{sec:tasks}). The formal uncertainties
in DIPD effectively represent the photon-statistical limit that we strive to approach.
The improvements achieved in successive processing cycles are very apparent, especially
for $G\lesssim 13$, and are the result of many years of focused efforts to improve
the models used by IDU and AGIS. We note, however, that even in DR4 the photon
noise only accounts for a minor part of the total variance in the bright regime
($G\lesssim 12.5$). There
is consequently room for some additional improvement, although it would be
unrealistic to expect that the remaining gap is closed in DR5.

\subsection{Mean residual versus time}
\label{sec:residT}

\begin{figure*}[!htbp]
\centering
  \includegraphics[width=\hsize]{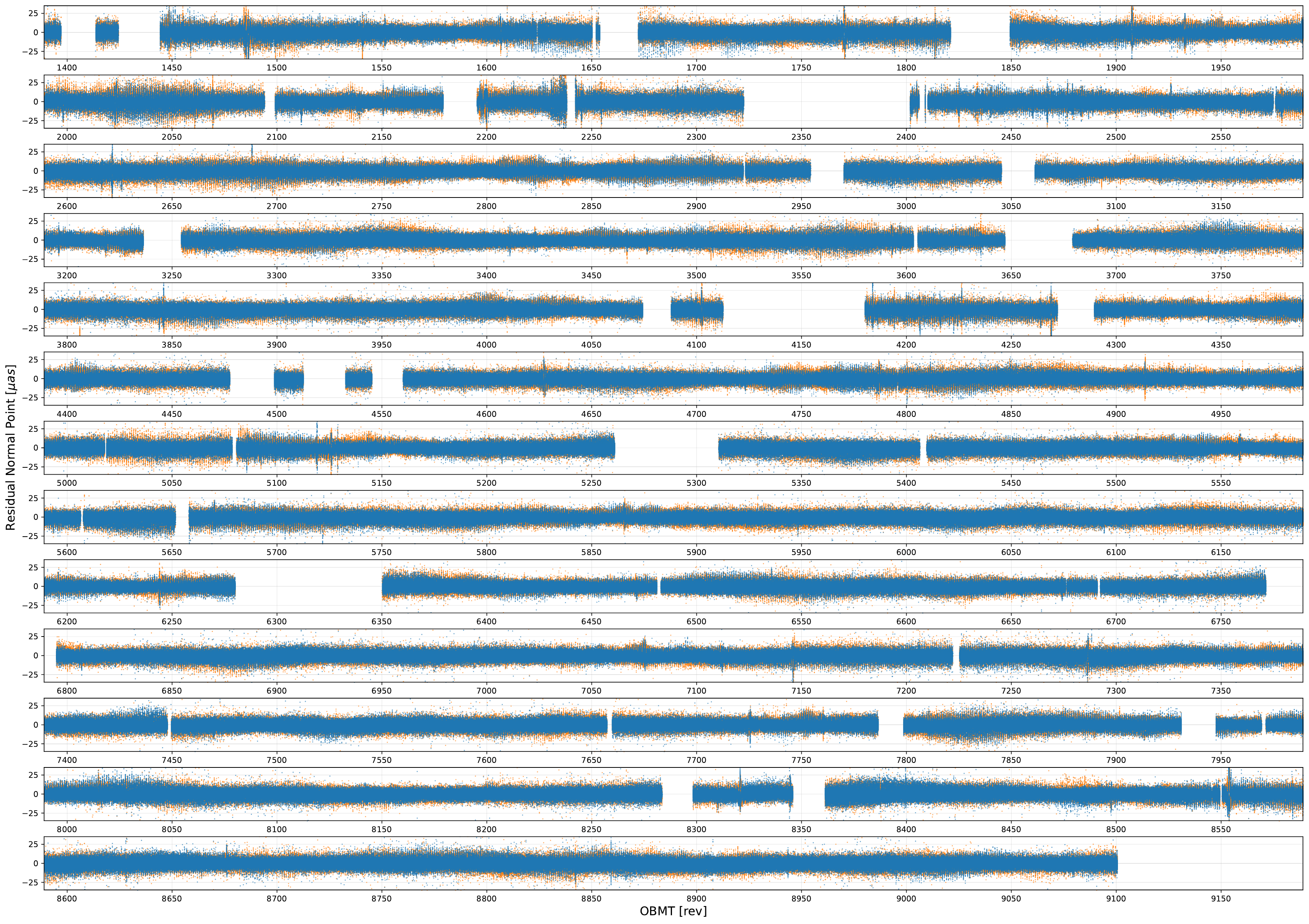}
    \caption{Residual normal points vs.\ time (in OBMT-revolutions, one OBMT-revolution is 6 hours). Blue and orange points are, respectively,
    for the preceding and following FoV. Each row covers a time interval of 600~revolutions or
    150~days. The empty intervals are observation gaps, in which
    no useful observations were acquired, or where the data were
    intentionally discarded from the primary astrometric solution because of
    some modelling problem (see Table~\ref{tab:gaps} for additional information).
  \label{fig:rnpAllTime}}
\end{figure*}

Figure~\ref{fig:rnpAllTime} shows residual normal points, separately for the two FoVs,
for the time interval covered by the astrometric solution, that is OBMT 1389.11--9100.29~rev.%

The normal points are weighted averages of the AL residuals in the AGIS~4.8 primary solution,
calculated in time bins of 42~s using the same weights as in the solution (Eq.~62 in
\citeads{2012A&A...538A..78L}). The mean number of residuals per (non-empty) bin is
2577, yielding a formal statistical uncertainty of about 3.2~$\mu$as per normal point.
Comparison with the corresponding diagram for DR3 (Fig.~A.2 in \citeads{2021A&A...649A...2L})
shows that the several intervals with large (up to $\pm 100$~$\mu$as) systematic differences
between the preceding and following FoV, seen in the earlier plot, are no longer present;
closer inspection reveals that this was often achieved by simply not using the
data in the problematic intervals, either by introducing a new gap or extending one already
present in DR3. An example of the latter is the treatment of the eclipse by the Moon around
OBMT 2955~rev, and the recovery of thermal equilibrium thereafter, which for DR3 introduced
a gap at OBMT 2954.2--2958.0~rev; for DR4 this was extended to OBMT 2954.2--2970.0~rev,
that is four times longer. On the other hand, some other intervals of bad residuals in DR3,
for example at OBMT~5217--5230~rev, are now successfully modelled thanks to the slow
VBAC spline (Sect.~\ref{sec:slow-VBAC}), which basically improves everything with a period
larger than one revolution (6~h). The overall dispersion of the normal points, as measured
by the RSE, is 4.4~$\mu$as in the PFoV and 5.0~$\mu$as in the FFoV, to be compared
with 14.9~$\mu$as and 16.6~$\mu$as in the solution for DR3.

\subsection{Mean residual versus magnitude}
\label{sec:residG}

\begin{figure*}[!htbp]
\sidecaption
  \includegraphics[width=12cm]{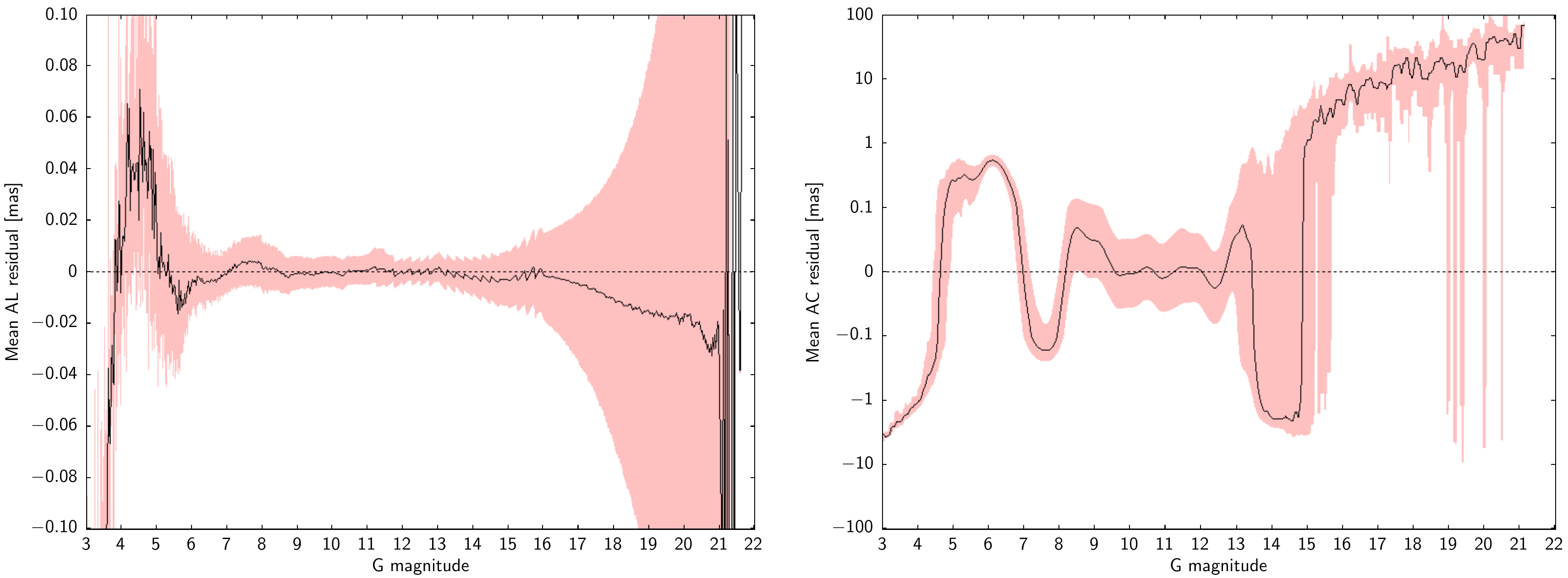}
  \caption{Mean residual AL (left) and AC (right) vs.\ magnitude for primary sources.
  The black curve is the median of the mean residual per source, and the shaded area indicates
  the 16th and 84th percentiles of the residual. The vertical axis in the right diagram uses a
  symmetric logarithmic scaling, which is linear in the interval $[-0.1,+0.1]$ and logarithmic
  for values outside this interval.
  \label{fig:meanAlAcResVsG}}
\end{figure*}

\begin{figure*}[!htbp]
\sidecaption
  \includegraphics[width=12cm]{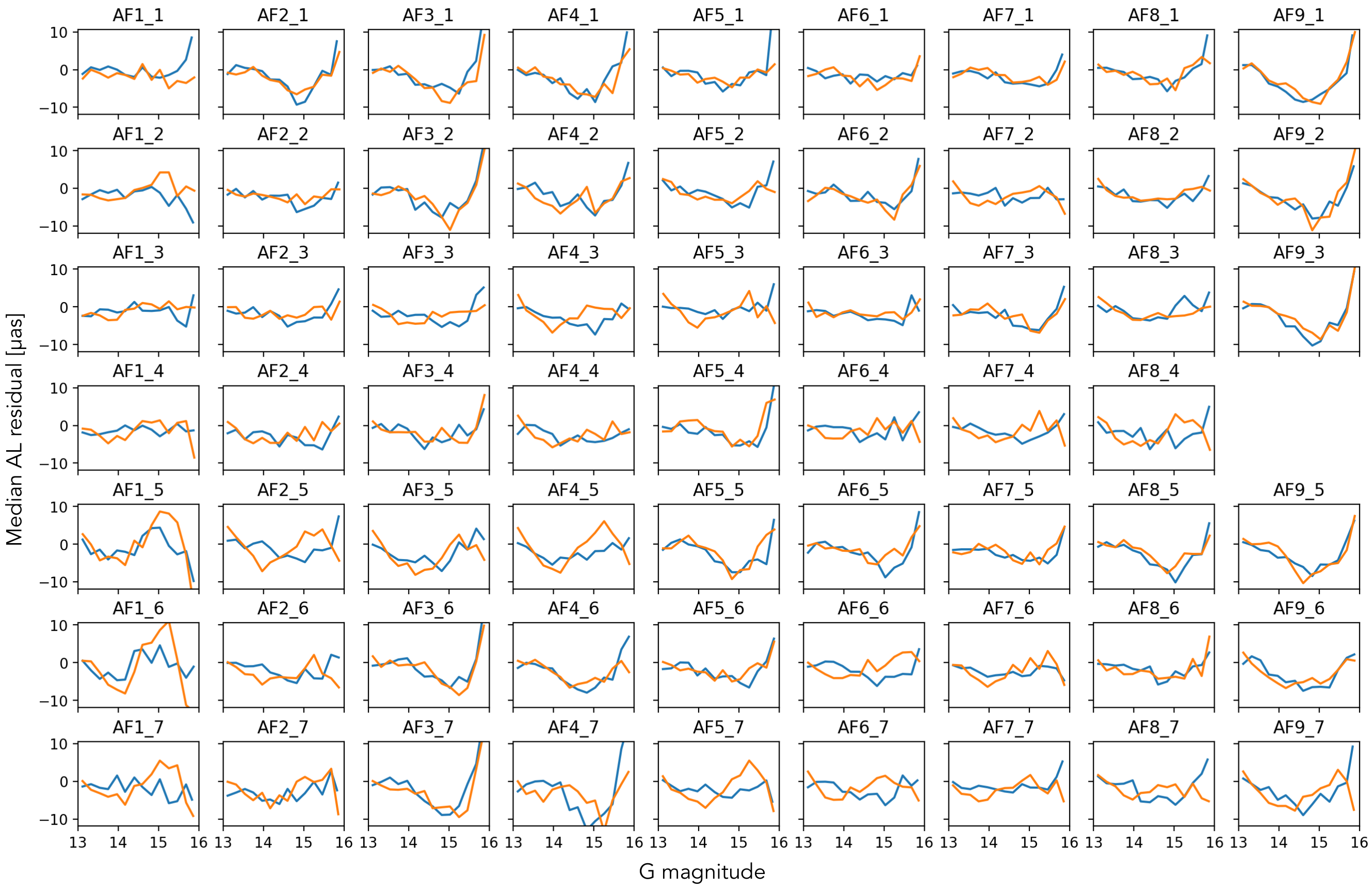}
  \caption{Median AL residual for WC1 vs.\ $G$ (in the range 13--16)
  for each of the 62 CCDs in the astrometric field (AF). Blue and orange curves are for the
  preceding and following FoV. See Fig.~3 in \citetads{2021A&A...649A...2L} for the labelling
  of the CCDs, and Fig.~A.5 in the same paper for the corresponding DR3 plot.
  \label{fig:gMagDep}}
\end{figure*}

Among the many diagnostic statistics computed per source in the primary astrometric
solution are the mean values of the AL and AC post-fit residuals for accepted observations
in the source update process. Ideally these should be close to zero, but deficiencies in the
AGIS calibration model (Sects.~\ref{sec:cal} and \ref{sec:glob}) could make the mean residuals
deviate systematically in the positive or negative direction.

The left panel of Fig.~\ref{fig:meanAlAcResVsG} shows mean AL residual versus $G$
magnitude for the 27.3~million primary sources in AGIS~4.8 (Sect.~\ref{sec:prim}). The black
curve is the median value, smoothed by a Gaussian kernel of standard deviation 0.01~mag,
and the shaded area shows the dispersion of mean residuals at a given magnitude (on average
there are 678 AL observations per source). Comparing with the corresponding diagram for
DR3 (Fig.~A.4 in \citeads{2021A&A...649A...2L}) shows a significant improvement especially
for magnitudes $G=6$--16 (WC0 and WC1), both in terms of the median and the dispersion
of the mean AL residual. In this magnitude interval the RSE of the mean AL residual for the
27.3~million primary sources in~AGIS~4.8 is 8.2~$\mu$as, compared
to 18.1~$\mu$as in the DR3 primary solution (8.8~million sources for $G=6$--16).
A major component of this improvement is the introduction of the dependence on the
AC scan rate, partitioned by gate/WC/magnitude as described in Sect.~\ref{sec:AC-rate-globals}
and Table~\ref{tab:acRate_partition}. The effect of the magnitude partitioning in steps of
0.25~mag is clearly seen in the diagram as a sawtooth pattern, in which the slope of each
`tooth' recalls the slope in the corresponding DR3 curve. For $G>16$ (WC2) the improvement
is marginal, but it is remarkable that the slope of the median versus $G$ is now negative in
this interval, where it was positive in DR3, at least for $G>17$.

The corresponding plot of the mean AC residual versus $G$ is in the right panel of
Fig.~\ref{fig:meanAlAcResVsG}. AC observations are normally only acquired for sources
brighter than $G\simeq 13$ observed in WC0; the mean number of AC observations per
source is 709 for $G<13$ and 0.4 for $G>13$. In fact no separate AC calibration is made
for WC1 and WC2 (see Table~\ref{tab:caldr4}), which explains the sudden increase in the
dispersion at $G\simeq 13$. In the interval $G=6$--13 (WC0) the RSE of the mean AC
residual per source is 68~$\mu$as in AGIS~4.8, compared with 213~$\mu$as in DR3.

As discussed in Appendix~A.3 of \citetads{2021A&A...649A...2L}, the CTI is probably a
major factor driving the systematics seen in the mean AL residuals. However, while the
CTI effects differ significantly between the different CCDs, the calibration depending on
the AC scan rate (Sect.~\ref{sec:AC-rate-globals}) is assumed to be the same for all the
astrometric CCDs. If the mean AL residual is computed per CCD and magnitude bin,
instead of per source, one therefore expects that significant CCD-dependent systematics
are still present in the DR4 data. That this is indeed the case is clearly shown in
Fig.~\ref{fig:gMagDep}.

\FloatBarrier

\section{Selected astrometric calibrations}
\label{sec:calib_model_appendix}

As introduced in Sect.~\ref{sec:cal}, the astrometric calibration model corrects for various instrumental effects, including geometric distortions and other systematic dependencies present in the AGIS input data. Here we briefly describe some selected aspects of the AL calibration model in more detail and provide some  examples.

\subsection{Geometric model}
\label{sec:cal_append_geom}

The geometric calibration model for DR4 is broadly similar in principle to that used for the DR3 astrometric solution \citep{2021A&A...649A...2L}. An analysis of the fitted parameters shows they exhibit stable and expected behaviour in most cases. For instance, consistency across different data partitions, such as the new gate/window class ($g^\star$) partition, is generally observed for the same CCD/FoV combination, which is characteristic of a well-constructed and well-constrained model.

\begin{figure}
	\centering
		\includegraphics[width=0.9\hsize]{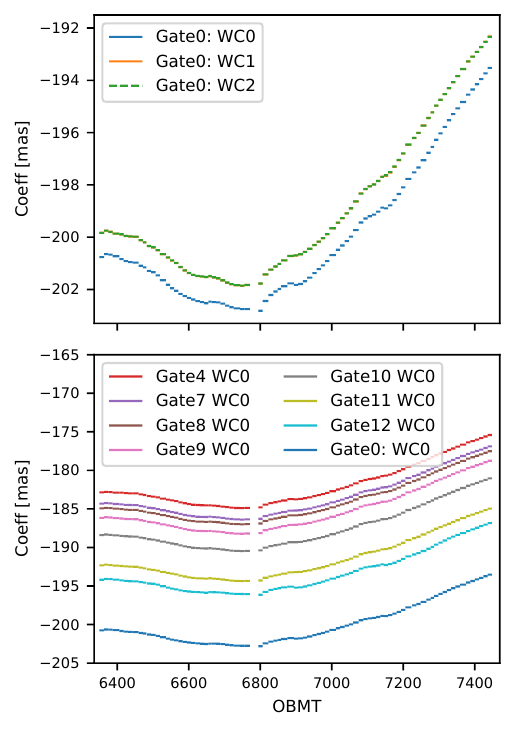}
		\caption{Example time evolution of the primary geometric AL shift coefficient ($\Delta\eta^{(1)}_{00}$) for one example CCD/FoV (row 5, AF3, P-FoV) over approx. 300 days. Top: Comparison for gate~0 across window classes 0, 1, and 2. Bottom: Comparison for window class 0 across all available gates (0, 4, 7--12). The y-axis shows the coefficient value in mas. The gap around revolution~6776 corresponds to a VPU switch-off in June 2018.}
		\label{fig:LargeScale_L0_gcg_comparison_2panel}
\end{figure}

Figure~\ref{fig:LargeScale_L0_gcg_comparison_2panel} illustrates this typical behaviour using the large-scale geometric AL $\Delta\eta^{(1)}_{00}$ coefficients for a specific CCD/FoV over approximately 300 days. These coefficients correspond to the $l=0, m=0$ basis function component of the primary large-scale AL geometric calibration (effect~1 in Table~\ref{tab:caldr4}, using the fine T1 time axis).
\begin{itemize}
    \item The top panel compares the $\Delta\eta^{(1)}_{00}$ coefficients for gate~0 across window classes 0, 1, and 2 (WC0, WC1, WC2). The coefficients for WC1 and WC2 are almost identical, showing good consistency even though they are derived from different subsets of observations. The WC0 coefficient is offset by less than 1~mas. This small difference is not unexpected, as WC0 observations are acquired in 2D windows, which thus require different  window modelling compared to WC1 and WC2 observations, as can be expected to display differing systematics.

    \item The bottom panel displays the same coefficients for WC0 observations across all eight available gates (0, 4, 7--12). The systematic offsets observed between the gates are geometric in origin. They arise primarily because the effective fiducial line, representing the reference point for the observation timing within the TDI integration, is located at different AL pixel coordinates on the CCD depending on the gate length. The magnitude of this offset (relative to the gate~0 calibration, for example)  increases for shorter gate lengths (e.g.\ the offset for gate~4 is larger than for Gate~12), reflecting the varying geometry of the integration windows relative to the CCD's physical structure.
\end{itemize}

The temporal variations are generally smooth, reflecting gradual changes in the instrument state. Discontinuities, such as the one visible around revolution~6776, typically correspond to known on-board events, usually aligned with the breakpoints in the time axes. This particular gap is due to a switch-off of a video processing unit (VPU) in June 2018. Large offsets often occur at such discontinuities when the events are more disruptive; in this case, the switch-off did not lead to a significant jump.

Though the geometrical calibration behaves nominally in most cases, some specific calibration units can exhibit anomalies. For example, for the AF9 device in row~3, the gate~4 calibration sometimes exhibits significant noise or instability in both FoVs. This particular anomaly stems from a known optical issue in which wavefront-sensor hardware mounted adjacent to this CCD degrades the light path reaching the detector region corresponding to the gate~4 integration interval (final TDI lines). This significantly impacts the image quality, leading to noisier and less reliable calibration parameters for this specific $g^\star$ partition and device.

\subsection{AC rate, magnitude, and colour dependencies}
\label{sec:cal_append_ac_mag_col}

A substantial part of the calibration development was focused on residual dependencies on AC scan rate, magnitude  and colour. These dependencies are particularly important because they can interact and propagate into systematic errors in the source astrometry. The AC-rate dependence is especially challenging owing to its correlation with the AL parallax factor; see Appendix~B of \citet{2021A&A...649A...2L}. An inadequately modelled magnitude dependence of an AC-rate-dependent centroid shift can therefore propagate into a magnitude-dependent parallax bias. Signal-dependent charge trapping and redistribution, together with changes in the charge distribution caused by AC smearing, can couple the magnitude and AC-rate dependencies; a detailed discussion of the underlying detector physics is beyond the scope of this paper.

The following examples illustrate selected magnitude and colour-dependent corrections fitted in the DR4 solution, highlighting their variation across CCDs, FoVs, gate/window-class partitions, and time. They are intended to show the behaviour of the residual corrections applied by AGIS, rather than to provide a complete characterisation of the interacting dependencies or their physical origins.

\begin{figure*} \centering \includegraphics[width=\textwidth]{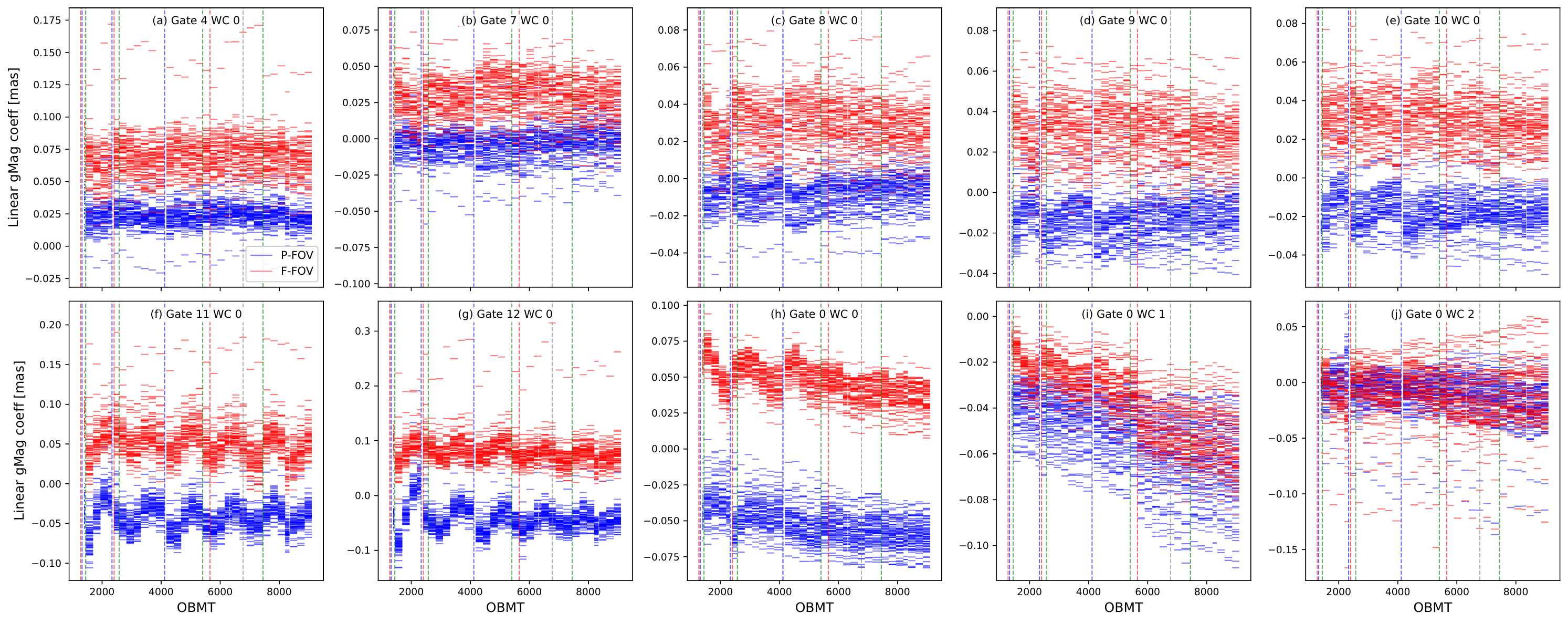} \caption{Time evolution of the calibration coefficients for the linear $G$-magnitude dependence (in mas), shown per CCD and separately for each FoV and $g^\star$ partition (panels a--j). Vertical dashed lines mark refocus events (green), decontaminations (blue), and the major solar event near OBMT~5650 (red). Grey vertical lines indicate the time-granule boundaries described in Table~\ref{tab:caldr4}. Note the different vertical scales across panels.} \label{fig:linear_gmag_calib_params} \end{figure*}

Figure~\ref{fig:linear_gmag_calib_params} shows the evolution of the linear $G$-magnitude coefficients, separately for each CCD, FoV, and $g^\star$ partition. Discontinuities coincide with decontamination and refocus events, indicating sensitivity to changes in the image profiles and their upstream modelling. Annual variations are particularly apparent for gates~11 and~12, while secular trends are prominent in the ungated observations. The latter are consistent with a contribution from accumulating radiation damage, although the coefficients alone do not establish its origin. A distinct change near OBMT~5650, coincident with a major solar event, is especially visible in WC2. These features illustrate the combined dependence of the residual magnitude corrections on detector response and image modelling.

\begin{figure*} \centering \includegraphics[width=\textwidth]{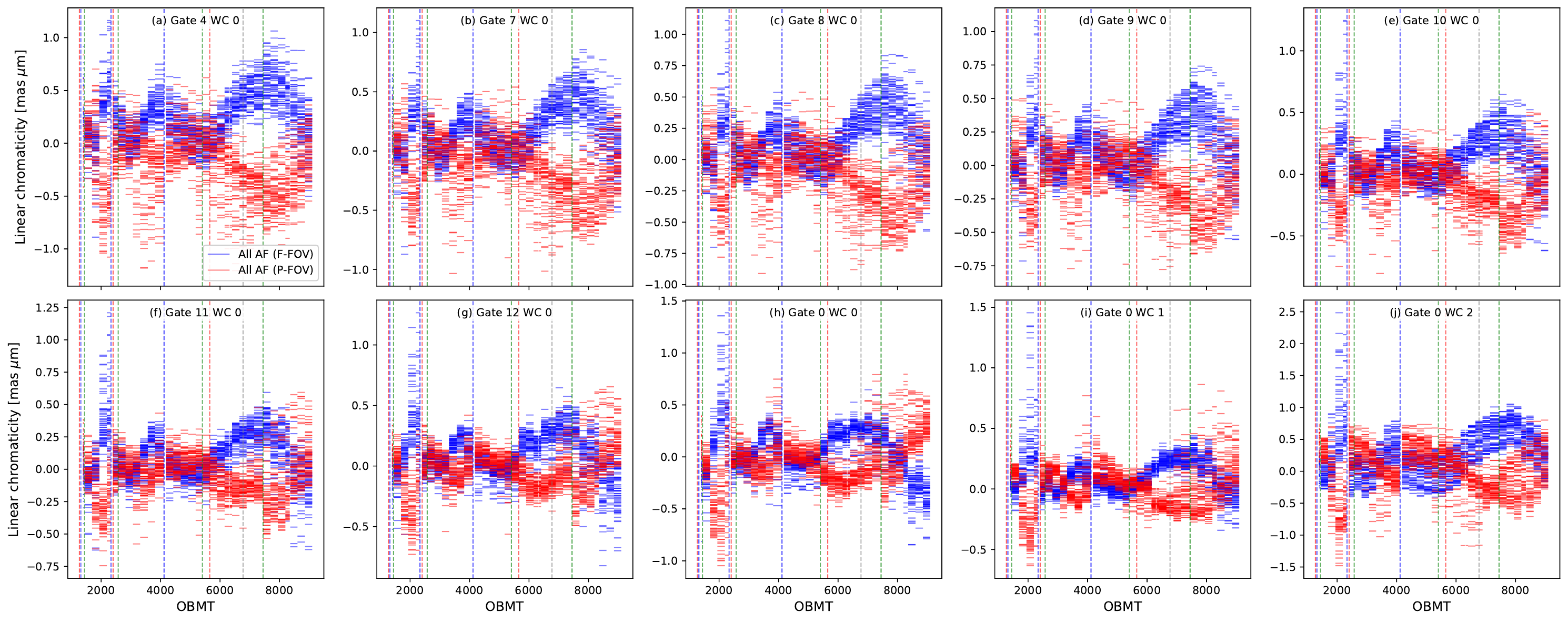} \caption{Time evolution of the calibration coefficients for the linear colour dependence, shown for all AF CCDs, separately for each FoV and $g^\star$ partition. The layout and event markers follow Fig.~\ref{fig:linear_gmag_calib_params}.} \label{fig:linear_chromaticity} \end{figure*}

Figure~\ref{fig:linear_chromaticity} shows the corresponding coefficients for the linear colour dependence. Within each FoV, their levels and temporal evolution are broadly similar across the ten $g^\star$ partitions and across CCDs, consistent with a substantial contribution from residual optical chromaticity and its upstream modelling. Compared with the EDR3 calibration (Fig.~A.6 of \citealt{2021A&A...649A...2L}), the DR4 coefficients show greater consistency between partitions and substantially smaller corrections for two-dimensional observations. This reduction is consistent with an improved treatment of chromaticity in IDU.

\subsection{Additional dependencies: calibrating CTI after trap state reset}
\label{sec:cal_append_add_deps}

The calibration model also addresses further dependencies, as outlined in Sect.~\ref{sec:cal}. Among these (as an example) is a specific CTI effect dependent on the time elapsed since the last commanded charge injection. By filling active traps, these periodic charge injection events reset the local CTI behaviour, leading to time-dependent centroid shifts for subsequent observations that must be calibrated.

\begin{figure*}
  \centering
  \includegraphics[width=\textwidth]{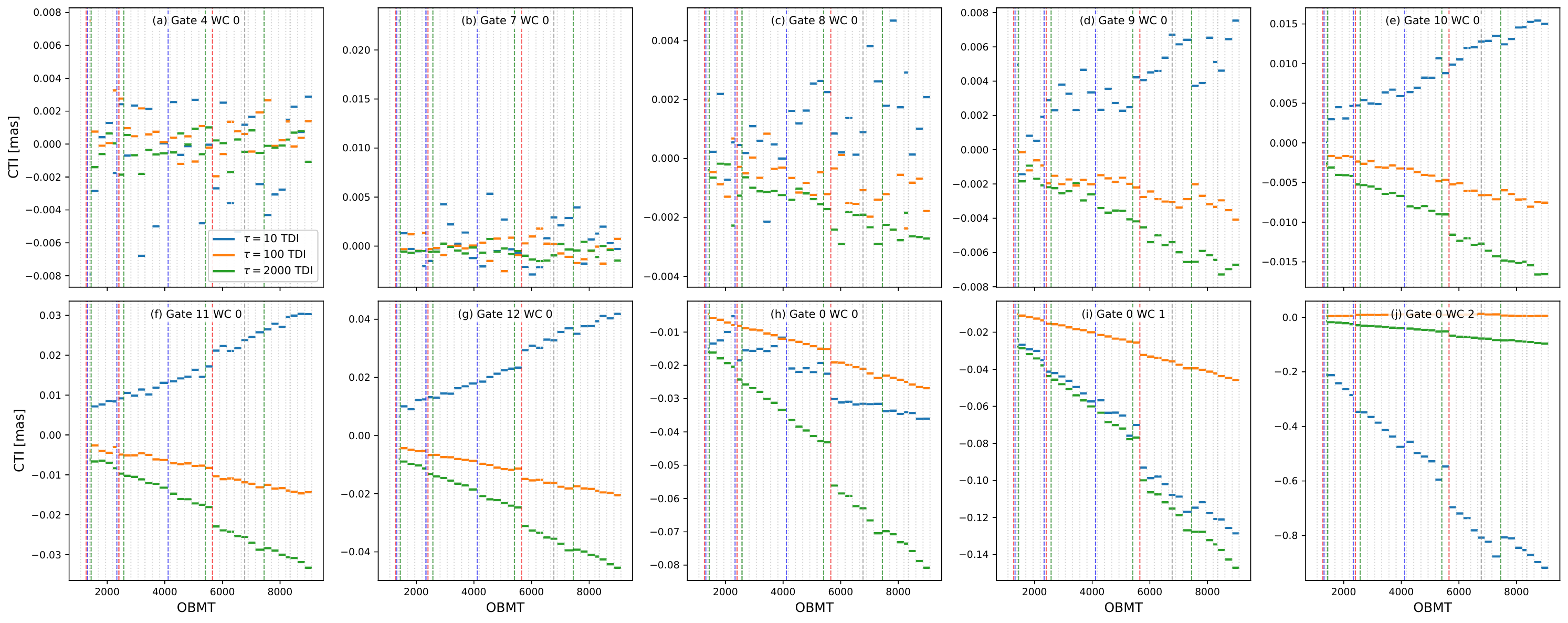}
  \caption{Time evolution of calibration coefficients (in mas) for CTI effects dependent on the time since the last charge injection, shown for the three exponential decay components with time constants $\tau=10$ TDI (blue), $100$ TDI (orange), and $2000$ TDI (green). Values shown are averages over all CCDs (coefficients are fitted per CCD and FoV).
  Note the different y-axis scales across panels.}
  \label{fig:cti_calib_params}
\end{figure*}

One specific model used to calibrate this CTI dependency approximates the charge release behaviour following a charge injection as a sum of three exponential decay functions. These reflect contributions from trap populations with different characteristic release times ($\tau$). Figure~\ref{fig:cti_calib_params} displays the time evolution of the fitted coefficients for these three components, corresponding to time constants $\tau=10$, $100$, and $2000$~TDI lines (where 1 TDI line is $\approx 1$~ms). These coefficients quantify the magnitude of the astrometric shift (in mas) attributed to charge release associated with each time constant, shown here averaged over all CCDs for each $g^\star$ partition.

The figure illustrates several key features of this CTI calibration:
\begin{itemize}
    \item A general trend of decreasing coefficients (typically becoming more negative) over the mission. This gradual degradation is consistent with accumulating radiation damage from galactic cosmic rays, which increases the density of charge traps in the silicon over time.
    \item Abrupt step-changes in the coefficients, which are temporally correlated with significant energetic events from the Sun. Increases in the CTI effect are particularly visible following known coronal-mass-ejection impacts (e.g.\ near revolution 5650, marked by the red dashed line), likely due to rapid generation of new traps. Other discontinuities align with decontamination and refocus events (blue and green dashed lines) illustrating their entanglement with the PSF and with the PSF model used in IDU.
    \item Clear differences in the magnitude and evolution of the coefficients depending on the $g^\star$ partition (large signal level variations), and the specific time constant ($\tau$), highlighting the complexity of the underlying CTI phenomena.
\end{itemize}

The fitted coefficients also differ between the two FoVs for the same CCD. Such differences are consistent with the differing image profiles in the two FoVs, which can produce different effective centroid responses to the same underlying detector trap population. The coefficients therefore characterise the residual astrometric response rather than the detector properties alone.

Some components exhibit more complex temporal behaviour, particularly the $\tau=100$ TDI component in certain WC0 partitions. This behaviour has been traced to limitations in the modelling of the charge-release background for gated observations, which leave residual dependencies to be absorbed by the astrometric calibration. The broad evolution of the coefficients is consistent with the increasing charge trapping seen in independent CCD diagnostics, whose full-mission evolution is described by \citet{DR4-DPACP-135}. They therefore provide a useful indication of the evolution of radiation-induced CTI, although their detailed behaviour also depends on image and background modelling and cannot be attributed uniquely to individual trap populations.

\FloatBarrier

\section{Astrometric GoF statistics}
\label{sec:statSol}

The core astrometry in \textit{Gaia} DR4 includes goodness-of-fit (GoF)
statistics that provide information on the quality of the solution for a given
source, namely
\gacs{astrometric\_chi2\_al}, \gacs{ruwe}, \gacs{astrometric\_gof\_al},
and \gacs{astrometric\_excess\_noise}.
These fields were given also in DR3, and retain their nominal meaning in DR4;
however, in DR4 the last three have been rescaled in a way that will, in most cases,
make them more relevant for their intended purpose. This Appendix describes
how this was done. Table~\ref{tab:notation} gives an overview of the various
GoF statistics in \textit{Gaia} DR2, DR3, and DR4, and their interrelations.

\begin{table*}[t]
\caption{Notations for some GoF statistics, and their names in
\textit{Gaia} DR2, DR3, and DR4.\label{tab:notation}}
\begin{tabular}{lllll}
\hline\hline
Description & Notation & Eq. & Field in DR2 and DR3 & Field in DR4 \\
\hline
chi-square & $\chi^2$ & (\ref{eq:s02})
& \gacs{astrometric{\_}chi2{\_}al}  &
\gacs{astrometric{\_}chi2{\_}al} \\
unit weight error (UWE) & $u$ & (\ref{eq:uwe}) & -- & -- \\
standard score &
$z$ & (\ref{eq:z3}) & \gacs{astrometric{\_}gof{\_}al} (DR2)  & -- \\
source excess noise &
$\epsilon$ & -- & \gacs{astrometric{\_}excess{\_}noise} &
\gacs{agis\_source{\_}excess{\_}noise}\tablefootmark{a} \\
significance of $\epsilon$ &
$D$ & (\ref{eq:s03}) & \gacs{astrometric{\_}excess{\_}noise{\_}sig} & -- \\
\hline
scaled (renormalised) UWE &
$u_\text{S}$ & (\ref{eq:ruwe0}) & \gacs{ruwe} & -- \\
scaled standard score &
$z_\text{S}$ & (\ref{eq:zS}) & \gacs{astrometric{\_}gof{\_}al} (DR3) & -- \\
\hline
rescaled UWE & $u_\text{R}$ & (\ref{eq:uR}) & -- & \gacs{ruwe} \\
rescaled standard score &
$z_\text{R}$ & (\ref{eq:gof}) & -- & \gacs{astrometric{\_}gof{\_}al} \\
rescaled source excess noise &
$\epsilon_\text{R}$ & (\ref{eq:epsR}) & -- & \gacs{astrometric{\_}excess{\_}noise} \\
significance of $\epsilon_\text{R}$ & $D_\text{R}$ & (\ref{eq:s03R}) & --
& --\tablefootmark{b}  \\
\hline
\end{tabular}
\tablefoot{The three panels show, from top to bottom, the formal, scaled, and
rescaled statistics.\\
\tablefoottext{a}{This field only appears in the \gacs{epoch\_astrometry} table.}
\tablefoottext{b}{Not given, but in practice equivalent to $\max(0,z_\text{R})$.}
}
\end{table*}

\subsection{Chi-square, ruwe, and standard score}
\label{sec:statSolGof}

The AL chi-square of the solution is given by
\begin{equation}\label{eq:s02}
\chi^2 = \sum_l \frac{R_l^2\, w_l}{\tilde{\sigma}_l^2}\, ,
\end{equation}
where $R_l$ and $w_l$ are the residuals and downweighting factors in the secondary solution,
$\tilde{\sigma}_l$ is the known AL uncertainty of the observation, and the sum is
taken over the AL observations $l$ of the source. The known uncertainty of the
observation is a combination of the centroid uncertainties from IPD and from the calibration
(Sect.~\ref{sec:excess_noise}),
\begin{equation}\label{eq:s02a}
\tilde{\sigma}_l^2=\sigma_{\text{IPD},l}^2+\epsilon_{\text{cal},l}^2 \, .
\end{equation}
In the secondary solution, $w_l$ is set to 1 or 0 depending on whether the
observation was accepted or not (Sect.~\ref{sec:sec}); thus, $n_\text{obs}=\sum_l 1$
($=\gacs{astrometric\_n\_obs\_al}$) is the total number of AL observations considered
in the solution, $n_\text{good}=\sum_l w_l$ ($=\gacs{astrometric\_n\_good\_obs\_al}$)
is the number actually used, and
\begin{equation}\label{eq:dof}
\nu = n_\text{good} - N \,
\end{equation}
is the number of degrees of freedom, with $N=6$ the number of parameters solved.
The unit weight error (UWE) is then
\begin{equation}\label{eq:uwe}
u = \sqrt{\chi^2/\nu} \, .
\end{equation}
In the idealised case when the data are fully consistent with the standard source model,
and the errors are independent normal variates with zero mean and variance
$\sigma_l^2+\epsilon_\text{cal}^2$, we expect $\chi^2$ to follow the chi-squared
distribution with $\nu$ degrees of freedom; in particular $\text{E}(\chi^2)=\nu$ and
$\text{Var}(\chi^2)=2\nu$. The distribution of $u$ under the same assumptions is
complicated, but asymptotically (for large $\nu$) we have
$\text{E}(u)\simeq 1$ and $\text{Var}(u)\simeq 1/(2\nu)$. Because the distributions
of $\chi^2$ and $u$ depend on $\nu$, it is convenient to transform them to a
standard score $z$, which under the same assumptions will have a standard normal
distribution ${\cal N}(0,1)$, and hence $\text{E}(z)=0$, $\text{Var}(z)=1$. The exact
transformation is
\begin{equation}\label{eq:z0}
z = \Phi^{-1}\left(F_{\chi^2}(\chi^2;\nu)\right)\, ,
\end{equation}
where $F_{\chi^2}$ is the cumulative chi-squared distribution and $\Phi^{-1}$
is the inverse cumulative standard normal distribution. When $\nu$ is not very small,
Eq.~(\ref{eq:z0}) can be approximated by means of elementary functions, and we use
the well-known cube-root transformation \citepads{1931PNAS...17..684W}
\begin{equation}\label{eq:z3}
z = \frac{(\chi^2/\nu)^{1/3}-(1-2/9\nu)}{\sqrt{2/9\nu}}={\cal G}(u; \nu)
\end{equation}
where
\begin{equation}\label{eq:zG}
{\cal G}(u; \nu)=\sqrt{\frac{9\nu}{2}}\left[u^{2/3}-1+\frac{2}{9\nu}\right] \,
\end{equation}
denotes the transformation used to `gaussianise' the UWE.
In \textit{Gaia} DR2 this $z$ was given as \gacs{astrometric\_gof\_al}.%
\footnote{The standard score computed by Eq.~(\ref{eq:z3}) was used as a concise
representation of the astrometric goodness-of-fit both in the original
\textsc{Hipparcos} Catalogue \citep{1997ESASP1200.....E}, where it was called `F2',
and in the re-reduced data \citep{2007ASSL..350.....V}, where it was called `gof', or
`F2' in the version on CDS/VizieR. The other main quality indicator in the
\textsc{Hipparcos} Catalogue was the percentage of rejected data, denoted `F1'.\label{fn:F2}}

\begin{figure}
\centering
\includegraphics[width=8cm]{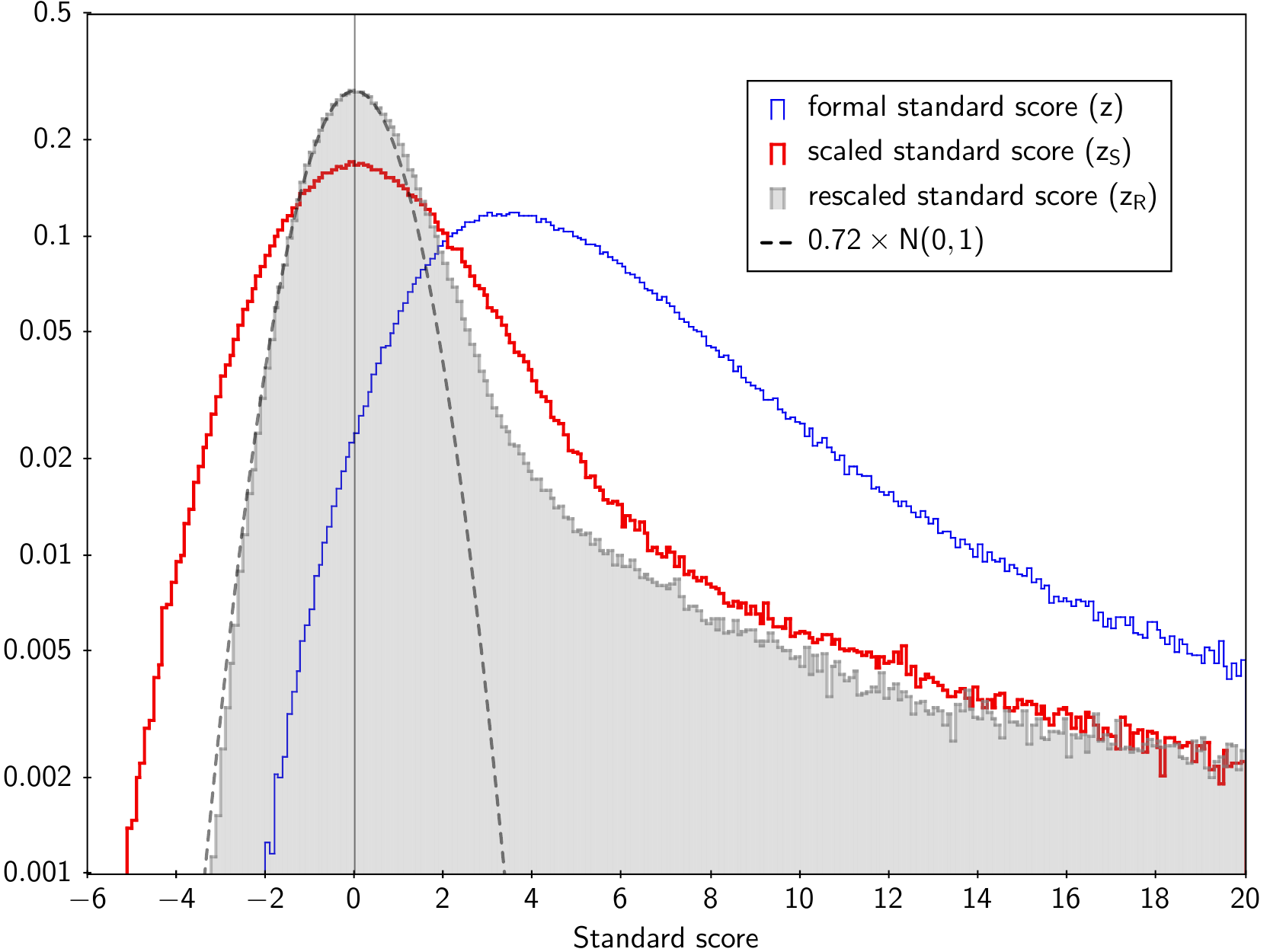}
\caption{Distribution of the different versions of the standard score for \textit{Gaia} DR4 sources with $10<G<11$~mag. The thin blue and thick red curves show the standard score $z$ and scaled standard score $z_\text{S}$, respectively; the filled grey histogram shows the rescaled standard score $z_\text{R}$. The dashed curve shows the unit normal distribution ${\cal N}(0,1)$, scaled to fit the negative flank of the rescaled distribution.
  \label{fig:standardScore}}
\end{figure}

In DR2 and DR3 it was noted that the distributions of $u$ and $z$ deviated
much more from the expected distributions, especially for red and blue stars,
than could reasonably be explained by the presence of binaries and other problematic
sources. This was clearly an undesirable effect of residual calibration errors, and the
remedy used was to scale the UWE by an empirical function of magnitude and colour,
\begin{equation}\label{eq:ruwe0}
u_\text{S} = \frac{u}{u_0(G,C)} \, ,
\end{equation}
where $u_0(G,C)$ was estimated as the 41st percentile of $u$ for sources of a given
magnitude and colour index $C=G_\text{BP}-G_\text{RP}$. This $u_\text{S}$ is the
renormalised unit weight error given in the field \gacs{ruwe} of DR2 and DR3.
In DR3, the field \gacs{astrometric\_gof\_al} instead contained, for consistency, the
gaussianised quantity
\begin{equation}\label{eq:zS}
z_\text{S} = {\cal G}(u_\text{S}; \nu) \, .
\end{equation}
For \textit{Gaia} DR4 a similar procedure was used to calculate $u_\text{S}$, except
that $C=\hat{\nu}_\text{eff}$ was used as colour argument in Eq.~(\ref{eq:ruwe0}),
and that $u_0$ was estimated from the 39th percentile of $u$ for $G>13$, and from
the 32nd percentile of $u$ for $G<13$. These percentiles were found to be convenient
proxies for the mode of $z$ at all magnitudes.

\begin{figure}
\centering
\includegraphics[width=8cm]{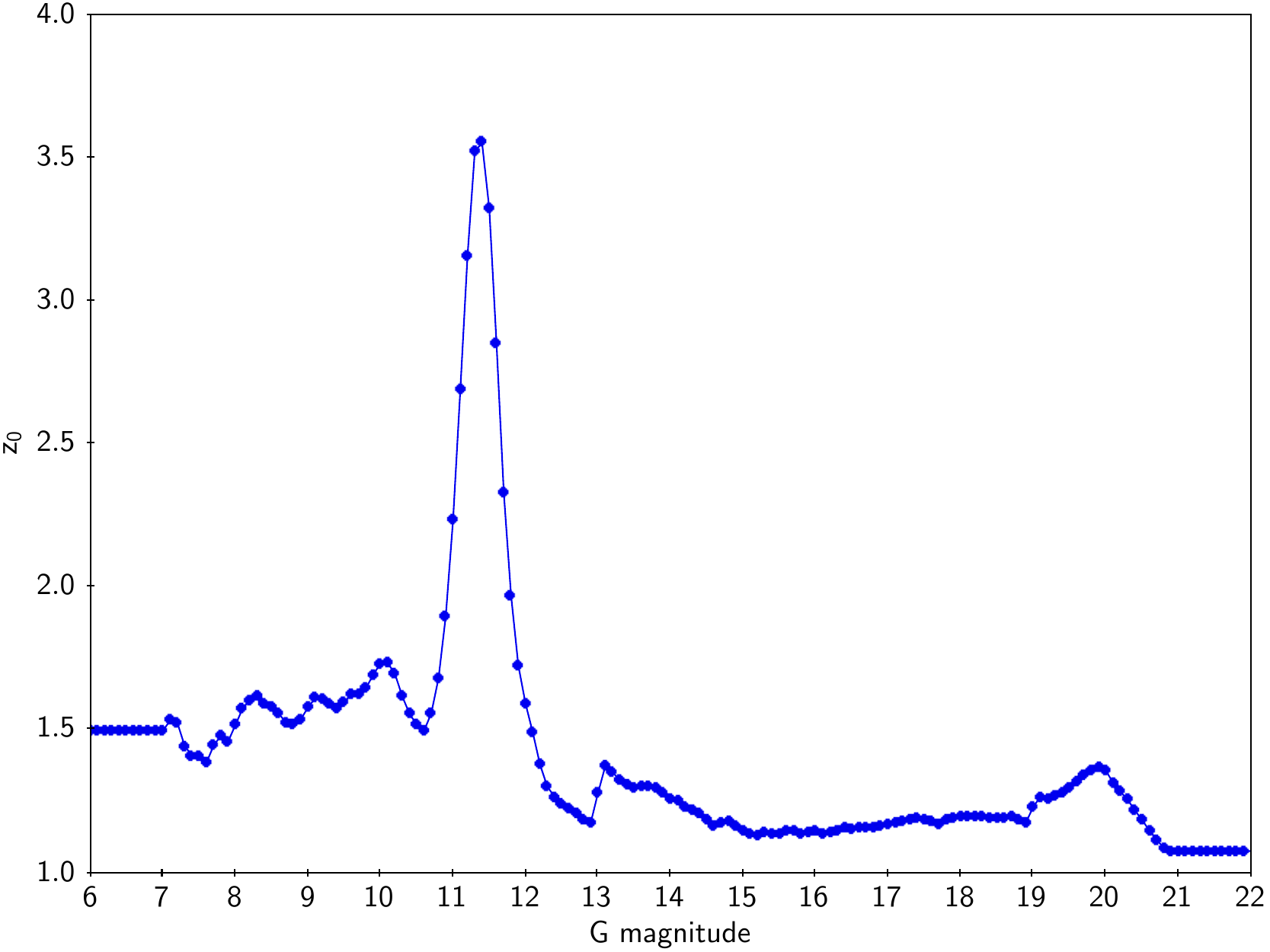}
\caption{Function $z_0(G)$ used in Eq.~(\ref{eq:gof}). Linear interpolation is used
between the data points, and constant values are assumed for $G\le 7$ and $G\ge 21$.
  \label{fig:z0vsG}}
\end{figure}

However, in DR4 the field called \gacs{ruwe} was redefined to contain the rescaled
quantity $u_\text{R}$ obtained by a further transformation. The background to this
is illustrated in Fig.~\ref{fig:standardScore}, showing three successive versions of
the standard score for the 0.66~million sources with $10<G<11$ with complete
core astrometry in DR4. The thin blue envelope shows the distribution of the
standard score $z$ according to Eq.~(\ref{eq:z3}). This is essentially what would have
been given as \gacs{astrometric\_gof\_al} if we still followed the DR2 recipe. Owing to
the unmodelled calibration errors, it has a mode at $z\simeq 3.5$, and if one were
to apply a nominal criterion such as $z>3$ to filter out `bad' sources, 76\% of the
sources would have been rejected. The thick red envelope shows the distribution of
the scaled standard score $z_\text{S}$ (Eq.~\ref{eq:zS}) for the same sample. The mode
is now at $z_\text{S}\simeq 0$, as was the goal of the scaling in Eq.~(\ref{eq:ruwe0}).
If we had followed the DR3 recipe, this is what \gacs{astrometric\_gof\_al} would contain.
It is clearly much better than $z$; for example only 28\% of the sample has
$z_\text{S}>3$. But the core of the distribution is still significantly wider than the
expected normal distribution of unit standard deviation, shown by the dashed curve.
This suggests that $z_\text{S}$ overestimates the `true' standard score. To rectify
this, the following rescaling was applied,
\begin{equation}\label{eq:gof}
z_\text{R} = \frac{z_\text{S}}{z_0(G)} \, ,
\end{equation}
where $z_0(G)$ is the function shown in Fig.~\ref{fig:z0vsG}. The resulting
distribution, shown by the filled grey histogram in Fig.~\ref{fig:standardScore}, looks more reasonable and has
$z_\text{R}>3$ for 20\% of the sample.
The function $z_0(G)$ was numerically determined by fitting the negative
flank of the rescaled distribution to the expected unit width normal distribution,
as can be seen in Fig.~\ref{fig:standardScore}. The required scaling of ${\cal N}(0,1)$
suggests that 72\% of this particular sample agrees (in some sense) with the standard
source model -- this percentage is found to increase almost monotonically with
magnitude up to $\simeq 94$\% around $G=20$.

The quantity given as \gacs{ruwe} in DR4 is the rescaled UWE obtained by the inverse
cube-root transformation
\begin{equation}\label{eq:uR}
u_\text{R} = {\cal G}^{-1}(z_\text{R}; \nu) \, .
\end{equation}
The somewhat convoluted path to the GoF statistics in DR4 is summarised in the
following graph:
\begin{equation}
\begin{CD}
\chi^2 @>\displaystyle{\text{(\ref{eq:uwe})}}>> u @>\displaystyle{\text{(\ref{eq:ruwe0})}}>>
u_\text{S} @. u_\text{R}\rlap{~(\gacs{ruwe})}\\[-3pt]
@. @V\displaystyle{\cal G~}VV @V\displaystyle{\cal G~}VV
@AA\displaystyle{~\cal G}^{-1}A\\[-7pt]
@. z  @. z_\text{S} @>\displaystyle{\text{(\ref{eq:gof})}}>>
z_\text{R}\rlap{~(\gacs{astrometric\_gof\_al})}
\end{CD}
\end{equation}

\subsection{Source excess noise}
\label{sec:statSolEn}

The source excess noise (field \gacs{astrometric\_excess\_noise})
is an alternative way to quantify the discrepancy between the observations of a source
and the fitted standard model, taking into account the known uncertainties
$\tilde{\sigma}_l$ (Eq.~\ref{eq:s02a}) of the individual observations.
Whereas the UWE (or \gacs{ruwe}) can be interpreted as a dimensionless, multiplicative
correction to the uncertainties, the source excess noise $\epsilon$ is a non-negative,
additive correction, expressed as an angle in mas. $\epsilon=0$ indicates a perfect fit.
The source excess noise may be useful in cases where the model misfit can be given a
physical interpretation, for example in terms of the angular extent of the object or of
its orbit.

The procedure for fitting the standard source model to the AL observations is outlined
in Sect.~\ref{sec:sec}. In the final iteration, the downweighting factors $w_l$ are kept fixed
(at 0 or 1), and the source parameters are adjusted to minimise the quantity
\begin{equation}\label{eq:Qsen}
Q = \sum_l \frac{R_l^2\, w_l}{\tilde{\sigma}_l^2 + \epsilon^2}\, ,
\end{equation}
using the smallest value of $\epsilon$ for which the minimised $Q\le\nu$. Comparison
with Eqs.~(\ref{eq:s02}), (\ref{eq:uwe}), and (\ref{eq:z3}) shows that $\epsilon=0$ if
$\chi^2\le\nu$, $u\le\nu\simeq 1$, or $z\le\sqrt{2/9\nu}\simeq 0$.
\textit{Gaia} DR2 and DR3 also gave the significance of $\epsilon$, computed as
\begin{equation}\label{eq:s03}
D = \begin{cases}
~0 & \text{if $\chi^2\le\nu$,}\\
~\left(\chi^2-\nu\right)/\sqrt{2\nu} & \text{otherwise.}
\end{cases}
\end{equation}

The transformation of $u$ and $z$ discussed above was motivated by the empirical
fact that the formal uncertainties $\tilde{\sigma}_l$ in Eq.~(\ref{eq:s02}) are generally
underestimated, leading to an overestimation of $\chi^2$. The same effect will
result in an overestimation of $\epsilon$ in Eq.~(\ref{eq:Qsen}) when $\epsilon>0$.
In DR4, having replaced $u$ and $z$ by their rescaled equivalents $u_\text{R}$ and
$z_\text{R}$, it is desirable to make a corresponding transformation of $\epsilon$
for consistency. Unfortunately, there is no strict procedure for this based on the
summary statistics calculated in the secondary solutions; it would require going back
to the individual observations, which was not deemed worthwhile. However, on the
assumption that all the accepted AL observations of a given source have approximately
the same $\tilde{\sigma}_l$, a rescaled source excess noise can be derived as
\begin{equation}\label{eq:epsR}
\epsilon_\text{R} = \begin{cases}
~0 & \text{if $u\le1$ or $u\le u_0(G,C)$,}\\[3pt]
~\epsilon\sqrt{\displaystyle\frac{u^2-u_0(G,C)^2}{u^2-1}}
& \text{otherwise.}
\end{cases}
\end{equation}
This statistic is given as \gacs{astrometric\_excess\_noise} in DR4.
The significance of $\epsilon_\text{R}$ can be obtained by inserting
$u_\text{R}^2\nu$ for $\chi^2$ in Eq.~(\ref{eq:s03}); the result is
\begin{equation}\label{eq:s03R}
D_\text{R} = \begin{cases}
~0 & \text{if $u_\text{R}\le 1$,}\\
~\left(u_\text{R}^2-1\right)\sqrt{\nu/2} & \text{otherwise.}
\end{cases}
\end{equation}
Under the (null) hypothesis that $u_\text{R}^2\nu$ has the chi-squared distribution
with $\nu$ degrees of freedom, we have $\text{E}(u_\text{R}^2)=1$ and
$\text{Var}(u_\text{R}^2)=2/\nu$. It is then clear that $D_\text{R}$, for positive
values, is simply a crude approximation of the standard score, for which $z_\text{R}$
provides a much better approximation. The statistic $D_\text{R}$ is therefore
not given in DR4. If an equivalent statistic is needed, one may use $\max(0,z_\text{R})$.

While DR4 gives $\epsilon_\text{R}$ as \gacs{astrometric\_excess\_noise},
the original (unscaled) value $\epsilon$ is also provided, but only in the
epoch astrometry table. It is preserved to make it possible to
reproduce the AGIS solution for a particular source from its epoch astrometry.
The total variance of an observation must then be taken as
\begin{multline}\label{eq:epsAgis}
\tilde{\sigma}_l^2+\epsilon^2 =(\gacs{centroid\_pos\_error\_al})^2\\
+(\gacs{agis\_source\_excess\_noise})^2 \,.
\end{multline}
Naturally, if an alternative source model (e.g.\ an orbital solution) is fitted to
the data, the source excess noise term should be omitted or re-evaluated.

\FloatBarrier

\section{Details on local plane coordinates for epoch astrometry and epoch images}
\label{LPC_details}

\subsection{Reproducing core astrometry using epoch astrometry data}
\label{sec:LpcSrc}

The epoch astrometry provides all the information needed to reproduce the
core astrometry results for a given source. The five astrometric parameters
plus the pseudocolour, with their uncertainties and correlations as well as all
other solutions statistics, such as the number of good and bad observations,
chi-square, and excess noise. Because of small implementation differences between
AGIS and the generation of epoch astrometry, it will not be possible to
reproduce the core astrometry to full numerical precision, and
differences of the order of 1~$\mu$as (with larger ones in rare cases) should be expected.
An example cause for such differences is discussed in Sect.~\ref{sec:weights-outliers}.

In the following we give the requisite formulation of the standard source model in LPCs,
but without technical details on how it can be fitted to the epoch astrometry%
\footnote{A Python implementation of the solution algorithm employing the standard
source model is available at \url{https://www.cosmos.esa.int/web/gaia/gaia-source-update}.}
This also serves as a basis for various extended source models; one example is
given further below.

We start by deriving the path of the source in local celestial coordinates $(a,d)$
for the standard source model in Sect.~\ref{sec:source}. Using that
$(\alpha_0,\delta_0)=(\alpha,\delta)$ we find by means of
Eqs.~(\ref{eq2}) and (\ref{eq:Src1}),
\begin{equation}\label{eq:Lpc1}
\left.\begin{aligned}
a(t_\text{B}) &= \frac{\tau\mu_{\alpha*}+f_a(t)\varpi}{1+\tau\mu_r+f_r(t)\varpi}\\
\\[-10pt]
d(t_\text{B}) &= \frac{\tau\mu_{\delta}+f_d(t)\varpi}{1+\tau\mu_r+f_r(t)\varpi}
\end{aligned}~~\right\}
\end{equation}
where $\tau=t_\text{B}-t_\text{ep}$ and
\begin{equation}\label{eq:Lpc2}
\left.\begin{aligned}
f_a(t) &=-\vec{p}_0'\vec{b}_\text{G}(t)/A_\text{u} \\
f_d(t) &=-\vec{q}_0'\vec{b}_\text{G}(t)/A_\text{u} \\
f_r(t) &=-\vec{r}_0'\vec{b}_\text{G}(t)/A_\text{u}
\end{aligned}~\right\}
\end{equation}
are the parallax factors in $a$, $d$, and in the radial direction (all of which are of
the order of unity).

Several important observations can be made concerning these expressions. To begin
with, they are exact under the assumptions of the standard source model described in
Sect.~\ref{sec:source}. That model and thus the above equations are non-linear in $t_\text{B}$, but to the first order in the small
quantities that are proportional to the parallax or proper motion, the denominator
can be set to 1, in which case the path in $(a,d)$ as a function of $t_\text{B}$ is seen
to be uniform along a straight line, only modulated by the parallax effect. Recalling
that the radial proper motion $\mu_r=v_r\varpi/A_\text{u}$ is proportional to
$\varpi$, we see that this is a good approximation whenever the parallax is small.
Expanding Eq.~(\ref{eq:Lpc1}) in powers
of the small quantities shows that the dominant second-order terms are
$-\tau^2\mu_{\alpha*}\mu_r$ in $a$, and
$-\tau^2\mu_{\delta}\mu_r$ in $d$; these are the well-known
perspective acceleration terms \citepads{1981ASSL...85.....V}. Among the 32.66~million
(bright) sources in \textit{Gaia} DR4 that have both radial velocities and full astrometry,
the calculated perspective effect after 10~yr exceeds 1~$\mu$as for 88.97\%,
10~$\mu$as for 45.90\%, and 100~$\mu$as for 10.88\%  of the sources.

Secondly, the use of $t_\text{B}$ as the time argument in Eq.~(\ref{eq:Lpc1}),
rather than $t$, eliminates the need for the user to consider the
barycentric correction when modelling the motion in the $(a,d)$ coordinates
(the same remark applies to the orbital motion terms in Eq.~\ref{eq4}).
The parallax factors and $\vec{b}_\text{G}$, however,
must be evaluated at $t$, not $t_\text{B}$. But because this is only done
when the LPCs are generated, the subsequent user of the LPCs has no need for $t$.
The parallax factors $f_a$, $f_d$, and $f_r$ are not directly given in the epoch
astrometry tables, which however give $f_w$ and $f_z$ (the parallax factors in local
scan coordinates $w$ and $z$), from which
\begin{equation}\label{eq8}
\left.\begin{aligned}
f_a &= f_w\sin\theta - f_z\cos\theta \\
f_d &= f_w\cos\theta + f_z\sin\theta
\end{aligned}\,\,\right\} \,
\end{equation}
in analogy with Eq.~(\ref{eq5}).
The epoch astrometry tables also give the barycentric correction $\Delta t$ (Eq.~\ref{eq:Src3}),
from which the radial parallax factor is obtained as
\begin{equation}\label{eq:fr}
f_r=-\Delta t/\tau_A\,,
\end{equation}
where $\tau_A=A_\text{u}/c=499.004783836156~\text{s}$ is the astronomical
unit in light-seconds.

Equation~(\ref{eq:Lpc1}) was derived on the assumption that the reference point
$(\alpha_0,\delta_0)$ coincides with the DR4 astrometric parameters $(\alpha,\delta)$.
This explains why the numerators do not have any term representing a constant
positional offset at the reference epoch ($t_\text{B}=t_\text{ep}$). However, when fitting the
standard source model (or indeed any source model) to the epoch data, it is necessary
to include the barycentric position at $t_\text{ep}$ among the unknown parameters.
This is done by adding the parameters $a_\text{ep}$ and $d_\text{ep}$ in
Eq.~(\ref{eq:Lpc1}), so that for example the numerator in the expression for
$a(t_\text{B})$ reads $a_\text{ep}+\tau\mu_{\alpha*}+f_a(t)\varpi$.
These two parameters represent the offset of the barycentric coordinate direction
from the reference point at time $t_\text{ep}$, and in the fitting they should come
out very close to zero, but with relevant uncertainties and correlations with
other unknowns. Applying the transformation to $(w,z)$ coordinates
(Eq.~\ref{eq5}) and appending the pseudocolour terms ultimately gives
\begin{equation}\label{eq:Lpc3}
\left.\begin{aligned}
&w(t_\text{B}) =\\
&~~~~~\frac{sa_\text{ep}+cd_\text{ep}+\tau\,
(s\mu_{\alpha*}+c\mu_\delta)+f_w(t)\varpi}{1+\tau\mu_r+f_r(t)\varpi}
-C_w\Delta\nu_\text{eff}\\
\\[-10pt]
&z(t_\text{B}) =\\
&~~~~~\frac{-ca_\text{ep}+sd_\text{ep}+\tau\,
(-c\mu_{\alpha*}+s\mu_{\delta})+f_z(t)\varpi}{1+\tau\mu_r+f_r(t)\varpi}
-C_z\Delta\nu_\text{eff}\\
\end{aligned}~\right\},
\end{equation}
where $\Delta\nu_\text{eff}$ is the correction to the effective wavenumber
$\tilde{\nu}_\text{eff}$ used in astrometry (Eq.~\ref{eq:NuEff}),
$C_w=\partial w/\partial\nu_\text{eff}$ and $C_z=\partial z/\partial\nu_\text{eff}$.
For brevity we have put $s=\sin\theta$, $c=\cos\theta$. The pseudocolour is obtained
as $\hat{\nu}_\text{eff}=\tilde{\nu}_\text{eff}+\Delta\nu_\text{eff}$. In terms of the
colour factors given in the epoch astrometry we have
$C_w=\gacs{colour\_factor\_al}$ and $C_z=\gacs{colour\_factor\_ac}$.
The pseudocolour terms in Eq.~(\ref{eq:Lpc3}) have the negative sign because they
are actually corrections to the coordinates $w(t_\text{B})$, $z(t_\text{B})$ given
in the epoch astrometry.%
\footnote{The $w$ in $C_w=\partial w/\partial\nu_\text{eff}$ refers to the `observed'
AL coordinate in the left-hand side of Eq.~(\ref{eq:Lpc3}), and similarly for $z$.
By contrast, the $w$ in the parallax factor $f_w=\partial w/\partial\varpi$ refers
to the `calculated' AL coordinate given by the rational expression in the right-hand side.}

As an example of how more general source models can
be formulated in terms of the LPCs, consider an astrometric binary in which the
centre of mass moves according to the standard source model of
Sect.~\ref{sec:source}, with the observed point in a Keplerian orbit around
the centre of mass:
\begin{equation}\label{eq4}
\left.\begin{aligned}
a(t_\text{B}) &= \frac{a_\text{ep} + \tau\mu_{\alpha*} + f_a(t)\varpi
+ BX(t_\text{B}) + GY(t_\text{B})}{1+\tau\mu_r+f_r(t)\varpi
+ [CX(t_\text{B}) + HY(t_\text{B})]\varpi/A_\text{u}} \\[6pt]
d(t_\text{B}) &= \frac{d_\text{ep} + \tau\mu_{\delta\phantom{*}} + f_d(t)\varpi
+ AX(t_\text{B}) + FY(t_\text{B})}{1+\tau\mu_r+f_r(t)\varpi
+ [CX(t_\text{B}) + HY(t_\text{B})]\varpi/A_\text{u}}
\end{aligned}~~\right\}.
\end{equation}
The further transformation to local scan coordinates $w(t_\text{B})$ and
$z(t_\text{B})$ is trivially achieved by means of Eq.~(\ref{eq5}).
Here, $A$, $B$, $C$, $F$, $G$, $H$ are the Thiele--Innes elements of the
orbit and the functions $X$ and $Y$ have their usual meaning in this context
(e.g.\ \citeads{2023A&A...674A...9H}). For a distant source, the denominator
may be set to 1, and the model is then linear in the nine parameters
$a_\text{ep}$, $d_\text{ep}$, $\varpi$, $\mu_{\alpha*}$, $\mu_\delta$,
$A$, $B$, $F$, and $G$. For the vast majority of astrometric binaries, this
should be adequate, but for some nearby
binaries it may be required to take perspective effects into account by using
the full denominator. This then requires (spectroscopic) knowledge of the
systemic radial velocity $v_r$ (for $\mu_r$) and for resolving the ambiguity
of the nodes (to get the correct sign of $C$ and $H$). Apart from the
perspective acceleration, Eq.~(\ref{eq4}) takes into account local perspective effects,
i.e.\ the perspective change of the size and inclination of the orbit, but
ignores the (local) light-travel time effects discussed by
\citetads{2009MNRAS.394.1075H}.

It should be remembered that the values of the fitted parameters in general
depend on the chosen reference point, and it is always necessary to specify
the reference point to which the parameters refer. If the fitted model results
in a non-zero positional offset $(a_\text{ep},d_\text{ep})$, it means that
both the reference point and the offset must be provided to specify the
solution. To avoid this complication, one can choose a new reference point
corresponding to the offset position, transform the epoch astrometry
as described in Appendix~\ref{app:ChangeRefPoint},
and make a new fit of the same model to the transformed data. The resulting
offset should now be essentially zero, thus eliminating the need to give
$a_\text{ep}$ and $d_\text{ep}$ in addition to the reference point. The
latter point then takes on the role of the fitted positional parameters, with
their associated uncertainties, in the same way as is done with $\alpha$
and $\delta$ for the core astrometry.

\subsection{Changing the reference point}
\label{app:ChangeRefPoint}

\begin{figure*}
	\sidecaption
		\includegraphics[width=12cm]{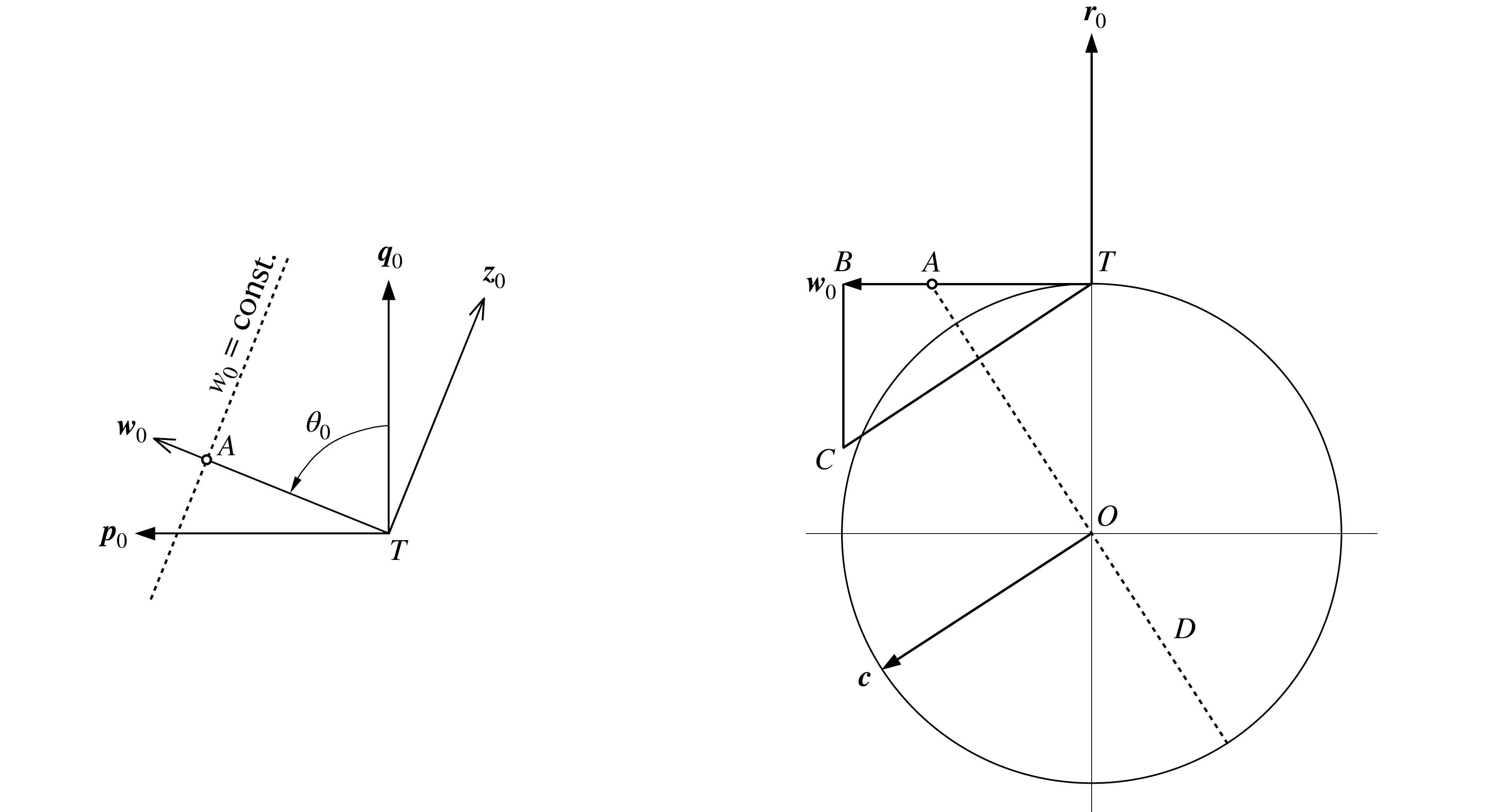}
		\caption{Geometric construction for Eq.~(\ref{eq111a}).
		Left:
		The one-dimensional AL observation locates the image centroid
		somewhere on the observation line (dashed) at distance $w_0$
		from the reference position $T$. The observation line intersects
		the AL unit vector $\vec{w}_0$ at point $A$. In this diagram, unit
		vector $\vec{r}_0=\vec{p}_0\times\vec{q}_0$ points away from the viewer.
		Right:
		A section through the unit sphere in the plane containing the vectors
		$\vec{r}_0$ and $\vec{w}_0$. The great circle $D$, intersecting the tangent
		plane on the observation line, has its pole at unit vector $\vec{c}$, which is
		also in the plane of the diagram. Constructing the triangle $T\!BC$ congruent
		with $OT\!A$, it is seen that $TC$ is normal to $OA$ and therefore parallel
		to $\vec{c}$. Because $\overline{BC}=\overline{TA}=w_0$, we have
		$TC=\vec{w}_0-\vec{r}_0w_0$ and $\overline{TC}=(1+w_0^2)^{1/2}$,
		from which $\vec{c}=(\vec{w}_0-\vec{r}_0w_0)/(1+w_0^2)^{1/2}$.
		Inserting $\vec{w}_0=\vec{p}_0\sin\theta_0+\vec{q}_0\cos\theta_0$
		gives Eq.~(\ref{eq111a}).
		\label{fig:cVector}}
\end{figure*}

For some applications of epoch astrometry it is desirable to change the reference point
$(\alpha_0,\delta_0)$ to some other point $(\alpha_1,\delta_1)$ nearby on
the sky. A typical example could be
a resolved binary, where the components have separate sets of epoch astrometry,
but where the user wants to make a joint solution for the system. It is then necessary
to transform the epoch astrometry of one component to the reference point of the
other component, or to transform both sets to a third reference point. This
section briefly explains how this can be done. Not only the epoch positions $(w,z)$
need to be transformed, but also the ancillary data, in particular $\theta$ and
the parallax factors.
To distinguish the two data sets we use subscript 0 for the original data referring
to $(\alpha_0,\delta_0)$, as in $w_0$ and $\theta_0$, and subscript 1 for the transformed
data referring to $(\alpha_1,\delta_1$), as in $w_1$ and $\theta_1$.
The new reference triad $[\vec{p}_1~\vec{q}_1~\vec{r}_1]$ is immediately obtained
from $\alpha_1$ and $\delta_1$in analogy with Eq.~(\ref{eq:Src2}).

The observation times $t_\text{obs}$ are of course unchanged by the transformation.
The same is in principle the case for the barycentric epochs $t_\text{B}$, but
if the barycentric correction $\Delta t$ is computed according to Eq.~(\ref{eq:Src3}),
with $\vec{r}=\vec{r}_1$, this is not strictly true. If the change in reference position is
less than 1~arcmin, we have $|\vec{r}_1-\vec{r}_0|<3\times 10^{-4}$ and
$|\Delta t_1-\Delta t_0|<0.15$~s, which has a negligible impact on the calculations
even in the most extreme cases of high proper motions. We can therefore disregard
this small discrepancy and transform $\Delta t$ consistently with the parallax factors
as described below. This guarantees that the transformation is strictly reversible.

For a given epoch position $(w_0,z_0)$ and position angle of the scan $\theta_0$,
we have from Eq.~(\ref{eq5}) the offset coordinates $(a_0,d_0)$ relative to the original
reference point, and hence from Eq.~(\ref{eq3}), we obtained the coordinate direction of the observation,
\begin{equation}\label{eq110a}
\vec{\bar{u}} = \frac{\displaystyle\vec{r}_0 + \vec{p}_0 a_0 + \vec{q}_0 d_0}%
{\displaystyle (1+a_0^2+d_0^2)^{1/2}} \, .
\end{equation}
This direction is of course independent of the choice of reference point
(hence it has no subscript), which immediately allows us to compute the new
offset coordinates in analogy with Eq.~(\ref{eq2}),
\begin{equation}\label{eq111}
a_1 = \frac{\displaystyle\vec{p}_1'\vec{\bar{u}}}{\displaystyle\vec{r}_1'\vec{\bar{u}}}\, ,
\quad\quad
d_1 = \frac{\displaystyle\vec{q}_1'\vec{\bar{u}}}{\displaystyle\vec{r}_1'\vec{\bar{u}}}\, .
\end{equation}
It can be noted that the result of Eq.~(\ref{eq111}) is invariant to an arbitrary scaling
of the vector $\vec{\bar{u}}$; thus, if $\vec{\bar{u}}$ is only used for this calculation,
one can omit the normalisation in Eq.~(\ref{eq110a}).

To make the transformation to AL and AC quantities we now need $\theta_1$, the
position angle of the scan at the new reference point. To derive the required
transformation, we note that the observed position of the source, relative to the
original reference point, is somewhere along the `observation line' line of constant
AL coordinate $w_0$ (dashed line in Fig.~\ref{fig:cVector}, left). The same should
be true for constant $w_1$ with respect to the new reference point. We now use an
important property of the gnomonic projection, namely that any straight line in the
local plane coordinates, for example $w_0=\text{constant}$, is the projection of a
great-circle on the celestial sphere. With reference to Fig.~\ref{fig:cVector} we find
that a unit vector towards one of the poles of that great circle is obtained as
\begin{equation}\label{eq111a}
\vec{c} = \frac{\displaystyle\vec{p}_0\sin\theta_0 + \vec{q}_0\cos\theta_0 - \vec{r}_0 w_0}%
{\displaystyle (1+w_0^2)^{1/2}} \, .
\end{equation}
This direction must be the same for this observation, independent
of the reference point (hence it has no subscript). For the new reference point,
we therefore have
\begin{equation}\label{eq111b}
\vec{c} = \frac{\displaystyle\vec{p}_1\sin\theta_1 + \vec{q}_1\cos\theta_1 - \vec{r}_1 w_1}%
{\displaystyle (1+w_1^2)^{1/2}} \, .
\end{equation}
Taking the scalar products of Eq.~(\ref{eq111b}) with $\vec{p}_1$ and $\vec{q_1}$
immediately gives
\begin{equation}\label{eq111c}
\theta_1=\mbox{atan2}(\vec{p}_1'\vec{c},\vec{q}_1'\vec{c})\, .
\end{equation}
It can be noted that Eq.~(\ref{eq111c}) holds also if $\vec{c}$ is not a unit vector,
so one can omit the normalisation in Eq.~(\ref{eq111a}). Finally, the local scan
coordinates with respect to the new reference point are obtained from
\begin{equation}\label{eq114a}
\left.\begin{aligned}
w_1 &= \phantom{-}a_1\sin\theta_1 + d_1\cos\theta_1 \\
z_1 &= -a_1\cos\theta_1 + d_1\sin\theta_1
\end{aligned}\,\,\right\} \, .
\end{equation}

To compute the new parallax factors in analogy with Eq.~(\ref{eq:Lpc2}) we need
the barycentric position of \textit{Gaia}, $\vec{b}_\text{G}$.
From Eqs.~(\ref{eq:Lpc2}) and (\ref{eq:fr}) we have
\begin{equation}\label{eq112a}
\vec{b}_\text{G}/A_\text{u} = -\vec{p}_0 f_{a0}-\vec{q}_0 f_{d0} + \vec{r}_0 \Delta t_0/\tau_A\, ,
\end{equation}
where
\begin{equation}\label{eq112b}
\left.\begin{aligned}
f_{a0} &= f_{w0}\sin\theta_0 - f_{z0}\cos\theta_0 \\
f_{d0} &= f_{w0}\cos\theta_0 + f_{z0}\sin\theta_0
\end{aligned}\,\,\right\} \,
\end{equation}
are the parallax factors in $(a_0,d_0)$ and $\tau_\text{A}=A_\text{u}/c$
is the astronomical unit in light-seconds.
The transformed parallax factors in $a_1$, $d_1$, and the barycentric correction,
are now obtained in analogy with Eqs.~(\ref{eq:Lpc2}) as
\begin{equation}\label{eq113a}
\left.\begin{aligned}
f_{a1} &=-\vec{p}_1'(\vec{b}_\text{G}/A_\text{u}) \\
f_{d1} &=-\vec{q}_1'(\vec{b}_\text{G}/A_\text{u}) \\
\Delta t_1 &=\phantom{+}\vec{r}_1'(\vec{b}_\text{G}/A_\text{u})\tau_A
\end{aligned}~\right\} \, ,
\end{equation}
from which
\begin{equation}\label{eq114}
\left.\begin{aligned}
f_{w1} &= \phantom{-}f_{a1}\sin\theta_1 + f_{d1}\cos\theta_1 \\
f_{z1} &= -f_{a1}\cos\theta_1 + f_{d1}\sin\theta_1
\end{aligned}\,\,\right\} \, ,
\end{equation}
The transformation of $w$, $z$, $\theta$,  $f_w$, $f_z$, and $\Delta t$
from one reference point to another is strictly reversible. When transformed back
to the original reference point, the original values are recovered up to numerical
rounding errors.

\subsection{The origin of shear terms in epoch image data}
\label{sec:shear}

\begin{figure}[b]
	\centering
		\includegraphics[width=0.9\hsize]{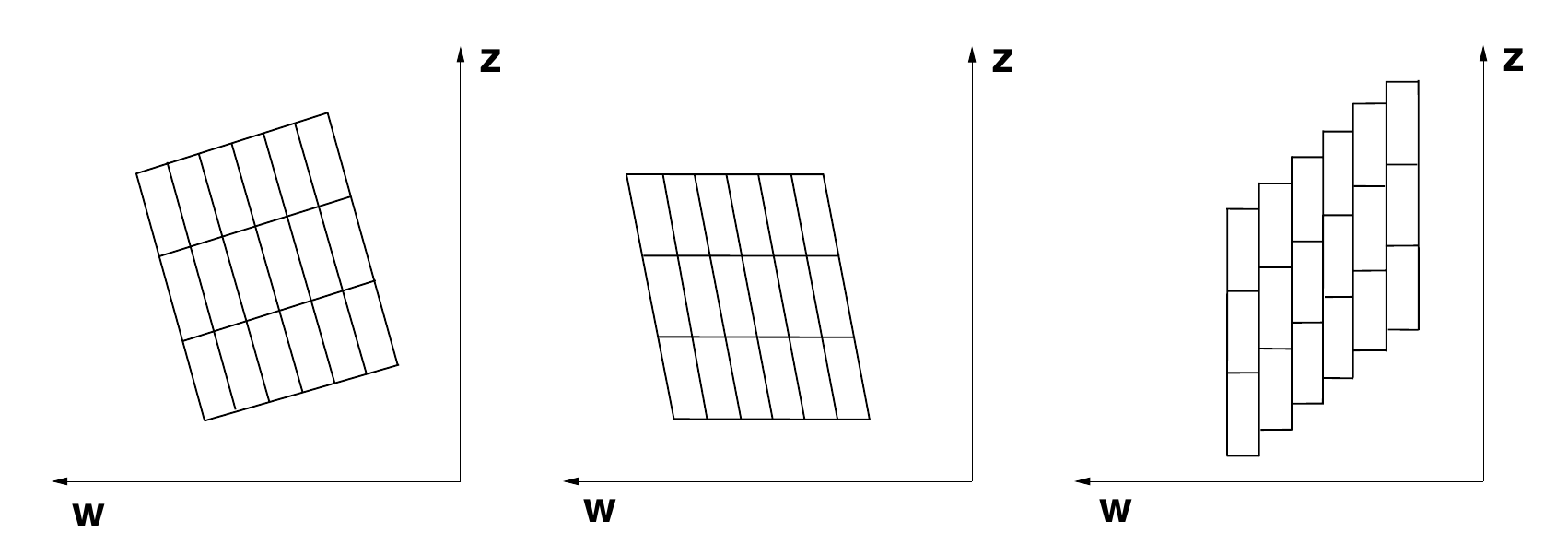}
		\caption{Causes of shear terms in epoch-image data. Left: Rotation of an otherwise rectangular CCD-sample pattern relative to the local scan-coordinate system, producing a non-zero $c_w$. Middle: Optical distortion shearing the projected observation window, also producing a non-zero $c_w$. Right: Across-scan attitude motion during TDI operation, producing a non-zero $v_z$.} \label{fig:LL-061.fig4}
\end{figure}

It is instructive to briefly consider the causes of the shear terms proportional
to $c_w$ and $v_z$ in Eq.~(\ref{eq9a}) and their typical sizes. The three main
causes are illustrated in Fig.~\ref{fig:LL-061.fig4}.

The left-hand
panel shows that shear terms may arise in the ${w,z}$ coordinate system
even if the samples form an exactly rectangular pattern on the sky. The reason
is a possible rotation of the projection of the CCDs on the sky with respect to the
scanning reference system (SRS). The latter is defined by the great circle joining
the two projections of the nominal FoV centres ($\eta=\zeta=0$;
see Figs.~2 and 4 in \citeads{2012A&A...538A..78L}), which in turn defines
the direction of the $w$ axis as described in Sect.~\ref{sec:LpcMaths}.
Due to the TDI operation of the CCDs, this rotation
leads to a non-zero $c_w$ term but does not affect the $v_z$ term (see below).
There are several possible causes of such a rotation: imperfections in the glueing of the
CCDs onto the focal-plane array (FPA), a rotation of the whole FPA with respect to the
above-mentioned great circle, an across-scan offset of the central FPA point from
that great circle, and the detailed pixel geometry within the CCD.

The middle panel illustrates a sheared image of the window on the sky. Such an
effect may be created by optical distortion. Again, due to the TDI operation of the CCDs,
this effect leads to a $c_w$ term only, but not to a $v_z$ term (see below).

The right-hand panel shows the effect of the across-scan attitude motion of images.
This time the samples shown in the panel do not indicate the projection of the physical
CCD samples on the sky, but the projection of TDI samples, that is of the actual
\textit{Gaia} data items. The location of a TDI sample represents the average
location on the sky of
the corresponding charge cloud over the actual exposure time for this sample.
An across-scan attitude motion slowly shifts the location of a given CCD column in
the across-scan direction on the sky and thus the across-scan position of the
TDI samples derived from that column. Across-scan attitude motion is the
only effect that creates a non-zero $v_z$.

In the epoch data, $c_w$ is given for all observations in two-dimensional windows,
that is, essentially for sources brighter than $G=13$. It is given in mas per
AC sample, but can be converted to an equivalent rotation angle (in radians)
through division by the AC sample size, which for the two-dimensional windows
is 354~mas for AF1 and 177~mas for AF2 to AF9. Inspection of the $c_w$ values
for the AF observations shows that the rotation angles have a roughly Gaussian
distribution around zero, with a standard deviation of about $7\times 10^{-5}$~rad.
For 90\% of the AF observations the absolute value of the rotation angle is
$<10^{-4}$~rad. Although $c_w$ is not provided for the one-dimensional
windows used for the vast majority of observations, it is safe to assume that
these statistics apply to those as well.

The distribution of $v_z$ is very different, reflecting the U-shaped distribution
of the AC rate between the extreme values $\pm 170$~mas~s$^{-1}$. For the
AF observations, where the AL sample is always one TDI period of $\simeq 1$~ms,
the maximum AC shift is $\pm 0.17$~mas, which is also the observed
range of $v_z$ in AF.

A further remark should be made concerning the `sample dimensions'
$(\Delta w,\Delta z)$. Due to the TDI operation of the CCDs, the along-scan
sample dimension $\Delta w$ has no connection whatsoever with the physical
size of the CCD samples on the sky. Thus it does not change by e.g.\ focal-length
variations, optical distortion or other optical effects. Instead, it is determined
solely by the ratio between the along-scan attitude motion and the TDI time interval.
It strictly measures the angle by which the spacecraft has rotated between two
successive TDI clock strokes, averaged over the actual exposure time for any
given star image. In stark contrast, the  across-scan
sample dimension (i.e.~$\Delta z$) is solely determined by optical effects and by
the physical size of the CCD pixels, i.e.~by the focal length,
optical distortion, the FPA temperature and so on. It
measures the angular offset between
neighbouring CCD columns, averaged over the path that the star image has taken
on the CCD until being read out at the trailing edge of the CCD.

\subsection{Required knowledge of the AC coordinate}
\label{necessity_of_zeta}

The local scan coordinates $(w,z)$ were introduced to distinguish easily between
AL and AC quantities. The epoch astrometry in \textit{Gaia} DR4 gives the accurate
AL measurement encoded in $w$ (field \gacs{centroid\_pos\_al}), while in the
AC direction only the value of $z$ computed from the fitted source model is given
(field \gacs{calculated\_pos\_ac}). The computed $z$ is relevant, because it defines,
together with $w$, the source direction that was used in the astrometric solution to
evaluate the instrument calibration and make the various transformations required
by the solution. For sources not accurately represented by the standard model, for
example long-period binaries with accelerated proper motion, the actual $z$ may
deviate significantly from the computed value given in the epoch astrometry. This
is the case for both one- and two-dimensional observations.

The orientation of the $w$ axis, defined by the angle $\theta$
(Fig.~\ref{fig:LL-061-fig13}, middle), should ideally be chosen in such a way that errors
in $z$ have minimal impact on the given AL coordinate $w$. For \textit{Gaia} DR4,
$\theta$ is computed by means of Eq.~(\ref{eq:theta}), which is not quite optimal
in this respect. The reason is that this computation ignores several details, for
example the small alignment errors in the mounting of the CCDs, referred to in
Sect.~\ref{sec:shear}, and the fact that the vector $\vec{z}$ in
Eq.~(\ref{eq:theta}) is expressed in a different reference system (CoMRS)
than that of $\vec{p}_0$ and $\vec{q}_0$ (BCRS). In the two-dimensional epoch
images, this mismatch is manifested in non-zero values of the shear factor
$c_w$ of Eq.~(\ref{eq9a}), but for one-dimensional images this information
is not available in the DR4 epoch data.

As discussed in Appendix~\ref{sec:shear}, the $c_w$ values obtained in the
astrometric field (AF) correspond to an RMS rotation of about $7\times 10^{-5}$~rad.
Thus, if the AC coordinate would be known to within $\pm 1$~AC pixel only,
or about 177~mas, the RMS error in $w$ induced by the shear would be
$7\times 10^{-5}\times(177~\text{mas})\simeq 12~\mu$as. This is still
only a fraction of the smallest photon-statistical error obtained for a single
CCD observation of a bright source, which is about $50~\mu$as (e.g.\ Fig.~A.1
in \citeads{2012A&A...538A..78L}). Taking into account that the shear terms
of the successive CCD observations in a transit across the AF are often strongly
correlated, we conclude, however, that the AC position needs to be known with a
precision of the order of 5~mas in order to achieve a systematic accuracy better
than $1~\mu$as per transit. For \textit{Gaia} DR5, $\theta$ is planned to be computed in a way that will minimise this effect.

\FloatBarrier
\end{appendix}

\end{document}